\pdfoutput=1
\documentclass[12pt]{article}

\usepackage[a4paper]{geometry}
\usepackage{graphicx}
\usepackage{amsthm,amsmath,amssymb,mathtools}
\mathtoolsset{showonlyrefs=true}
\usepackage{etoolbox}
\usepackage{dsfont}
\usepackage{booktabs}
\usepackage{tikz}
\usetikzlibrary{positioning,arrows.meta}

\usepackage[linesnumbered,ruled]{algorithm2e}
\SetKwIF{If}{ElseIf}{Else}{if}{then}{else if}{else}{end}
\SetKw{Break}{break}

\usepackage{hyperref}

\usepackage[square,semicolon]{natbib}
\newtheorem{theorem}{Theorem}
\newtheorem{assumption}{Assumption}
\newtheorem{lemma}[theorem]{Lemma}
\newtheorem{proposition}[theorem]{Proposition}
\newtheorem{remark}[theorem]{Remark}
\newtheorem{corollary}[theorem]{Corollary}
\newtheorem{definition}[theorem]{Definition}

\newcommand{\norm}[1]{\left\lVert#1\right\rVert}
\newcommand{\abs}[1]{\left\lvert#1 \right\rvert}

\DeclareFontFamily{U}{matha}{\hyphenchar\font45}
\DeclareFontShape{U}{matha}{m}{n}{
<-6> matha5 <6-7> matha6 <7-8> matha7
<8-9> matha8 <9-10> matha9
<10-12> matha10 <12-> matha12
}{}
\DeclareSymbolFont{matha}{U}{matha}{m}{n}

\DeclareFontFamily{U}{mathx}{\hyphenchar\font45}
\DeclareFontShape{U}{mathx}{m}{n}{
<-6> mathx5 <6-7> mathx6 <7-8> mathx7
<8-9> mathx8 <9-10> mathx9
<10-12> mathx10 <12-> mathx12
}{}
\DeclareSymbolFont{mathx}{U}{mathx}{m}{n}

\DeclareMathDelimiter{\vvvert} {0}{matha}{"7E}{mathx}{"17}%

\DeclarePairedDelimiterX{\normiii}[1]
{\vvvert}
{\vvvert}
{\ifblank{#1}{\:\cdot\:}{#1}}

\newcommand{\by}{\mathbf{y}}
\newcommand{\bx}{\mathbf{x}}
\newcommand{\bz}{\mathbf{z}}
\newcommand{\bZ}{\mathbf{Z}}
\newcommand{\bK}{\mathbf{K}}
\newcommand{\bq}{\mathbf{q}}
\newcommand{\bof}{\mathbf{f}}
\newcommand{\bv}{\mathbf{v}}
\newcommand{\be}{\mathbf{e}}
\newcommand{\ba}{\mathbf{a}}
\newcommand{\bb}{\mathbf{b}}
\newcommand{\bd}{\mathbf{d}}
\newcommand{\bw}{\mathbf{w}}
\newcommand{\bg}{\mathbf{g}}
\newcommand{\bzeros}{\mathbf{0}}
\newcommand{\bone}{\mathbf{1}}

\newcommand{\blambda}{\boldsymbol{\lambda}}
\newcommand{\bnu}{\boldsymbol{\nu}}
\newcommand{\balpha}{\boldsymbol{\alpha}}
\newcommand{\bLambda}{\boldsymbol{\Lambda}}
\newcommand{\bMu}{\boldsymbol{\mathcal{M}}}
\newcommand{\bmu}{\boldsymbol{\mu}}
\newcommand{\bpi}{\boldsymbol{\pi}}
\newcommand{\btau}{\boldsymbol{\tau}}
\newcommand{\bDelta}{\boldsymbol{\Delta}}
\newcommand{\bPi}{\boldsymbol{\Pi}}
\newcommand{\bell}{\boldsymbol{\ell}}
\newcommand{\bsigma}{\boldsymbol{\sigma}}

\newcommand{\Multi}{\mathbf{Multi}}
\newcommand{\Bin}{\mathbf{Bin}}
\newcommand{\Pois}{\mathbf{Pois}}

\newcommand{\ind}{\mathds{1}}
\newcommand{\argmax}{\operatorname*{argmax}}
\newcommand{\argmin}{\operatorname*{argmin}}

\title{Fast Detection of Abrupt Changes in Epidemiological Models}
\author{Florian Pein\thanks{School of Mathematical Sciences, Lancaster University, UK. \href{mailto:f.pein@lancaster.ac.uk}{f.pein@lancaster.ac.uk}} \and Lorenzo Rimella\thanks{Department of Economics, University of Bergamo, Italy. \href{mailto:lorenzo.rimella@unibg.it}{lorenzo.rimella@unibg.it}} \and Gaetano Romano\thanks{School of Mathematical Sciences, Lancaster University, UK. \href{mailto:g.romano@lancaster.ac.uk}{g.romano@lancaster.ac.uk}}}

\begin{document}

\maketitle

\begin{abstract}
Epidemic dynamics can shift abruptly when a new variant emerges, an intervention is imposed, or the reporting system changes, and our focus is on estimating these time points. Existing changepoint methods for compartmental models are predominantly Bayesian and either fix the number of changes in advance, allow only a single change, or assume complete reporting. The few frequentist approaches use deterministic dynamics and, to the best of our knowledge, lack theoretical guarantees. We propose \texttt{EpiC}, a general frequentist method for estimating an unknown number of abrupt parameter changes in stochastic epidemic models using a goodness-of-fit criterion. We then study the method in detail for stochastic compartmental models, using a Poisson approximate likelihood that is inexpensive to evaluate and can be maximised by gradient-based optimisation. Under regularity and identifiability conditions, we establish consistency of the underlying single-changepoint test as the population size $N$ grows and show that it consistently detects vanishing parameter changes of size $\Delta \gg N^{-1/2}$. We also prove that this rate is optimal: no test can consistently detect changes of size $\Delta = \mathcal{O}(N^{-1/2})$. Numerical experiments demonstrate good performance in both single- and multiple-changepoint scenarios. We analyse the 1995 Ebola outbreak in the Democratic Republic of the Congo and the first COVID-19 wave in Lombardia, identifying changes consistent with documented interventions and changes in reporting. Code is available at \url{https://github.com/gtromano/EpiC/}.
\end{abstract}

\section{Introduction}\label{sec:introduction}

Epidemiological modelling is crucial for understanding how a disease spreads and for informing decisions about which interventions to impose, when to relax them, and how to assess their effects afterwards. Compartmental models \citep{kermack1927contribution,keeling2008modeling} are a standard tool for studying these dynamics at the population level. They partition individuals into compartments representing disease states, with movements between compartments describing the evolution of the epidemic. Their flexibility has made them widely used: modellers can incorporate as much detail as the data support, including immigration and emigration \citep{ning2023iterated}, metapopulation structure \citep{park2020inference}, spatial interaction \citep{Funk2020}, seasonal variation \citep{stocks2020model}, under-reporting \citep{kucharski2020early}, and clutter \citep{whitehouse2023}.

Compartmental models are often formulated as systems of deterministic ordinary differential equations \citep{keeling2008modeling}, motivated as large-population limits of stochastic counterparts. This is convenient, but it attributes all randomness in the data to the observation model and can therefore under-represent uncertainty \citep{king2015avoidable}. Stochastic compartmental models account for randomness in the compartment counts themselves, but at a greater computational cost. Since the counts are
observed only partially and noisily, evaluating the likelihood requires marginalising over the unobserved states. Inference therefore typically relies on simulation-based methods \citep{neal2015exact,kypraios2017tutorial,ENDO2019100363,wang2025bayesian} or approximations \citep{whiteley2021inference,whitehouse2023}.

While the parameters of these models are often assumed to be constant, there is growing interest in allowing them to vary over time. Examples include periodic parameters for seasonal outbreaks \citep{stocks2020model,tang2020review}, transmission rates that decay over time or drop at dates fixed in advance \citep{lekone2006statistical,loli2020monitoring,gozzi2021importance}, and rates driven by exogenous covariates \citep{eisenberg2013examining}. Alternatively, temporal variation can be represented through the model structure by adding compartments for variants, vaccination, or behavioural strata \citep{ramos2021modeling,dashtbali2021compartmental}. A separate strand of research estimates the transmission rate nonparametrically \citep{pollicott2012extracting,xu2016bayesian,kypraios2018bayesian,jagan2020fast}.

Our focus is on dynamics that shift abruptly at unknown times. The emergence of a new variant \citep{ramos2021modeling}, a change in social behaviour \citep{dashtbali2021compartmental}, the delayed effect of an extreme weather event \citep{eisenberg2013examining}, or a change in the reporting system can all produce such a shift. Moreover, even when the date of an intervention is known, estimating the timing and magnitude of a change can help assess whether and when the epidemic dynamics changed following the intervention, for example when studying the effectiveness of a lockdown \citep{woods2025}.

Combining changepoint detection with compartmental modelling is relatively recent. Approaches that estimate the changepoints without a prior are few, and all assume deterministic dynamics: \citet{kim2020estimating} fit an SIR model with a single break by least squares, \citet{sun2024magic} apply a generalised likelihood ratio test to a Gaussian-process approximation of the ODE solution, and \citet{lotfi2026mica} combine binary segmentation with penalised fits of model simulations. Bayesian approaches are more common, but typically fix the number of changepoints together with their dates or place informative priors around documented intervention times \citep{dehning2020inferring,mbuvha2020bayesian,mandal2020detection,dass2021data}, assume complete reporting \citep{boys2007bayesian,guyin2022bayesian,huang2024detecting,johnson2025bayesian}, or segment a summary count first and fit an epidemic model within each segment afterwards \citep{jiang2021bayessmiles}. Others apply generic changepoint detectors to a summary series, such as daily infections or a transmission rate computed from the compartment counts \citep{axioms11050213}. More general changepoint detection techniques for hidden Markov and state-space models also exist, but many focus on detecting a single change or assume that the model parameters are known \citep{lai1995sequential,lai1998information,fuh2003sprt,andrieu2004particle,moustakides2019detecting,fuh2021asymptotically,ford2023exactly}.

To the best of our knowledge, no existing method estimates an unknown number of abrupt changes in a stochastic compartmental model from partially observed counts while providing theoretical guarantees for its underlying changepoint test. To address this methodological gap, we propose \texttt{EpiC}  (\textbf{epi}demiology \textbf{c}hange\-point estimator), a general frequentist framework that infers both the number and locations of changes from epidemiological data. A single change is detected by maximising a goodness-of-fit criterion under the no-change and single-change models and comparing the resulting test statistic with a threshold calibrated by Monte Carlo simulation under the null hypothesis. The framework only requires a parametric family and an optimisable goodness-of-fit criterion, allowing the epidemiological model to be chosen to suit the application. Possible criteria include the likelihood function and approximations to it.

To estimate multiple changepoints, one could in principle search over all combinations of locations, but the number of combinations grows exponentially with the number of changes. The changepoint literature offers many alternatives, most prominently binary segmentation and its variants \citep{fryzlewicz2014wild,kovacs2023seeded} and pruned dynamic programmes for penalised likelihood estimation \citep{Jackson,Killick,maidstone2017optimal};
for overviews, we refer the reader to \citet{basseville1993detection,csorgo1997limit,truong2020selective,cho2024data}. However, applying these methods to partially observed compartmental models is not straightforward, as the observations are coupled through the latent process. \texttt{EpiC} instead proceeds greedily on a growing window. The window is enlarged until a change is found, that location is then fixed, and all parameters are re-estimated at each subsequent step. Restricting the search to a window is standard practice, going back to the moving-sum test  for parameter constancy of \citet{chu1995mosum} and its descendants \citep{eichinger2018mosum,kirch2024data}. Section~\ref{sec:method} gives the details including why the common alternatives are not feasible.

The computational efficiency of \texttt{EpiC} depends on whether the goodness-of-fit criterion can be maximised efficiently. For compartmental models, in Section~\ref{sec:PALcompartmental} we use the Poisson approximate likelihood (PAL) of \citet{whitehouse2023}, which approximates the predictive distribution, the filtering distribution, and the likelihood increments by products of Poisson distributions. It is inexpensive to evaluate and can be maximised by gradient-based optimisation using automatic differentiation. 

In Section~\ref{sec:theory} we study the underlying single-changepoint test and show that its decisions are asymptotically correct when changes are large enough; see Theorem~\ref{theorem:main}. The asymptotics are in the population size $N$, with the number of observations $T$ held fixed, and we allow the size of the change to converge to zero as $N$ grows. What ``large enough'' means is made precise in Theorem~\ref{theorem:largeKLGeneral}: a change of size $\Delta$ in the parameter vector is detectable whenever $\Delta \gg N^{-1 \slash 2}$, provided that certain assumptions on the compartmental model hold. Conversely, Theorem~\ref{theorem:lowerBound} shows that no test can consistently detect changes of size $\Delta = \mathcal{O}(N^{-1 \slash 2})$. We verify the relevant conditions for an SIR model; see Proposition~\ref{prop:summarySIRcases}. To the best of our knowledge, these are the first detectability results for changepoints in a stochastic compartmental model.

In Section~\ref{sec:simulations} we assess \texttt{EpiC} on simulated SIR data. Under the null hypothesis, the test statistic is almost unaffected by the population size and grows slowly with $T$, in line with what is known for a single change in the mean of independent Gaussian observations. The estimation errors are also remarkably stable across the true parameter vectors considered. Under the alternative, changes are detected and located well, although accuracy decreases as more parameters have to be estimated. Some large errors appear to be related to the identifiability of the model: compartmental models are known to be poorly identifiable \citep{whiteley2021inference,gallo2022lack,whitehouse2023}, and fixing a parameter such as the reporting probability improves the estimates considerably.

Section~\ref{sec:applications} turns to two real-world outbreaks. For the 1995 Ebola outbreak in the Democratic Republic of the Congo, we fit an SEIR model to incidence data and estimate a change, with a sharp drop in the reproduction number, on 9 May or one day later, depending on whether the reporting probabilities are plugged in or estimated. On 9 May, the diagnosis of Ebola was confirmed, and all published fits of these data allow the transmission rate to fall from this date; this is directly identified by \texttt{EpiC} from the data without including any information a priori. For the first COVID-19 wave in Lombardia, Italy, we fit an SEIRAH model to prevalence data and we find two changes: the first occurs one day after Lombardia was closed off and is associated with a drop in the transmission rate; the second occurs in May, when reporting changed.

\section{Detecting abrupt changes}\label{sec:method}

In this section we present our methodology for detecting single and multiple changepoints in epidemiological models. We keep the setting general: all we require is a parametric model equipped with a goodness-of-fit criterion, and none of what follows is specific to epidemiology. Compartmental models and the PAL as a goodness-of-fit criterion are treated in Section~\ref{sec:PALcompartmental}. Stochastic, partially observed compartmental models are nevertheless the only ones we have in mind in this section, and they dictate the design: their whole path is coupled, which rules out the standard search strategies, see the discussion in Section~\ref{sec:multipleCps}.

\subsection{Model}\label{sec:model}

Let $T \in \mathbb{N}$ be the time horizon and let $\by_{\lceil T \rceil} = (\by_1,\ldots,\by_T)$, with $\by_t \in \mathbb{Y}$, be a time series of $T$ observations generated by a model with observation space $\mathbb{Y}$ and underlying parameter $\theta^\star_{\lfloor T \rfloor} \in \Theta_T$. Here, with $\mathbb{N}_0 \coloneqq \{0\} \cup \mathbb{N}$, for $n \in \mathbb{N}_0$ we use the notation $\lceil n \rceil \coloneqq \{1,\dots,n\}$, with $\lceil 0 \rceil \coloneqq \emptyset$, and $\lfloor n \rfloor \coloneqq \{0\} \cup \lceil n \rceil$. We use the same symbols for indexing, i.e.~$\bx_{\lceil n \rceil} \coloneqq (\bx_1,\dots,\bx_n)$ and $\bx_{\lfloor n \rfloor} \coloneqq (\bx_0,\dots,\bx_n)$. Each element $\theta_{\lfloor T \rfloor} \in \Theta_T$ consists of a parameter vector $\theta_0 \in \Theta_{\mathrm{init}} \subseteq \mathbb{R}^{p_0}$ governing the initial conditions and, for each time point $t \in \lceil T \rceil$, a parameter vector $\theta_t \in \Theta \subseteq \mathbb{R}^{p}$ governing the
evolution of the time series at time $t$; that is, $\Theta_T = \Theta_{\mathrm{init}} \times \Theta^T$.

We assume that $\theta^\star_{\lfloor T \rfloor}$ is piecewise constant in time, meaning that there exist $K^\star$ changepoints at $\tau^\star_0 \coloneqq 0 < \tau^\star_1 < \cdots <
\tau^\star_{K^\star} < T \eqqcolon \tau^\star_{K^\star + 1}$ and vectors $\vartheta^{\star}_0,\ldots,\vartheta^\star_{K^\star} \in \Theta$, with
$\vartheta^\star_k \neq \vartheta^\star_{k + 1}$ for $k = 0,\ldots,K^\star - 1$, such that
\begin{equation}\label{eq:changepointStructure}
\theta^\star_t = \vartheta^\star_k, \quad
\forall\ \tau^\star_k < t \leq \tau^\star_{k + 1},\
k = 0,\ldots,K^\star.
\end{equation}
Throughout, $\theta_0^\star$ parametrises the initial conditions and is not subject to the changepoint structure. The vector $\theta^\star_{\lfloor T \rfloor}$ is determined by $\theta_0^\star$, the changepoints $\tau^\star_{\lceil K^\star \rceil}$, and the segment parameters $\vartheta^\star_{\lfloor K^\star \rfloor}$. Conversely, the changepoints and
segment parameters are uniquely determined by $\theta^\star_{\lfloor T \rfloor}$. We use the two representations interchangeably whenever there is no risk of ambiguity.

\subsection{Testing for a single changepoint}\label{sec:singleCp}

In this section, we derive a statistic to test whether the epidemic has no
abrupt change versus a single change at a fixed
$\tau \in \lceil T - 1 \rceil$. More precisely, we test the hypothesis
\begin{equation}
\theta^\star_{\lfloor T \rfloor} \in \Theta_T^0
\coloneqq
\big\{\theta_{\lfloor T \rfloor} \in \Theta_T\, :\,
\exists\ \vartheta_0 \in \Theta \text{ s.t. }
\theta_t = \vartheta_0,\, t \in \lceil T \rceil\big\}
\end{equation}
against the alternative model
\begin{equation}
\theta^\star_{\lfloor T \rfloor} \in \Theta_{T,\tau}^{1}
\coloneqq
\bigg\{ \theta_{\lfloor T \rfloor} \in \Theta_T\, : \,
\exists\ \vartheta_0,\vartheta_1 \in \Theta \text{ s.t. }
\theta_t = \begin{cases}
\vartheta_0 & \text{if } t = 1,\ldots,\tau,\\
\vartheta_1 & \text{if } t = \tau + 1,\ldots,T
\end{cases}
\bigg\}.
\end{equation}
For any parameter $\theta_{\lfloor T \rfloor} \in \Theta_T$, let
$\mathcal{L}_T(\theta_{\lfloor T \rfloor})$ be a goodness-of-fit criterion
measuring how well $\theta_{\lfloor T \rfloor}$ fits the observation vector
$\by_{\lceil T \rceil}$, with larger values indicating a better fit.
Examples include the log-likelihood function and approximations to it, such
as the PAL approximation detailed in Section~\ref{sec:PAL}. Suppose that we
can compute the following maximisers, that is, parameter estimates under the
null and alternative models:
\begin{equation}
\hat{\theta}^{0}_{\lfloor T \rfloor}
\in \argmax_{\theta_{\lfloor T \rfloor} \in \Theta_{T}^0}
\mathcal{L}_T\left(\theta_{\lfloor T \rfloor}\right)
\quad \text{and} \quad
\hat{\theta}^{1, \tau}_{\lfloor T \rfloor}
\in \argmax_{\theta_{\lfloor T \rfloor} \in \Theta_{T,\tau}^{1}}
\mathcal{L}_T\left(\theta_{\lfloor T \rfloor}\right),
\end{equation}
where, in the case of multiple maximisers, we pick an arbitrary one. In
practice, the maximisers are not available in closed form and can be computed,
for instance, by gradient-based optimisation; see
Section~\ref{sec:optimisation}. Other optimisation schemes can also be
integrated into our approach. We then define our test statistic as
\begin{equation}\label{eq:testStatisticSingleChange}
\mathcal{T}_{T}(\tau) \coloneqq
\mathcal{L}_T\left(\hat{\theta}^{1, \tau}_{\lfloor T \rfloor} \right)
- \mathcal{L}_T\left(\hat{\theta}^{0}_{\lfloor T \rfloor}\right).
\end{equation}
As the location of the potential changepoint is unknown, we take the
maximum over all possible locations. We reject the null hypothesis that
$\theta^\star_{\lfloor T \rfloor} \in \Theta_T^0$ if
\begin{equation}\label{eq:testStatisticSingleChangeMax}
\mathcal{T}_T \coloneqq
\max_{\tau \in \lceil T - 1 \rceil} \mathcal{T}_{T}(\tau) > c_T,
\end{equation}
where the threshold $c_T$ is the $(1-\alpha)$-quantile of $\mathcal{T}_T$
under the null hypothesis. Note that this quantile can depend on the unknown
null parameters $\theta_0$ and $\vartheta_0$. In practice, it is obtained by
Monte Carlo simulation; see Sections~\ref{sec:tuning} and
\ref{sec:sim_null}, where we also discuss the unknown null parameters in a
general context.

In summary, we have obtained a test for the null hypothesis $\theta^\star_{\lfloor T \rfloor} \in \Theta_T^0$ against the alternative $\theta^\star_{\lfloor T \rfloor} \in \bigcup_{\tau \in \lceil T - 1 \rceil}\Theta_{T,\tau}^{1}$. If the test does not reject the null hypothesis, then $\theta^\star_{\lfloor T \rfloor}$ is estimated by $\hat{\theta}^{0}_{\lfloor T \rfloor}$. Otherwise the changepoint location is estimated by $\hat{\tau} \coloneqq \argmax_{\tau \in \lceil T - 1 \rceil} \mathcal{T}_{T}(\tau)$ and $\theta^\star_{\lfloor T \rfloor}$ by $\hat{\theta}^{1, \hat{\tau}}_{\lfloor T \rfloor}$.

\subsection{Multiple changepoints}\label{sec:multipleCps}

We now extend the approach to multiple changepoints. An exhaustive search over all possible combinations of changepoints scales exponentially with the number of changepoints and quickly becomes computationally infeasible. To address this challenge, the changepoint detection literature commonly employs methods such as binary segmentation and dynamic programming. Binary segmentation techniques \citep{fryzlewicz2014wild, kovacs2023seeded} search for a single changepoint, fix it, and then recursively search for additional changepoints to the left and right, terminating when further segmentation no longer yields a significant improvement. Applying these techniques typically involves fitting the observations within each interval separately. Dynamic programming approaches \citep{Jackson, maidstone2017optimal} compute optimal solutions for all time points preceding $t$ and use them to derive the optimal segmentation up to time $t$. This is exact when the objective can be expressed as a sum of segment-specific costs, and can allow for computationally efficient pruning strategies.

Applying these methods to epidemiological models is challenging because the fit within one interval may depend on the dynamics in other intervals. For example, the compartmental models discussed in Section~\ref{sec:PALcompartmental} are hidden Markov models, so observations are conditionally independent given the latent process but otherwise dependent. As a result, the log-likelihood cannot generally be decomposed into additive segment-specific contributions. Therefore, to keep our method computationally feasible, we propose the greedy window-based approach \texttt{EpiC}. It uses an extension of the test in Section~\ref{sec:singleCp} to decide whether there is an additional changepoint within a given window. The window is enlarged until a changepoint is detected or the end of the data is reached. Once a changepoint is detected, the window is reset to a small one starting immediately after it. Detected changepoint locations are fixed once and for all, whereas all parameters are re-estimated at every subsequent step. Numerical experiments (Section~\ref{sec:simulations}) and real-data applications (Section~\ref{sec:applications}) show that this provides a good trade-off between statistical accuracy and computational efficiency.

We now detail \texttt{EpiC}. Let $W \in \mathbb{N}$ be a given window size, used both as the initial window size and as the amount by which the window is enlarged, and let $c_T > 0$ be a threshold. The choice of these two tuning parameters is discussed in Section~\ref{sec:tuning}. To define the test used at each iteration, consider a changepoint vector $\tilde{\btau} \coloneqq (\tilde{\tau}_0,\ldots,\tilde{\tau}_{K+1})$, with
$0 \eqqcolon \tilde{\tau}_0 < \tilde{\tau}_1 < \cdots < \tilde{\tau}_{K} < \tilde{\tau}_{K+1} \coloneqq u$. We define the parameter space
\begin{equation}
    \Theta_u(\tilde{\btau})
    \coloneqq
    \big\{
    \theta_{\lfloor u \rfloor} \in \Theta_u\,:\,
    \exists\ \vartheta_0,\ldots,\vartheta_K \in \Theta
    \text{ s.t. }
    \theta_t = \vartheta_k
    \ \forall\ \tilde{\tau}_k < t \leq \tilde{\tau}_{k+1},\,
    k \in \lfloor K \rfloor
    \big\},
\end{equation}
where $\vartheta_k$ denotes the parameter value for the segment from
$\tilde{\tau}_k + 1$ to $\tilde{\tau}_{k+1}$. Here and in the following,
an expression such as $(\bx,\tau,u)$
denotes the vector obtained by appending $\tau$ and $u$ to a vector
$\bx$.

Suppose that $\hat{K}$ changepoints have already been detected, with locations $\hat{\btau} \coloneqq (\hat{\tau}_0,\ldots,\hat{\tau}_{\hat{K}})$, where $\hat{\tau}_0 = 0$, and that $u$ is the right endpoint of the current window. We compare two models: one that assumes no additional changepoint between $\hat{\tau}_{\hat{K}}$ and $u$, denoted by $(\hat{\btau},u)$; and another that assumes one additional changepoint at $\tau \in \{\hat{\tau}_{\hat{K}}+1,\ldots,u-1\}$, denoted by $(\hat{\btau},\tau,u)$. We compare the fit of these models to the observations $\by_{\lceil u \rceil}$ using
\begin{equation}\label{eq:testStatistic}
\begin{split}
\mathcal{T}_{\hat{\btau},u}(\tau)
\coloneqq\;&
\max_{\theta_{\lfloor u \rfloor} \in
\Theta_u((\hat{\btau},\tau,u))}
\mathcal{L}_u\left(\theta_{\lfloor u \rfloor}\right)
-
\max_{\theta_{\lfloor u \rfloor} \in
\Theta_u((\hat{\btau},u))}
\mathcal{L}_u\left(\theta_{\lfloor u \rfloor}\right).
\end{split}
\end{equation}
This extends the statistic in \eqref{eq:testStatisticSingleChange} by allowing for previously detected changepoints. In particular, $\mathcal{T}_T(\tau) = \mathcal{T}_{(0),T}(\tau)$.

We initialise the algorithm with $\hat{K}=0$, $\hat{\tau}_0=0$, and $u=\min(W,T)$. At each iteration, we compute
\begin{equation}
\mathcal{T}_{\hat{\btau},u}
\coloneqq
\max_{\tau \in \{\hat{\tau}_{\hat{K}}+1,\ldots,u-1\}}
\mathcal{T}_{\hat{\btau},u}(\tau).
\end{equation}
The algorithm then proceeds as follows. If $\mathcal{T}_{\hat{\btau},u} > c_T$, we add a changepoint at
\[ \hat{\tau}_{\hat{K}+1} \coloneqq \min \argmax_{\tau \in \{\hat{\tau}_{\hat{K}}+1,\ldots,u-1\}} \mathcal{T}_{\hat{\btau},u}(\tau).\]
In the case of multiple maximisers, we choose the earliest; however, this did not occur in our simulations. We then increase $\hat{K}$ by one and reset the right endpoint to $u=\min(\hat{\tau}_{\hat{K}}+W,T)$. If $\mathcal{T}_{\hat{\btau},u} \leq c_T$ and $u<T$, no changepoint is detected and we enlarge the window by setting $u=\min(u+W,T)$. If $\mathcal{T}_{\hat{\btau},u} \leq c_T$ and $u=T$, the algorithm stops. At every iteration, the previously detected changepoint locations remain fixed, while all model parameters are re-estimated when evaluating the test statistic. After the algorithm stops, the parameter vector is estimated
by
\begin{equation}
\hat{\theta}_{\lfloor T \rfloor}
\in \argmax_{\theta_{\lfloor T \rfloor} \in
\Theta_T((\hat{\btau},T))}
\mathcal{L}_T\left(\theta_{\lfloor T \rfloor}\right).
\end{equation}
Pseudocode summarising the approach is given in Algorithm~\ref{alg:epic}.

\begin{algorithm}[t]
    \caption{The \texttt{EpiC} algorithm.}
    \label{alg:epic}

    \KwData{the observed data $\by_{\lceil T \rceil}$}
    \KwIn{the window size $W \in \mathbb{N}$ and the threshold $c_T > 0$}

    $\hat{K} \leftarrow 0$, $\hat{\btau} \leftarrow (0)$, and $u \leftarrow \min(W, T)$

    \While{\textnormal{true}}{
        $\mathcal{T}_{\hat{\btau},u} \leftarrow \max_{\tau \in \{\hat{\tau}_{\hat K}+1,\ldots,u - 1\}} \mathcal{T}_{\hat{\btau},u}(\tau)$
        \tcp*[\bof]{see \eqref{eq:testStatistic} for details}

        \If{$\mathcal{T}_{\hat{\btau},u} > c_T$}{

            $\hat{\tau}_{\mathrm{new}} \leftarrow \min \argmax_{\tau \in \{\hat{\tau}_{\hat K}+1,\ldots,u - 1\}} \mathcal{T}_{\hat{\btau},u}(\tau)$

            $\hat{K} \leftarrow \hat{K}+1$, $\hat{\btau} \leftarrow (\hat{\btau}, \hat{\tau}_{\mathrm{new}})$, and $u \leftarrow \min(\hat{\tau}_{\hat K}+W,T)$
        }
        \Else{
            \lIf{$u = T$}{\Break}
            $u \leftarrow \min(u+W,T)$
        }
    }

    $\hat{\theta}_{\lfloor T \rfloor} \leftarrow \argmax_{\theta_{\lfloor T \rfloor} \in \Theta_T((\hat{\btau},T))} \mathcal{L}_T(\theta_{\lfloor T \rfloor})$

    \Return{$\hat{\btau},\hat{\theta}_{\lfloor T \rfloor}$}
\end{algorithm}

\subsection{Parameter tuning}\label{sec:tuning}

Ideally, the threshold $c_T > 0$ would be chosen so that the family of tests controls the familywise error rate at level $\alpha$. Such a choice, however, may depend on the number of observations, the model parameters, and the changepoint configuration. Our simulations show that the $(1-\alpha)$-quantile of the single-changepoint statistic is highly robust to the underlying parameter vector $\theta^\star_{\lfloor T \rfloor}$. For fixed $T$, we therefore estimate this quantile of $\mathcal{T}_T$ in \eqref{eq:testStatisticSingleChangeMax} from Monte Carlo samples pooled over a representative set of null parameter values. Allowing for multiple changepoints may require a larger critical value: in other changepoint settings, the penalty is known to scale as $\log T$ for multiple changes rather than $\log\log T$ for a single change; see \citep[Theorem~1]{chan2013detection} and \citep[Propositions~1,~2 and~5]{verzelen2023optimal}. We do not incorporate this factor explicitly and instead use the quantile level $1-\alpha=95\%$. In Section~\ref{sec:simulations}, we assess the performance of this choice in our setup. An alternative approach based on an elbow plot is used in the COVID-19 application; see Section~\ref{sec:covid}.

The choice of the window size $W \in \mathbb{N}$ is also important. If the initial window or the increments by which it is enlarged are too large, there is a risk of having two changepoints within the window simultaneously. This can lead to poor estimates, as we test for a single additional changepoint at a time. If $W$ is too small, the estimate of a changepoint location may be inaccurate due to the limited number of observations available when the change is detected. Since our method fixes changepoint locations once estimated, it cannot recover from such errors. In practice, choosing $W$ too small is often the lesser risk, as detecting a changepoint also requires a sufficient number of observations after it, but this comes at a greater computational cost, as more iterations may be needed. Multi-window approaches are also available to mitigate the problem of window choice; see, for instance, \citet[Section~VI]{10129981}. However, these introduce an additional trade-off between computational complexity and performance.

\section{Model and goodness-of-fit criterion}\label{sec:PALcompartmental} 

In this section, we specify the parametric model we consider and for which we develop theoretical results. Specifically, after summarising the main notation, we mathematically define the class of stochastic compartmental models we consider and introduce the PAL algorithm  as a goodness-of-fit criterion.

\subsection{Notation}\label{sec:notation}

In compartmental models, apart from the time horizon $T$, there are two crucial quantities: the population size $N \in \mathbb{N}$ and the number of compartments $M \in \mathbb{N}$.

Vectors are column vectors and $\bx^\top$ denotes the transpose of $\bx$. For $\bx \in \mathbb{R}^m$ and $\mathbf{Z} \in \mathbb{R}^{m \times n}$ we write $\bx^{(i)}$ and $\mathbf{Z}^{(i,j)}$ for their entries, and $\mathbf{Z}^{(i, \cdot)}$ and $\mathbf{Z}^{(\cdot, j)}$ for the $i$-th row and the $j$-th column of $\mathbf{Z}$. More generally, for a finite index set $\mathcal{J}$ we write $\mathbb{R}^{\mathcal{J}}$ and $\mathbb{R}^{\mathcal{J} \times n}$ for the vectors and matrices whose entries and rows, respectively, are indexed by $\mathcal{J}$. In particular, the entries of state and rate vectors are indexed by the compartment labels, e.g.~$\bx^{(I)}$ is the entry of the infectious (I) compartment. Let $\bone_m$ and $\bzeros_m$ be the vectors of ones and zeros, $\bzeros_{m \times n}$ the zero matrix, and $\mathbf{I}_m$ the identity matrix. We use $\be_i$ for the $i$-th standard basis vector, whose dimension is omitted. Vectors and matrices whose entries or rows are indexed by compartments or by pairs of a time and a compartment are set in bold, e.g.~$\bx$, $\bq$, $\mathbf{K}$, and $\mathbf{A}$, whereas parameters and other elements of the parameter spaces, such as $\theta_t$ and $D$, are set in plain type. Let $\mathbb{S}^m \coloneqq \{\bx \in [0,1]^m : \bone_m^\top \bx = 1\}$ be the $m$-dimensional simplex. For vectors of equal length, $\odot$ and $\oslash$ denote elementwise multiplication and division, with scalars broadcast, and functions such as $\log$ and factorial are applied entrywise. For $\bx \in [0,\infty)^m \setminus \{\bzeros_m\}$ we write $\bar{\bx} \coloneqq \bx \oslash \big( \bone_m^\top \bx \big) \in \mathbb{S}^m$ for the associated vector of proportions.

\subsection{Compartmental models}\label{sec:compartmental}

We consider a class of stochastic compartmental models in which the compartment counts over time, $\bx_{\lfloor T \rfloor} = (\bx_0,\ldots,\bx_T)$, are hidden and noisily observed through $\by_{\lceil T \rceil}^N$, which represents the data in Section~\ref{sec:method}. At each time step $t$, we have $\bone_M^\top \bx_t = N$, and hence $\bar{\bx}_t = \bx_t \oslash N \in \mathbb{S}^M$ is the corresponding vector of proportions. Specifically, the hidden compartment counts follow the Markovian dynamics
\begin{equation} \label{eq:prevalence_compartmental_model}
    \begin{split}
        &\bx_0 \sim \Multi(N, \bpi_0(\theta_0^\star)^\top) \quad \text{ and } \quad
        \bx_t^{(j)} =\sum_{i=1}^M \bZ_t^{(i,j)},\\
        & \text{with } \bZ_t^{(i,\cdot)}| \bx_{t-1} \sim \Multi\left (\bx_{t-1}^{(i)},
        \mathbf{K}_{\bar{\bx}_{t-1}}(\theta_t^\star)^{(i,\cdot)}\right )
        \text{ independently for } i = 1,\dots,M,
    \end{split}
\end{equation}
where $\bpi_0(\theta_0) \in \mathbb{S}^M$ is a column probability vector representing the initial probabilities of being in each compartment, $\mathbf{K}_{\bar{\bx}}(\theta)$ is a stochastic transition matrix whose $(i,j)$-th entry gives the probability that an individual in compartment $i$ moves to compartment $j$ when the vector of compartment proportions is $\bar{\bx}$, $\Multi(N,\bpi^\top)$ is the multinomial distribution with population parameter $N$ and probability parameter given by the row vector $\bpi^\top$, and $\bZ_t \in \mathbb{N}_0^{M \times M}$ is the matrix of transition counts, with $\bZ_t^{(i,j)}$ denoting the number of individuals moving from compartment $i$ to compartment $j$.

The data are then observed via a binomial emission distribution:
\begin{equation} \label{eq:prevalence_emission}
    (\by^N_t)^{(i)} \mid \bx_t^{(i)}
    \sim \Bin\left(\bx_t^{(i)}, \bq(\theta_t^\star)^{(i)}\right),
    \text{ for } i = 1,\ldots,M,
\end{equation}
independently across $i$ and $t$ conditional on $\bx_{\lfloor T \rfloor}$. Here, $\bq(\theta_t^\star) \in [0,1]^M$ is a column vector representing the probabilities of reporting an individual given its compartment, and $\Bin(x,p)$ is a binomial distribution with population parameter $x$ and probability parameter $p$. Observations of the compartment counts $\bx_t$ are called ``prevalence'' data. It is also common to have ``incidence'' data, where the focus is on the counts of individuals transitioning between compartments, where the term transition also includes individuals who remain in the same compartment. In this case, $\bZ_t$ is considered, and a plausible observation model would be $\Bin\left(\bZ_t^{(i,j)}, \bq(\theta_t^\star)^{(i,j)}\right)$ for $i,j = 1,\ldots,M$, with $\bq(\theta_t^\star)$ a matrix of probabilities; see Appendix~\ref{sec:incidence} for more details.

We assume that $\bpi_0$ maps from the parameter space $\Theta_{\mathrm{init}}$ to the $M$-dimensional simplex $\mathbb{S}^M$, $\mathbf{K}_{\bar{\bx}}$ maps, for any $\bar{\bx} \in \mathbb{S}^M$, from the parameter space $\Theta$ to the space of stochastic transition matrices, and $\bq$ maps from $\Theta$ to $[0,1]^M$. Important examples are the SIR and SEIR models, as defined in Sections~\ref{sec:SIR} and~\ref{sec:SEIR}.

\subsubsection{Example: SIR model}\label{sec:SIR}

The SIR model has $M = 3$ compartments: susceptible ($S$), infectious ($I$), and removed ($R$) individuals. Individuals can move from $S$ to $I$ and from $I$ to $R$. For any $\bar{\bx} \in \mathbb{S}^3$ and any $\theta \in \Theta$,
\begin{equation}\label{eq:K_SIR}
\mathbf{K}_{\bar{\bx}}(\theta) =
\begin{pmatrix}
e^{-\beta(\theta)\bar{\bx}^{(I)}} &
1 - e^{-\beta(\theta)\bar{\bx}^{(I)}} & 0\\[2pt]
0 & e^{-\gamma(\theta)} & 1 - e^{-\gamma(\theta)}\\[2pt]
0 & 0 & 1
\end{pmatrix},
\end{equation}
where $\bar{\bx}^{(I)}$ is the proportion of infectious individuals. For any parameter vector $\theta \in \Theta$, the functions $\beta(\theta) > 0$ and $\gamma(\theta) > 0$ give the transmission and removal rates, respectively. The remaining quantities are the initial distribution
\begin{equation}
\bpi_0(\theta_0) =
(\pi_{0,S}(\theta_0), \pi_{0,I}(\theta_0), \pi_{0,R}(\theta_0))^\top
\in \mathbb{S}^3
\end{equation}
and the reporting probabilities
\begin{equation}
\bq(\theta) =
(q_S(\theta), q_I(\theta), q_R(\theta))^\top \in [0,1]^3.
\end{equation}
Here and in the following, a compartment label in the subscript denotes the corresponding entry, that is, $\pi_{0,I}(\theta_0) \coloneqq \bpi_0(\theta_0)^{(I)}$ and $q_I(\theta) \coloneqq \bq(\theta)^{(I)}$, and for incidence data (Appendix~\ref{sec:incidence}) $q_{EI}(\theta) \coloneqq \bq(\theta)^{(E,I)}$ for the transition from $E$ to $I$. One possible parametrisation is $\theta_0=\pi_{0,I}$ and $\bpi_0(\theta_0)=(1-\pi_{0,I},\pi_{0,I},0)^\top$, with $\theta=(\beta,\gamma,q_I)$, $\beta(\theta)=\beta$, $\gamma(\theta)=\gamma$, and $\bq(\theta)=(0,q_I,0)^\top$. Here, $\pi_{0,I}$ is the probability of being infectious at the beginning of the epidemic, $\beta$ is the transmission rate, $\gamma$ is the removal rate, and $q_I$ is the probability of being reported if infectious, while susceptible and removed individuals are never reported.

\subsubsection{Example: SEIR model}\label{sec:SEIR}

The SEIR model refines the SIR model by adding a compartment $E$ of exposed individuals, who have been infected but are not yet infectious. For any $\bar{\bx} \in \mathbb{S}^4$ and any $\theta \in \Theta$,
\begin{equation}\label{eq:K_SEIR}
\mathbf{K}_{\bar{\bx}}(\theta) =
\begin{pmatrix}
e^{-\beta(\theta)\bar{\bx}^{(I)}} &
1 - e^{-\beta(\theta)\bar{\bx}^{(I)}} & 0 & 0\\[2pt]
0 & e^{-\rho(\theta)} & 1 - e^{-\rho(\theta)} & 0\\[2pt]
0 & 0 & e^{-\gamma(\theta)} & 1 - e^{-\gamma(\theta)}\\[2pt]
0 & 0 & 0 & 1
\end{pmatrix},
\end{equation}
where $\rho(\theta) > 0$ is the rate at which exposed individuals become infectious, while, as for the SIR model, $\beta(\theta)$ and $\gamma(\theta)$ are the transmission and removal rates, respectively. Similarly to the SIR, one parametrisation could be $\theta_0=\pi_{0,E}$ and $\bpi_0(\theta_0)=(1-\pi_{0,E},\pi_{0,E},0,0)^\top$, with $\theta=(\beta,\rho,\gamma,q_I)$, $\beta(\theta)=\beta$, $\rho(\theta)=\rho$, $\gamma(\theta)=\gamma$, and $\bq(\theta)=(0,0,q_I,0)^\top$. Thus, $\pi_{0,E}$ is the probability of being exposed initially, and $q_I$ is the probability of being reported if infectious, while individuals in the other compartments are never reported.

\subsection{Poisson approximate likelihood}\label{sec:PAL}

We now define the goodness-of-fit criterion $\mathcal{L}_T^N$, where we make its dependence on $N$ explicit. We could take the log-likelihood function of the model detailed in Section~\ref{sec:compartmental}, evaluated by the forward algorithm. However, this requires marginalising over the space of possible values of $\bx_t$, making the computation demanding even for moderate $N$. \citet{whitehouse2023} propose a theoretically grounded algorithm that approximates the marginal likelihood of stochastic compartmental models using Poisson distributions, at a computational cost that does not depend on $N$. The crucial steps of the approximation are: (i) evaluating the transition matrix at the mean of the approximate filtering distribution, which makes the prediction step available in closed form; (ii) exploiting the binomial observation model to obtain an approximate filtering distribution and likelihood increment; and (iii) matching a Poisson distribution to the mean of this approximate filtering distribution.

We define $\mathcal{L}_T^N$ to be the PAL approximation of the log-likelihood
\begin{equation}
\mathcal{L}_T^N(\theta_{\lfloor T \rfloor})
\coloneqq \sum_{t=1}^T \ell_t^N(\theta_{\lfloor t \rfloor}),
\text{ }
\ell_t^N(\theta_{\lfloor t \rfloor})
\coloneqq
(\by^N_t)^\top
\log\big(\bmu_t^N(\theta_{\lfloor t \rfloor})\big)
- \bone_M^\top \left [ \bmu_t^N(\theta_{\lfloor t \rfloor}) + \log \left(\by_t^N ! \right ) \right ],
\end{equation}
where the quantities $\bmu_t^N$ are obtained by the recursion
\begin{align}
& \blambda^N_0(\theta_{\lfloor 0 \rfloor})
  = N \bpi_0(\theta_0),\\
& \blambda^N_{t|t-1}(\theta_{\lfloor t \rfloor})
  = [\blambda^N_{t-1}(\theta_{\lfloor t - 1 \rfloor})^\top
  \bK_{\bar{\blambda}^N_{t-1}(\theta_{\lfloor t - 1 \rfloor})}
  (\theta_t)]^\top,\\
& \bmu^N_t(\theta_{\lfloor t \rfloor})
  = \bq(\theta_t) \odot
  \blambda^N_{t|t-1}(\theta_{\lfloor t \rfloor}),\\
& \blambda^N_t(\theta_{\lfloor t \rfloor})
  = \by^N_t + (\bone_M - \bq(\theta_t)) \odot
  \blambda^N_{t|t-1}(\theta_{\lfloor t \rfloor}),
\end{align}
with $\bar{\blambda}^N_t(\theta_{\lfloor t \rfloor})$ the vector of proportions corresponding to $\blambda^N_t(\theta_{\lfloor t \rfloor})$; see Section~\ref{sec:notation}.

A PAL algorithm also exists for incidence data, where the main modification is to work with matrices of Poisson rates rather than vectors; see Appendix~\ref{sec:incidence} for details. Moreover, the PAL algorithm can be extended to allow for immigration and emigration, clutter, misreporting, and overdispersion. We refer to Sections~3 and~6 of \citet{whitehouse2023} for these modelling extensions and to \citet{whitehouse2026accelerated} for an additional extension to overdispersion.

\subsection{Gradient-based optimisation}\label{sec:optimisation}

For a fixed changepoint vector $\tilde{\btau} = (\tilde{\tau}_0,\ldots,\tilde{\tau}_{K+1})$, with $0=\tilde{\tau}_0 < \tilde{\tau}_1 < \cdots < \tilde{\tau}_K < \tilde{\tau}_{K+1}=u$, the maximisations can be written as \begin{equation}\label{eq:opt-problem}
\hat{\theta}_{\lfloor u \rfloor} \in
\argmin_{\theta_{\lfloor u \rfloor} \in \Theta_u(\tilde{\btau})}
-\mathcal{L}_u^N(\theta_{\lfloor u \rfloor}),
\end{equation}
where $\Theta_u(\tilde{\btau})$ is defined in Section~\ref{sec:multipleCps}. A changepoint may not affect every coordinate; for example, in an SIR model, the transmission rate may change while the other parameters remain constant. In our implementation, we distinguish between known coordinates, unknown coordinates that remain constant across segments, and coordinates that may change. With a slight abuse of notation, we use $\Theta_u(\tilde{\btau})$ for the considered parameter space and $\theta_{\lfloor u \rfloor}$ for the vector of entries to be estimated: the unknown initial-condition parameters, the unknown constant coordinates, and the potentially changing coordinates. This distinction matters because compartmental models can be non-identifiable: distinct parameter values may generate indistinguishable observations \citep{gallo2022lack,MESHKAT2025100559}. This is a long-standing difficulty of compartmental models, present even without changepoints, with noise-free observations \citep{MESHKAT2025100559}, and in the large-population limit \citep{whitehouse2023}. Identifiability issues can sometimes be mitigated by fixing some parameters \citep{whitehouse2023} or incorporating additional prior information \citep{whiteley2021inference}.

The optimisation is performed using Adam \citep{kingma2014adam} and automatic differentiation. We run Adam for $n_{\mathrm{grad}} \in \mathbb{N}$ steps with learning rate $\eta>0$, where suitable values depend on the model and the number of parameters to be estimated. See Section~\ref{sec:simulations} for the SIR model case. All other hyperparameters are set to the default values of the considered library. As the objective is non-convex and must be minimised for each candidate changepoint, we use the following refinements.

Optimisation is performed on an unconstrained scale, meaning that, for instance, positive rates are parametrised on the log scale, probabilities on the logit scale, and $\bpi_0$ using a stick-breaking construction. Fixed parameter values are not optimised.

Maximising $\mathcal{T}_{\hat{\btau},u}(\tau)$ in \eqref{eq:testStatistic} over $\tau$ requires solving \eqref{eq:opt-problem} for every candidate $\tau\in\{\hat{\tau}_{\hat K}+1,\ldots,u-1\}$. We solve these problems in parallel, using a single run of Adam and batched automatic differentiation to update all candidates simultaneously.

We record the parameter vector every $B\in\mathbb{N}$ iterations and return the best recorded vector, with $B=50$ by default. From the second iteration of Algorithm~\ref{alg:epic} onwards, we also use warm starts. After a window without detection, all candidates in the enlarged window are initialised from the fit of the maximising candidate in the previous window. After a detection, all candidates are initialised from the fit at the detected changepoint $\hat{\tau}_{\mathrm{new}}$, whose last segment is copied for the new one. These warm starts reduce the number of gradient steps required and help keep estimates coherent across iterations.

Lastly, as convergence to the global minimum is sensitive to the starting value, we select this by a grid search over a subset of the parameters. This is performed once before the first window of \texttt{EpiC} and before the single-changepoint test of Section~\ref{sec:singleCp}. The grid can incorporate prior knowledge or domain expertise; otherwise, geometrically spaced grids usually work well. Each coordinate chosen for pre-tuning receives a finite set of candidate values, and all other coordinates are set to model-specific default values. For each point of the resulting Cartesian grid, we run a short optimisation of $n_{\mathrm{pre}}$ gradient steps, where $n_{\mathrm{pre}} = 200$ by default. The fit with the highest approximate log-likelihood is then used. If no subset is selected for this grid search, the unknown parameters still receive an $n_{\mathrm{pre}}$-step preliminary optimisation before the main run.

\section{EpiC in the large-population limit}\label{sec:theory}

We begin by studying the consistency of the single-changepoint test in the large-population limit. We focus on the test of Section~\ref{sec:singleCp} at a fixed location $\tau \in \lceil T-1\rceil$, with the time horizon $T$ held fixed. More precisely, we show that, for a sequence of parameter spaces $\Theta_{T,\tau}^{1,N} \subset \Theta_{T,\tau}^{1}$ containing sufficiently large changes, there exists a sequence of thresholds $c_T^N>0$ such that:
\begin{enumerate}
    \item under the null hypothesis, the probability of rejection converges to zero:
    \begin{equation}\label{eq:statementNull}
        \lim_{N \to \infty}
        \sup_{\theta^{\star,N}_{\lfloor T \rfloor} \in \Theta_T^0}
        \mathbb{P}^{\theta^{\star,N}_{\lfloor T \rfloor}}\!\left(
        \mathcal{T}_T(\tau) > c_T^N \right) = 0;
    \end{equation}
    \item under the alternative, the probability of failing to reject converges to zero:
    \begin{equation}\label{eq:statementAlternative}
        \lim_{N \to \infty}
        \sup_{\theta^{\star,N}_{\lfloor T \rfloor}
        \in \Theta_{T,\tau}^{1,N}}
        \mathbb{P}^{\theta^{\star,N}_{\lfloor T \rfloor}}\!\left(
        \mathcal{T}_T(\tau) \leq c_T^N \right) = 0.
    \end{equation}
\end{enumerate}
Here, $\mathbb{P}^{\theta_{\lfloor T \rfloor}}$ denotes the joint law of
the hidden counts and transitions in \eqref{eq:prevalence_compartmental_model}
and of the data $\by^N_{\lceil T \rceil}$ under the parameter
$\theta_{\lfloor T \rfloor}$, with its dependence on $N$ left implicit.
We then make precise what is meant by ``sufficiently large changes'' by
studying the size of detectable changes. Before presenting the main results,
we introduce some additional notation.

\subsection{Notation}\label{sec:notationTheory}

The supports of $\bx \in \mathbb{R}^m$ and of $\mathbf{Z} \in \mathbb{R}^{m \times n}$ are $\operatorname{supp}(\bx) \coloneqq \big\{ i \in \lceil m \rceil : \bx^{(i)} \neq 0 \big\}$ and $\operatorname{supp}(\mathbf{Z}) \coloneqq \big\{ (i,j) \in \lceil m \rceil \times \lceil n \rceil : \mathbf{Z}^{(i,j)} \neq 0 \big\}$. We write $\norm{\bx}_2$ for the Euclidean norm and $\abs{\cdot}$ for the absolute value of a scalar and for the cardinality of a finite set.

Throughout, we use the conventions $0 \log 0 \coloneqq 0$ and $0 \log (0 \slash 0) \coloneqq 0$. We write $\Pois(\bmu)$ for the law of a vector of independent Poisson random variables with rates $\bmu \in [0,\infty)^m$. The Kullback--Leibler divergence between two such laws is
\begin{equation}
\mathbf{KL}\big( \Pois(\bmu) \,\big\Vert\, \Pois(\bmu') \big) \coloneqq \bmu^\top \log\big( \bmu \oslash \bmu' \big) - \bone_m^\top \big( \bmu - \bmu' \big)
\end{equation}
if $\operatorname{supp}(\bmu) \subseteq \operatorname{supp}(\bmu')$, and $+\infty$ otherwise.

A superscript $\infty$ marks the limit of a PAL quantity as $N \to \infty$, such as $\blambda^\infty_t$ and $\bmu^\infty_t$; the limits $\balpha_t$ and $\bnu_t$ of the data-generating process carry no superscript. A hat marks an estimate, e.g.~$\hat{\theta}_{\lfloor T \rfloor}$ and $\hat{\tau}$, and a star the quantity it estimates, namely the data-generating parameter $\theta^\star_{\lfloor T \rfloor}$ and its changepoints $\tau^\star_k$ or, under a restricted parameter set, the best approximation of the truth in the limit, such as $\theta^{\star, 0}_{\lfloor T \rfloor}$, defined after Assumption~\ref{ass:largeKLalternative}. The decorations also combine, e.g.~$\theta^{\star, N}_{\lfloor T \rfloor}$ is a data-generating parameter that may vary with $N$ in terms of changepoint size.

Finally, we use a uniform version of the stochastic Landau notation of \citet{janson2011probability}. For random variables $\delta_N$, whose law depends on the parameter that generates the data, and constants $r_N > 0$, we write $\delta_N = \mathcal{O}_\mathbb{P}^\star(r_N)$ if for every $\epsilon > 0$ there exist $C_\epsilon < \infty$ and $N_\epsilon \in \mathbb{N}$, chosen independently of that parameter, such that $\mathbb{P}\big( \abs{\delta_N} > C_\epsilon r_N \big) < \epsilon$ for every $N \geq N_\epsilon$. For deterministic quantities, $o(\cdot)$ and $\mathcal{O}(\cdot)$ are the usual Landau symbols, taken in the limit that the context specifies, such as $N \to \infty$ or $\Delta \to 0$, and any uniformity in further quantities is stated explicitly.

\subsection{Consistent detection of vanishing changepoints}

In contrast to many changepoint results, we treat the time horizon $T \in \mathbb{N}$ as finite and fixed, and take all asymptotics with respect to the population size $N$. This is motivated by epidemiological applications that have short observation periods but large population sizes, such as the two in Section~\ref{sec:applications}. We allow for vanishing signals: the size of the change may converge to zero as $N \to \infty$, as encoded by the sequence $\Theta_{T,\tau}^{1,N}$. 

We require a few assumptions. We assume that the parameter spaces are compact. Note that if $\Theta$ and $\Theta_{\mathrm{init}}$ are compact, then so is $\Theta_T = \Theta_{\mathrm{init}} \times \Theta^T$, since $T$ is finite.

\begin{assumption}\label{ass:compact}
The parameter spaces $\Theta$ and $\Theta_{\mathrm{init}}$ are compact.
\end{assumption}

We then impose regularity conditions on $\bpi_0$, $\bq$, and $\mathbf{K}$, and assume that the supports of $\bpi_0$, $\bq$, $\bone_M-\bq$, and $\mathbf{K}$ do not depend on the parameters or, for $\mathbf{K}$, on the state of the population, with also at least one compartment having a positive reporting probability.

\begin{assumption}\label{ass:continuity}
\begin{enumerate}
\item[(a)] The maps $\bpi_0$, $\bq$, and $(\bar{\bx},\theta) \mapsto \mathbf{K}_{\bar{\bx}}(\theta)$ are continuously differentiable with Lipschitz derivatives.
\item[(b)] There exists a $\bd \in [0,\infty)^M$ with
$\bone_M^\top \bd > 0$ such that
\begin{equation}
\max_{i \in \lceil M \rceil}\sum_{j \in \lceil M \rceil} \abs{\mathbf{K}_{\bar{\bx}}(\theta)^{(i,j)} - \mathbf{K}_{\bar{\bx}'}(\theta)^{(i,j)}}
\leq \left\vert \bd^\top \bar{\bx} - \bd^\top \bar{\bx}' \right\vert
\end{equation}
for all $\theta \in \Theta$ and $\bar{\bx},\bar{\bx}' \in \mathbb{S}^M$.
\end{enumerate}
\end{assumption}

\begin{assumption}\label{ass:support}
We assume that:
\begin{itemize}
\item[(a)] the supports of $\bpi_0$, $\bq$, $\bone_M-\bq$, and
$\mathbf{K}$ are fixed, that is,
\begin{align*}
\operatorname{supp}\big(\bpi_0(\theta)\big) &= \operatorname{supp}\big(\bpi_0(\theta')\big) && \text{for all } \theta, \theta' \in \Theta_{\mathrm{init}}, \\
\operatorname{supp}\big(\bq(\theta)\big) &= \operatorname{supp}\big(\bq(\theta')\big) && \text{for all } \theta, \theta' \in \Theta, \\
\operatorname{supp}\big(\bone_M - \bq(\theta)\big) &= \operatorname{supp}\big(\bone_M - \bq(\theta')\big) && \text{for all } \theta, \theta' \in \Theta, \\
\operatorname{supp}\big(\mathbf{K}_{\bar{\bx}}(\theta)\big) &= \operatorname{supp}\big(\mathbf{K}_{\bar{\bx}'}(\theta')\big) && \text{for all } \theta, \theta' \in \Theta \text{ and } \bar{\bx}, \bar{\bx}' \in \mathbb{S}^M;
\end{align*}
\item[(b)] at least one compartment has a positive reporting probability,
that is, $\operatorname{supp}\big(\bq(\theta)\big) \neq \emptyset$ for all
$\theta \in \Theta$.
\end{itemize}
\end{assumption}

Under these assumptions, the data-generating process proportions $\bx_t \oslash N$ and $\by_t \oslash N$ converge in $L^4$ as $N\to \infty$ to the deterministic quantities $\balpha_t(\theta^\star_{\lfloor t \rfloor})$ and $\bnu_t(\theta^\star_{\lfloor t \rfloor})$, respectively, defined by the recursion
\begin{equation}\label{rec:DGP_asym}
\begin{split}
    & \balpha_0(\theta_{\lfloor 0 \rfloor}^\star)
    = \bpi_0(\theta_0^\star),\\
    & \balpha_t(\theta_{\lfloor t \rfloor}^\star)
    = \left[
    \balpha_{t-1}(\theta_{\lfloor t-1 \rfloor}^\star)^\top
    \mathbf{K}_{\balpha_{t-1}(\theta_{\lfloor t-1 \rfloor}^\star)}
    (\theta_t^\star)
    \right]^\top,\\
    & \bnu_t(\theta_{\lfloor t \rfloor}^\star)
    = \bq(\theta_t^\star) \odot
    \balpha_t(\theta_{\lfloor t \rfloor}^\star).
\end{split}
\end{equation}
The normalised PAL output also converges in $L^4$ as $N\to \infty$ to deterministic quantities, in the sense that $\blambda^N_t(\theta_{\lfloor t \rfloor}) \oslash N
\to \blambda^\infty_t(\theta_{\lfloor t \rfloor})$ and $\bmu^N_t(\theta_{\lfloor t \rfloor}) \oslash N \to \bmu^\infty_t(\theta_{\lfloor t \rfloor})$ following
\begin{equation}\label{rec:filter_asym}
\begin{split}
    & \blambda^\infty_0(\theta_{\lfloor 0 \rfloor})
    = \bpi_0(\theta_0),\\
    & \blambda^\infty_{t|t-1}(\theta_{\lfloor t \rfloor})
    = \left[
    \blambda^\infty_{t-1}(\theta_{\lfloor t-1 \rfloor})^\top
    \mathbf{K}_{\bar{\blambda}^\infty_{t-1}
    (\theta_{\lfloor t-1 \rfloor})}(\theta_t)
    \right]^\top,\\
    & \bmu^\infty_t(\theta_{\lfloor t \rfloor})
    = \bq(\theta_t) \odot
    \blambda^\infty_{t|t-1}(\theta_{\lfloor t \rfloor}),\\
    & \blambda^\infty_t(\theta_{\lfloor t \rfloor})
    = \bnu_t(\theta_{\lfloor t \rfloor}^\star)
    + (\bone_M-\bq(\theta_t)) \odot
    \blambda^\infty_{t|t-1}(\theta_{\lfloor t \rfloor}).
\end{split}
\end{equation}
We will also show that \eqref{rec:DGP_asym} and \eqref{rec:filter_asym} coincide when $\theta_{\lfloor T \rfloor}=\theta_{\lfloor T \rfloor}^\star$.

The convergence of the PAL output allows us to study the asymptotic behaviour of the normalised approximate log-likelihood difference, and specifically
\begin{equation}\label{eq:crudeLikelihoodRatio}
    N^{-1}\left[
    \mathcal{L}_T^N\left(\theta_{\lfloor T \rfloor}\right)
    - \mathcal{L}_T^N\left(\theta^\star_{\lfloor T\rfloor}\right)
    \right]
    - \mathcal{C}_T\left(\theta_{\lfloor T \rfloor},
    \theta^\star_{\lfloor T\rfloor}\right)
    = \mathcal{O}_{\mathbb{P}}^\star\left(N^{-1/2}\right),
\end{equation}
where 
\begin{equation}\label{eq:C_T_def_sumKL}
\mathcal{C}_T\big(\theta_{\lfloor T \rfloor},
\theta^\star_{\lfloor T \rfloor}\big)
\coloneqq
-\sum_{t=1}^T
\mathbf{KL}\!\left(
\Pois\big(\bnu_t(\theta_{\lfloor t \rfloor}^\star)\big)
\,\Big\|\,
\Pois\big(\bmu_t^\infty(\theta_{\lfloor t \rfloor})\big)
\right).
\end{equation}
Thus, $\mathcal{C}_T$ measures the discrepancy between the limiting data-generating process and the limiting PAL output for a candidate parameter vector: it is non-positive and equals zero when the corresponding Poisson means agree at every time point. A sharper $\mathcal{O}_{\mathbb{P}}^\star(N^{-1})$ bound is available when the contrast is evaluated at the relevant maximisers. To establish these results, we also show that the PAL recursion and the limiting recursion are well defined, in particular that they do not generate indeterminate forms. See Appendices~\ref{sec:wellDefined}--\ref{sec:L4local} for details and proofs.

The asymptotic properties above are combined with Assumption~\ref{ass:largeKLalternative} below, which specifies how large a change must be to be detectable. This assumption is somewhat abstract, as it does not directly impose conditions on the magnitude of the change in the parameter vector $\theta_{\lfloor T \rfloor}^{\star,N}$. In Section~\ref{sec:largeKLalternative}, we provide more explicit and interpretable conditions under which it is satisfied.

\begin{assumption}\label{ass:largeKLalternative}
The sets $\Theta_{T,\tau}^{1,N} \subseteq \Theta_{T,\tau}^{1}$ contain only
changes that are sufficiently large, in the sense that
\begin{equation}
\lim_{N\to\infty}
\inf_{\theta_{\lfloor T \rfloor}^{\star,N}
\in \Theta_{T,\tau}^{1,N}}
\min_{\theta_{\lfloor T \rfloor}\in\Theta_T^0}
N\left[-\mathcal{C}_T\big(
\theta_{\lfloor T \rfloor},
\theta_{\lfloor T \rfloor}^{\star,N}\big)\right]
= \infty.
\end{equation}
\end{assumption}

Here and below, for a data-generating parameter $\theta^{\star,N}_{\lfloor T \rfloor}$, we write $\theta^{\star,0}_{\lfloor T \rfloor}$ for a minimiser of $-\mathcal{C}_T\big(\cdot, \theta^{\star,N}_{\lfloor T \rfloor}\big)$ over $\Theta_T^0$, i.e.~for a no-change parameter that best approximates the truth in the limit. This assumption, together with the previous ones, allows us to establish
the consistency of the test in the large-population limit.

\begin{theorem}\label{theorem:main}
Let $\by_{\lceil T \rceil}^N$ be generated from the model of Section~\ref{sec:compartmental}, let $\tau \in \lceil T-1\rceil$ be fixed, and let $\Theta_{T,\tau}^{1,N} \subseteq \Theta_{T,\tau}^{1}$ be a sequence of alternative parameter spaces. Suppose that Assumptions~\ref{ass:compact}, \ref{ass:continuity}, \ref{ass:support}, and \ref{ass:largeKLalternative} hold. Then there exists a sequence of thresholds $c_T^N>0$ such that \eqref{eq:statementNull} and \eqref{eq:statementAlternative} hold.
\end{theorem}

The proof is given in Appendix~\ref{sec:proofMain}, with an overview at the beginning and the key intermediate results presented throughout. It also shows that $c_T^N$ may be chosen as any sequence such that $c_T^N\to\infty$ and
$
{c_T^N} \slash {
\inf_{\theta_{\lfloor T \rfloor}^{\star,N}
\in \Theta_{T,\tau}^{1,N}}
\left[-N\,
\mathcal{C}_T\big(
\theta_{\lfloor T \rfloor}^{\star,0},
\theta_{\lfloor T \rfloor}^{\star,N}\big)\right]}
\longrightarrow 0.
$

\begin{remark}\label{remark:unknownLocation}
Theorem~\ref{theorem:main} considers a fixed changepoint location. Since $T$ is finite, a union bound yields the corresponding result for an unknown location, with $\mathcal{T}_T(\tau)$ replaced by $\mathcal{T}_T$ and the alternative parameter space replaced by $\bigcup_{\tau \in \lceil T-1\rceil}\Theta_{T,\tau}^{1,N}$. A localisation error bound, and with it results for multiple changepoints, would require an analogue of Assumption~\ref{ass:largeKLalternative} for misspecified locations. Due to the technical complexity, we do not pursue such extensions here.
\end{remark}

\subsection{Detectable changepoints}\label{sec:largeKLalternative}

We now determine which changepoints are large in the sense of Assumption~\ref{ass:largeKLalternative}. The true parameter vector $\theta_{\lfloor T \rfloor}^{\star,N} \in \Theta_{T,\tau}^{1}$ has a single changepoint at $\tau \in \lceil T-1\rceil$. We abbreviate the initial and pre-change parameters by $\theta_0^\star \coloneqq \theta_0^{\star,N}$ and $\theta^\star \coloneqq \theta_1^{\star,N}$, and define the size and direction of the change by
\begin{equation}\label{eq:changeSizeGeneral}
\Delta \coloneqq
\norm{\theta_{\tau+1}^{\star,N}-\theta_1^{\star,N}}_2 > 0,
\qquad
\Delta_\theta \coloneqq
\big(\theta_{\tau+1}^{\star,N}-\theta_1^{\star,N}\big)
\big/ \Delta \in \mathbb{R}^p,
\end{equation}
so that $\theta_{\tau+1}^{\star,N} = \theta^\star+\Delta_\theta\Delta$ and $\norm{\Delta_\theta}_2=1$. We suppress the dependence of these quantities on $N$ to simplify the notation.

In the following, we consider small changes, that is, $\Delta\to 0$ with $M$, $T$, and $\tau$ held fixed, and expand $-\mathcal{C}_T\big(\theta_{\lfloor T \rfloor}^{\star,0}, \theta_{\lfloor T \rfloor}^{\star,N}\big)$ in $\Delta$. We will show that the size of the change enters quadratically and, under the conditions stated below, that a change is detectable if $\Delta^2 \gg N^{-1}$.

A no-change vector is determined by its initial parameter and by the common value of $\theta_1^0,\ldots,\theta_T^0$. There is
therefore a natural bijection between $\Theta_T^0$ and
$\Theta_{\mathrm{init}}\times\Theta
\subseteq \mathbb{R}^{p_0+p}$. For
$\delta_0 \in \mathbb{R}^{p_0}$ and $\delta \in \mathbb{R}^p$, we write
\begin{equation}\label{eq:deviationDefsGeneral}
\theta_0^0 = \theta_0^\star+\delta_0\Delta,
\qquad
\theta_t^0 = \theta^\star+\delta\Delta
\quad \text{for } t \in \lceil T\rceil,
\end{equation}
and collect the deviations in $D\coloneqq(\delta_0^\top,\delta^\top)^\top \in \mathbb{R}^{p_0+p}$. Thus, for $\Delta>0$, any pair of no-change parameters can be expressed in terms of the true pre-change parameters and the change size $\Delta$, where the corresponding deviations $D$ may depend on $\Delta$. We write $\theta^0(D)$ for the corresponding no-change vector, whenever it belongs to $\Theta_T^0$. Some further notation and one more assumption are needed before we can state the expansion.

For the limiting data-generating process, we suppress the arguments and write $\balpha_t\coloneqq \balpha_t(\theta_{\lfloor t \rfloor}^{\star,N})$ and $\bnu_t\coloneqq\bnu_t(\theta_{\lfloor t \rfloor}^{\star,N})$. For the limiting PAL recursion, we make its dependence on the sequence $\bnu_{\lceil T \rceil} = (\bnu_1,\ldots,\bnu_T)$ explicit and write $\blambda_t(\theta;\bnu_{\lceil T \rceil})$ and $\bmu_t(\theta;\bnu_{\lceil T \rceil})$, without the superscript $\infty$, for the output of \eqref{rec:filter_asym} evaluated at $\theta_{\lfloor T \rfloor}$ and $\bnu_{\lceil T \rceil}$. Where no confusion can arise, we abbreviate a sequence such as $\bnu_{\lceil T \rceil}$ to $\bnu$.

\paragraph{Baseline trajectory.}
We write $\balpha^\circ_{\lfloor T \rfloor}$ for the trajectory \eqref{rec:DGP_asym} generated by $\theta_0^\star$ and the constant parameter $\theta^\star$ at \emph{every} step:
\begin{equation}\label{eq:baselineTrajectoryGeneral}
\balpha_0^\circ = \bpi_0(\theta_0^\star),
\qquad
\balpha_{t+1}^\circ
= \big[(\balpha_t^\circ)^\top\mathbf{K}_t^\circ\big]^\top,
\qquad
\mathbf{K}_t^\circ
\coloneqq \mathbf{K}_{\balpha_t^\circ}(\theta^\star).
\end{equation}
This is the trajectory the limiting process would have followed had no change occurred, and for a fixed pre-change pair, it does not depend on $\Delta$. We further write $\bq^\circ\coloneqq\bq(\theta^\star)$ and $\bnu_t^\circ\coloneqq\bq^\circ\odot\balpha_t^\circ$, and if $\theta^\circ$ denotes the no-change vector with initial parameter $\theta_0^\star$ and common evolution parameter $\theta^\star$ we also have
\begin{equation}\label{eq:baselineFixedPoint}
\blambda_t(\theta^\circ;\bnu^\circ_{\lceil T \rceil})=\balpha_t^\circ
\quad \text{for } t\in\lfloor T\rfloor,
\qquad
\bmu_t(\theta^\circ;\bnu^\circ_{\lceil T \rceil})=\bnu_t^\circ
\quad \text{for } t\in\lceil T\rceil.
\end{equation}

\paragraph{Pre-change pair.} We fix a set $\Theta^{\mathrm{pre}} \subseteq\Theta_{\mathrm{init}}\times\Theta$ of admissible pre-change pairs, and read the following assumptions as applying to each of its elements. We write
\begin{equation}\label{eq:TclassGeneral}
\Theta_{T,\tau}^{1}(\Theta^{\mathrm{pre}})
\coloneqq
\big\{\theta_{\lfloor T \rfloor}\in\Theta_{T,\tau}^{1} :
(\theta_0,\theta_1)\in\Theta^{\mathrm{pre}}\big\}
\end{equation}
for the parameter vectors whose pre-change pair lies in $\Theta^{\mathrm{pre}}$.

The following assumption requires the admissible pre-change pairs to lie
away from the boundary of the parameter space, which holds for the SIR model
under the conditions discussed in Section~\ref{sec:SIRmodel}.

\begin{assumption}\label{ass:differentiable}
$\Theta^{\mathrm{pre}}$ is compact and contained in the interior of
$\Theta_{\mathrm{init}}\times\Theta$.
\end{assumption}

\paragraph{Active compartments.}
We write $\mathcal{S} \coloneqq \operatorname{supp}(\bq(\theta))$ for the set of reported compartments, which does not depend on $\theta$ by Assumption~\ref{ass:support}. We call compartment $i$ \emph{active} at time $t$ if its limiting emission mean is non-zero, and define, for $t \in \lceil T \rceil$,
\begin{equation}\label{eq:activePairs}
\mathcal{S}_t \coloneqq
\big\{ i \in \mathcal{S} :
\bnu_t^{(i)} \neq 0 \big\},
\qquad
\mathcal{I} \coloneqq
\big\{ (t,i) : t \in \lceil T \rceil,\ i \in \mathcal{S}_t \big\}.
\end{equation}
By Lemma~\ref{lemma:zeroPattern} in Appendix~\ref{sec:PositiveRates}, the support of $\bnu_t$ is the same for every admissible parameter vector and coincides with that of $\bmu_t^\infty$. Moreover, pairs outside $\mathcal{I}$ contribute nothing to $\mathcal{L}_T^N$ or to $\mathcal{C}_T$.

\begin{lemma}[Expansion of $\bmu$]\label{lemma:expansionMu}
Suppose Assumptions~\ref{ass:compact}, \ref{ass:continuity}, \ref{ass:support}, and \ref{ass:differentiable} hold. Then, for every $t \in \lceil T \rceil$, every $D \in \mathbb{R}^{p_0+p}$, and every $\Delta_\theta \in \mathbb{R}^p$ with $\norm{\Delta_\theta}_2=1$,
\begin{equation}
\bmu_t\big(\theta^0(D);\bnu_{\lceil T \rceil}\big)
= \bnu_t + \big(\bDelta_{\bmu}\big)_t\Delta + o(\Delta),
\end{equation}
where
\begin{equation}\label{eq:affineMu}
\big(\bDelta_{\bmu}\big)_t
= \mathbf{P}_tD-\mathbf{R}_t\Delta_\theta.
\end{equation}
Here $\mathbf{P}_t \in \mathbb{R}^{M \times (p_0 + p)}$ and $\mathbf{R}_t \in \mathbb{R}^{M \times p}$ depend only on $\balpha^{\circ}_{\lfloor T \rfloor}$, $\bq^{\circ}$, the kernels $\mathbf{K}^{\circ}_t$, and the derivatives of $\bpi_0$, $\bq$, and $\mathbf{K}$, and $\mathbf{R}_t$ in addition on $\tau$; $\mathbf{P}_t$ depends on neither $\tau$ nor $\Delta_{\theta}$, and $\mathbf{R}_t = \bzeros_{M \times p}$ for every $t \leq \tau$. The sum of Kullback--Leibler divergences satisfies
\begin{equation}\label{eq:KLquadratic}
\begin{split}
&\sum_{t\in\lceil T\rceil}
\mathbf{KL}\Big(
\Pois\big(\bnu_t\big)
\,\Big\Vert\,
\Pois\big(\bmu_t\big(\theta^0(D);\bnu_{\lceil T \rceil}\big)\big)
\Big)\\
&\qquad =
\frac{\Delta^2}{2}
\sum_{t\in\lceil T\rceil}\sum_{i\in\mathcal{S}_t}
\frac{\Big(\big(\bDelta_{\bmu}\big)_t^{(i)}\Big)^2}
{(\bq^\circ)^{(i)}\big(\balpha_t^\circ\big)^{(i)}}
+o\big(\Delta^2\big).
\end{split}
\end{equation}
Both remainders are uniform over $\norm{\Delta_\theta}_2=1$, over $\Theta^{\mathrm{pre}}$, and over $\norm{D}_2\leq c_D$, for any fixed $c_D<\infty$, subject to the parameter vectors being admissible.
\end{lemma}

The proof is given in Appendix~\ref{app:expansionMu}, together with explicit expressions for $\mathbf{P}_t$ and $\mathbf{R}_t$. The leading term of \eqref{eq:KLquadratic} is a quadratic form in $D$, and minimising it is an ordinary linear least-squares problem. Indeed, the right-hand side of \eqref{eq:KLquadratic} is $\tfrac{1}{2}\norm{\mathbf{A}D-\mathbf{B}\Delta_\theta}_2^2\Delta^2 +o(\Delta^2)$, where $\mathbf{A}$ and $\mathbf{B}$ are defined below.

\begin{definition}[Design]\label{def:designMatrixGeneral}
Let $\mathbf{A}\in\mathbb{R}^{\mathcal{I}\times(p_0+p)}$ and
$\mathbf{B}\in\mathbb{R}^{\mathcal{I}\times p}$ have rows indexed by
the active pairs $(t,i)\in\mathcal{I}$ of \eqref{eq:activePairs}. With
$\mathbf{P}_t$ and $\mathbf{R}_t$ as in \eqref{eq:affineMu}, define
\begin{equation}\label{eq:designMatrixGeneral}
\mathbf{A}^{((t,i),\cdot)}
\coloneqq
\frac{\mathbf{P}_t^{(i,\cdot)}}
{\sqrt{(\bq^\circ)^{(i)}\big(\balpha_t^\circ\big)^{(i)}}},
\qquad
\mathbf{B}^{((t,i),\cdot)}
\coloneqq
\frac{\mathbf{R}_t^{(i,\cdot)}}
{\sqrt{(\bq^\circ)^{(i)}\big(\balpha_t^\circ\big)^{(i)}}}.
\end{equation}
\end{definition}

To minimise the leading term and establish a uniform expansion of the minimised contrast, we impose the following assumption.

\begin{assumption}\label{ass:fullRank}
$\mathbf{A}$ has full column rank for every $(\theta_0^\star,\theta^\star)\in\Theta^{\mathrm{pre}}$.
\end{assumption}

Under Assumption~\ref{ass:fullRank}, the minimum over $D\in\mathbb{R}^{p_0+p}$ of
$\norm{\mathbf{A}D-\mathbf{B}\Delta_\theta}_2^2$ is attained at $\big(\mathbf{A}^\top\mathbf{A}\big)^{-1}
\mathbf{A}^\top\mathbf{B}\Delta_\theta$ and equals $\Delta_\theta^\top\mathbf{V}_\tau\Delta_\theta$, where
\begin{equation}\label{eq:VtauGeneral}
\mathbf{V}_\tau
\coloneqq
\mathbf{B}^\top
\Big(
\mathbf{I}_{\abs{\mathcal{I}}}
-\mathbf{A}
\big(\mathbf{A}^\top\mathbf{A}\big)^{-1}
\mathbf{A}^\top
\Big)\mathbf{B}
\in\mathbb{R}^{p\times p}
\end{equation}
is symmetric, positive semidefinite, and depends on the pre-change pair and on $\tau$.

Finally, \eqref{eq:baselineFixedPoint} says that the no-change model can match the baseline observations exactly. We require the identifiability assumption that the baseline parameter vector is the only no-change vector that does so.

\begin{assumption}\label{ass:identifiabilityBaseline}
For every $(\theta_0^\star,\theta^\star)\in\Theta^{\mathrm{pre}}$, the only $\theta^0\in\Theta_T^0$ satisfying $\bmu_t\big(\theta^0;\bnu^\circ_{\lceil T \rceil}\big)=\bnu_t^\circ$ for every $t\in\lceil T\rceil$ is $\theta^\circ$.
\end{assumption}

The following theorem answers the question of this section by relating Assumption~\ref{ass:largeKLalternative} to the magnitude of the change in the parameter vector.

\begin{theorem}\label{theorem:largeKLGeneral}
Consider the setting of this section, let $\mathbf{V}_\tau$ be as in \eqref{eq:VtauGeneral}, and suppose that Assumptions~\ref{ass:compact}, \ref{ass:continuity}, \ref{ass:support}, \ref{ass:differentiable}, \ref{ass:fullRank}, and \ref{ass:identifiabilityBaseline} hold. Suppose in addition that the sets $\Theta_{T,\tau}^{1,N}$ of Assumption~\ref{ass:largeKLalternative} satisfy $\Theta_{T,\tau}^{1,N}\subseteq \Theta_{T,\tau}^{1}\big(\Theta^{\mathrm{pre}}\big)$ as well as
\begin{equation}\label{eq:uniformHypothesesGeneral}
\lim_{N\to\infty}
\sup_{\theta_{\lfloor T \rfloor}^{\star,N}
\in\Theta_{T,\tau}^{1,N}}\Delta=0
\qquad\text{and}\qquad
\inf_N
\inf_{\theta_{\lfloor T \rfloor}^{\star,N}
\in\Theta_{T,\tau}^{1,N}}
\Delta_\theta^\top\mathbf{V}_\tau\Delta_\theta>0.
\end{equation}
Then Assumption~\ref{ass:largeKLalternative}, the condition
\begin{equation}\label{eq:largeKLsufficientGeneral}
\lim_{N\to\infty}
\inf_{\theta_{\lfloor T \rfloor}^{\star,N}
\in\Theta_{T,\tau}^{1,N}}
N\big(\theta_{\tau+1}^{\star,N}-\theta_1^{\star,N}\big)^\top
\mathbf{V}_\tau
\big(\theta_{\tau+1}^{\star,N}-\theta_1^{\star,N}\big)
=\infty,
\end{equation}
and the condition
$\inf_{\Theta_{T,\tau}^{1,N}}N\Delta^2\to\infty$ are equivalent.
\end{theorem}

The proof is given in Appendix~\ref{app:largeKLGeneral}; there, Lemma~\ref{lemma:interchange} isolates the interchange of expansion and
minimisation in abstract form, while Lemma~\ref{lemma:quadraticConstantGeneral} verifies its hypotheses for $-\mathcal{C}_T$.

For a fixed pre-change pair and direction $\Delta_\theta$, $\Delta_\theta^\top\mathbf{V}_\tau\Delta_\theta>0$ if and only if $\mathbf{B}\Delta_\theta$ does not lie in the column space of $\mathbf{A}$. Thus, the second condition in \eqref{eq:uniformHypothesesGeneral} requires the distance of $\mathbf{B}\Delta_\theta$ from this column space to be uniformly bounded away from zero over the alternatives considered. In other words, the no-change model cannot imitate these changes to first order, uniformly over those alternatives. Assumptions~\ref{ass:fullRank} and \ref{ass:identifiabilityBaseline}, as well as the second condition in \eqref{eq:uniformHypothesesGeneral}, must be checked for each model, and we verify them for an SIR model, see Section~\ref{sec:SIRmodel}.

Together with Theorem~\ref{theorem:main}, Theorem~\ref{theorem:largeKLGeneral} shows that the test of Section~\ref{sec:singleCp} is uniformly consistent over alternatives satisfying the conditions above and $\inf_{\Theta_{T,\tau}^{1,N}}N\Delta^2\to\infty$, for a suitable threshold sequence. For vanishing changes, this corresponds to the rate $\Delta\gg N^{-1\slash 2}$.

This rate cannot be improved: no test can consistently detect changes of size $\Delta=\mathcal{O}(N^{-1\slash 2})$, even if it knows $\tau$, the pre-change pair, and the direction $\Delta_\theta$. The following result concerns the exact model of Section~\ref{sec:compartmental} and does not involve the PAL. It requires neither Assumption~\ref{ass:fullRank} nor Assumption~\ref{ass:identifiabilityBaseline}, and therefore holds whether or not the model is identifiable. Its proof is given in Appendix~\ref{app:lowerBound}.

\begin{theorem}[Lower bound]\label{theorem:lowerBound}
Consider the setting of this section and suppose that
Assumptions~\ref{ass:continuity}(a) and
\ref{ass:differentiable} hold. Let
$\Theta_{T,\tau}^{1,N}\subseteq
\Theta_{T,\tau}^{1}\big(\Theta^{\mathrm{pre}}\big)$ be such that
\begin{equation*}
\liminf_{N\to\infty}
\inf_{\theta_{\lfloor T \rfloor}^{\star,N}
\in\Theta_{T,\tau}^{1,N}}N\Delta^2<\infty.
\end{equation*}
Then no sequence of tests $\phi_N$, that is, maps from
$\big(\mathbb{N}_0^M\big)^T$ to $\{0,1\}$ applied to
$\by_{\lceil T\rceil}^N$, satisfies \eqref{eq:statementNull} and
\eqref{eq:statementAlternative} with
$\mathcal{T}_T(\tau)>c_T^N$ and
$\mathcal{T}_T(\tau)\leq c_T^N$ replaced by $\phi_N=1$ and
$\phi_N=0$, respectively.
\end{theorem}

\subsection{SIR model and validity of the assumptions}\label{sec:SIRmodel}

As an example, we now work out Section~\ref{sec:largeKLalternative} for an SIR model, i.e.~$\mathbf{K}$, $\bq$, and $\bpi_0$ are as defined in Section~\ref{sec:SIR}, with $M = 3$ and the compartments ordered $(S, I, R)$. We consider changes in $\beta$ and assume that only the infectious compartment is reported and nobody starts out removed,
\begin{equation}\label{eq:SIRrestrictions}
q_S(\theta_t) = q_R(\theta_t) = 0,
\qquad
\pi_{0, R}(\theta_0) = 0,
\qquad \text{hence } \pi_{0, S}(\theta_0) = 1 - \pi_{0, I}(\theta_0),
\end{equation}
for every $\theta_{\lfloor T \rfloor} \in \Theta_T$. The remaining parameters are $\theta_0 = \pi_{0, I}$ for the initial distribution and $\theta = (\beta, \gamma, q_I)$ for the evolution, as in Section~\ref{sec:SIR}. To satisfy Assumptions~\ref{ass:compact} and~\ref{ass:differentiable} we assume lower and upper bounds for the parameters, i.e.
\begin{equation}\label{eq:SIRThetaPre}
\Theta_{\mathrm{init}} = [\pi_-, \pi_+],
\quad
\Theta = [\beta_-, \beta_+] \times [\gamma_-, \gamma_+] \times [q_-, q_+],
\end{equation}
with bounds $0 < \pi_- \leq \pi_+ < 1$ for $\pi_{0, I}$, $0 < \beta_- \leq \beta_+ < \infty$, $0 < \gamma_- \leq \gamma_+ < \infty$, and $0 < q_- \leq q_+ < 1$ chosen such that $\Theta^{\mathrm{pre}}$ is an arbitrary compact subset in the interior of $\Theta_{\mathrm{init}} \times \Theta$.

We vary which of the parameters are unknown. More precisely, we consider four nested cases, indexed by the number $k \in \{1, 2, 3, 4\}$ of unknown parameters: in case $k$ the first $k$ entries of $(\beta, \gamma, q_I, \pi_{0, I})$ are unknown, while the remaining ones are known constants, fixed at their true pre-change values, so that in the notation of Section~\ref{sec:largeKLalternative}
\begin{equation}\label{eq:SIRdictionary}
\mathcal{S} = \{I\}, \qquad (p_0, p) = (0, k) \ \text{ for } k \leq 3, \qquad (p_0, p) = (1, 3) \ \text{ for } k = 4,
\end{equation}
and $p_0 + p = k$ in every case. Accordingly, in case $k$ we let $\Theta_{\mathrm{init}}$ and $\Theta$ refer to the unknown coordinates only, in the spirit of the abuse of notation in Section~\ref{sec:optimisation}. Of the four parameters only $\beta$ changes, so the direction of the change is $\Delta_{\theta} = \pm \be_{\beta}$, and we write $\Delta_{\beta} \coloneqq \beta\big(\theta^{\star, N}_{\tau + 1}\big) - \beta\big(\theta^{\star, N}_{1}\big)$ for the signed change, so that $\Delta_{\theta} \Delta = \Delta_{\beta} \be_{\beta}$ by \eqref{eq:changeSizeGeneral}. The four deviations of \eqref{eq:deviationDefsGeneral} are collected in
\begin{equation}\label{eq:deviationDefs}
D \coloneqq \big(\delta_{\beta},\ \delta_{\gamma},\ \delta_{q, I},\ \delta_{\pi, I}\big)^\top \in \mathbb{R}^4,
\end{equation}
that is, $\beta^0 = \beta + \delta_{\beta} \Delta_{\beta}$, $\gamma^0 = \gamma + \delta_{\gamma} \Delta_{\beta}$, $q_I^0 = q_I + \delta_{q, I} \Delta_{\beta}$, and $\pi^0_{0, I} = \pi_{0, I} + \delta_{\pi, I} \Delta_{\beta}$, where a superscript $0$ denotes the parameter of the no-change vector and the unadorned symbol its pre-change value. This is the $D$ of Section~\ref{sec:largeKLalternative} with the initial coordinate moved to the last position, a permutation we adopt so that the $\beta$-direction is $\be_{\beta} = \be_1$, that is, $\delta_0 = \delta_{\pi, I}$ and $\delta = \big(\delta_{\beta},\ \delta_{\gamma},\ \delta_{q, I}\big)^\top$ in the notation of \eqref{eq:deviationDefsGeneral}.

We write $\mathbf{A}_k$ for the design of case $k$, i.e.
\begin{equation}\label{eq:nestedDesigns}
\mathbf{A}_k = \text{the first $k$ columns of } \mathbf{A},
\quad
\bb \coloneqq \mathbf{B} \be_{\beta} \ \text{ is the same in every case},
\end{equation}
and $C_k \coloneqq \tfrac{1}{2} \min_{D \in \mathbb{R}^{k}} \norm{\mathbf{A}_k D - \bb}_2^2$ for the corresponding leading constant. 

\paragraph{Discussion of the assumptions.} Assumption~\ref{ass:compact} holds because the parameter spaces \eqref{eq:SIRThetaPre} are closed boxes, and Assumption~\ref{ass:differentiable} because $\Theta^{\mathrm{pre}}$ was taken compact in the interior. The latter requires the boxes to be chosen large enough.

Assumption~\ref{ass:continuity} is automatic: the entries of \eqref{eq:K_SIR} and the maps $\bq$ and $\bpi_0$ are compositions of exponentials, products, and affine maps of the parameters and the state, hence real-analytic. Part (b) holds with $\bd = (0, 2\beta_+, 0)^\top$ since $\abs{e^{-\beta \bar{\bx}^{(I)}} - e^{-\beta \bar{\bx}'^{(I)}}} \leq \beta_+ \abs{\bar{\bx}^{(I)} - \bar{\bx}'^{(I)}}$.

Assumption~\ref{ass:support}(a) does not hold for the SIR model as defined in Section~\ref{sec:SIR}: the probability $1 - e^{-\beta(\theta) \bar{\bx}^{(I)}}$ that a susceptible individual is infected vanishes if and only if $\bar{\bx}^{(I)} = 0$, so that the support of \eqref{eq:K_SIR} depends on the state. The assumption holds, however, for the common extension by an external force of infection $\iota(\theta) \geq \iota_- > 0$, which replaces $\beta(\theta) \bar{\bx}^{(I)}$ by $\beta(\theta) \bar{\bx}^{(I)} + \iota(\theta)$ in the first row of \eqref{eq:K_SIR}, since the probability of infection is then at least $1 - e^{-\iota_-} > 0$ at every state. We impose Assumption~\ref{ass:support}(a) in this form since it keeps the proof of the well-definedness of the PAL in Appendix~\ref{sec:wellDefined} short. The results nevertheless hold for the SIR model \eqref{eq:K_SIR} itself: the assumption enters the proofs only through Appendix~\ref{sec:wellDefined}, whose conclusions Lemma~\ref{lemma:wellDefinedSIR} in Appendix~\ref{sec:proofSIR} establishes for this model directly. The remaining conditions of Assumption~\ref{ass:support} hold since $q_S$ and $q_R$ vanish identically and $0 < q_- \leq q_I \leq q_+ < 1$. 

Only Assumptions~\ref{ass:fullRank}~and~\ref{ass:identifiabilityBaseline} remain, and they are the substantial ones. A general answer can only be given when a single scalar parameter changes, i.e.~$p = 1$ and $p_0 = 0$. Then $\mathbf{A}$ is a single column, written $\ba$, $\mathbf{B} = \bb$ by \eqref{eq:nestedDesigns}, and $\Delta_{\theta} \in \{-1, +1\}$, so that Assumption~\ref{ass:fullRank} reads $\ba \neq \bzeros_{\abs{\mathcal{I}}}$ and
\begin{equation}\label{eq:VtauOneDim}
\Delta_{\theta}^\top \mathbf{V}_{\tau} \Delta_{\theta} = \mathbf{V}_{\tau} = \norm{\bb}_2^2 - \frac{\big(\ba^\top \bb\big)^2}{\norm{\ba}_2^2} ,
\end{equation}
which is non-negative by the Cauchy--Schwarz inequality and strictly positive if and only if $\ba$ and $\bb$ are linearly independent. The remaining conditions are then very weak, as the following lemma shows.

\begin{lemma}\label{lemma:oneDimRank}
Let $p = 1$, $p_0 = 0$, and $1 \leq \tau \leq T - 1$. If $\ba^{(t, i)} \neq 0$ for some $(t, i) \in \mathcal{I}$ with $t \leq \tau$, and $\bb \neq \bzeros_{\abs{\mathcal{I}}}$, then $\mathbf{A}$ has full column rank and $\mathbf{V}_{\tau} > 0$.
\end{lemma}

We now discuss both assumptions for the SIR model, where the derivatives, and hence the design, are explicit. Substituting the derivatives makes the expansion of Lemma~\ref{lemma:expansionMu} explicit, with $\mathbf{P}_t$ depending on $\balpha^{\circ}_{\lfloor T \rfloor}$, $\beta$, $\gamma$, and $q_I$, and $\mathbf{R}_t$ depending on these and on $\tau$, see Proposition~\ref{prop:affineGeneral}. Since $\mathcal{S} = \{I\}$ and every pair is active by Lemma~\ref{lemma:positiveRatesSIR} in Appendix~\ref{sec:proofSIR}, the design of Definition~\ref{def:designMatrixGeneral} is a matrix $\mathbf{A} \in \mathbb{R}^{T \times 4}$, and only the $\beta$-column of $\mathbf{B}$ is used, namely the vector $\bb \in \mathbb{R}^{T}$ of \eqref{eq:nestedDesigns}. Every entry of $\mathbf{A}$ is a function of $\beta$, $\gamma$, $q_I$, and $\pi_{0, I}$ alone; the vector $\bb$ depends in addition on $\tau$. The exact forms are given in Proposition~\ref{prop:designSIR} in Appendix~\ref{sec:proofSIR}, and they yield the statements of Proposition~\ref{prop:summarySIRcases}. Both assumptions, and $C_k > 0$, then follow provided that $T \geq 4$ and $\tau \geq 4$.

\begin{proposition}[The SIR cases]\label{prop:summarySIRcases}
Consider case $k \in \{1, 2, 3, 4\}$ of this section, let $T \geq k$, and let $T \geq 4$ if $k \geq 3$.
\begin{itemize}
\item[(i)] $\mathbf{A}_k$ has full column rank at every pre-change pair, that is, Assumption~\ref{ass:fullRank} holds.
\item[(ii)] Assumption~\ref{ass:identifiabilityBaseline} holds.
\item[(iii)] If moreover $k \leq \tau \leq T - 1$, and $\tau \geq 4$ if $k \geq 3$, then $C_k$ is bounded away from zero uniformly over $\Theta^{\mathrm{pre}}$.
\end{itemize}
\end{proposition}
\begin{proof}
The cases $k \in \{1, 2\}$ are shown by Propositions~\ref{prop:oneDimBaseline} and~\ref{prop:twoDimBaseline}, and the cases $k \in \{3, 4\}$ by Proposition~\ref{prop:fourDimBaseline} together with Lemma~\ref{lemma:nestedCases}, in each case together with lower bounds for $C_k$.
\end{proof}

\begin{figure}[ht!]
    \centering
    \includegraphics[width=0.9\textwidth]{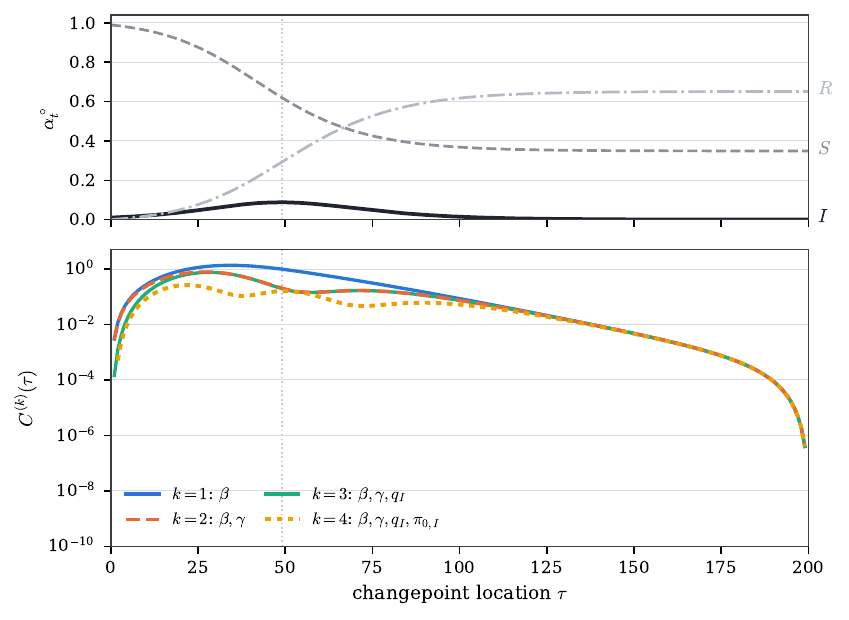}
    \caption{An illustration of the constants $C_k$ from Corollary~\ref{cor:CTSIR}, for an SIR model with pre-change parameters $\beta = 0.2$, $\gamma = 2 \slash 15$, $q_I = 0.11$, $\pi_{0, I} = 0.01$, and $T = 200$. Top: the baseline trajectory $\balpha^{\circ}_t$; bottom: $C_k$, on a logarithmic scale, against the changepoint location $\tau$ for the four cases $k$ of unknown parameters. The dotted vertical line marks the epidemic peak $\big(\balpha^{\circ}_{49}\big)^{(I)} = 0.088$.}
    \label{fig:constantVsTau}
\end{figure}

We conclude that for the SIR model a change is detectable when $\abs{\Delta_{\beta}} \gg N^{-1 \slash 2}$ in all four cases, provided that $T \geq 4$ and, with three or four unknown parameters, $\tau \geq 4$, see Corollary~\ref{cor:CTSIR} in Appendix~\ref{sec:proofSIR}. How difficult a given setting is may be judged by the constant $C_k$ multiplying $\Delta_{\beta}^2$. Figure~\ref{fig:constantVsTau} shows the constants $C_k$ of Corollary~\ref{cor:CTSIR} for the four cases of Section~\ref{sec:SIRmodel}, as functions of the changepoint location $\tau$, with the same pre-change parameters as in the simulation study in Section~\ref{sec:simulations}.

In all cases changes are easier to detect during the growth phase before the epidemic peak. This is expected, as a change in $\beta$ is easier to detect if the infectious and susceptible compartments are large. In line with Lemma~\ref{lemma:nestedCases}, every additional unknown parameter can only lower the constant. Interestingly, the loss is substantial for some changepoint locations and barely visible for others. Note that this comparison rests on the first-order expansion above. For large $T$, or for extreme parameters, higher-order terms can contribute substantially, and in numerical experiments (not displayed) we found that they may well help detection rather than hinder it. The expansion itself requires Assumption~\ref{ass:fullRank}, i.e.~full column rank of $\mathbf{A}_k$. For the SIR model it holds whenever $T \geq 4$, by Proposition~\ref{prop:summarySIRcases}. For other compartmental models it can be checked numerically, and we expect it to hold for standard models as well.

The identifiability condition in Assumption~\ref{ass:identifiabilityBaseline} is the more critical of the two. It cannot be verified by a linear-algebra computation, and it can fail for otherwise appropriate epidemiological models. Such identifiability problems are well documented for compartmental models \citep{whiteley2021inference,whitehouse2023,gallo2022lack,rimella2025scalable}, and our changepoint analysis neither causes nor aggravates them. For the SIR model the assumption holds in all four cases as soon as $T \geq 4$, by Proposition~\ref{prop:summarySIRcases}, but identifiability can be weak: with all four parameters unknown, distinct parameter vectors can produce almost the same prevalence curve, and in the simulations of Section~\ref{sec:sim_null} we indeed found distinct parameter vectors attaining almost the same value of the criterion. A failure of identifiability does not by itself make a change undetectable, but Theorem~\ref{theorem:largeKLGeneral} no longer applies to it and detection is typically harder. Which parameters to leave unknown therefore has to be decided case by case; for example, for the SIR model, fixing $q_I$ or $\pi_{0, I}$ at a value known from the reporting system helps wherever this is possible.

\subsubsection{Large changes}\label{sec:largeChanges}

Theorem~\ref{theorem:largeKLGeneral} is an expansion and says nothing when $\Delta$ is not small. One would expect a change larger than a detectable one to be detectable as well. This is hard to prove in general, but Proposition~\ref{prop:largeChangeOneDim} confirms it for the SIR model of Section~\ref{sec:SIRmodel} with one unknown parameter.

\begin{proposition}[Detection of arbitrary changes, one unknown parameter]\label{prop:largeChangeOneDim}
Consider case $k = 1$ of Section~\ref{sec:SIRmodel}, so that $\gamma$, $q_I$, and $\pi_{0, I}$ are known and fixed at their true values, the no-change model is free in $\beta$ alone, and $\beta(\theta_t) \in [\beta_-, \beta_+]$ for every $\theta_{\lfloor T \rfloor} \in \Theta_T$, by \eqref{eq:SIRThetaPre}. Let $1 \leq \tau \leq T - 1$. Then
\begin{equation}\label{eq:largeChangeOneDim}
-\mathcal{C}_T\big(\theta^{\star,0}_{\lfloor T \rfloor}, \theta^{\star, N}_{\lfloor T \rfloor}\big) \;\geq\; c\, \Delta_{\beta}^2
\qquad \text{for every } \theta^{\star, N}_{\lfloor T \rfloor} \in \Theta_{T,\tau}^{1} ,
\end{equation}
with a constant $c > 0$ depending only on the horizon $T$, $\beta_-$, $\beta_+$, $\gamma$, $q_I$, and $\pi_{0, I}$. Consequently, $N \inf \Delta_{\beta}^2 \to \infty$ implies Assumption~\ref{ass:largeKLalternative}.
\end{proposition}
\begin{proof}
The proof is given in Appendix~\ref{sec:proofLargeChanges}.
\end{proof}

\section{Simulations}\label{sec:simulations}

In this section, we assess the empirical performance of \texttt{EpiC} in a series of numerical experiments, all based on the SIR model of Section~\ref{sec:SIR} observed through prevalence data. We are not aware of any competing method for an unknown number of changes in a partially observed stochastic compartmental model (see Section~\ref{sec:introduction}), and therefore make no comparison here. A few alternatives are included in the real-data application of Section~\ref{sec:ebola}.

\subsection{Setup}

We use the four configurations of Section~\ref{sec:SIRmodel}, denoted by \texttt{bT}, \texttt{bT\_gF}, \texttt{bT\_gF\_qIF}, and \texttt{bT\_gF\_pIF\_qIF}, which are also reported in Table~\ref{tab:tuning}. In all configurations, only $\beta$ is allowed to change; the other unknown parameters remain constant and are estimated jointly across all segments. The learning rate $\eta$ and number of gradient steps $n_{\mathrm{grad}}$ are set for each configuration, reflecting the difficulty of the optimisation problem as the number of free parameters increases. The values used are summarised in Table~\ref{tab:tuning}. All remaining tuning parameters are held at the defaults of Section~\ref{sec:optimisation}.

\begin{table}[ht!]
\centering
\begin{tabular}{cllcc}
\toprule
$k$ & Configuration & Unknown parameters & $\eta$ & $n_{\mathrm{grad}}$ \\
\midrule
$1$ & \texttt{bT}               & $\beta$                                & 0.010 & 1{,}000 \\
$2$ & \texttt{bT\_gF}           & $\beta$, $\gamma$                      & 0.010 & 1{,}500 \\
$3$ & \texttt{bT\_gF\_qIF}      & $\beta$, $\gamma$, $q_I$               & 0.015 & 4{,}000 \\
$4$ & \texttt{bT\_gF\_pIF\_qIF} & $\beta$, $\gamma$, $q_I$, $\pi_{0, I}$ & 0.050 & 5{,}000 \\
\bottomrule
\end{tabular}
\caption{The four configurations, the unknown parameters, and the tuning parameters of Adam used for them. The index $k$ refers to the cases of Section~\ref{sec:SIRmodel}.}
\label{tab:tuning}
\end{table}

Unless stated otherwise, we initialise rates at $e^{-1}$, reporting probabilities at $0.1$, and initial probabilities at $0.01$. Whenever $q_I$ is unknown, we pre-tune it on the grid $\mathcal{G} = \{0.01, 0.02, \ldots, 0.10\} \cup \{0.12, 0.14, \ldots, 0.20\} \cup \{0.25, 0.30, \ldots, 0.60\}$.

\subsection{Performance under the null}\label{sec:sim_null}

We start by simulating data without changepoints, i.e.~$K^\star=0$. The pair $(\beta,\gamma)$ takes the five values $(0.2,0.2)$, $(0.1,1\slash 15)$, $(0.2,2\slash 15)$, $(0.3,0.2)$, and $(0.2,0.1)$, resulting in reproduction numbers $R_0\coloneqq\beta\slash\gamma$ of $1$, $1.5$, and $2$, with three different pairs of $\beta$ and $\gamma$ giving $R_0=1.5$. Unless stated otherwise, the remaining parameters are $\pi_{0,I}=0.01$, $q_I=0.11$, $\pi_{0,R}=q_S=q_R=0$, $T=200$, and $N=10^6$. For $N=10^6$, we additionally consider $\pi_{0,I}=0.1$. Each scenario is repeated $10$ times. The value $q_I=0.11$ lies exactly halfway between two points of the pre-tuning grid $\mathcal{G}$. This avoids an unrealistically favourable starting value that could not be chosen in an application.

\begin{figure}[ht!]
    \centering
    \includegraphics[width=0.85\textwidth]{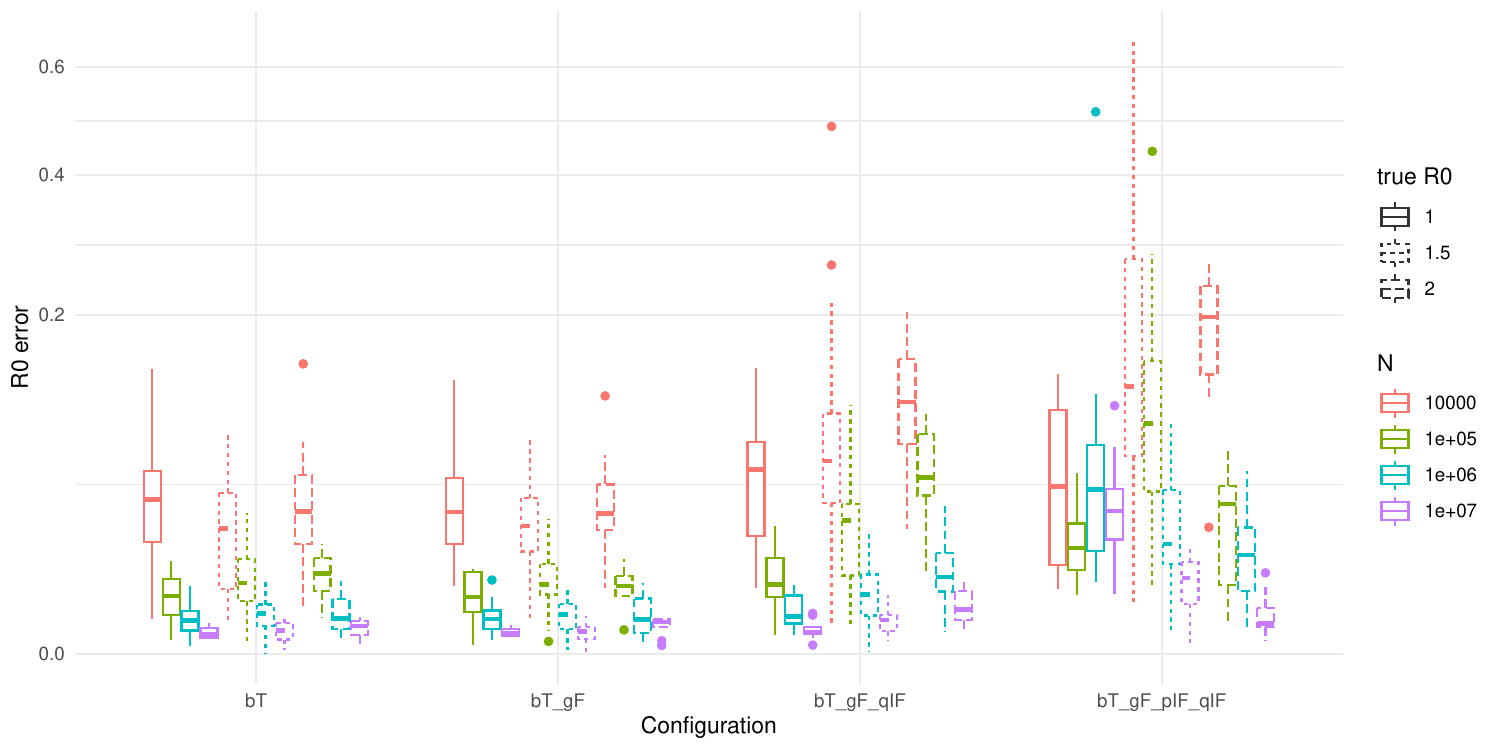}
    \caption{Absolute estimation error of $R_0=\beta\slash\gamma$ under the null, shown on a square-root scale, for the four configurations, the three true values $R_0\in\{1,1.5,2\}$, and the four population sizes $N\in\{10^4,10^5,10^6,10^7\}$.}
    \label{fig:r0_error}
\end{figure}

\begin{figure}[ht!]
    \centering
    \includegraphics[width=0.9\textwidth]{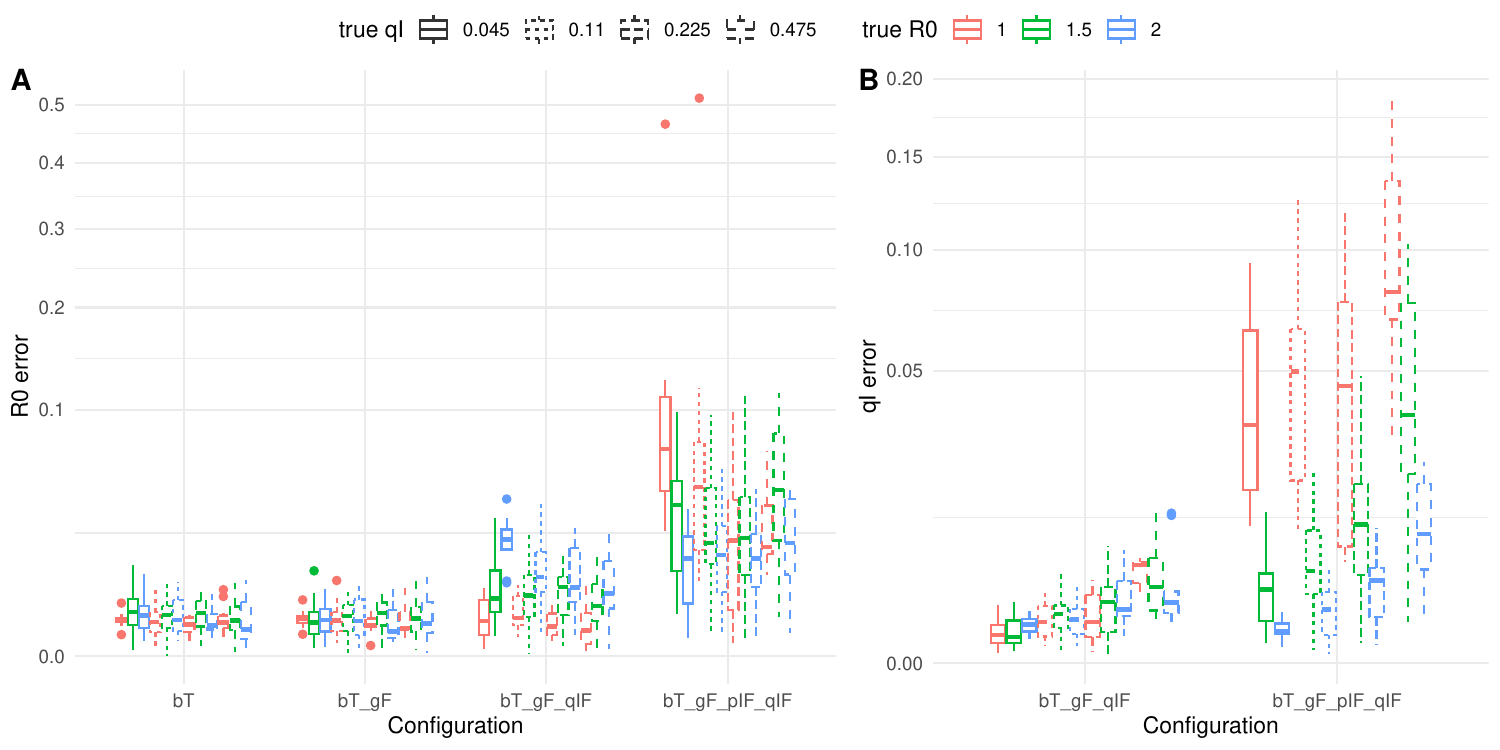}
    \caption{Absolute estimation error of $R_0$ (\textbf{A}) and $q_I$ (\textbf{B}) under the null, shown on a square-root scale, for $q_I\in\{0.045,0.11,0.225,0.475\}$ and $R_0\in\{1,1.5,2\}$.}
    \label{fig:qI_error}
\end{figure}

First, Figure~\ref{fig:r0_error} displays the absolute estimation error of $R_0$ for its three true values and for $N\in\{10^4,10^5,10^6,10^7\}$. Second, Figure~\ref{fig:qI_error} keeps the other parameters at their default values and considers $q_I\in\{0.045,0.11,0.225,0.475\}$, reporting the estimation errors of both $R_0$ and $q_I$. Remarkably, the errors barely change with the true parameter vector. As expected, they decrease with the population size and increase as more parameters have to be estimated. The latter two configurations produce a few outliers with very large errors. These may be caused by identifiability problems, which are well documented for compartmental models \citep{whiteley2021inference, whitehouse2023, gallo2022lack, rimella2025scalable}. Indeed, we found distinct parameter vectors attaining almost the same approximate log-likelihood (not displayed). Fixing $q_I$, $\pi_{0,I}$, or both, whenever possible, therefore improves the reliability of the estimates considerably.

\begin{figure}[ht!]
    \centering
    \includegraphics[width=0.8\textwidth]{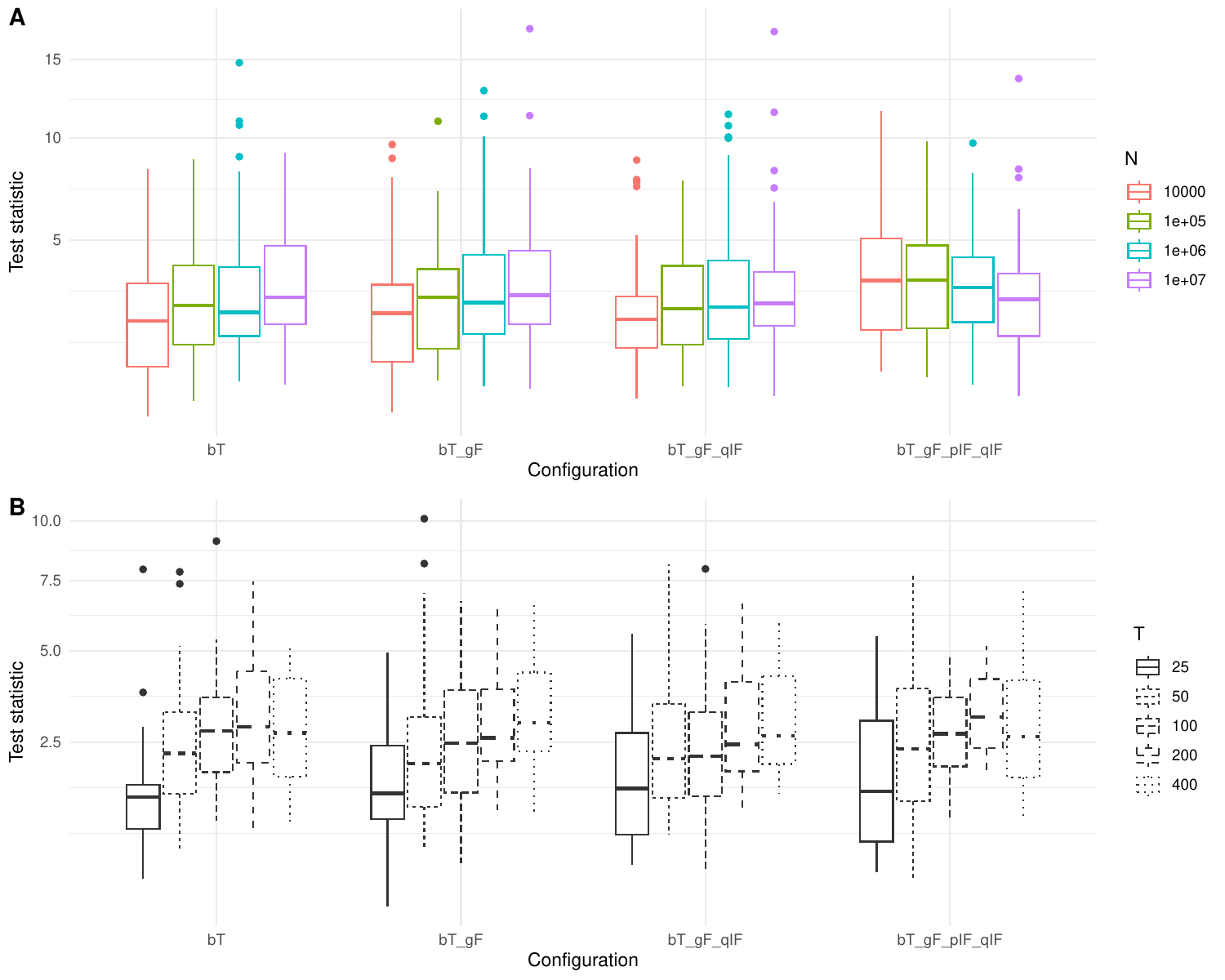}
    \caption{Distribution of the test statistic $\mathcal{T}_T$ under the null on a square-root scale, for the four configurations. For \textbf{A} $T = 200$ and $N \in \{10^4, 10^5, 10^6, 10^7\}$; for \textbf{B} $T \in \{25, 50, 100, 200, 400\}$, pooled over $N \in \{10^5, 10^6\}$, at $(\beta, \gamma) = (0.2, 2 \slash 15)$.}
    \label{fig:cusum}
\end{figure}

Third, Figure~\ref{fig:cusum} shows the distribution of the test statistic $\mathcal{T}_T$ under the null, for the four configurations and various values of $T$ and $N$. The statistic is essentially unaffected by $N$, consistent with our theoretical result that it is $\mathcal{O}_{\mathbb{P}}^\star(1)$ as $N\to\infty$; see the proof of Theorem~\ref{theorem:main}. It also grows slowly with $T$, which is consistent with results in the changepoint literature: for a single change in the mean of independent Gaussian observations, the null quantiles of the likelihood-ratio statistic grow like $\log\log T$; see \citet[Section~1.2]{fearnhead2022detecting}.

\subsection{Performance under one or more changes}

We now turn to data in which true changes are present and consider three scenarios: a single change at $\tau^\star_1=25$, a single change at $\tau^\star_1=75$, and two changes at $\tau_1^\star=25$ and $\tau_2^\star=75$. In all scenarios, $\beta$ starts at $0.2$ and each change is of size $\Delta_\beta\in\{\pm 0.01,\pm 0.03,\pm 0.05\}$. The remaining parameters are as before: $\gamma=2\slash 15$, so that $R_0=1.5$ on the first segment, $q_I=0.11$, $\pi_{0,I}=0.01$, $\pi_{0,R}=q_S=q_R=0$, and $N\in\{10^5,10^6\}$. Under the baseline parameters, the epidemic peaks at approximately $t=50$, so the two candidate changepoint locations lie before and after the peak. Each scenario is replicated $30$ times and fitted under all four configurations. To keep the presentation concise, we report results for the \texttt{bT} configuration only; interactive \texttt{html} visualisations covering the other three configurations are available online; see Appendix~\ref{app:digital_resources}. The thresholds $c_T$ are specific to each configuration and are the $95\%$-quantiles of $\mathcal{T}_T$ across all simulations under the null with $T=200$ in Section~\ref{sec:sim_null}.

\begin{figure}[ht!]
    \centering
    \includegraphics[width=\textwidth]{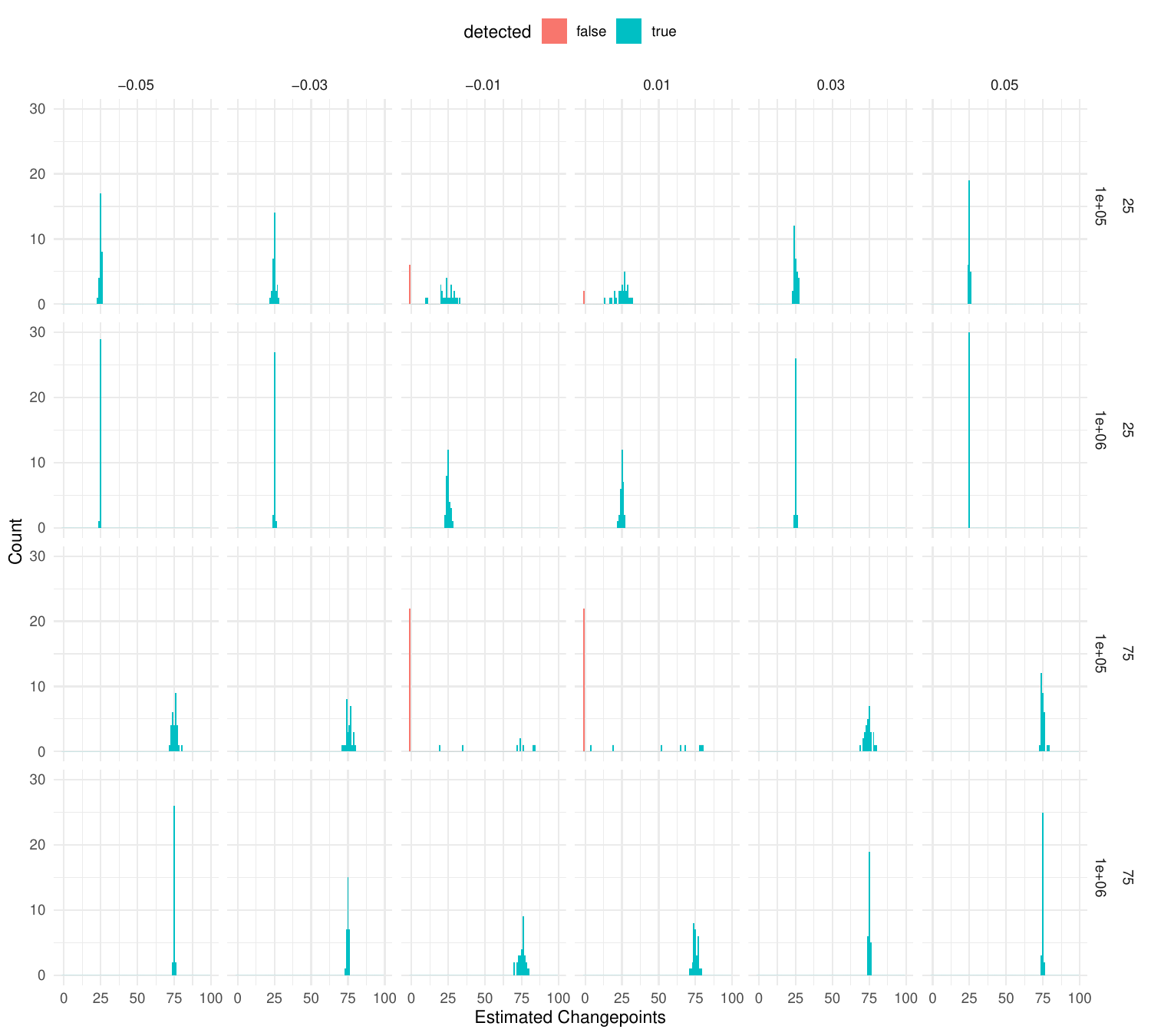}
    \caption{Distribution of the estimated changepoint $\hat{\tau}$ when a single true change in $\beta$ is present, for the \texttt{bT} configuration. Columns range over the change magnitude $\Delta_{\beta} \in \{\pm 0.01, \pm 0.03, \pm 0.05\}$, rows over the true location $\tau^\star_1 \in \{25, 75\}$ and the population size $N \in \{10^5, 10^6\}$. The red bar at $-1$ shows the missed detections, i.e.~the runs in which $\mathcal{T}_T \leq c_T$.}
    \label{fig:one_change}
\end{figure}

\begin{figure}[ht!]
    \centering
    \includegraphics[width=\textwidth]{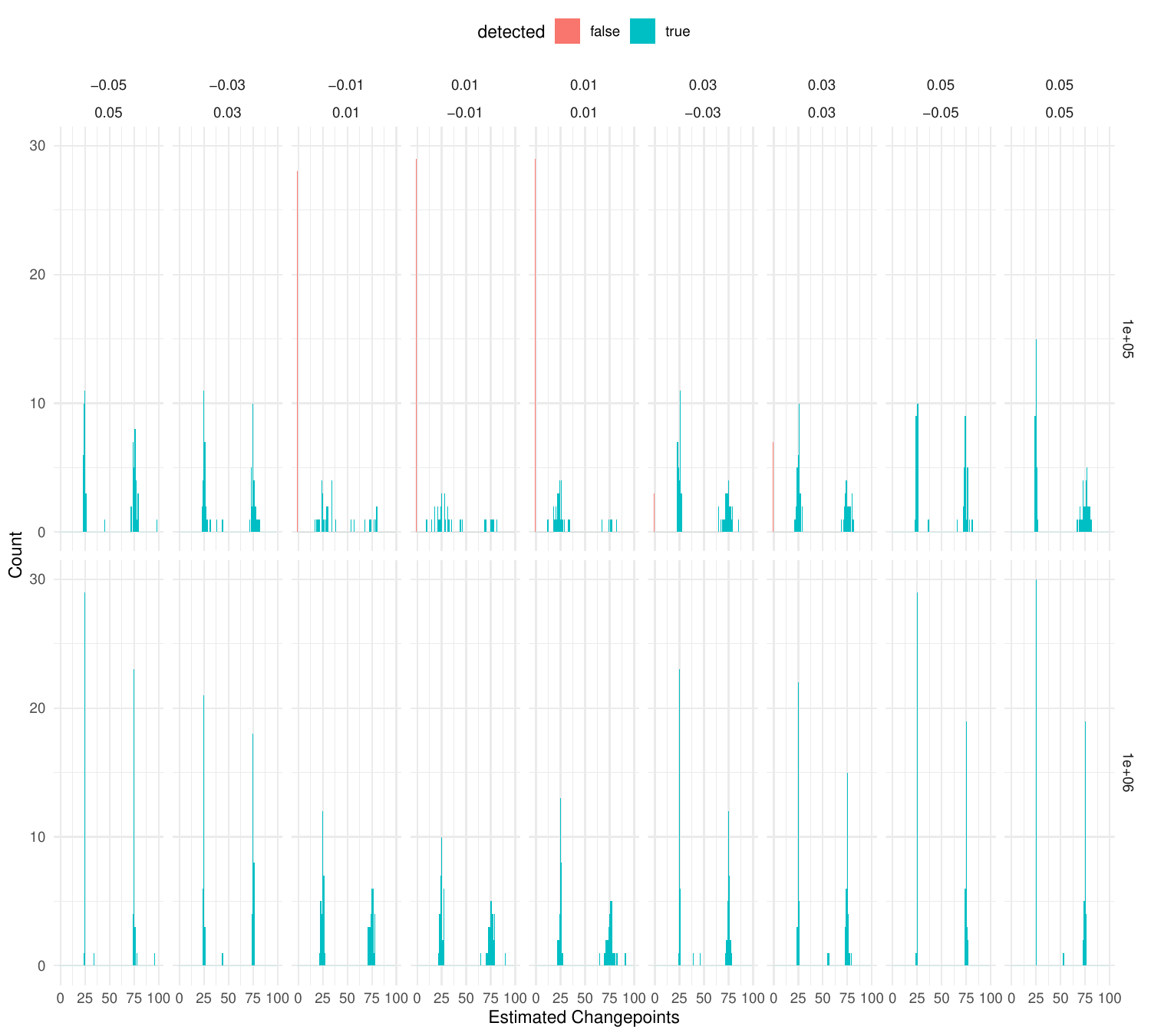}
    \caption{Distribution of the estimated changepoints when two true changes are present, at $\tau^\star_1 = 25$ and $\tau^\star_2 = 75$, for the \texttt{bT} configuration, estimated with \texttt{EpiC} using $W = 40$. Columns range over nine pairs of magnitudes, the upper number giving the change at $\tau^\star_1$ and the lower one the change at $\tau^\star_2$, and rows over $N \in \{10^5, 10^6\}$. The red bar collects the missed detections, a replicate in which both changes are missed contributing $2$. For readability, we omit the few changes that occur at locations above $100$. The interactive \texttt{html} pages have no limit, see Appendix~\ref{app:digital_resources}.}
    \label{fig:two_changes}
\end{figure}

Figure~\ref{fig:one_change} reports the estimated locations and missed detections for the single-changepoint scenarios. The corresponding estimation errors of $R_0$ are reported in Appendix~\ref{app:add_sim}. Changes are detected and localised well throughout: the only missed detections occur for the smallest change size, $\abs{\Delta_\beta}=0.01$, combined with the smaller population size, $N=10^5$. Across all configurations, the change at $75$ is harder to detect than the one at $25$, consistent with our theoretical findings. By time $75$, the epidemic is well past its baseline peak and is much smaller. The other three configurations behave similarly, although performance degrades as more parameters are estimated. For instance, in the most difficult configuration, \texttt{bT\_gF\_pIF\_qIF}, missed detections also occur for $N=10^6$, for $\tau^\star_1=25$, and for change magnitudes of $0.03$ and $0.05$.

For two changepoints, we run \texttt{EpiC} (Algorithm~\ref{alg:epic}) with window size $W=40$ and consider the nine pairs of change sizes displayed in Figure~\ref{fig:two_changes}. The overall picture is similar to that for a single change, and the change at $75$ is again the harder of the two to detect. Among the different combinations of signs, changes are easier to detect when the first change is downwards and the second is upwards.

\section{Real-data applications}\label{sec:applications}

In this section, we apply our methodology to two outbreaks: the 1995 Ebola outbreak in Kikwit, Democratic Republic of the Congo (Section~\ref{sec:ebola}), and the first COVID-19 wave in Lombardia, Italy (Section~\ref{sec:covid}). For the two applications, we consider an SEIR model fitted to incidence data for Ebola and an SEIRAH model fitted to prevalence data for COVID-19; competing fits are available for the former. Both applications involve a containment measure imposed on a documented date, which is not provided as input to \texttt{EpiC}. Our method locates a change within one day of the documented date in both applications, with estimated changes in the epidemic dynamics consistent with an intervention effect. Both datasets are available in our GitHub repository; see Appendix~\ref{app:digital_resources}.

\subsection{The 1995 Kikwit Ebola outbreak}\label{sec:ebola}

In this section, we model the 1995 Ebola outbreak in Kikwit, Democratic Republic of the Congo \citep{khanebola1995}, to infer key epidemiological parameters together with the timing and effect of the implemented control measures. This application allows for a direct comparison with competing methods and provides a setting in which the timing of the control measures is documented. Previous studies modelling these data, such as \citet{whiteley2021inference,lekone2006statistical,chowell2004basic}, represented the control measures by introducing a parametric decay in the infection-rate parameter of an SEIR model, starting from a known time point. Here, we treat this time point as unknown and estimate it as the location of an abrupt change in the infection-rate parameter. Since we consider a single changepoint, we use the single-changepoint test described in Section~\ref{sec:singleCp}.

We have $N=5{,}364{,}501$ and $T=138$ days, spanning 1 March to 16 July 1995. Control measures were introduced from $t_{\mathrm{int}}=70$, corresponding to 9 May, onwards. This is the date from which all published fits assume that the transmission rate begins to decrease; see Appendix~\ref{app:ebola_estimates}. We consider an incidence model that focuses on transitions between compartments; see Appendix~\ref{sec:incidence}. The transitions from $E\to I$ (symptom onsets) and $I\to R$ (deaths) are assumed to be partially reported with probabilities $q_{EI}$ and $q_{IR}$, respectively.

We consider two configurations: \texttt{EpiC\_all} and \texttt{EpiC\_q\_kn}. Both fix $\pi_{0,I}=\pi_{0,R}=0$ and $q_{SE}=0$, and allow $\beta$ to change while holding $\gamma$ and $\rho$ constant. However, they differ in their treatment of the reporting probabilities $q_{EI}$ and $q_{IR}$: \texttt{EpiC\_all} estimates them, whereas \texttt{EpiC\_q\_kn} fixes them at $q_{EI}=0.50$ and $q_{IR}=0.41$, which are the posterior means obtained by \citet{whiteley2021inference}. We pre-tune $\pi_{0,E}$ and $\rho$ on a grid: $\pi_{0,E}$ is chosen from $\{0.9,1.9,3.8\}\cdot 10^{-7}$, which corresponds to roughly $0.5$, $1$, and $2$ exposed individuals on average, and $\rho$ from ten geometrically spaced values between $0.001$ and $0.1$. All other unknown parameters start at the default values specified in Section~\ref{sec:simulations}.

We run Adam with learning rate $\eta=0.01$ for $n_{\mathrm{grad}}=8{,}000$ gradient steps; all remaining tuning parameters are set to the defaults specified in Section~\ref{sec:optimisation}. Each threshold is the $95\%$-quantile of $\mathcal{T}_T$ under the null hypothesis, estimated using $100$ Monte Carlo simulations. More precisely, for each configuration, we fit the SEIR model without a change to the data and simulate $100$ datasets without a change from the fitted model over the same time horizon, $T=138$ days. Datasets with no exposed or infectious individuals at the end of day $30$, corresponding to 30 March, are discarded and redrawn. Each simulated dataset is then fitted in the same way as the real data, under the corresponding configuration, and the quantile is computed. This gives thresholds of $c_T=13.05$ for \texttt{EpiC\_all} and $c_T=12.15$ for \texttt{EpiC\_q\_kn}. The threshold varies mildly with the day used to determine whether a simulated epidemic is still active. When this cut-off day ranges from day $30$ to the end of the series, $T=138$, the thresholds lie between $11.4$ and $13.8$. As a further robustness check, we repeat the calibration on grids of null models with latent and infectious periods close to those of the fits
in Appendix~\ref{app:ebola_estimates}; this gives comparable thresholds
that are slightly smaller on average.

\begin{figure}[htp!]
    \centering
    \includegraphics[width=0.75\linewidth]{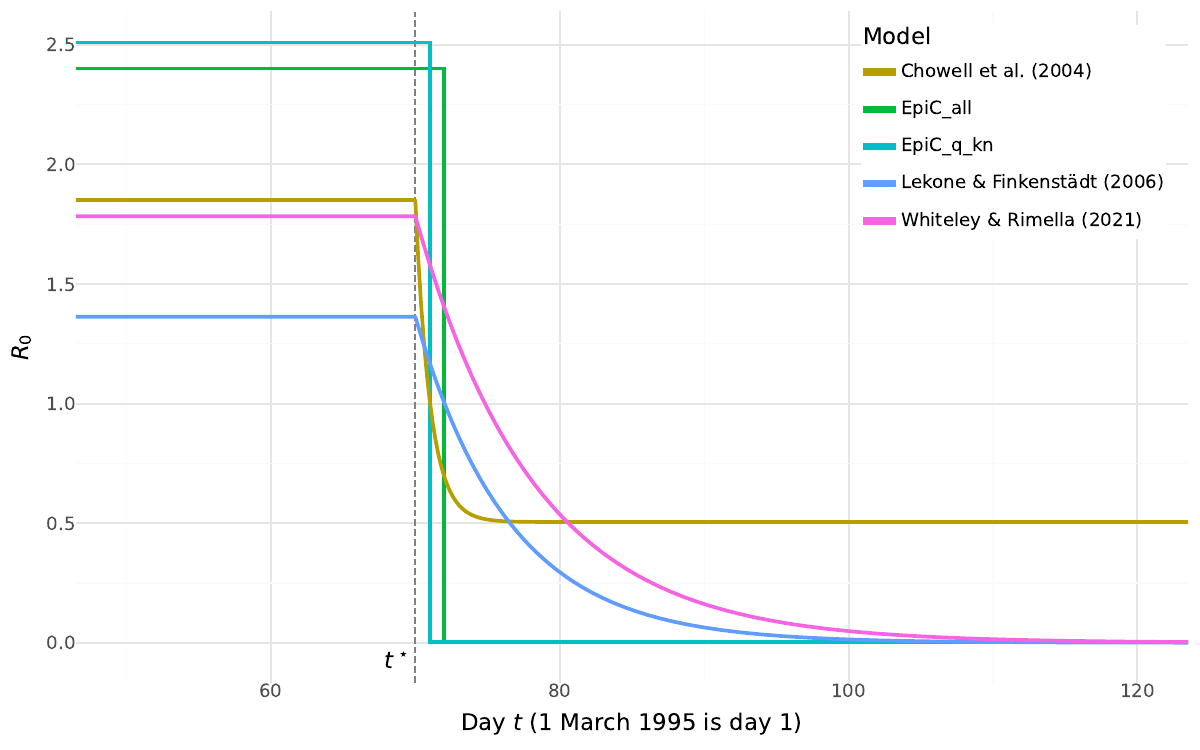}\par
    \caption{Estimated $R_0$ over time for the 1995 Ebola outbreak under different models. The two \texttt{EpiC} fits exhibit an abrupt decrease after $\hat{\tau}=70$ (\texttt{EpiC\_q\_kn}) and $\hat{\tau}=71$ (\texttt{EpiC\_all}), reaching values close to zero, whereas the competing models allow a smooth decay.}
    \label{fig:ebola-competitors}
\end{figure}

In Figure~\ref{fig:ebola-competitors}, we present the estimates of $R_0=\beta\slash\gamma$ obtained under the different models. \texttt{EpiC\_q\_kn} estimates the changepoint at $\hat{\tau}=70$, corresponding to 9 May, the day of the confirmation. The post-change parameter values therefore apply from 10 May. \texttt{EpiC\_all} estimates the changepoint at $\hat{\tau}=71$, corresponding to 10 May, one day later. For comparison, the transmission rates in \citet{lekone2006statistical} and \citet{whiteley2021inference} first decrease on 10 May, whereas that in \citet{chowell2004basic} decreases on 9 May; see Appendix~\ref{app:ebola_estimates}.

The maximum values of the two test statistics, $31.28$ and $38.26$, are both well above their respective thresholds, $12.15$ and $13.05$. Both statistics are relatively flat around their maxima: the statistic for \texttt{EpiC\_q\_kn} is $30.94$ at $\tau=69$ and $30.87$ at $\tau=71$, while that for \texttt{EpiC\_all} is $38.25$ at $\tau=70$. Thus, the data provide limited information for distinguishing between neighbouring days. The estimated reproduction number drops substantially, providing evidence of the effectiveness of the control measures. The estimates of $R_0$ before the changepoint tend to be higher than those obtained by the other models. This difference may reflect our assumption of an abrupt change, whereas the competing approaches use a parametric decay that allows transmission to remain elevated for longer. We do not claim that our estimates are more accurate; rather, the comparison highlights how modelling choices can influence parameter estimates. The fitted transmission rates and all parameter estimates are reported in Appendix~\ref{app:ebola_estimates}.

When the reporting probabilities are estimated from the data (\texttt{EpiC\_all}), the model infers much lower values than the plug-in values from \citet{whiteley2021inference}, together with an average of approximately $530$ initially exposed individuals instead of $8$. The pre-change estimates of $R_0$ are similar, at $2.40$ and $2.51$. The \texttt{EpiC\_all} estimates imply that the observed cases represent only a small fraction of total infections and that the underlying epidemic was therefore considerably larger. Serological studies offer some support for the possibility of unrecognised infections: seroprevalence surveys in the Democratic Republic of the Congo have detected Ebolavirus IgG in populations with no recorded outbreak history \citep{mulangu2018serologic}. This is consistent with some subclinical or unrecognised infections escaping case-based surveillance, and hence with lower reporting probabilities. However, this evidence is not decisive, and we do not attempt to establish which of the two configurations is more realistic from an epidemiological perspective. We leave this question for future research.

\subsection{The 2020 Lombardia COVID-19 outbreak}\label{sec:covid}

\begin{figure}
    \centering
    \includegraphics[width=\linewidth]{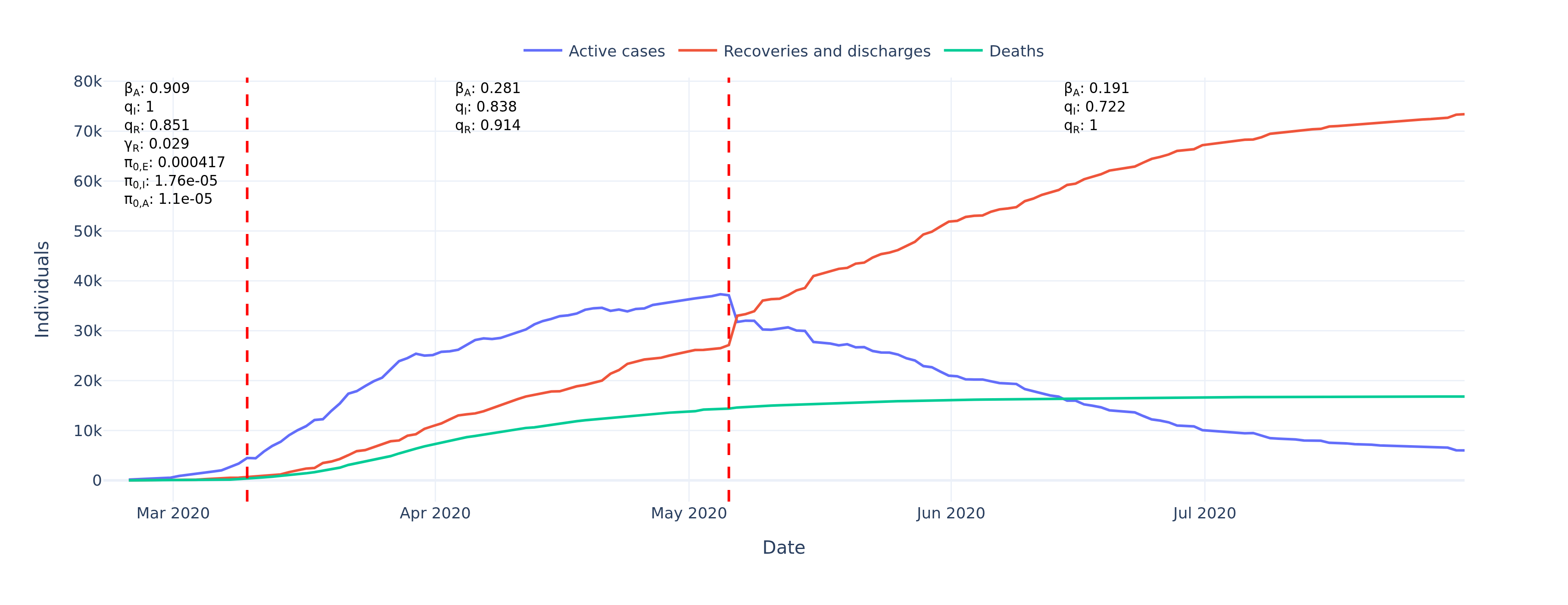}
    \caption{COVID-19 dynamics in Lombardia over $T = 159$ days, from 24 February to 31 July 2020: active cases (blue), cumulative recoveries and discharges (red), and cumulative deaths (green). The vertical dashed red lines mark the changepoints detected by \texttt{EpiC}, on 9 March and 5 May. Within each segment, we report estimates of the parameters that change; in the first segment, we also report estimates of the parameters that remain constant across segments.}
    \label{fig:covid}
\end{figure}

We now analyse the first wave of the COVID-19 outbreak in Lombardia, the Italian region that includes Milan. Lombardia was the epicentre of the first wave in Italy, and on 8 March 2020 it was closed off as part of one of the first large-scale containment measures in Europe \citep{DPCM2020}. We use the official epidemiological data \citep{coviddata2020} from 24 February 2020, the date of the earliest records, to 31 July 2020, around the beginning of the second wave in most European countries \citep{bbc2020,guardian2020}; hence $T=159$ days. The population size is $N=9{,}597{,}086$. We use three daily series: active cases, \texttt{totale\_positivi} (hospitalised and home-confined individuals who have tested positive); recoveries, \texttt{dimessi\_guariti}; and deaths, \texttt{deceduti}. These series are plotted in Figure~\ref{fig:covid}.

Many infections were not confirmed. A national serological survey estimated that approximately 754,000 people in Lombardia had SARS-CoV-2 antibodies, compared with about 96,000 laboratory-confirmed cases reported by 21 July 2020 \citep{istat2020siero}. This suggests that the number of infections substantially exceeded the number of confirmed cases.

\begin{figure}[ht!]
    \centering
    \begin{tikzpicture}[
      scale=0.8,
      transform shape,
      >=Stealth,
      comp/.style={
        draw,
        rectangle,
        minimum width=8mm,
        minimum height=8mm,
        align=center
      },
      label/.style={
        font=\small,
        inner sep=1.5pt,
        outer sep=2pt,
        fill=white
      }
    ]

    % Nodes
    \node[comp] (S) {$S$};
    \node[comp, right=30mm of S] (E) {$E$};
    \node[comp, right=30mm of E] (A) {$A$};
    \node[comp, right=37.5mm of A, yshift=14mm] (I) {$I$};
    \node[comp, right=37.5mm of A, yshift=-14mm] (H) {$H$};
    \node[comp, right=22.5mm of I] (R) {$R$};

    % Transitions
    \draw[->] (S) --
      node[label, above=3pt] {$1 - e^{-\phi_t}$} (E);

    \draw[->] (E) --
      node[label, above=3pt] {$1 - e^{-\rho}$} (A);

    \draw[->] (A) --
      node[label, pos=.5, above=4pt] {$1 - e^{-\delta}$} (I);

    \draw[->] (A) --
      node[label, pos=.5, below=10pt] {$e^{-\delta} \big(1 - e^{-\gamma_H}\big)$} (H);

    \draw[->] (I) --
      node[label, above=3pt] {$1 - e^{-\gamma_R}$} (R);

    \end{tikzpicture}

    \caption{The SEIRAH model: arrows are labelled with the probabilities of a transition from day $t$ to day $t + 1$, and $\phi_t = \beta_A \bar{\bx}_t^{(A)}$ is the force of infection. Only $I$ and $R$ are observed.}
    \label{fig:SEIRAH}
\end{figure}
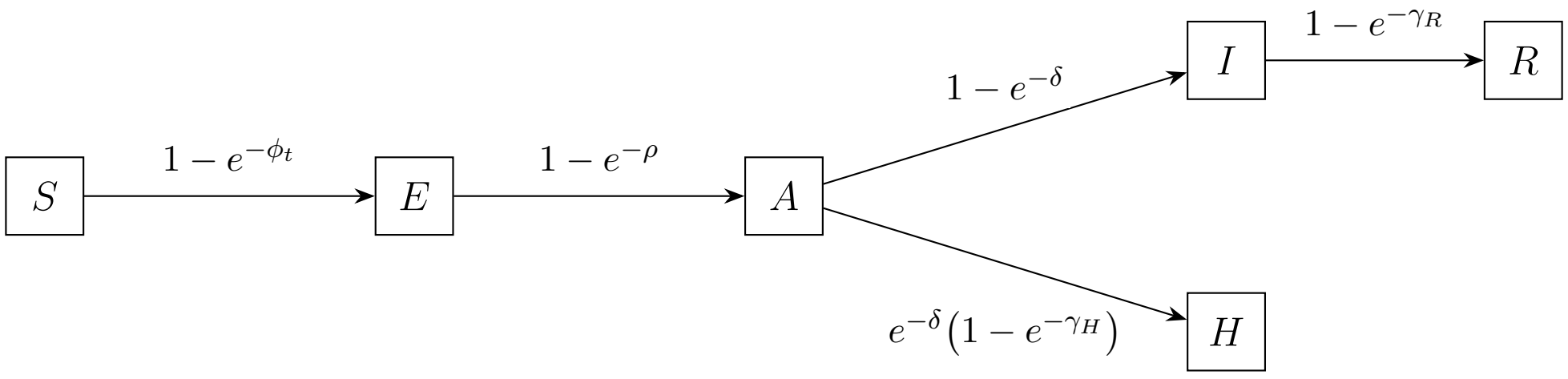

We therefore use the SEIRAH model; see Figure~\ref{fig:SEIRAH}. The compartments are $S$ for susceptible individuals, $E$ for exposed individuals, $A$ for infected individuals who are currently asymptomatic and therefore unconfirmed, $I$ for symptomatic infected individuals who are confirmed, $H$ for asymptomatic individuals who have recovered, and $R$ for symptomatic individuals who have recovered or died. In the model,
symptomatic individuals are assumed to be confirmed and to isolate, so that they do not transmit the virus. The force of infection is consequently driven by compartment $A$ only, i.e.~$\phi_t=\beta_A \bar{\bx}_t^{(A)}$, where $\bar{\bx}_t^{(A)} = \bx_t^{(A)} \slash N$.

Exposed individuals become infectious and enter $A$ with probability $1-e^{-\rho}$. Individuals in $A$ become symptomatic with probability $1-e^{-\delta}$ and, conditional on not becoming symptomatic, move to $H$ with probability $1-e^{-\gamma_H}$. Symptomatic individuals recover or die with probability $1-e^{-\gamma_R}$. We observe $I$ through the active-case series and $R$ through the sum of recoveries and deaths; the other four compartments are unreported.

Neither $A$ nor $H$ is observed, so the rates $\rho$, $\delta$, and $\gamma_H$ are difficult to identify from the data, and we fix them using values from the literature. Since the number of days spent in a compartment follows a geometric distribution, its mean is the reciprocal of the daily probability of leaving. The reciprocal of the rate provides a continuous-time approximation.

For $\rho$, we take a mean latent period of $3$ days, giving $\rho = -\log(1 - 1 \slash 3) = 0.405$. This is the value used by \citet{russo2020tracing} for Lombardia and is close to the $3.3$ days estimated by \citet{gatto2020spread}. We take a mean time in $A$ of $3.6$ days, so that the mean latent period plus the mean time in $A$ equals $6.6$ days, the mean serial interval estimated for Lombardia by \citet{cereda2021early}. The assumed mean time in $A$ gives $\delta + \gamma_H = -\log(1 - 1 \slash 3.6)$.

Finally, the serological survey of \citet{istat2020siero} shows that the ratio of the number of confirmed cases to the estimated number of people with antibodies is approximately $96{,}000 \slash 754{,}000 \approx 0.13$. Taking this ratio as a proxy for the probability that an individual entering $A$ is eventually confirmed, we obtain $0.13 = 3.6(1-e^{-\delta})$ and hence $\delta = 0.037$. Substituting this value into $\delta + \gamma_H = -\log(1 - 1 \slash 3.6)$ gives $\gamma_H = 0.289$.

At a changepoint, the transmission rate $\beta_A$ and the reporting probabilities $q_I$ and $q_R$ may change. The removal rate $\gamma_R$ and the initial probabilities $\pi_{0,E}$, $\pi_{0,A}$, and $\pi_{0,I}$ are estimated but remain constant across segments, and we set $\pi_{0,R} = \pi_{0,H} = 0$. We run \texttt{EpiC} with window size $W = 30$, learning rate $\eta = 0.05$, and $n_{\mathrm{grad}} = 4{,}000$ gradient steps. The initial probabilities are each pre-tuned over the grid $\{10^{-5}, 10^{-4}, 10^{-3}\}$, yielding $27$ candidate combinations. In these short runs, the other unknown parameters are initialised at their package default values, i.e.~$\beta_A = \gamma_R = e^{-1}$ and $q_I = q_R = 0.1$.

\begin{figure}
    \centering
    \includegraphics[width=0.7\linewidth]{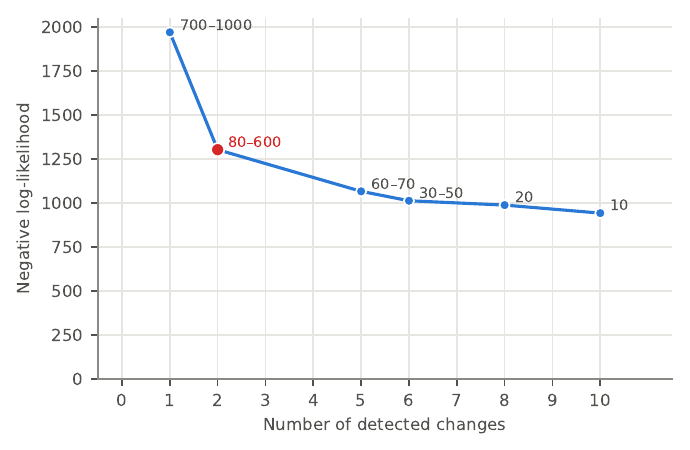}
    \caption{Choice of the threshold for the COVID-19 data. Negative approximate log-likelihood of the final \texttt{EpiC} fit against the number of detected changes, for $23$ thresholds $c_T$ between $10$ and $1{,}000$. Each point is labelled with the thresholds that yield it. All thresholds from $80$ to $600$ detect the same two changes (red), on 9 March and 5 May, and further changes offer little improvement in fit.}
    \label{fig:covid_elbow}
\end{figure}

Unlike for Ebola, we do not calibrate the threshold to a level $\alpha$, since we expect the SEIRAH model to be a crude approximation of the data. Instead, we choose the threshold using an elbow plot. We run \texttt{EpiC} with the settings above for $23$ thresholds $c_T$ between $10$ and $1{,}000$ and record the detected changes and the approximate log-likelihood of the final fit; see Figure~\ref{fig:covid_elbow}. The plot shows a plateau for thresholds from $80$ to $600$: all detect the same two changes, on 9 March and 5 May, and give nearly identical fits. Thresholds from $80$ to $300$ give the same fit, which we report below.

The \texttt{EpiC} estimates are reported in Figure~\ref{fig:covid}. We detect changepoints on 9 March and 5 May. Their statistics, $338.4$ and $604.9$, are far above the threshold. The first changepoint occurs one day after Lombardia was closed off and is associated with a drop in the transmission rate $\beta_A$ from $0.909$ to $0.281$. The estimated removal rate $\gamma_R = 0.029$ corresponds to a mean of approximately $35$ days from symptom onset to recovery or death, in line with the roughly $30$ days from a positive to the first negative swab reported by \citet{mancuso2020temporal}. The estimated initial probabilities correspond to about $4{,}000$ exposed, $105$ asymptomatic infected, and $169$ symptomatic infected individuals on 24 February. These numbers are also plausible as the virus had circulated in the region since about 20 January \citep{gatto2020spread,alteri2021genomic}.

While the first changepoint coincides closely with the lockdown, the second, on 5 May, is consistent with a change in reporting. On 6 May, recoveries rise by $5{,}881$ and deaths by $222$, while active cases fall from $37{,}092$ to $31{,}753$, a fall occurring almost entirely among cases in home isolation. Until late April, the recoveries also counted patients discharged from hospital while still positive. From 6 May, the region reported discharged and recovered patients separately, and the official series added the recoveries of previous days in bulk on 6 May
\citep{coviddata2020}.

\begin{figure}[htb!]
    \centering
    \includegraphics[width=0.5\linewidth]{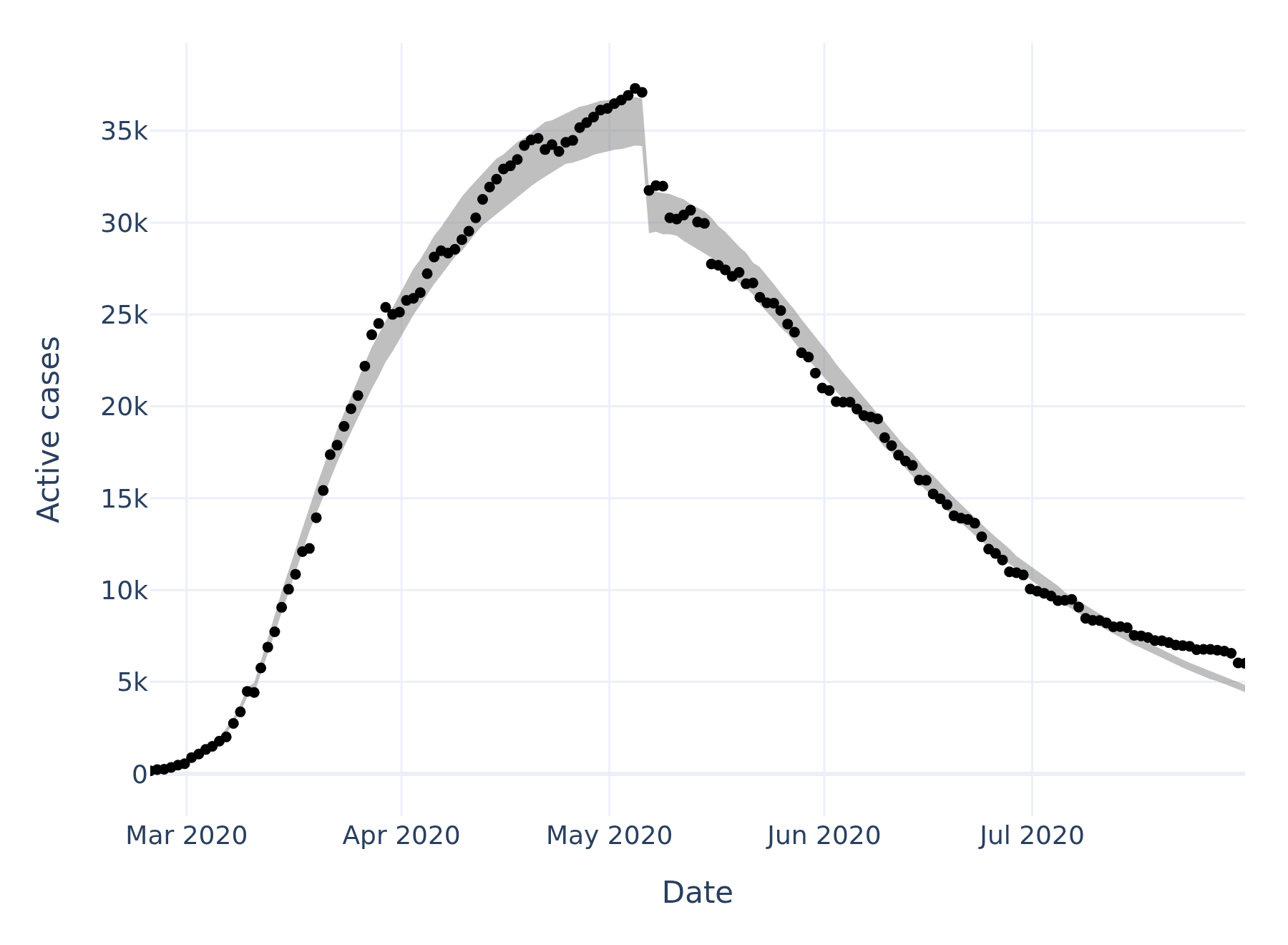}
    \caption{Observed active cases (black dots) against $50$ epidemics simulated with the parameters of the fitted segmented detection model. The grey band is formed by the pointwise $2.5\%$ and $97.5\%$ quantiles of the simulated counts. The band shows the variability of the epidemic at the estimated parameters only and does not include the uncertainty of the estimates. The fit follows the course of the epidemic and the drop on 6 May.}
    \label{fig:covid_pred}
\end{figure}

Figure~\ref{fig:covid_pred} compares the observed active cases with $50$ epidemics simulated with the parameters of the fitted model. The simulations reproduce the rise, the drop on 6 May, and the decline.

\section{Conclusion}\label{sec:discussion}

We introduced \texttt{EpiC}, a flexible methodology for detecting an unknown number of abrupt parameter changes using a goodness-of-fit criterion, and developed it in detail for stochastic compartmental models. For the underlying single-changepoint test, we showed that, under suitable assumptions and with $T$ fixed, changes of size $\Delta \gg N^{-1 \slash 2}$ can be detected consistently, while no test can consistently detect changes with $\Delta = \mathcal{O}(N^{-1 \slash 2})$, so that this detection rate is optimal. We verified the assumptions of our theory for an SIR model with up to four unknown parameters and discussed their applicability to other models. The numerical experiments and the applications to the 1995 Ebola outbreak in Kikwit and the 2020 COVID-19 outbreak in Lombardia demonstrate the detection performance and flexibility of \texttt{EpiC}. In both applications, it detected changes in the transmission rate consistent with the timing of interventions.

Our implementation currently covers the SIR, SEIR, and SEIRAH models. Both the methodology and the code are designed for general compartmental models, so further models can be added with little effort.

\newpage
\appendix
\begin{center}
{\large SUPPLEMENTARY MATERIAL}
\end{center}

\section{Code and digital resources} \label{app:digital_resources}
The official open-source project repository implementing \texttt{EpiC} can be found at: \url{https://github.com/gtromano/EpiC/}.
More precisely:
\begin{itemize}
    \item Code implementing a Python \texttt{EpiC} interface can be found on \url{https://github.com/gtromano/EpiC/tree/main/package}. The python is also available on pypi at \url{https://pypi.org/project/epic-changepoint/}
    \item Code implementing the simulations can be found on \url{https://github.com/gtromano/EpiC/tree/main/Simulations}
    \item Code covering the real-data study can be found on \url{https://github.com/gtromano/EpiC/tree/main/Real_Data}
    \item Self-contained interactive \texttt{html} visualisations can be found on \url{https://github.com/gtromano/EpiC/tree/main/Simulations/interactives}.
\end{itemize}

\section{Additional empirical results} \label{app:add_sim}

\begin{figure}
    \centering
    \includegraphics[width=\linewidth]{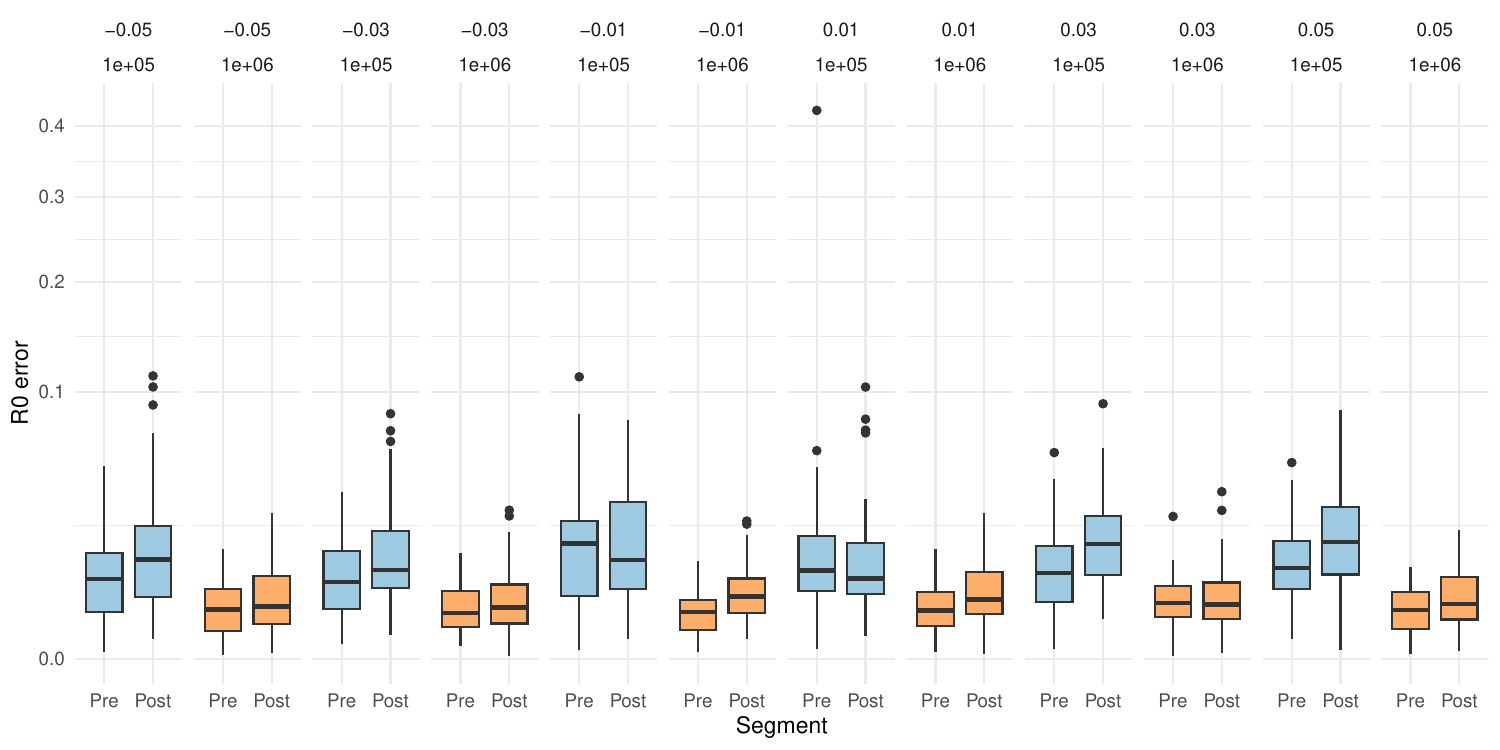}
    \caption{Absolute estimation error of $R_0$ on the segments before and after the change, restricted to the runs in which a change was detected, in the single changepoint scenarios of Figure~\ref{fig:one_change}. Columns range over the change magnitude $\Delta_{\beta} \in \{\pm 0.01, \pm 0.03, \pm 0.05\}$ (top) and the population size $N \in \{10^5, 10^6\}$ (bottom). Square root scale on the $y$-axis.}
    \label{fig:err-one-change}
\end{figure}

This appendix collects further empirical results supporting the simulation study of Section~\ref{sec:simulations}. Figure~\ref{fig:err-one-change} reports the absolute estimation error of $R_0$ on the segments before and after the change, for the single changepoint scenarios of Figure~\ref{fig:one_change} and restricted to the runs in which the change was detected. As under the null, the errors decrease with the population size.

\section{Incidence data}\label{sec:incidence}

The model of Section~\ref{sec:compartmental} describes prevalence data, the reported numbers of individuals in each compartment. Incidence data report instead the transitions between compartments from time $t-1$ to time $t$: the entry $(\mathbf{Y}_t^N)^{(i,j)}$ of the matrix $\mathbf{Y}_t^N \in \mathbb{N}_0^{M \times M}$ is the number of reported transitions from compartment $i$ to compartment $j$. The hidden dynamics remain \eqref{eq:prevalence_compartmental_model}, and the data are generated from the matrix of transition counts $\bZ_t$ defined there by the emission distribution
\begin{equation} \label{eq:incidence_emission}
    (\mathbf{Y}_t^N)^{(i,j)} \mid \bZ_t^{(i,j)} \sim \Bin\left(\bZ_t^{(i,j)}, \bq(\theta_t^\star)^{(i,j)}\right), \text{ for } i,j = 1,\dots,M,
\end{equation}
where $\bq$ now maps from $\Theta$ to $[0,1]^{M \times M}$ and $\bq(\theta)^{(i,j)}$ is the probability that a transition from compartment $i$ to compartment $j$ is reported.

Algorithm~\ref{alg:PAL_prevalence} summarises the PAL of Section~\ref{sec:PAL} for prevalence data, and Algorithm~\ref{alg:PAL_incidence} its counterpart for incidence data. Both approximate the multinomial distribution of $\bx_0$ by a Poisson distribution with the same mean, $N \bpi_0(\theta_0)$. For incidence data, the PAL propagates matrices of Poisson rates: $\bLambda_{t|t-1}^N(\theta_{\lfloor t \rfloor})$ and $\bLambda_{t}^N(\theta_{\lfloor t \rfloor})$, whose entry $(i,j)$ is the rate of the transitions from compartment $i$ to compartment $j$ before and after the data at time $t$ are taken into account, and $\bMu_t^N(\theta_{\lfloor t \rfloor})$, whose entry $(i,j)$ is the rate of the reported transitions.

\begin{algorithm}[htb!]
    \caption{PAL for prevalence data}
    \label{alg:PAL_prevalence}
    
    \KwData{$\by^N_{\lceil T \rceil}$}
    
    \KwIn{$N, \theta_{\lfloor T \rfloor}$, and the maps $\bpi_0(\cdot), \mathbf{K}_{\cdot}(\cdot), \bq(\cdot)$}

    Set $\blambda_0^N(\theta_{\lfloor 0 \rfloor}) \leftarrow N \bpi_0(\theta_{ 0 })$

    \For{$t=1,\dots,T$}{
        Set $\blambda_{t|t-1}^N (\theta_{\lfloor t \rfloor}) \leftarrow [\blambda_{t-1}^N (\theta_{\lfloor t-1 \rfloor})^\top \mathbf{K}_{\bar{\blambda}_{t-1}^N(\theta_{\lfloor t-1 \rfloor})}(\theta_{ t})]^\top$
    
        Set $\bmu_t^N(\theta_{\lfloor t \rfloor}) \leftarrow \bq(\theta_{ t}) \odot \blambda_{t|t-1}^N (\theta_{\lfloor t \rfloor})$ and $\blambda_{t}^N(\theta_{\lfloor t \rfloor}) \leftarrow \by_{t}^N + (\bone_M-\bq(\theta_{ t})) \odot \blambda_{t|t-1}^N(\theta_{\lfloor t \rfloor})$
        }

    \Return{$\sum_{t=1}^T \sum_{i=1}^M (\by_t^N)^{(i)} \log (\bmu_t^N(\theta_{\lfloor t \rfloor})^{(i)}) -\bmu_t^N(\theta_{\lfloor t \rfloor})^{(i)} - \log((\by_t^N)^{(i)}!)$}
\end{algorithm}

\begin{algorithm}[htb!]
    \caption{PAL for incidence data}
    \label{alg:PAL_incidence}

    \KwData{$\mathbf{Y}^N_{\lceil T \rceil}$}

    \KwIn{$N$, $\theta_{\lfloor T \rfloor}$, and the maps $\bpi_0(\cdot)$, $\bK_\cdot(\cdot)$, $\bq(\cdot)$}

    Set $\blambda_0^N(\theta_{\lfloor 0 \rfloor}) \leftarrow N \bpi_0(\theta_0)$

    \For{$t=1,\dots,T$}{
        Set $\bLambda_{t|t-1}^N(\theta_{\lfloor t \rfloor}) \leftarrow (\blambda_{t-1}^N(\theta_{\lfloor t-1 \rfloor}) \bone_M^\top) \odot \bK_{\bar{\blambda}_{t-1}^N(\theta_{\lfloor t-1 \rfloor})}(\theta_t)$

        Set $\bMu_t^N(\theta_{\lfloor t \rfloor}) \leftarrow \bq(\theta_t) \odot \bLambda_{t|t-1}^N(\theta_{\lfloor t \rfloor})$

        Set $\bLambda_{t}^N(\theta_{\lfloor t \rfloor}) \leftarrow \mathbf{Y}_{t}^N + (\bone_M \bone_M^\top - \bq(\theta_t)) \odot \bLambda_{t|t-1}^N(\theta_{\lfloor t \rfloor})$

        Set $\blambda_{t}^N(\theta_{\lfloor t \rfloor}) \leftarrow (\bone_M^\top \bLambda_{t}^N(\theta_{\lfloor t \rfloor}))^\top$
    }

    \Return{$\sum_{t=1}^T \sum_{i,j=1}^M (\mathbf{Y}_t^N)^{(i,j)} \log (\bMu_t^N(\theta_{\lfloor t \rfloor})^{(i,j)}) - \bMu_t^N(\theta_{\lfloor t \rfloor})^{(i,j)} - \log((\mathbf{Y}_t^N)^{(i,j)}!)$}
\end{algorithm}

\section{Fitted transmission rates in the Ebola application}\label{app:ebola_estimates}

This appendix gives the transmission rates $\beta(t)$ behind Figure~\ref{fig:ebola-competitors} together with all parameter estimates. Here, $\beta(\cdot)$ and $R_0(\cdot)$ are functions of time. Each curve in the figure is $R_0(t) = \beta(t) \slash \gamma$, evaluated at the estimates in Table~\ref{tab:ebola-estimates}. For the competitors, $t$ counts days with 1 March 1995 as day $1$, so that 9 May 1995 is $t_{\mathrm{int}} = 70$. On 9 May the diagnosis of Ebola virus was confirmed, and all published fits of these data let the transmission rate fall from this date, among them \citet{lekone2006statistical} and \citet{chowell2004basic}. The control measures themselves were introduced over the following days; \citet{khanebola1995} date the upgraded infection control practices in the hospitals to 12 May. The daily record of onsets and deaths starts on 6 January 1995, the day of the first recorded onset, so that 9 May is its day $124$; the analysed series starts on its day $55$, 1 March, which gives $t_{\mathrm{int}} = 124 - 55 + 1 = 70$. \citet{lekone2006statistical} count time from the start of the epidemic instead, in which the intervention is on day $130$ of their time axis; we shift their function to the common time axis.

\citet{lekone2006statistical} and \citet{whiteley2021inference} fit the discrete-time SEIR model, in which the transmission rate decays exponentially after the intervention,
\begin{equation}\label{eq:ebola-beta-lekone}
\beta(t) = \begin{cases} \beta_{\mathrm{pre}}, & t < t_{\mathrm{int}},\\ \beta_{\mathrm{pre}} e^{-\kappa (t - t_{\mathrm{int}})}, & t \geq t_{\mathrm{int}}, \end{cases}
\end{equation}
where \citet{lekone2006statistical} write $q$ for the decay rate $\kappa$. \citet{chowell2004basic} fit a deterministic SEIR model by least squares, in which the transmission rate decays from $\beta_{\mathrm{pre}}$ to a lower level $\beta_{\mathrm{post}}$,
\begin{equation}\label{eq:ebola-beta-chowell}
\beta(t) = \begin{cases} \beta_{\mathrm{pre}}, & t < t_{\mathrm{int}},\\ \beta_{\mathrm{post}} + (\beta_{\mathrm{pre}} - \beta_{\mathrm{post}}) e^{-\kappa (t - t_{\mathrm{int}})}, & t \geq t_{\mathrm{int}}. \end{cases}
\end{equation}
They report the time $t_h = \log(2) \slash \kappa = 0.71$ days in which $\beta(t)$ falls halfway to $\beta_{\mathrm{post}}$, i.e.~$\kappa = 0.98$. In the discrete-time model \eqref{eq:ebola-beta-lekone} the rate $\beta(t_{\mathrm{int}})$ still equals the pre-intervention rate, so that the first reduced rate of \citet{lekone2006statistical} and \citet{whiteley2021inference} applies on day $t_{\mathrm{int}} + 1 = 71$, 10 May. The model of \citet{chowell2004basic}, in contrast, is in continuous time: $\beta(t)$ starts to decay at $t_{\mathrm{int}}$ and has fallen more than halfway to $\beta_{\mathrm{post}}$ by the end of that day, so that their rate is already lower on 9 May. Both \texttt{EpiC} configurations fit a single abrupt change in $\beta$,
\begin{equation}\label{eq:ebola-beta-epic}
\beta(t) = \begin{cases} \beta_{\mathrm{pre}}, & t \leq \hat{\tau},\\ \beta_{\mathrm{post}}, & t > \hat{\tau}, \end{cases}
\end{equation}
with $\hat{\tau} = 71$ for \texttt{EpiC\_all} and $\hat{\tau} = 70$ for \texttt{EpiC\_q\_kn}, see Section~\ref{sec:ebola}, so that the first reduced rate applies on day $\hat{\tau} + 1$, 11 May for \texttt{EpiC\_all} and 10 May for \texttt{EpiC\_q\_kn}, the same day as for \citet{lekone2006statistical} and \citet{whiteley2021inference}, while $\rho$, $\gamma$, $\pi_{0, E}$ and, in \texttt{EpiC\_all}, $q_{EI}$ and $q_{IR}$ are constant over time.

\begin{table}[ht!]
\centering
\resizebox{\textwidth}{!}{%
\begin{tabular}{lccccccccc}
\toprule
Fit & $\beta_{\mathrm{pre}}$ & change & $1 \slash \rho$ & $1 \slash \gamma$ & $q_{EI}$ & $q_{IR}$ & $\pi_{0, E}$ & reported $R_0$ & $\beta_{\mathrm{pre}} \slash \gamma$ \\
\midrule
\citet{lekone2006statistical} & $0.209$ & $\kappa = 0.153$ & $10.11$ & $6.523$ & -- & -- & $1 \slash N$ & $1.359$ & $1.36$ \\
\citet{whiteley2021inference} & $0.26$ & $\kappa = 0.12$ & $6.07$ & $6.86$ & $0.50$ & $0.41$ & $1 \slash N$ & $1.64$ & $1.78$ \\
\citet{chowell2004basic} & $0.33$ & $\beta_{\mathrm{post}} = 0.09$, $\kappa = 0.98$ & $5.30$ & $5.61$ & -- & -- & -- & $1.83$ & $1.85$ \\
\texttt{EpiC\_all} & $0.400$ & $\beta_{\mathrm{post}} = 0.00083$ & $12.83$ & $6.01$ & $0.0053$ & $0.0043$ & $9.9 \cdot 10^{-5}$ & $2.40$ & $2.40$ \\
\texttt{EpiC\_q\_kn} & $0.362$ & $\beta_{\mathrm{post}} = 0.00037$ & $13.28$ & $6.93$ & $0.5^{\dagger}$ & $0.41^{\dagger}$ & $1.5 \cdot 10^{-6}$ & $2.51$ & $2.51$ \\
\bottomrule
\end{tabular}}
\caption{Parameter estimates for the 1995 Ebola outbreak, with the transmission rate $\beta(t)$ as in \eqref{eq:ebola-beta-lekone} to \eqref{eq:ebola-beta-epic}.}
\label{tab:ebola-estimates}
\end{table}

After the change, the \texttt{EpiC} estimates give $R_0 = 0.0050$ for \texttt{EpiC\_all} and $R_0 = 0.0026$ for \texttt{EpiC\_q\_kn}. The estimates of \texttt{EpiC\_all} correspond to about $530$ initially exposed individuals and to reporting probabilities below $1\%$; those of \texttt{EpiC\_q\_kn} to about $8$ initially exposed individuals.

\section{Proofs}\label{sec:proofs}

\subsection{Additional notations and identities}

In addition to the notation of Sections~\ref{sec:notation} and~\ref{sec:notationTheory}, we use the infinity norms of a vector $\bx \in \mathbb{R}^m$ and of a matrix $\mathbf{Z} \in \mathbb{R}^{m \times n}$,
\begin{equation}\label{eq:infinityNorms}
\norm{\bx}_\infty \coloneqq \max_{i \in \lceil m \rceil} \abs{\bx^{(i)}},
\qquad
\norm{\mathbf{Z}}_\infty \coloneqq \max_{i \in \lceil m \rceil} \sum_{j \in \lceil n \rceil} \abs{\mathbf{Z}^{(i,j)}},
\end{equation}
the $\ell^1$ norm for a vector $\bx \in \mathbb{R}^m$:
\begin{equation}\label{eq:L1Norms}
\norm{\bx}_1\coloneqq \sum_{i \in \lceil m \rceil} \abs{\bx^{(i)}},
\end{equation}
and the $L^4$ norm of a real-valued random variable $X$,
\begin{equation}
\normiii{X}_4 \coloneqq \big( \mathbb{E}\big[ X^4 \big] \big)^{1 \slash 4}.
\end{equation}
We write $\ind\{\cdot\}$ for the indicator of an event or a condition, equal to one if it holds and to zero otherwise, and $\norm{\mathbf{Z}}_{\mathrm{op}} \coloneqq \max_{\bx \in \mathbb{R}^n,\, \norm{\bx}_2 = 1} \norm{\mathbf{Z} \bx}_2$ for the operator norm of $\mathbf{Z} \in \mathbb{R}^{m \times n}$ induced by $\norm{\cdot}_2$.

Throughout, $\theta^\star_{\lfloor T \rfloor} \in \Theta_T$ denotes the data-generating parameter. Expectations $\mathbb{E}$, also inside $\normiii{\cdot}_4$, are taken under $\mathbb{P}^{\theta^\star_{\lfloor T \rfloor}}$. We abbreviate the errors that the proof of Theorem~\ref{theorem:main} tracks, namely those of the filter, of its prediction, of its predicted emissions, and of the data itself, by
\begin{equation}\label{eq:localErrors}
\begin{split}
& \mathbf{r}_t\big(\theta_{\lfloor t \rfloor}\big) \coloneqq \big(\blambda^N_t(\theta_{\lfloor t \rfloor}) \oslash N\big) - \blambda^\infty_t(\theta_{\lfloor t \rfloor}),\\
& \mathbf{r}_{t|t-1}\big(\theta_{\lfloor t \rfloor}\big) \coloneqq \big(\blambda^N_{t|t-1}(\theta_{\lfloor t \rfloor}) \oslash N\big) - \blambda^\infty_{t|t-1}(\theta_{\lfloor t \rfloor}),\\
& \mathbf{r}^{\bmu}_t\big(\theta_{\lfloor t \rfloor}\big) \coloneqq \big(\bmu^N_t(\theta_{\lfloor t \rfloor}) \oslash N\big) - \bmu^\infty_t(\theta_{\lfloor t \rfloor}),\\
& \boldsymbol{\varepsilon}_t \coloneqq \big(\by^N_t \oslash N\big) - \bnu_t\big(\theta^\star_{\lfloor t \rfloor}\big),\\
&\varepsilon_{\mathrm{tot}} \coloneqq \sum_{t = 1}^{T} \norm{\boldsymbol{\varepsilon}_t}_\infty .
\end{split}
\end{equation}
On $\Theta_T$ we use, for $t \in \lfloor T \rfloor$, the pseudometric
\begin{equation}\label{eq:rhoMetric}
\operatorname{dist}_t\big(\theta_{\lfloor t \rfloor}, \theta'_{\lfloor t \rfloor}\big) \coloneqq \norm{\theta_0 - \theta'_0}_2 + \sum_{s \in \lceil t \rceil} \norm{\theta_s - \theta'_s}_2 ,
\end{equation}
which depends on $\theta_{\lfloor T \rfloor}$ only through $\theta_{\lfloor t \rfloor}$ and is a metric in it, and for a random function $\bg$ on $\Theta_T$ with values in $\mathbb{R}^M$ we write
\begin{equation}\label{eq:supLipNotation}
\norm{\bg}_{\sup} \coloneqq \sup_{\theta_{\lfloor T \rfloor} \in \Theta_T} \norm{\bg(\theta_{\lfloor T \rfloor})}_\infty.
\end{equation}
This supremum is measurable, all the functions involved being continuous in $\theta_{\lfloor T \rfloor}$ and $\Theta_T$ being separable.

\begin{lemma}\label{lemma:identity_infinity_pal}
We have $\blambda^\infty_{0}(\theta_{\lfloor 0 \rfloor}^\star)=\balpha_0(\theta^\star_{\lfloor 0 \rfloor})$ and, for any $t \in \lceil T \rceil$,
    \begin{equation}\label{eq:PALtrueParameter}
    \blambda^\infty_{t}(\theta_{\lfloor t \rfloor}^\star)=\blambda^\infty_{t|t-1}(\theta_{\lfloor t \rfloor}^\star)=\balpha_t(\theta^\star_{\lfloor t \rfloor}) \text{ and } \bmu^\infty_{t}(\theta_{\lfloor t \rfloor}^\star)=\bnu_t(\theta_{\lfloor t \rfloor}^\star).
    \end{equation}
\end{lemma}
\begin{proof}
We show $\blambda^\infty_{t}(\theta_{\lfloor t \rfloor}^\star)=\balpha_t(\theta^\star_{\lfloor t \rfloor})$ for every $t \in \lfloor T \rfloor$ by induction. The remaining two identities in \eqref{eq:PALtrueParameter} are obtained along the way. Observe that $\blambda^\infty_0(\theta_{\lfloor 0 \rfloor}^\star) = \bpi_0 (\theta_0^\star)$ by \eqref{rec:filter_asym}. Hence $\blambda^\infty_0(\theta_{\lfloor 0 \rfloor}^\star) = \balpha_0(\theta^\star_{\lfloor 0 \rfloor})$ by \eqref{rec:DGP_asym}, which shows that the statement holds for $t=0$. Assuming $\blambda^\infty_{t-1}(\theta_{\lfloor t-1 \rfloor}^\star) = \balpha_{t-1}(\theta^\star_{\lfloor t-1 \rfloor})$ for some $t \in \lceil T \rceil$, we first note that $\bone_M^\top \balpha_{t-1}(\theta^\star_{\lfloor t-1 \rfloor}) = 1$, since $\bpi_0(\theta^\star_0) \in \mathbb{S}^M$ and $\mathbf{K}_{\bar{\bx}}(\theta)$ is a stochastic matrix. Hence the normalisation in $\bar{\blambda}^\infty_{t-1}(\theta_{\lfloor t-1 \rfloor}^\star)$ in \eqref{rec:filter_asym} is well defined and has no effect, $\bar{\blambda}^\infty_{t-1}(\theta_{\lfloor t-1 \rfloor}^\star) = \blambda^\infty_{t-1}(\theta_{\lfloor t-1 \rfloor}^\star) = \balpha_{t-1}(\theta^\star_{\lfloor t-1 \rfloor})$, so $\mathbf{K}_{\bar{\blambda}^\infty_{t-1}(\theta_{\lfloor t-1 \rfloor}^\star)}(\theta_t^\star) = \mathbf{K}_{\balpha_{t-1}(\theta_{\lfloor t-1 \rfloor}^\star)}(\theta_t^\star)$, hence $\blambda^\infty_{t|t-1}(\theta_{\lfloor t \rfloor}^\star)=\balpha_t(\theta_{\lfloor t \rfloor}^\star)$ and $\bmu^\infty_{t}(\theta_{\lfloor t \rfloor}^\star)=\bnu_t(\theta_{\lfloor t \rfloor}^\star)$. As $\bnu_t(\theta_{\lfloor t \rfloor}^\star) = \bq(\theta_t^\star) \odot \blambda^\infty_{t|t-1}(\theta_{\lfloor t \rfloor}^\star)$ we can conclude $\blambda^\infty_{t}(\theta_{\lfloor t \rfloor}^\star)=\balpha_t(\theta^\star_{\lfloor t \rfloor})$ which completes the induction.
\end{proof}

\subsection{Well-definedness of the log-PAL}\label{sec:wellDefined}
To ensure that the log-PAL is well-defined we need to prove that for any $t \in \lceil T \rceil$ and $\theta_{\lfloor T \rfloor} \in \Theta_T$ if there exists $i\in\lceil M \rceil$ such that $\bmu_t^N(\theta_{\lfloor t \rfloor})^{(i)}= 0$ then $(\by_t^N)^{(i)} = 0$ almost surely in $\mathbb{P}$. This allows us to run the PAL under the convention $0\log(0)=0$. 

Throughout this subsection, $\mathbb{P}$ abbreviates $\mathbb{P}^{\theta^\star_{\lfloor T \rfloor}}$, the law under the data-generating parameter, and, for $t \in \lfloor T \rfloor$, we write $\mathbb{P}\big( \, \cdot \mid \by^N_{\lceil t \rceil}\big)$ for the conditional law given the observations up to time $t$, which is $\mathbb{P}$ itself for $t = 0$, as $\lceil 0 \rceil = \emptyset$. As the observations are discrete and we condition on a realisation of positive probability, $\mathbb{P}\big( \, \cdot \mid \by^N_{\lceil t \rceil}\big) \ll \mathbb{P}\big( \, \cdot \mid \by^N_{\lceil s \rceil}\big) \ll \mathbb{P}$ for $s \leq t$, so that every $\mathbb{P}$-null event is null under each of these conditional laws; we use this repeatedly without further mention. We also record that every vector produced by the recursion of Section~\ref{sec:PAL} and by \eqref{rec:filter_asym} is non-negative, since $\bpi_0(\theta_0)$, $\by^N_t$, $\bnu_t(\theta^\star_{\lfloor t \rfloor})$, $\bq(\theta_t)$, $\bone_M - \bq(\theta_t)$, and $\mathbf{K}_{\bar{\bx}}(\theta_t)$ are, so that a vanishing sum of such terms forces every summand to vanish.

Note that both the recursion of Section~\ref{sec:PAL} and \eqref{rec:filter_asym} evaluate $\mathbf{K}$ at the normalised vectors $\bar{\blambda}^N_{t-1}(\theta_{\lfloor t-1 \rfloor})$ and $\bar{\blambda}^\infty_{t-1}(\theta_{\lfloor t-1 \rfloor})$, which require $\bone_M^\top \blambda^N_{t-1}(\theta_{\lfloor t-1 \rfloor}) > 0$ and $\bone_M^\top \blambda^\infty_{t-1}(\theta_{\lfloor t-1 \rfloor}) > 0$. This is shown by Corollary~\ref{corol:PAL_positivity}, which is deduced from the results below. This is not circular, but the results of this subsection should be read as a single induction over $t$: Corollary~\ref{corol:PAL_positivity} at time $t-1$, which holds trivially at $t=0$ because $\bone_M^\top \blambda^N_0(\theta_{\lfloor 0 \rfloor}) = N$ and $\bone_M^\top \blambda^\infty_0(\theta_{\lfloor 0 \rfloor}) = 1$, makes the recursion at time $t$ well defined, and hence Lemmas~\ref{lemma:PAL_well_defLambdatbartm1Tox} and~\ref{lemma:PAL_well_defLambdaTox} and Propositions~\ref{prop:PAL_well_def} and~\ref{prop:infPAL_well_def} available at time $t$, from which Corollary~\ref{corol:PAL_positivity} at time $t$ follows.

We begin with some useful lemmas.

\begin{lemma} \label{lemma:PAL_well_defLambdatbartm1Tox}
Assume that given $\by^N_{\lceil t-1 \rceil}$ if there exists $i\in\lceil M \rceil$ such that $\blambda_{t-1}^N(\theta_{\lfloor t-1 \rfloor})^{(i)}=0$ then $\bx_{t-1}^{(i)}= 0$ almost surely in $\mathbb{P}(\,\cdot \mid \by^N_{\lceil t-1 \rceil})$, and that Assumption~\ref{ass:support} holds. Then, given $\by^N_{\lceil t-1 \rceil}$ if there exists $i\in\lceil M \rceil$ such that $\blambda_{t|t-1}^N(\theta_{\lfloor t \rfloor})^{(i)}=0$ then $\bx_t^{(i)} = 0$ almost surely in $\mathbb{P}(\,\cdot \mid \by^N_{\lceil t-1 \rceil})$.
\end{lemma}
\begin{proof}
    Suppose that there exists $i\in\lceil M \rceil$ such that $\blambda_{t|t-1}^N(\theta_{\lfloor t \rfloor})^{(i)}=0$. Then,
    \begin{equation}
        0 = \blambda^N_{t|t-1}(\theta_{\lfloor t \rfloor})^{(i)} = \sum_{j =1}^M \blambda^N_{t-1}(\theta_{\lfloor t - 1 \rfloor})^{(j)} \mathbf{K}_{\bar{\blambda}^N_{t-1}(\theta_{\lfloor t - 1 \rfloor})}(\theta_t)^{(j,i)}.
    \end{equation}
    As all the quantities in the sum are non-negative, we have that for all $j\in\lceil M \rceil$: 
    \begin{equation}
        \blambda^N_{t-1}(\theta_{\lfloor t - 1 \rfloor})^{(j)} \mathbf{K}_{\bar{\blambda}^N_{t-1}(\theta_{\lfloor t - 1 \rfloor})}(\theta_t)^{(j,i)}=0,
    \end{equation}
    Hence, for any $j\in\lceil M \rceil$ one of the following two cases must be true:
    \begin{itemize}
        \item $\blambda^N_{t-1}(\theta_{\lfloor t - 1 \rfloor})^{(j)}=0$, which implies $\bx_{t-1}^{(j)}=0$ almost surely in $\mathbb{P}(\,\cdot \mid \by^N_{\lceil t-1 \rceil})$ by assumption for $t - 1$. As the rows of $\bZ_t$ are multinomial distributed with population parameter $\bx_{t-1}^{(j)}$, we can conclude that $\bx_{t-1}^{(j)}=0$ almost surely in $\mathbb{P}(\,\cdot \mid \by^N_{\lceil t-1 \rceil})$ implies also $\bZ_t^{(j,i)}=0$ almost surely in $\mathbb{P}(\,\cdot \mid \by^N_{\lceil t-1 \rceil})$.        
        \item $\mathbf{K}_{\bar{\blambda}^N_{t-1}(\theta_{\lfloor t - 1 \rfloor})}(\theta_t)^{(j,i)}=0$, which implies $\mathbf{K}_{\bar{\bx}}(\theta)^{(j,i)}=0$ for any $\bar{\bx} \in \mathbb{S}^M$ and any $\theta \in \Theta$ because of Assumption~\ref{ass:support}. As $\mathbf{K}_{\bar{\bx}}(\theta)^{(j,i)}=0$ for any $\bar{\bx} \in \mathbb{S}^M$ and any $\theta \in \Theta$, this holds also for the realised population proportions $\bar{\bx}_{t-1}$ and for $\theta=\theta_t^\star$. This implies $\bZ_t^{(j,i)}=0$ almost surely in $\mathbb{P}$ and hence also almost surely in $\mathbb{P}(\,\cdot \mid \by^N_{\lceil t-1 \rceil})$.
\end{itemize}

We have shown that $\bZ_t^{(j,i)}=0$ almost surely in $\mathbb{P}(\,\cdot \mid \by^N_{\lceil t-1 \rceil})$ for all $j\in\lceil M \rceil$. We conclude $\bx_t^{(i)} = \bone_M^\top \bZ_t^{(\cdot,i)}=0$ almost surely in $\mathbb{P}(\,\cdot \mid \by^N_{\lceil t-1 \rceil})$.
\end{proof}

\begin{lemma}\label{lemma:PAL_well_defLambdaTox}
Suppose that Assumption~\ref{ass:support} holds. Given $\by^N_{\lceil t \rceil}$ if there exists $i\in\lceil M \rceil$ such that $\blambda_{t}^N(\theta_{\lfloor t \rfloor})^{(i)}=0$ then $\bx_t^{(i)}= 0$ almost surely in $\mathbb{P}(\,\cdot \mid \by^N_{\lceil t \rceil})$.
\end{lemma}

\begin{proof}
We prove the statement by induction. Looking at $t=0$, if $\blambda_0^{N}(\theta_{\lfloor 0 \rfloor})^{(i)}=N \bpi_0 (\theta_0)^{(i)}=0$, then $\bpi_0 (\theta_0)^{(i)}=0$. Hence $\bpi_0(\theta^\star_0)^{(i)}=0$ because of Assumption~\ref{ass:support}, and so $\bx_0^{(i)}=0$ almost surely in $\mathbb{P}$, as $\bx_0$ is sampled from a Multinomial with probability parameter $\bpi_0 (\theta_0^\star)$. Suppose the statement holds for $t - 1$: given $\by^N_{\lceil t-1 \rceil}$ if there exists $i\in\lceil M \rceil$ such that $\blambda_{t-1}^{N}(\theta_{\lfloor t-1 \rfloor})^{(i)}=0$ then $\bx_{t-1}^{(i)}=0$ almost surely in $\mathbb{P}(\,\cdot \mid \by^N_{\lceil t-1 \rceil})$ (this is also part of the assumption in Lemma \ref{lemma:PAL_well_defLambdatbartm1Tox}). Suppose now that given $\by^N_{\lceil t \rceil}$ we have an $i \in \lceil M \rceil$ such that:
    \begin{equation}
        0 = \blambda_{t}^N(\theta_{\lfloor t \rfloor})^{(i)} = (\by_t^N)^{(i)} + \big(\bone_M - \bq(\theta_t)\big)^{(i)}\blambda_{t|t-1}^N(\theta_{\lfloor t \rfloor})^{(i)}.
    \end{equation}
    As both $(\by_t^N)^{(i)}$ and $\big(\bone_M - \bq(\theta_t)\big)^{(i)}\blambda_{t|t-1}^N(\theta_{\lfloor t \rfloor})^{(i)}$ are non-negative quantities we can conclude that:
    \begin{equation}
        (\by_t^N)^{(i)}=0 \text{ and } \big(\bone_M - \bq(\theta_t)\big)^{(i)}\blambda_{t|t-1}^N(\theta_{\lfloor t \rfloor})^{(i)}=0.
    \end{equation}
    Hence we must have either:
    \begin{itemize}
        \item $(\by_t^N)^{(i)}=0$ and $\bq(\theta_t)^{(i)}=1$, which implies $\bq(\theta_t^\star)^{(i)}=1$ because of Assumption \ref{ass:support}. Hence $(\by_t^N)^{(i)}=\bx_t^{(i)}$ almost surely in $\mathbb{P}$, as $(\by_t^N)^{(i)}$ is drawn from a Binomial with population parameter $\bx_t^{(i)}$ and probability parameter $\bq(\theta_t^\star)^{(i)}=1$. Since we are conditioning on $\by_t^N$ and $(\by_t^N)^{(i)}=0$, this gives $\bx_t^{(i)}=0$ almost surely in $\mathbb{P}(\,\cdot \mid \by^N_{\lceil t \rceil})$; or,
        \item $(\by_t^N)^{(i)}=0$ and $\blambda_{t|t-1}^N(\theta_{\lfloor t \rfloor})^{(i)}= 0$. Then, Lemma~\ref{lemma:PAL_well_defLambdatbartm1Tox} yields $\bx_t^{(i)}=0$ almost surely in $\mathbb{P}(\,\cdot \mid \by^N_{\lceil t-1 \rceil})$. Moreover, we have that
       \begin{equation*}
           \begin{split}
           \mathbb{P}\big( \bx_t^{(i)}\neq 0 \mid \by^N_{\lceil t \rceil} \big)
           &= \frac{\mathbb{P}\big( \bx_t^{(i)}\neq 0,\ \by_t^N \mid \by^N_{\lceil t-1 \rceil} \big)}{\mathbb{P}\big( \by_t^N \mid \by^N_{\lceil t-1 \rceil} \big)}\\
           &\leq \frac{\mathbb{P}\big( \bx_t^{(i)}\neq 0 \mid \by^N_{\lceil t-1 \rceil} \big)}{\mathbb{P}\big( \by_t^N \mid \by^N_{\lceil t-1 \rceil} \big)} = 0.
           \end{split}
       \end{equation*}
    \end{itemize}
    In both cases $\bx_t^{(i)} = 0$ almost surely in $\mathbb{P}(\,\cdot \mid \by^N_{\lceil t \rceil})$, which completes the induction.
\end{proof}

\begin{proposition}\label{prop:PAL_well_def}
Under Assumption~\ref{ass:support}, for any $t \in \lceil T \rceil$ it holds almost surely in $\mathbb{P}$ that, for every $\theta_{\lfloor T \rfloor} \in \Theta_T$ and every $i\in\lceil M \rceil$, $\bmu_{t}^N(\theta_{\lfloor t \rfloor})^{(i)}=0$ implies $(\by_t^N)^{(i)}=0$, and $\blambda_{t}^N(\theta_{\lfloor t \rfloor})^{(i)}=0$ implies $\bx_t^{(i)}=0$.
\end{proposition}
\begin{proof}  
    Fix $t \in \lceil T \rceil$. Suppose that given $\by^N_{\lceil t-1 \rceil}$ there exists $i\in\lceil M \rceil$ such that $\bmu_{t}^N(\theta_{\lfloor t \rfloor})^{(i)}=0$. As $\bmu^N_t(\theta_{\lfloor t \rfloor}) = \bq(\theta_t) \odot \blambda^N_{t|t-1}(\theta_{\lfloor t \rfloor})$, we have that either:
    \begin{itemize}
        \item $\bq(\theta_t)^{(i)}=0$, which implies $\bq(\theta_t^\star)^{(i)}=0$ because of Assumption \ref{ass:support} and so $(\by_t^N)^{(i)}= 0$ almost surely in $\mathbb{P}$ (and so also in $\mathbb{P}(\,\cdot \mid \by^N_{\lceil t-1 \rceil})$); or,
        \item $\blambda_{t|t-1}^N(\theta_{\lfloor t \rfloor})^{(i)}=0$ which implies $\bx_t^{(i)}= 0$ almost surely in $\mathbb{P}(\,\cdot \mid \by^N_{\lceil t-1 \rceil})$, because of Lemmas~\ref{lemma:PAL_well_defLambdatbartm1Tox} and~\ref{lemma:PAL_well_defLambdaTox}, the latter providing at time $t-1$ the assumption of the former, and so also $(\by_t^N)^{(i)}= 0$ almost surely in $\mathbb{P}(\,\cdot \mid \by^N_{\lceil t-1 \rceil})$, by \eqref{eq:prevalence_emission}.
    \end{itemize}
    
    In either case the exceptional event $\big\{(\by_t^N)^{(i)} \neq 0\big\}$ does not depend on $\theta_{\lfloor t \rfloor}$. Hence, intersecting over the at most $M$ indices $i$ for which some $\theta_{\lfloor T \rfloor} \in \Theta_T$ satisfies $\bmu_{t}^N(\theta_{\lfloor t \rfloor})^{(i)}=0$, we may quantify over all $\theta_{\lfloor T \rfloor} \in \Theta_T$ simultaneously, even though $\Theta_T$ is uncountable. We conclude that
    \begin{equation}\label{eq:yConvergenceConditionMuYtm1}
        \mathbb{P}
    \left ( \forall\ \theta_{\lfloor T \rfloor} \in \Theta_T \text{ if } \exists\ i\in\lceil M \rceil:\bmu_{t}^N(\theta_{\lfloor t \rfloor})^{(i)}=0 \text{ then }(\by_t^N)^{(i)}=0\,\middle\vert\, \by^N_{\lceil t-1 \rceil} \right )=1
    \end{equation}
    for any $\by^N_{\lceil t-1 \rceil}$. The law of total probability and \eqref{eq:yConvergenceConditionMuYtm1} yield
    \begin{equation}
        \begin{split}
        &\mathbb{P}
        \left ( \forall\ \theta_{\lfloor T \rfloor} \in \Theta_T \text{ if } \exists\ i\in\lceil M \rceil:\bmu_{t}^N(\theta_{\lfloor t \rfloor})^{(i)}=0 \text{ then }(\by_t^N)^{(i)}=0\right )\\
        = &
        \sum_{\by_{\lceil t-1 \rceil}^N}
        \mathbb{P}
        \left ( \forall\ \theta_{\lfloor T \rfloor} \in \Theta_T \text{ if } \exists\ i\in\lceil M \rceil:\bmu_{t}^N(\theta_{\lfloor t \rfloor})^{(i)}=0 \text{ then }(\by_t^N)^{(i)}=0\,\middle\vert\, \by^N_{\lceil t-1 \rceil} \right )\\
        & \cdot\mathbb{P}\left( \by_{\lceil t-1 \rceil}^N \right)\\
        = & 1,
        \end{split}
    \end{equation}
    which concludes the proof of the first statement.

    The second statement follows by the same two steps, with the conditioning on $\by^N_{\lceil t-1 \rceil}$ replaced by conditioning on $\by^N_{\lceil t \rceil}$. Fix $t \in \lceil T \rceil$ and suppose that given $\by^N_{\lceil t \rceil}$ there exists $i\in\lceil M \rceil$ such that $\blambda_{t}^N(\theta_{\lfloor t \rfloor})^{(i)}=0$. Lemma~\ref{lemma:PAL_well_defLambdaTox} gives $\bx_t^{(i)}=0$ almost surely in $\mathbb{P}(\,\cdot \mid \by^N_{\lceil t \rceil})$. Again the exceptional event $\big\{\bx_t^{(i)} \neq 0\big\}$ does not depend on $\theta_{\lfloor t \rfloor}$, and the set of indices $i$ for which some $\theta_{\lfloor T \rfloor} \in \Theta_T$ satisfies $\blambda_{t}^N(\theta_{\lfloor t \rfloor})^{(i)}=0$ is a function of $\by^N_{\lceil t \rceil}$, hence fixed under $\mathbb{P}(\,\cdot \mid \by^N_{\lceil t \rceil})$ and of cardinality at most $M$. Intersecting the corresponding events therefore gives
    \begin{equation}\label{eq:xConvergenceConditionLambdaYt}
\mathbb{P}
    \left ( \forall\ \theta_{\lfloor T \rfloor} \in \Theta_T \text{ if } \exists\ i\in\lceil M \rceil:\blambda_{t}^N(\theta_{\lfloor t \rfloor})^{(i)}=0 \text{ then }\bx_t^{(i)}=0\,\middle\vert\, \by^N_{\lceil t \rceil} \right )=1
    \end{equation}
for any $\by^N_{\lceil t \rceil}$, and the law of total probability over $\by^N_{\lceil t \rceil}$ yields
    \begin{equation}
        \begin{split}
        &\mathbb{P}
        \left ( \forall\ \theta_{\lfloor T \rfloor} \in \Theta_T \text{ if } \exists\ i\in\lceil M \rceil:\blambda_{t}^N(\theta_{\lfloor t \rfloor})^{(i)}=0 \text{ then }\bx_t^{(i)}=0\right )\\
        = &
        \sum_{\by_{\lceil t \rceil}^N}
        \mathbb{P}
        \left ( \forall\ \theta_{\lfloor T \rfloor} \in \Theta_T \text{ if } \exists\ i\in\lceil M \rceil:\blambda_{t}^N(\theta_{\lfloor t \rfloor})^{(i)}=0 \text{ then }\bx_t^{(i)}=0\,\middle\vert\, \by^N_{\lceil t \rceil} \right ) \cdot\mathbb{P}\left( \by_{\lceil t \rceil}^N \right)\\
        = & 1,
        \end{split}
    \end{equation}
which concludes the proof.
\end{proof}

\begin{proposition}\label{prop:infPAL_well_def}
    Under Assumption~\ref{ass:support}, for any $t \in \lceil T \rceil$ and $\theta_{\lfloor T \rfloor} \in \Theta_T$ if there exists $i\in\lceil M \rceil$ such that $\bmu_{t}^\infty(\theta_{\lfloor t \rfloor})^{(i)}=0$ then $(\by_t^N)^{(i)}=0$ almost surely in $\mathbb{P}$. Moreover, for any $t \in \lceil T \rceil$ and $\theta_{\lfloor T \rfloor} \in \Theta_T$ if there exists $i\in\lceil M \rceil$ such that $\blambda_{t}^\infty(\theta_{\lfloor t \rfloor})^{(i)}=0$ then $\bx_t^{(i)}=0$ almost surely in $\mathbb{P}$.
\end{proposition}

\begin{proof}
    Let us start with the second statement, which we prove by induction over $t$, simultaneously for all $\theta_{\lfloor T \rfloor} \in \Theta_T$. Consider $t=0$ and note that by Assumption \ref{ass:support} the vanishing entries of $\blambda_{0}^\infty(\theta_{\lfloor 0 \rfloor})=\bpi_0(\theta_0)$ are exactly those of $\blambda_{0}^\infty(\theta_{\lfloor 0 \rfloor}^\star)=\bpi_0(\theta_0^\star)$, meaning that if there exists $i\in\lceil M \rceil$ such that $\blambda_{0}^\infty(\theta_{\lfloor 0 \rfloor})^{(i)}=0$ then $\bx_0^{(i)}=0$ almost surely in $\mathbb{P}$. We can then proceed by induction and assume that if there exists $i\in\lceil M \rceil$ such that $\blambda_{t-1}^\infty(\theta_{\lfloor t-1 \rfloor})^{(i)}=0$ then  $\bx_{t-1}^{(i)}=0$ almost surely in $\mathbb{P}$, for every $\theta_{\lfloor T \rfloor} \in \Theta_T$. We first show that if there exists $i\in\lceil M \rceil$ such that $\blambda_{t|t-1}^\infty(\theta_{\lfloor t \rfloor})^{(i)}=0$ then $\bx_{t}^{(i)}=0$ almost surely in $\mathbb{P}$, by repeating the argument of Lemma~\ref{lemma:PAL_well_defLambdatbartm1Tox} with $\blambda^N$ replaced by $\blambda^\infty$ and with the conditional law given $\by^N_{\lceil t-1 \rceil}$ replaced by $\mathbb{P}$. Indeed, by \eqref{rec:filter_asym},
    \begin{equation}
    0 = \blambda^\infty_{t|t-1}(\theta_{\lfloor t \rfloor})^{(i)} = \sum_{j =1}^M \blambda^\infty_{t-1}(\theta_{\lfloor t - 1 \rfloor})^{(j)} \mathbf{K}_{\bar{\blambda}^\infty_{t-1}(\theta_{\lfloor t - 1 \rfloor})}(\theta_t)^{(j,i)},
    \end{equation}
 and all summands are non-negative, so that for every $j\in\lceil M \rceil$ one of the two factors $\blambda^\infty_{t-1}(\theta_{\lfloor t - 1 \rfloor})^{(j)}$ and $\mathbf{K}_{\bar{\blambda}^\infty_{t-1}(\theta_{\lfloor t - 1 \rfloor})}(\theta_t)^{(j,i)}$ vanishes. In the first case the induction hypothesis gives $\bx_{t-1}^{(j)}=0$ almost surely in $\mathbb{P}$, and since the row $\bZ_t^{(j,\cdot)}$ is multinomial with population parameter $\bx_{t-1}^{(j)}$ this yields $\bZ_t^{(j,i)}=0$ almost surely in $\mathbb{P}$. In the second case Assumption~\ref{ass:support} gives $\mathbf{K}_{\bar{\bx}}(\theta)^{(j,i)}=0$ for every $\bar{\bx} \in \mathbb{S}^M$ and every $\theta \in \Theta$, in particular at the realised population proportions $\bar{\bx}_{t-1}$ and at $\theta^\star_t$, so that again $\bZ_t^{(j,i)}=0$ almost surely in $\mathbb{P}$.

Summing over $j$ gives $\bx_t^{(i)} = \bone_M^\top \bZ_t^{(\cdot,i)}=0$ almost surely in $\mathbb{P}$. To conclude remark that, by \eqref{rec:filter_asym} and \eqref{rec:DGP_asym},
    $$
    \blambda_{t}^\infty(\theta_{\lfloor t \rfloor})= \bq(\theta_{t}^\star) \odot \balpha_t(\theta_{\lfloor t \rfloor}^\star) + (\bone_M-\bq(\theta_{t})) \odot \blambda_{t|t-1}^\infty(\theta_{\lfloor t \rfloor}),
    $$
    hence $\blambda_{t}^\infty(\theta_{\lfloor t \rfloor})^{(i)}=0$ if and only if both
    \begin{equation}
        \bq(\theta_{t}^\star)^{(i)} \balpha_t(\theta_{\lfloor t \rfloor}^\star)^{(i)}=0 \quad \text{ and } \quad \big(\bone_M-\bq(\theta_{t})\big)^{(i)} \blambda_{t|t-1}^\infty(\theta_{\lfloor t \rfloor})^{(i)}=0.
    \end{equation}
    We can then note that:
    \begin{itemize}
        \item $\bq(\theta_{t}^\star)^{(i)} \balpha_t(\theta_{\lfloor t \rfloor}^\star)^{(i)}=0$ implies either $\balpha_t(\theta_{\lfloor t \rfloor}^\star)^{(i)}=0$ and so $\bx_{t}^{(i)}=0$ almost surely in $\mathbb{P}$ as $\balpha_t(\theta_{\lfloor t \rfloor}^\star)^{(i)}=\blambda^\infty_{t|t-1}(\theta_{\lfloor t \rfloor}^\star)^{(i)}$ by Lemma~\ref{lemma:identity_infinity_pal}, and the previous paragraph applies at $\theta^\star_{\lfloor t \rfloor}$, or $\bq(\theta_{t}^\star)^{(i)}=0$ which implies $\bq(\theta_{t})^{(i)}=0$ by Assumption~\ref{ass:support} and hence $1-\bq(\theta_{t})^{(i)}=1$;
        \item $\big(\bone_M-\bq(\theta_{t})\big)^{(i)} \blambda_{t|t-1}^\infty(\theta_{\lfloor t \rfloor})^{(i)}=0$ implies either $\blambda_{t|t-1}^\infty(\theta_{\lfloor t \rfloor})^{(i)}=0$ and so $\bx_{t}^{(i)}=0$ almost surely in $\mathbb{P}$, or $1-\bq(\theta_{t})^{(i)}=0$ and so $\bq(\theta_{t})^{(i)}=1$.
    \end{itemize}
    As $\bq(\theta_{t})^{(i)}=0$ excludes $1-\bq(\theta_{t})^{(i)}=0$, and vice versa, the only way to get $\blambda_{t}^\infty(\theta_{\lfloor t \rfloor})^{(i)}=0$ is if either $\balpha_t(\theta_{\lfloor t \rfloor}^\star)^{(i)}=0$ or $\blambda_{t|t-1}^\infty(\theta_{\lfloor t \rfloor})^{(i)}=0$ which both imply $\bx_{t}^{(i)}=0$ almost surely in $\mathbb{P}$.

    The first statement follows trivially as $\bmu_{t}^\infty(\theta_{\lfloor t \rfloor})^{(i)}=0$ if and only if either $\bq(\theta_{t})^{(i)}=0$ and so $\bq(\theta_{t}^\star)^{(i)}=0$ by Assumption~\ref{ass:support}, or $\blambda_{t|t-1}^\infty(\theta_{\lfloor t \rfloor})^{(i)}=0$, which both imply $(\by_{t}^N)^{(i)}=0$ almost surely in $\mathbb{P}$.
\end{proof}

\subsubsection{Positivity of the summed rates, and the active pairs}\label{sec:PositiveRates}

This section supplies the positivity of the rates entering the logarithms. The corollary that follows states the positivity of the summed rates.

\begin{corollary}\label{corol:PAL_positivity}
    Under Assumption~\ref{ass:support}, for any $N\geq 1$ and $t \in \lfloor T \rfloor$ we have, almost surely in $\mathbb{P}$ and simultaneously for all $\theta_{\lfloor T \rfloor} \in \Theta_T$, $\bone_M^\top \blambda^N_{t}(\theta_{\lfloor t \rfloor}) >0$. Moreover, for any $t \in \lceil T \rceil$ and $\theta_{\lfloor T \rfloor} \in \Theta_T$ we have $\bone_M^\top \blambda^\infty_{t}(\theta_{\lfloor t \rfloor}) >0$.
\end{corollary}

\begin{proof}
Remark that by definition $\bone_M^\top \bx_{t}>0$ almost surely in $\mathbb{P}$, as we are considering a compartmental model without emigration (we refer to \cite{whitehouse2023} to relax this assumption). Consider the event on which the conclusion of Proposition~\ref{prop:PAL_well_def} holds and on which $\bone_M^\top \bx_{t}>0$; it has probability one. Suppose, on this event, that $\bone_M^\top \blambda^N_{t}(\theta_{\lfloor t \rfloor})=0$ for some $\theta_{\lfloor T \rfloor} \in \Theta_T$. As the rates are non-negative, this forces $\blambda^N_{t}(\theta_{\lfloor t \rfloor})^{(i)} =0$ for all $i\in \lceil M \rceil$ and so, by the second statement of Proposition~\ref{prop:PAL_well_def}, $\bx_{t}^{(i)} =0$ for all $i\in \lceil M \rceil$, which contradicts $\bone_M^\top \bx_{t}>0$. The claim for the finite-population rates follows. At $t=0$ there is nothing to prove, since $\bone_M^\top \blambda^N_0(\theta_{\lfloor 0 \rfloor}) = N > 0$ and $\bone_M^\top \blambda^\infty_0(\theta_{\lfloor 0 \rfloor}) = 1 > 0$ by \eqref{rec:filter_asym} and $\bpi_0(\theta_0) \in \mathbb{S}^M$.

For the limiting rates, suppose that $\bone_M^\top \blambda^\infty_{t}(\theta_{\lfloor t \rfloor})=0$ for some $t \in \lceil T \rceil$ and $\theta_{\lfloor T \rfloor} \in \Theta_T$. Since $\blambda^\infty_{t}(\theta_{\lfloor t \rfloor})$ is non-negative, this forces $\blambda^\infty_{t}(\theta_{\lfloor t \rfloor})^{(i)}=0$ for all $i \in \lceil M \rceil$, and the second statement of Proposition~\ref{prop:infPAL_well_def} then gives $\bx_{t}^{(i)}=0$ for all $i\in \lceil M \rceil$ almost surely in $\mathbb{P}$, that is $\bone_M^\top \bx_{t}=0$ almost surely in $\mathbb{P}$, which again contradicts $\bone_M^\top \bx_{t}>0$ almost surely in $\mathbb{P}$. Note that here, unlike in the finite-population case, the hypothesis is deterministic and the contradiction is reached directly.
\end{proof}

Corollary~\ref{corol:PAL_positivity} makes the normalisations of both recursions well defined. The remaining results of this subsection identify the compartments on which the reported rates vanish, show that these compartments carry no data, and turn the positivity of the remaining rates into the uniform constants used from Appendix~\ref{sec:L4bounds} onwards. Recall from Section~\ref{sec:largeKLalternative} that $\mathcal{S} = \operatorname{supp}(\bq(\theta))$ does not depend on $\theta$, by Assumption~\ref{ass:support}.

We begin with the structural consequence of Assumption~\ref{ass:support} on which the rest of the subsection rests: the pattern of vanishing coordinates produced by \eqref{rec:DGP_asym} and \eqref{rec:filter_asym} is the same set at every parameter.

\begin{lemma}[The zero pattern does not depend on the parameter]\label{lemma:zeroPattern}
Suppose Assumption~\ref{ass:support} holds. Then there exist sets $\mathcal{M}_0, \ldots, \mathcal{M}_T \subseteq \lceil M \rceil$, depending on the model alone, such that for every $t \in \lfloor T \rfloor$, every $\theta_{\lfloor T \rfloor} \in \Theta_T$, and every $\theta^\star_{\lfloor T \rfloor} \in \Theta_T$,
\begin{equation}\label{eq:zeroPattern}
\operatorname{supp}\big(\balpha_t(\theta^\star_{\lfloor t \rfloor})\big)
= \operatorname{supp}\big(\blambda^\infty_{t}(\theta_{\lfloor t \rfloor})\big)
= \mathcal{M}_t,
\qquad \operatorname{supp}\big(\blambda^\infty_{t \vert t-1}(\theta_{\lfloor t \rfloor})\big) = \mathcal{M}_t \text{ if } t \in \lceil T \rceil,
\end{equation}
and
\begin{equation}\label{eq:zeroPatternEmission}
\operatorname{supp}\big(\bnu_t(\theta^\star_{\lfloor t \rfloor})\big)
= \operatorname{supp}\big(\bmu^\infty_{t}(\theta_{\lfloor t \rfloor})\big)
= \mathcal{S} \cap \mathcal{M}_t
\end{equation}
for $t \in \lceil T \rceil$. Moreover, almost surely in $\mathbb{P}$ and simultaneously for every $\theta_{\lfloor T \rfloor} \in \Theta_T$, $\operatorname{supp}(\bx_t) \subseteq \mathcal{M}_t$ and $\operatorname{supp}\big(\blambda^N_t(\theta_{\lfloor t \rfloor})\big) \subseteq \mathcal{M}_t$ for $t \in \lfloor T \rfloor$, and $\operatorname{supp}(\by^N_t) \subseteq \mathcal{S} \cap \mathcal{M}_t$ and $\operatorname{supp}\big(\bmu^N_t(\theta_{\lfloor t \rfloor})\big) \subseteq \mathcal{S} \cap \mathcal{M}_t$ for $t \in \lceil T \rceil$.
\end{lemma}

\begin{proof}
Write $\mathcal{P} \coloneqq \operatorname{supp}(\bpi_0(\theta_0))$, $\mathcal{K} \coloneqq \operatorname{supp}(\mathbf{K}_{\bar{\bx}}(\theta))$, $\mathcal{S} = \operatorname{supp}(\bq(\theta))$, and $\mathcal{R} \coloneqq \operatorname{supp}(\bone_M - \bq(\theta))$. By Assumption~\ref{ass:support} each of these four sets is fixed, independent of the parameter and, in the case of $\mathcal{K}$, of the state. We define $\mathcal{M}_0 \coloneqq \mathcal{P}$ and, for $t \in \lceil T \rceil$, $\mathcal{M}_t \coloneqq \{ i \in \lceil M \rceil : (j, i) \in \mathcal{K} \text{ for some } j \in \mathcal{M}_{t-1} \}$, a definition involving no parameter. We prove \eqref{eq:zeroPattern} by induction over $t$.

\emph{Base case.} By \eqref{rec:DGP_asym} and \eqref{rec:filter_asym}, $\balpha_0(\theta^\star_{\lfloor 0 \rfloor}) = \bpi_0(\theta^\star_0)$ and $\blambda^\infty_0(\theta_{\lfloor 0 \rfloor}) = \bpi_0(\theta_0)$, and both have support $\mathcal{P} = \mathcal{M}_0$.

\emph{Prediction.} Let $t \in \lceil T \rceil$ and assume \eqref{eq:zeroPattern} at $t - 1$. By \eqref{rec:filter_asym}, $\blambda^{\infty}_{t \vert t-1}(\theta_{\lfloor t \rfloor})^{(i)} = \sum_{j =1}^M \blambda^{\infty}_{t-1}(\theta_{\lfloor t-1 \rfloor})^{(j)} \mathbf{K}_{\bar{\blambda}^\infty_{t-1}(\theta_{\lfloor t-1 \rfloor})}(\theta_t)^{(j, i)}$, a sum of non-negative terms, which is therefore non-zero if and only if at least one summand is, that is if and only if $(j, i) \in \mathcal{K}$ for some $j \in \operatorname{supp}\big(\blambda^\infty_{t-1}(\theta_{\lfloor t-1 \rfloor})\big) = \mathcal{M}_{t-1}$. Hence $\operatorname{supp}\big(\blambda^\infty_{t \vert t-1}(\theta_{\lfloor t \rfloor})\big) = \mathcal{M}_t$. The normalisation entering $\mathbf{K}$ is well defined by Corollary~\ref{corol:PAL_positivity} and does not affect the support. The same computation applied to \eqref{rec:DGP_asym} gives $\operatorname{supp}\big(\balpha_t(\theta^\star_{\lfloor t \rfloor})\big) = \mathcal{M}_t$.

\emph{Emission.} By definition, $\bmu^\infty_t(\theta_{\lfloor t \rfloor}) = \bq(\theta_t) \odot \blambda^\infty_{t \vert t-1}(\theta_{\lfloor t \rfloor})$ and $\bnu_t(\theta^\star_{\lfloor t \rfloor}) = \bq(\theta^\star_t) \odot \balpha_t(\theta^\star_{\lfloor t \rfloor})$. The support of a coordinatewise product is the intersection of the supports, so the previous step gives \eqref{eq:zeroPatternEmission}.

\emph{Update.} Similarly, $\blambda^\infty_t(\theta_{\lfloor t \rfloor}) = \bnu_t(\theta^\star_{\lfloor t \rfloor}) + (\bone_M - \bq(\theta_t)) \odot \blambda^\infty_{t \vert t-1}(\theta_{\lfloor t \rfloor})$, a sum of two non-negative vectors, so its support is the union of theirs, namely $(\mathcal{S} \cap \mathcal{M}_t) \cup (\mathcal{R} \cap \mathcal{M}_t) = (\mathcal{S} \cup \mathcal{R}) \cap \mathcal{M}_t$. As $\mathcal{S} \cup \mathcal{R} = \lceil M \rceil$, $\operatorname{supp}\big(\blambda^\infty_t(\theta_{\lfloor t \rfloor})\big) = \mathcal{M}_t$, which completes the induction and establishes \eqref{eq:zeroPattern} and \eqref{eq:zeroPatternEmission}.

\emph{The finite-population statements.} If $i \notin \mathcal{M}_t$ then $\blambda^{\infty}_t(\theta_{\lfloor t \rfloor})^{(i)} = 0$ by \eqref{eq:zeroPattern}, so $\bx_t^{(i)} = 0$ almost surely in $\mathbb{P}$ by the second statement of Proposition~\ref{prop:infPAL_well_def} for $t \in \lceil T \rceil$, and because $\bx_0$ is Multinomial with probability parameter $\bpi_0(\theta^\star_0)$ for $t = 0$. If $i \notin \mathcal{S} \cap \mathcal{M}_t$ then $\bmu^{\infty}_t(\theta_{\lfloor t \rfloor})^{(i)} = 0$ by \eqref{eq:zeroPatternEmission}, so $(\by^N_t)^{(i)} = 0$ almost surely in $\mathbb{P}$ by the first statement of the same proposition. Both exceptional events are indexed by $i$ alone and not by the parameter, and there are at most $M$ of them, so the two inclusions hold simultaneously for every $\theta_{\lfloor T \rfloor} \in \Theta_T$.

The remaining two inclusions follow by induction over $t$. At $t = 0$ the support of $\blambda^N_0(\theta_{\lfloor 0 \rfloor}) = N \bpi_0(\theta_0)$ is $\mathcal{M}_0$. The prediction step maps a vector supported in $\mathcal{M}_{t-1}$ to one supported in $\mathcal{M}_t$, by the computation above. Hence $\operatorname{supp}\big(\bmu^N_t(\theta_{\lfloor t \rfloor})\big) \subseteq \mathcal{S} \cap \mathcal{M}_t$. The update step adds $\by^N_t$, supported in $\mathcal{S} \cap \mathcal{M}_t$, to a vector supported in $\mathcal{M}_t$, which leaves the support inside $\mathcal{M}_t$.
\end{proof}

The set $\mathcal{S} \cap \mathcal{M}_t$ appearing in \eqref{eq:zeroPatternEmission} is the set $\mathcal{S}_t$ of \eqref{eq:activePairs}, which is thereby well defined, and $\mathcal{I} = \{ (t, i) : t \in \lceil T \rceil,\ i \in \mathcal{S}_t \}$ is the set of active pairs. The next lemma records that the pairs outside $\mathcal{I}$ carry no information, so that restricting every coordinatewise argument below to $\mathcal{I}$ discards nothing.

\begin{lemma}[Degenerate pairs do not contribute]\label{lemma:degeneratePairs}
Let Assumption~\ref{ass:support} hold, let $t \in \lceil T \rceil$, and let $i \in \lceil M \rceil \setminus \mathcal{S}_t$. Then $\bnu_t(\theta^\star_{\lfloor t \rfloor})^{(i)} = 0 = \bmu^{\infty}_t(\theta_{\lfloor t \rfloor})^{(i)}$ for every $\theta_{\lfloor T \rfloor} \in \Theta_T$ and every $\theta^\star_{\lfloor T \rfloor} \in \Theta_T$. 
Moreover, almost surely in $\mathbb{P}$ and simultaneously for every $\theta_{\lfloor T \rfloor} \in \Theta_T$, $(\by^N_t)^{(i)} = 0 = \bmu^{N}_t(\theta_{\lfloor t \rfloor})^{(i)}$. Consequently, under the convention $0 \log 0 = 0$, the coordinate $i$ contributes nothing to $\ell^N_t(\theta_{\lfloor t \rfloor})$ and nothing to the summand of \eqref{eq:C_T_def_sumKL} at time $t$, at any parameter.
\end{lemma}

\begin{proof}
The four vanishing statements are \eqref{eq:zeroPatternEmission} and the finite-population part of Lemma~\ref{lemma:zeroPattern}, together with $\operatorname{supp}(\bmu^\infty_t) = \operatorname{supp}(\bnu_t) = \mathcal{S}_t$ and $\operatorname{supp}(\by^N_t) \cup \operatorname{supp}(\bmu^N_t) \subseteq \mathcal{S}_t$.

For the consequence, the $i$-th summand of $\ell^N_t(\theta_{\lfloor t \rfloor})$ is
\begin{equation*}
(\by^N_t)^{(i)} \log \bmu^{N}_t(\theta_{\lfloor t \rfloor})^{(i)} - \bmu^{N}_t(\theta_{\lfloor t \rfloor})^{(i)} - \log\big((\by^N_t)^{(i)}!\big),
\end{equation*}
and all three terms vanish, since $(\by^N_t)^{(i)} = 0 = \bmu^{N}_t(\theta_{\lfloor t \rfloor})^{(i)}$, the first by the convention and the last as $0! = 1$. Likewise the $i$-th one-dimensional divergence in \eqref{eq:C_T_def_sumKL} is $\bmu^{\infty}_t(\theta_{\lfloor t \rfloor})^{(i)} - \bnu_t(\theta^\star_{\lfloor t \rfloor})^{(i)} + \bnu_t(\theta^\star_{\lfloor t \rfloor})^{(i)} \log \big( \bnu_t(\theta^\star_{\lfloor t \rfloor})^{(i)} \big/ \bmu^{\infty}_t(\theta_{\lfloor t \rfloor})^{(i)} \big)$, which vanishes when both rates do. It is essential here that the degenerate coordinates are the same for the candidate and for the truth at the infinite population, which is the second equality in \eqref{eq:zeroPatternEmission}. 

\end{proof}

Note that degenerate pairs are the exception rather than the rule, but they do occur. There are none in the SIR model of Section~\ref{sec:SIRmodel}, where $\mathcal{S}_t = \{I\}$ for every $t \in \lceil T \rceil$ by Lemma~\ref{lemma:positiveRatesSIR} below. If we consider a SEIR model where only $R$ is reported and we start with only $S,E$, i.e. $\operatorname{supp}(\bpi_0(\theta_0))=\{S,E\}$, $\balpha_1(\theta^\star_{\lfloor 1 \rfloor})^{(R)} = 0$, as it takes two steps to travel $E \to I \to R$. Hence $R \notin \mathcal{M}_1$, the pair $(1, R)$ is degenerate, $\mathcal{S}_1 = \emptyset$, and $\mathcal{I} = \{2, \ldots, T\} \times \{R\}$. No observation is discarded by this, $(\by^N_1)^{(R)}$ vanishing almost surely in any case by Lemma~\ref{lemma:degeneratePairs}.

We now convert positivity at each parameter, which Corollary~\ref{corol:PAL_positivity} and Lemma~\ref{lemma:zeroPattern} supply, into a lower bound that is uniform over the parameter.

\begin{lemma}[Uniform lower bounds for the limiting rates]\label{lemma:uniformLowerBounds}
Let Assumptions~\ref{ass:compact}, \ref{ass:continuity}, and~\ref{ass:support} hold. Then there are constants $c_{\blambda} \in (0, 1]$ and $c_{\bmu} \in (0, 1]$, depending only on the model, on $T$, and on the parameter spaces, such that for every $\theta_{\lfloor T \rfloor} \in \Theta_T$ and every $\theta^\star_{\lfloor T \rfloor} \in \Theta_T$,
\begin{equation}\label{eq:uniformLowerBounds}
\begin{split}
& \bone_M^\top \blambda^\infty_t\big(\theta_{\lfloor t \rfloor}\big) \geq c_{\blambda} \qquad \text{for } t \in \lfloor T \rfloor,\\
& \bmu^{\infty}_t\big(\theta_{\lfloor t \rfloor}\big)^{(i)} \geq c_{\bmu} \text{ and } \bnu_t\big(\theta^\star_{\lfloor t \rfloor}\big)^{(i)}  \geq c_{\bmu} \qquad \text{for } (t, i) \in \mathcal{I}.
\end{split}
\end{equation}
\end{lemma}

\begin{proof}
\emph{Step 1: continuity.} All considered maps are continuous as they are a composition of continuous functions.

\emph{Step 2: compactness.} By Assumption~\ref{ass:compact} and the finiteness of $T$, the space $\Theta_T = \Theta_{\mathrm{init}} \times \Theta^T$ is compact, hence so is $\Theta_T \times \Theta_T$. For $t \in \lfloor T \rfloor$ the map $\big(\theta_{\lfloor T \rfloor}, \theta^\star_{\lfloor T \rfloor}\big) \mapsto \bone_M^\top \blambda^\infty_t(\theta_{\lfloor t \rfloor})$ is continuous by Step~1 and strictly positive by Corollary~\ref{corol:PAL_positivity}, so it attains a positive minimum on that compact set. For $(t, i) \in \mathcal{I}$ the maps $\bmu^{\infty}_t$ and $\bnu_t$ have continuous components by Step~1 which are also strictly positive at every point, by \eqref{eq:zeroPatternEmission} and $i \in \mathcal{S}_t$, so each of them attains a positive minimum as well. As $\lfloor T \rfloor$ and $\mathcal{I}$ are finite, we may let $c_{\blambda}$ be the smallest of the first family of minima and of $1$, and $c_{\bmu}$ the smallest of the second family and of $1$, which gives \eqref{eq:uniformLowerBounds}. Both minima are taken over a set that is fixed once the model and the parameter spaces are, of functions that are deterministic and involve neither $N$ nor the data. They are therefore free of $N$, of the data, and of both parameters.
\end{proof}

\subsection{Proof of Theorem~\ref{theorem:main}}\label{sec:proofMain}
\subsubsection{Outline of the proof}\label{sec:proofOutline}

The proof of Theorem~\ref{theorem:main} requires multiple lemmas and propositions. In Appendix~\ref{sec:L4bounds} we show that the data-generating process, normalised by $N$, converges in $L^4$ to \eqref{rec:DGP_asym} at rate $N^{-1 \slash 2}$, and Proposition~\ref{prop:L4_PAL_local} in Appendix~\ref{sec:L4local} shows the same for the PAL output and \eqref{rec:filter_asym}, uniformly in the parameter. Writing
\begin{equation}\label{eq:RNdef}
\mathcal{R}_N\big(\theta_{\lfloor T \rfloor}\big)
\coloneqq
N^{-1}\Big[ \mathcal{L}^N_T\big(\theta_{\lfloor T \rfloor}\big) - \mathcal{L}^N_T\big(\theta^\star_{\lfloor T \rfloor}\big) \Big]
- \mathcal{C}_T\big(\theta_{\lfloor T \rfloor}, \theta^\star_{\lfloor T \rfloor}\big),
\end{equation}
these bounds suggest $\mathcal{R}_N(\theta_{\lfloor T \rfloor}) = \mathcal{O}^\star_{\mathbb{P}}(N^{-1 \slash 2})$ for each fixed $\theta_{\lfloor T \rfloor}$, and $\mathcal{R}_N(\theta^\star_{\lfloor T \rfloor}) = 0$ by construction.

That bound alone is not enough. The test statistic is a difference of two maximised log-likelihoods, both taken over sets containing the truth under the null, so $\mathcal{T}_T(\tau) = N\big[\mathcal{R}_N(\hat\theta^{1,\tau}_{\lfloor T \rfloor}) - \mathcal{R}_N(\hat\theta^{0}_{\lfloor T \rfloor})\big] + N\big[\mathcal{C}_T(\hat\theta^{1,\tau}_{\lfloor T \rfloor}, \theta^\star_{\lfloor T \rfloor}) - \mathcal{C}_T(\hat\theta^{0}_{\lfloor T \rfloor}, \theta^\star_{\lfloor T \rfloor})\big]$, where $\hat\theta^{0}_{\lfloor T \rfloor}$ and $\hat\theta^{1,\tau}_{\lfloor T \rfloor}$ are the maximisers of Section~\ref{sec:singleCp} with $\mathcal{L}_T = \mathcal{L}^N_T$; bounding the two values of $\mathcal{R}_N$ separately gives only $\mathcal{T}_T(\tau) = \mathcal{O}^\star_{\mathbb{P}}(N^{1 \slash 2})$, which would force the threshold to grow like $N^{1 \slash 2}$ and cost a factor $N^{1 \slash 2}$ in Assumption~\ref{ass:largeKLalternative}. In Appendix~\ref{sec:L4local} we therefore sharpen \eqref{eq:crudeLikelihoodRatio} in two respects at once. The bound is made \emph{uniform} in the parameter, so that it may be applied at the data-dependent maximiser, and it is made \emph{self-bounding}: the deviation $\mathcal{R}_N$ is controlled not by a constant but by $\sqrt{-\mathcal{C}_T}$, the very quantity whose smallness is at issue. The resulting inequality reads
\begin{equation}\label{eq:selfBoundingPreview}
\abs{\mathcal{R}_N\big(\theta_{\lfloor T \rfloor}\big)}
\;\leq\; \mathcal{O}^\star_{\mathbb{P}}\big(N^{-1 \slash 2}\big)
\Big[ \sqrt{-\mathcal{C}_T\big(\theta_{\lfloor T \rfloor}, \theta^\star_{\lfloor T \rfloor}\big)} + \mathcal{O}^\star_{\mathbb{P}}\big(N^{-1 \slash 2}\big) \Big],
\end{equation}
simultaneously for all $\theta_{\lfloor T \rfloor} \in \Theta_T$, where neither of the two $\mathcal{O}^\star_{\mathbb{P}}$ terms depends on $\theta_{\lfloor T \rfloor}$. It is proved as Proposition~\ref{prop:selfBounding} and immediately yields Theorem~\ref{theorem:main} in Appendix~\ref{sec:proofMainProper}. Being uniform, it also yields \eqref{eq:crudeLikelihoodRatio} at the data-dependent maximiser.

Two features of this route are worth noting, because they dispense with hypotheses that a more conventional argument would need. First, the whole randomness of the PAL error is carried by finitely many vectors that do not involve the parameter, so the supremum over $\Theta_T$ can be taken pathwise and no chaining or entropy argument is required; this is Lemma~\ref{lemma:pathwiseError}. Secondly, because \eqref{eq:selfBoundingPreview} is expressed through $-\mathcal{C}_T$ and never through a distance in the parameter, we require no rate of convergence for $\hat\theta^{0}_{\lfloor T \rfloor}$ or $\hat\theta^{1,\tau}_{\lfloor T \rfloor}$, and hence no identifiability or non-degeneracy condition.

\subsubsection{\texorpdfstring{$L^4$}{L4} bounds for the data-generating process}\label{sec:L4bounds}
Here and in the rest of Appendix~\ref{sec:proofMain} we write $d_{\max} \coloneqq \norm{\bd}_\infty < \infty$, with $\bd$ as in Assumption~\ref{ass:continuity}. In the notation of \eqref{eq:localErrors}, Proposition~\ref{prop:L4_DGP} bounds $\normiii{\bof^\top \boldsymbol{\varepsilon}_t}_4$.

The following lemma is the main tool for the $L^4$ bound of Proposition~\ref{prop:L4_DGP}.
\begin{lemma}\label{lemma:mean_bound}
Given a collection of random variables $X_1,\dots,X_N$ such that they are conditionally independent given the $\sigma$-algebra $\mathcal{F}$, bounded by $b>0$ (i.e.~$\vert X_n \vert \leq b < \infty$ almost surely), and mean zero given the $\sigma$-algebra $\mathcal{F}$ (i.e.~$\mathbb{E}[X_n|\mathcal{F}]=0$), it holds that:
\begin{equation}
\normiii[\Bigg]{\frac{1}{N} \sum_{n\in \lceil N \rceil} X_n}_4 \leq b \sqrt[4]{6} N^{-\frac{1}{2}}.
\end{equation}
\end{lemma}
\begin{proof}
See Lemma~5 of \citet{rimella2025scalable}, which states this bound and proves it following Lemma~7 of \citet{whitehouse2023}.
\end{proof}

\begin{proposition}\label{prop:L4_DGP}
Given Assumptions~\ref{ass:compact}~and~\ref{ass:continuity}, for every $t \in \lfloor T \rfloor$ there exists a constant $\xi_t> 0$ such that for any bounded test vector $\bof \in [0,b]^M$, in particular $\norm{\bof}_\infty \leq b < \infty$, and every $\theta^\star_{\lfloor T \rfloor} \in \Theta_T$ we have:
    \begin{equation}\label{eq:L4boundXt}
        \normiii[\Bigg]{ 
        \bof^\top [\bx_t \oslash N ]-  \bof^\top \balpha_t(\theta_{\lfloor t \rfloor}^\star)}_4 \leq b \sqrt[4]{6} N^{-\frac{1}{2}} \xi_t,
    \end{equation}
    and, if $t \in \lceil T \rceil$,
    \begin{equation}\label{eq:L4boundYt}
        \normiii[\Bigg]{
        \bof^\top [\by_t^N \oslash N ]-  \bof^\top \bnu_t(\theta_{\lfloor t \rfloor}^\star)}_4 \leq b \sqrt[4]{6} N^{-\frac{1}{2}} (1+\xi_t).
    \end{equation}
\end{proposition}

\begin{proof}
We prove \eqref{eq:L4boundXt} by induction. We observe that $\bx_0 = \sum_{n\in \lceil N \rceil} \bz_{n,0}$, where $\bz_{1,0},\ldots,\bz_{N,0}$ are independent Categorical distributed random variables with probability vector $\bpi_0 (\theta_0^\star)$. To see this we switch from a compartmental model to an individual-based model. Meaning that, while $\bx_0$ is a vector with components the counts of individuals per each compartment, $\bz_{n,0}$ is a one-hot encoding vector with a one in the position of the state of individual $n$ at time $t=0$. We refer to \cite{rimella2025scalable} for more details. As $\bx_0 = \sum_{n\in \lceil N \rceil} \bz_{n,0}$ we can then apply Lemma~\ref{lemma:mean_bound} with $\mathcal{F} = \{\emptyset,\Omega\}$, $X_n \coloneqq \bof^\top\left(\bz_{n,0} - \bpi_0 (\theta_0^\star)\right)$ with $\abs{X_n}\leq \norm{\bof}_\infty \leq b$. Hence we conclude:
    \begin{equation}
        \begin{split}
        & \normiii[\Bigg]{ 
        \bof^\top [\bx_0 \oslash N ]-  \bof^\top \balpha_0(\theta_{\lfloor 0 \rfloor}^\star)}_4\\
        = & 
        \normiii[\Bigg]{\frac{1}{N} \sum_{n\in \lceil N \rceil} \bof^\top\left(\bz_{n,0} - \bpi_0 (\theta_0^\star)\right)}_4
        = 
        \normiii[\Bigg]{\frac{1}{N} \sum_{n\in \lceil N \rceil} X_n}_4
        \leq b \sqrt[4]{6} N^{-\frac{1}{2}},
        \end{split}
    \end{equation}
    meaning that the statement holds at $t=0$ for $\xi_0 \coloneqq 1$. 
    
    Suppose now that \eqref{eq:L4boundXt} holds for $t - 1$. Note that:
    \begin{equation}
        \begin{split}
            &\bof^\top [\bx_t \oslash N ]-  \bof^\top \balpha_t(\theta_{\lfloor t \rfloor}^\star)\\ 
            = &
            \bof^\top [\bx_t \oslash N ]-  \bof^\top \{ [\bx_{t-1}^\top \mathbf{K}_{\bar{\bx}_{t-1}}(\theta_t^\star)]^\top \oslash N \}\\
            & +
            \bof^\top \{ [\bx_{t-1}^\top \mathbf{K}_{\bar{\bx}_{t-1}}(\theta_t^\star)]^\top \oslash N \}
            -
            \bof^\top \{ [\bx_{t-1}^\top \mathbf{K}_{\balpha_{t-1}(\theta_{\lfloor t-1 \rfloor}^\star)}(\theta_t^\star)]^\top \oslash N \}\\
            & +
            \bof^\top \{
            [\bx_{t-1}^\top \mathbf{K}_{\balpha_{t-1}(\theta_{\lfloor t-1 \rfloor}^\star)}(\theta_t^\star)]^\top \oslash N \}
            -
            \bof^\top \{
            [\balpha_{t-1}(\theta_{\lfloor t-1 \rfloor}^\star)^\top \mathbf{K}_{\balpha_{t-1}(\theta_{\lfloor t-1 \rfloor}^\star)}(\theta_t^\star)]^\top \},
        \end{split}
    \end{equation}
    hence by Minkowski inequality we have:
    \begin{align}
            &\normiii[\Bigg]{\bof^\top [\bx_t \oslash N ]-  \bof^\top \balpha_t(\theta_{\lfloor t \rfloor}^\star)}_4\\ 
            \leq &
            \normiii[\Bigg]{ \bof^\top [\bx_t \oslash N ]-  \bof^\top \{ [\bx_{t-1}^\top \mathbf{K}_{\bar{\bx}_{t-1}}(\theta_t^\star)]^\top \oslash N \}}_4 \label{eq:DGP_A}\\
            &+
            \normiii[\Bigg]{ \bof^\top \{ [\bx_{t-1}^\top \mathbf{K}_{\bar{\bx}_{t-1}}(\theta_t^\star)]^\top \oslash N \}
            -
            \bof^\top \{ [\bx_{t-1}^\top \mathbf{K}_{\balpha_{t-1}(\theta_{\lfloor t-1 \rfloor}^\star)}(\theta_t^\star)]^\top \oslash N \}}_4\label{eq:DGP_B}\\
            &+
            \normiii[\Bigg]{\left(\mathbf{K}_{\balpha_{t-1}(\theta_{\lfloor t-1 \rfloor}^\star)}(\theta_t^\star) \bof \right)^\top
            [\bx_{t-1} \oslash N ]
            -
            \left(\mathbf{K}_{\balpha_{t-1}(\theta_{\lfloor t-1 \rfloor}^\star)}(\theta_t^\star) \bof \right)^\top \balpha_{t-1}(\theta_{\lfloor t-1 \rfloor}^\star)}_4.\label{eq:DGP_C}
    \end{align}
    We apply Lemma~\ref{lemma:mean_bound} to \eqref{eq:DGP_A}. Indeed, we observe that $\bx_t = \sum_{n\in \lceil N \rceil} \bz_{n,t}$, where $\bz_{1,t},\ldots,\bz_{N,t}$ conditionally on $\bz_{1,t-1},\ldots,\bz_{N,t-1}$ are Categorical distributed random variables with probability vectors $(\bz_{1,t-1}^\top \mathbf{K}_{\bar{\bx}_{t-1}}(\theta_t^\star))^\top,\ldots,(\bz_{N,t-1}^\top \mathbf{K}_{\bar{\bx}_{t-1}}(\theta_t^\star))^\top$. This follows again from an individual-based model perspective where $\bz_{n,t}$ is a one-hot encoding vector with a one in the position of the state of individual $n$ at time $t$ while $\bz_{n,t-1}$ is a one-hot encoding vector with a one in the position of the state of individual $n$ at time $t-1$, i.e.~the state of the individual before $t$. Remark also that $\bx_{t-1} = \sum_{n\in \lceil N \rceil} \bz_{n,t-1}$ and $\bx_t = \sum_{n\in \lceil N \rceil} \bz_{n,t}$. Then Lemma~\ref{lemma:mean_bound} can be applied with $\mathcal{F} = \sigma(\bz_{1,t-1},\dots,\bz_{N,t-1})$ the sigma algebra generated by $\bz_{1,t-1},\dots,\bz_{N,t-1}$, $X_n \coloneqq \bof^\top\big(\bz_{n,t} - (\bz_{n,t-1}^\top \mathbf{K}_{\bar{\bx}_{t-1}}(\theta_t^\star))^\top \big)$, and $\abs{X_n} \leq \norm{\bof}_\infty \leq b$, hence we conclude:
    \begin{equation}
        \begin{split}
        &\normiii[\Bigg]{ 
        \bof^\top \left [ \bx_t \oslash N -  \left ( \bx_{t-1}^\top \mathbf{K}_{\bar{\bx}_{t-1}}(\theta_t^\star) \right )^\top  \oslash N \right ]}_4\\
        = & 
        \normiii[\Bigg]{\frac{1}{N} \sum_{n\in \lceil N \rceil} \bof^\top\left(\bz_{n,t} - (\bz_{n,t-1}^\top \mathbf{K}_{\bar{\bx}_{t-1}}(\theta_t^\star))^\top \right)}_4
        = 
        \normiii[\Bigg]{\frac{1}{N} \sum_{n\in \lceil N \rceil} X_n}_4
        \leq b \sqrt[4]{6} N^{-\frac{1}{2}}.
        \end{split}
    \end{equation}
    
    Moving to \eqref{eq:DGP_B}, we observe that:
    \begin{equation}
        \begin{split}
             &\Bigg\vert \bof^\top \{ [\bx_{t-1}^\top \mathbf{K}_{\bar{\bx}_{t-1}}(\theta_t^\star)]^\top \oslash N \}
            -
            \bof^\top \{ [\bx_{t-1}^\top \mathbf{K}_{\balpha_{t-1}(\theta_{\lfloor t-1 \rfloor}^\star)}(\theta_t^\star)]^\top \oslash N \}\Bigg\vert\\
            = & \Bigg\vert
            \frac{1}{N} \sum_{i, j \in \lceil M \rceil} \bx_{t-1}^{(i)} \left ( \mathbf{K}_{\bar{\bx}_{t-1}}(\theta_t^\star)
            -
            \mathbf{K}_{\balpha_{t-1}(\theta_{\lfloor t-1 \rfloor}^\star)}(\theta_t^\star) \right )^{(i,j)} \bof^{(j)}\Bigg\vert\\
            \leq & \norm{\bof}_\infty \frac{1}{N} \sum_{i =1}^M \bx_{t-1}^{(i)} \norm{\mathbf{K}_{\bar{\bx}_{t-1}}(\theta_t^\star) 
            -
            \mathbf{K}_{\balpha_{t-1}(\theta_{\lfloor t-1 \rfloor}^\star)}(\theta_t^\star)}_\infty.
        \end{split}
    \end{equation}
    This and $\bone_M^\top \bx_{t-1}=N$ implies
    \begin{equation}
        \begin{split}
            &\normiii[\Bigg]{ \bof^\top \{ [\bx_{t-1}^\top \mathbf{K}_{\bar{\bx}_{t-1}}(\theta_t^\star)]^\top \oslash N \}
            -
            \bof^\top \{ [\bx_{t-1}^\top \mathbf{K}_{\balpha_{t-1}(\theta_{\lfloor t-1 \rfloor}^\star)}(\theta_t^\star)]^\top \oslash N \}}_4\\
            \leq & 
            \norm{\bof}_\infty
            \sqrt[4]{\mathbb{E}\left[\norm{\mathbf{K}_{\bar{\bx}_{t-1}}(\theta_t^\star) 
            -
            \mathbf{K}_{\balpha_{t-1}(\theta_{\lfloor t-1 \rfloor}^\star)}(\theta_t^\star)}_\infty^4 \right]}.
        \end{split}
    \end{equation}
    It then follows from Assumption~\ref{ass:continuity} that:
    \begin{equation}
        \begin{split}
            &\normiii[\Bigg]{ \bof^\top \{ [\bx_{t-1}^\top \mathbf{K}_{\bar{\bx}_{t-1}}(\theta_t^\star)]^\top \oslash N \}
            -
            \bof^\top \{ [\bx_{t-1}^\top \mathbf{K}_{\balpha_{t-1}(\theta_{\lfloor t-1 \rfloor}^\star)}(\theta_t^\star)]^\top \oslash N \}}_4\\
              \leq &
            \norm{\bof}_\infty 
            \sqrt[4]{\mathbb{E}\left[\abs{\bd^\top \bar{\bx}_{t-1}
            -
            \bd^\top \balpha_{t-1}(\theta_{\lfloor t-1 \rfloor}^\star)}^4\right]}
           \leq
            b  
            \normiii[\Bigg]{\bd^\top \bar{\bx}_{t-1}
            -
            \bd^\top \balpha_{t-1}(\theta_{\lfloor t-1 \rfloor}^\star)}_4.
        \end{split}
    \end{equation}
    Because of the inductive hypothesis and $\bone_M^\top \bx_{t-1}=N$ we have:
    \begin{equation}
        \normiii[\Big]{\bd^\top \bar{\bx}_{t-1}-\bd^\top \balpha_{t-1}(\theta_{\lfloor t-1 \rfloor}^\star)}_4 
    \leq
    d_{\max} \sqrt[4]{6} N^{-\frac{1}{2}} \xi_{t-1}.
    \end{equation}
    Hence we conclude:
    \begin{equation}
        \begin{split}
            &\normiii[\Bigg]{ \bof^\top \{ [\bx_{t-1}^\top \mathbf{K}_{\bar{\bx}_{t-1}}(\theta_t^\star)]^\top \oslash N \}
            -
            \bof^\top \{ [\bx_{t-1}^\top \mathbf{K}_{\balpha_{t-1}(\theta_{\lfloor t-1 \rfloor}^\star)}(\theta_t^\star)]^\top \oslash N \}}_4\\
             \leq &
            b d_{\max} \sqrt[4]{6} N^{-\frac{1}{2}} \xi_{t-1}.
        \end{split}
    \end{equation}
    
    Looking at \eqref{eq:DGP_C} we observe that for any stochastic transition matrix $\mathbf{K}$:
    \begin{equation}
        \norm{\mathbf{K}\bof}_\infty \leq \norm{\bof}_\infty,
    \end{equation}
    hence we can apply the induction hypothesis on the test vector $\mathbf{K}_{\balpha_{t-1}(\theta_{\lfloor t-1 \rfloor}^\star)}(\theta_t^\star) \bof$ and get:
    \begin{equation}
        \begin{split}
            &\normiii[\Bigg]{\left(\mathbf{K}_{\balpha_{t-1}(\theta_{\lfloor t-1 \rfloor}^\star)}(\theta_t^\star) \bof \right)^\top
            [\bx_{t-1} \oslash N ]
            -
            \left(\mathbf{K}_{\balpha_{t-1}(\theta_{\lfloor t-1 \rfloor}^\star)}(\theta_t^\star) \bof \right)^\top \balpha_{t-1}(\theta_{\lfloor t-1 \rfloor}^\star)}_4\\
            \leq & 
            b \sqrt[4]{6} N^{-\frac{1}{2}} \xi_{t-1}.
        \end{split}
    \end{equation}
    This completes the proof of \eqref{eq:L4boundXt} with $\xi_t \coloneqq 1 + d_{\max} \xi_{t-1} + \xi_{t-1}$.

    We now consider statement \eqref{eq:L4boundYt} and observe that:
    \begin{equation}
        \begin{split}
            \bof^\top [\by_t^N \oslash N ]-  \bof^\top \bnu_t(\theta_{\lfloor t \rfloor}^\star) 
            &= 
            \bof^\top [\by_t^N \oslash N ]-  \bof^\top [\bq(\theta_t^\star) \odot (\bx_t \oslash N)]\\
            &\quad +
            \bof^\top [\bq(\theta_t^\star) \odot (\bx_t \oslash N)]
            -
            \bof^\top [\bq(\theta_t^\star) \odot \balpha_t(\theta_{\lfloor t \rfloor}^\star)].
        \end{split}
    \end{equation}
    Applying Minkowski inequality gives us:
    \begin{equation}
        \begin{split}
            \normiii[\Big]{\bof^\top [\by_t^N \oslash N ]-  \bof^\top \bnu_t(\theta_{\lfloor t \rfloor}^\star)}_4
            &\leq
            \normiii[\Big]{\bof^\top [\by_t^N \oslash N ]-  \bof^\top [\bq(\theta_t^\star) \odot (\bx_t \oslash N)]}_4\\
            &\quad +
            \normiii[\Bigg]{\bof^\top [\bq(\theta_t^\star) \odot (\bx_t \oslash N)]
            -
            \bof^\top [\bq(\theta_t^\star) \odot \balpha_t(\theta_{\lfloor t \rfloor}^\star)]}_4.
        \end{split}
    \end{equation}
    On the first term we can apply Lemma~\ref{lemma:mean_bound} by taking again an individual-based model perspective, i.e.~$\by^N_t = \sum_{n \in \lceil N \rceil} \tilde{\bz}_{n,t}$ where $\tilde{\bz}_{n,t}$ equals $\bz_{n,t}$ with probability $\bz_{n,t}^\top \bq(\theta_t^\star)$ and $\mathbf{0}_M$ with probability $1 - \bz_{n,t}^\top \bq(\theta_t^\star)$. The second term is bounded because of \eqref{eq:L4boundXt} and by noting that $\norm{\bof \odot \bq(\theta_t^\star)}_\infty \leq \norm{\bof}_\infty$. Combining the aforementioned bounds together completes the proof.
\end{proof}

\subsubsection{A self-bounding likelihood-ratio inequality}\label{sec:L4local}

Appendix~\ref{sec:L4bounds} bounds the error $\boldsymbol{\varepsilon}_t$ of the data alone, by Proposition~\ref{prop:L4_DGP}. This section turns that bound into \eqref{eq:selfBoundingPreview}, which is uniform in the parameter and self-bounding. The single structural fact behind both properties is that \emph{in each step of the PAL the data enter the recursion additively and without the candidate parameter}: the update steps of the finite-$N$ recursion of Section~\ref{sec:PAL} and of \eqref{rec:filter_asym} differ only in their first summands, $\by^N_t \oslash N$ and $\bnu_t(\theta^\star_{\lfloor t \rfloor})$, whose difference is $\boldsymbol{\varepsilon}_t$. Dividing the former recursion by $N$ and subtracting the latter therefore gives, in the notation of \eqref{eq:localErrors} and for every $\theta_{\lfloor T \rfloor} \in \Theta_T$,
\begin{equation}\label{eq:additiveNoise}
\mathbf{r}_t(\theta_{\lfloor t \rfloor}) = \boldsymbol{\varepsilon}_t + \big(\bone_M - \bq(\theta_t)\big) \odot \mathbf{r}_{t|t-1}(\theta_{\lfloor t \rfloor}),
\qquad
\mathbf{r}^{\bmu}_t(\theta_{\lfloor t \rfloor}) = \bq(\theta_t) \odot \mathbf{r}_{t|t-1}(\theta_{\lfloor t \rfloor}) .
\end{equation}
The vectors $\boldsymbol{\varepsilon}_1, \ldots, \boldsymbol{\varepsilon}_T$ do not depend on the candidate parameter at all, so they carry the entire randomness of the error process: conditionally on them, $\mathbf{r}_t$ and $\mathbf{r}^{\bmu}_t$ are deterministic functions of $\theta_{\lfloor t \rfloor}$, so the supremum over $\Theta_T$ can be taken pathwise, and $\boldsymbol{\varepsilon}_t$ cancels identically from increments such as $\mathbf{r}_t(\theta_{\lfloor t \rfloor}) - \mathbf{r}_t(\theta'_{\lfloor t \rfloor})$. The error process does depend on the data-generating parameter $\theta^\star_{\lfloor T \rfloor}$. Every constant introduced below is, however, free of $\theta^\star_{\lfloor T \rfloor}$, so that all bounds are uniform over the data-generating parameter, as the notation $\mathcal{O}^\star_{\mathbb{P}}$ requires.

The section is organised as follows. Lemmas~\ref{lemma:massBounds}, \ref{lemma:predictionLipschitz}, \ref{lemma:massLipschitzFiniteN}, and~\ref{lemma:pathwiseError} control the error process pathwise: for every realisation of the data, every supremum of $\mathbf{r}_t$ and $\mathbf{r}^{\bmu}_t$ over $\Theta_T$ is bounded by a constant multiple of $\varepsilon_{\mathrm{tot}}$. Proposition~\ref{prop:L4_PAL_local} converts this into $L^4$ bounds of order $N^{-1 \slash 2}$, and Lemma~\ref{lemma:positiveRatesFiniteN} into an event $\mathcal{E}_N$, of probability tending to one, on which the finite-$N$ reported rates are bounded away from zero on the active pairs $\mathcal{I}$ of \eqref{eq:activePairs}; on the remaining pairs they vanish identically, by Lemma~\ref{lemma:degeneratePairs}, and never enter a logarithm. Lemma~\ref{lemma:klQuadraticMain} then shows that $\sqrt{-\mathcal{C}_T}$ dominates the $\ell^1$ discrepancy between the emission trajectories of the candidate and of the truth. Proposition~\ref{prop:selfBounding} combines the two halves into \eqref{eq:selfBoundingPreview}, and Corollary~\ref{cor:excessAtMaximiser} draws the consequences at the data-dependent maximisers that the proof of Theorem~\ref{theorem:main} requires.

We begin with the limiting filter, whose total mass grows by at most one unit in each update step.

\begin{lemma}[Total mass of the limiting filter]\label{lemma:massBounds}
Let Assumptions~\ref{ass:compact}, \ref{ass:continuity}, and~\ref{ass:support} hold. Then, for every $t \in \lfloor T \rfloor$, every $\theta_{\lfloor T \rfloor} \in \Theta_T$, and every $\theta^\star_{\lfloor T \rfloor} \in \Theta_T$, the vector $\blambda^\infty_t\big(\theta_{\lfloor t \rfloor}\big)$ is non-negative and
\begin{equation}\label{eq:massBounds}
\bone_M^\top \blambda^\infty_t\big(\theta_{\lfloor t \rfloor}\big) \;\leq\; 1 + t .
\end{equation}
\end{lemma}
\begin{proof}
\emph{Non-negativity.} Every vector produced by \eqref{rec:filter_asym} is non-negative, since $\bpi_0(\theta_0)$, $\bnu_t(\theta^\star_{\lfloor t \rfloor})$, $\bq(\theta_t)$, $\bone_M - \bq(\theta_t)$, and $\mathbf{K}_{\bar{\bx}}(\theta_t)$ are.

\emph{The mass identity and the upper bound.} We sum \eqref{rec:filter_asym} over the compartments. The prediction step preserves total mass, $\mathbf{K}_{\bar{\bx}}(\theta_t)$ being stochastic, so that the predicted mass equals $\bone_M^\top \blambda^\infty_{t-1}(\theta_{\lfloor t-1 \rfloor})$, while the update step removes the reported part $\bmu^\infty_t(\theta_{\lfloor t \rfloor})$ of that mass and adds $\bnu_t(\theta^\star_{\lfloor t \rfloor})$ in its place. Hence
\begin{equation}\label{eq:massIdentity}
\bone_M^\top \blambda^\infty_t\big(\theta_{\lfloor t \rfloor}\big) = \bone_M^\top \blambda^\infty_{t-1}\big(\theta_{\lfloor t-1 \rfloor}\big) + \bone_M^\top \bnu_t\big(\theta^\star_{\lfloor t \rfloor}\big) - \bone_M^\top \bmu^\infty_t\big(\theta_{\lfloor t \rfloor}\big) .
\end{equation}
The last term is non-negative, and $\bone_M^\top \bnu_t(\theta^\star_{\lfloor t \rfloor}) = \bq(\theta^\star_t)^\top \balpha_t(\theta^\star_{\lfloor t \rfloor}) \leq 1$ because $\bq(\theta^\star_t) \in [0, 1]^M$ and $\balpha_t(\theta^\star_{\lfloor t \rfloor}) \in \mathbb{S}^M$ as the transition kernel in \eqref{rec:DGP_asym} is stochastic. Thus, $\bone_M^\top \blambda^\infty_t \leq \bone_M^\top \blambda^\infty_{t-1} + 1$, and induction from total mass one at $t = 0$ gives the upper bound in \eqref{eq:massBounds}.
\end{proof}

Both recursions carry out the prediction step by applying the map $\mathbf{m}$ defined in \eqref{eq:predictionMap} below to the incoming filter. In this form, the prediction step is the positively homogeneous extension of a Lipschitz map on the simplex to the non-negative cone. The next lemma shows that such an extension is Lipschitz on the whole cone, without any lower bound on the mass that is normalised. This is what allows us to carry out the analysis below pathwise. The obvious alternative is to write the prediction as the normalisation $\bv \mapsto \bar{\bv}$ followed by a bilinear map. However, this only works where the mass stays away from zero.

\begin{lemma}[The prediction map is Lipschitz on the cone]\label{lemma:predictionLipschitz}
Let Assumptions~\ref{ass:compact} and~\ref{ass:continuity} hold, and let $d_{\max}$ be as in Appendix~\ref{sec:L4bounds}. Moreover, let $L_{\mathbf{K}} < \infty$ be a Lipschitz constant of $\theta \mapsto \mathbf{K}_{\bar{\bx}}(\theta)$ on $\Theta$ with respect to the matrix norm in \eqref{eq:infinityNorms}, uniformly over $\bar{\bx} \in \mathbb{S}^M$. Define
\begin{equation}\label{eq:predictionMap}
\mathbf{m}(\bv, \theta) \coloneqq \big[ \bv^\top \mathbf{K}_{\bar{\bv}}(\theta) \big]^\top \quad \text{for } \bv \in [0, \infty)^M \setminus \{\bzeros_M\}, \qquad \mathbf{m}(\bzeros_M, \theta) \coloneqq \bzeros_M .
\end{equation}
Then $\bone_M^\top \mathbf{m}(\bv, \theta) = \bone_M^\top \bv$ and
\begin{equation}\label{eq:predictionLipschitz}
\norm{ \mathbf{m}(\bv, \theta) - \mathbf{m}(\bv', \theta') }_1 \;\leq\; (3 + 2 d_{\max})\, \norm{ \bv - \bv' }_1 + L_{\mathbf{K}}\, \norm{\bv}_1\, \norm{ \theta - \theta' }_2
\end{equation}
for all $\bv, \bv' \in [0, \infty)^M$ and all $\theta, \theta' \in \Theta$.
\end{lemma}
\begin{proof}
\emph{Step 1: the map on the simplex.} For $\bar{\bx} \in \mathbb{S}^M$ let $\mathbf{m}_{\mathbb{S}}(\bar{\bx}, \theta) \coloneqq \big[ \bar{\bx}^\top \mathbf{K}_{\bar{\bx}}(\theta) \big]^\top$. Since $\bar{\bv}$ does not change when $\bv$ is multiplied by a positive scalar, we have $\mathbf{m}(\bv, \theta) = \big( \bone_M^\top \bv \big)\, \mathbf{m}_{\mathbb{S}}(\bar{\bv}, \theta)$ for every $\bv \neq \bzeros_M$. Moreover, $\mathbf{m}_{\mathbb{S}}(\bar{\bx}, \theta) \in \mathbb{S}^M$, because $\mathbf{K}_{\bar{\bx}}(\theta)$ is a stochastic matrix and $\bar{\bx} \in \mathbb{S}^M$. Hence $\norm{\mathbf{m}_{\mathbb{S}}(\bar{\bx}, \theta)}_1 = 1$ and $\bone_M^\top \mathbf{m}(\bv, \theta) = \bone_M^\top \bv$, where the latter holds trivially at $\bv = \bzeros_M$. To show that $\mathbf{m}_{\mathbb{S}}$ is Lipschitz in its first argument, let $\bar{\bx}, \bar{\bx}' \in \mathbb{S}^M$ and decompose $\mathbf{m}_{\mathbb{S}}(\bar{\bx}, \theta) - \mathbf{m}_{\mathbb{S}}(\bar{\bx}', \theta) = \big[ (\bar{\bx} - \bar{\bx}')^\top \mathbf{K}_{\bar{\bx}}(\theta) \big]^\top + \big[ \bar{\bx}'^\top \big( \mathbf{K}_{\bar{\bx}}(\theta) - \mathbf{K}_{\bar{\bx}'}(\theta) \big) \big]^\top$. The $\ell^1$ norm of the first summand is at most $\norm{\bar{\bx} - \bar{\bx}'}_1$, since the rows of a stochastic matrix sum to one. Since $\bar{\bx}'$ is non-negative, the $\ell^1$ norm of the second summand is at most $\norm{\bar{\bx}'}_1 \norm{ \mathbf{K}_{\bar{\bx}}(\theta) - \mathbf{K}_{\bar{\bx}'}(\theta) }_\infty$, with the matrix norm of \eqref{eq:infinityNorms}. It follows from $\norm{\bar{\bx}'}_1 = 1$ and Assumption~\ref{ass:continuity}(b) for the first inequality and from the definition of $d_{\max}$ for the second inequality that
\begin{equation}\label{eq:GLipschitz}
\norm{ \mathbf{m}_{\mathbb{S}}(\bar{\bx}, \theta) - \mathbf{m}_{\mathbb{S}}(\bar{\bx}', \theta) }_1 \;\leq\; \norm{\bar{\bx} - \bar{\bx}'}_1 + \abs{ \bd^\top (\bar{\bx} - \bar{\bx}') } \;\leq\; (1 + d_{\max})\, \norm{\bar{\bx} - \bar{\bx}'}_1 .
\end{equation}
Bounding $\mathbf{m}(\bv, \theta) - \mathbf{m}(\bv, \theta') = \big[ \bv^\top \big( \mathbf{K}_{\bar{\bv}}(\theta) - \mathbf{K}_{\bar{\bv}}(\theta') \big) \big]^\top$ in the same way as the second summand, and using the definition of $L_{\mathbf{K}}$, we obtain for every $\bv \neq \bzeros_M$ that
\begin{equation}
\norm{ \mathbf{m}(\bv, \theta) - \mathbf{m}(\bv, \theta') }_1 \;\leq\; \norm{\bv}_1 \norm{ \mathbf{K}_{\bar{\bv}}(\theta) - \mathbf{K}_{\bar{\bv}}(\theta') }_\infty \;\leq\; L_{\mathbf{K}}\, \norm{\bv}_1\, \norm{\theta - \theta'}_2 ,
\end{equation}
and this bound holds trivially at $\bv = \bzeros_M$. Hence, by the triangle inequality, it suffices to prove \eqref{eq:predictionLipschitz} for $\theta = \theta'$.

\emph{Step 2: the extension to the cone.} Let $\bv, \bv' \in [0, \infty)^M$, and let $\sigma \coloneqq \bone_M^\top \bv$ and $\sigma' \coloneqq \bone_M^\top \bv'$. By symmetry, we may assume that $\sigma \geq \sigma'$. If $\sigma = 0$, then $\bv = \bv' = \bzeros_M$ and both sides of \eqref{eq:predictionLipschitz} vanish. If $\sigma' = 0 < \sigma$, then $\bv' = \bzeros_M$ and $\norm{\mathbf{m}(\bv, \theta) - \mathbf{m}(\bv', \theta)}_1 = \sigma \norm{\mathbf{m}_{\mathbb{S}}(\bar{\bv}, \theta)}_1 = \sigma = \norm{\bv - \bv'}_1$. It remains to consider $\sigma' > 0$. Adding and subtracting $\sigma'\, \mathbf{m}_{\mathbb{S}}(\bar{\bv}, \theta)$, we obtain from $\norm{\mathbf{m}_{\mathbb{S}}(\bar{\bv}, \theta)}_1 = 1$ and \eqref{eq:GLipschitz} that
\begin{equation}\label{eq:coneSplit}
\begin{split}
\norm{ \mathbf{m}(\bv, \theta) - \mathbf{m}(\bv', \theta) }_1
& \;\leq\; (\sigma - \sigma')\, \norm{ \mathbf{m}_{\mathbb{S}}(\bar{\bv}, \theta) }_1 + \sigma'\, \norm{ \mathbf{m}_{\mathbb{S}}(\bar{\bv}, \theta) - \mathbf{m}_{\mathbb{S}}(\bar{\bv}', \theta) }_1\\
& \;\leq\; (\sigma - \sigma') + (1 + d_{\max})\, \sigma'\, \norm{ \bar{\bv} - \bar{\bv}' }_1 .
\end{split}
\end{equation}
To bound the second term, note that $\sigma'\, (\bar{\bv} - \bar{\bv}') = (\sigma' \slash \sigma)\, \bv - \bv' = (\bv - \bv') - \big( (\sigma - \sigma') \slash \sigma \big)\, \bv$, and hence $\sigma' \norm{ \bar{\bv} - \bar{\bv}' }_1 \leq \norm{\bv - \bv'}_1 + (\sigma - \sigma')$. Moreover, $\sigma - \sigma' = \abs{ \norm{\bv}_1 - \norm{\bv'}_1 } \leq \norm{\bv - \bv'}_1$, since both vectors are non-negative. Inserting these two bounds into \eqref{eq:coneSplit} gives $\norm{ \mathbf{m}(\bv, \theta) - \mathbf{m}(\bv', \theta) }_1 \leq \norm{\bv - \bv'}_1 + 2 (1 + d_{\max}) \norm{\bv - \bv'}_1 = (3 + 2 d_{\max}) \norm{\bv - \bv'}_1$, which is \eqref{eq:predictionLipschitz} for $\theta = \theta'$.
\end{proof}

The next two lemmas form the deterministic core of this subsection. Lemma~\ref{lemma:massLipschitzFiniteN} extends the non-negativity and the upper mass bound of Lemma~\ref{lemma:massBounds} to the finite-$N$ filter and shows that the filters and their emissions are Lipschitz in the parameter. Lemma~\ref{lemma:pathwiseError} unrolls the error recursion that results from Lemma~\ref{lemma:predictionLipschitz} and the additive structure in \eqref{eq:additiveNoise}, with explicit constants. Neither lemma involves an exceptional event, and neither requires the total mass of the finite-$N$ filter to be bounded away from zero.

\begin{lemma}[Mass bound and Lipschitz continuity]\label{lemma:massLipschitzFiniteN}
Let Assumptions~\ref{ass:compact},~\ref{ass:continuity}, and~\ref{ass:support} hold. Then there are constants $L_1, \ldots, L_T < \infty$, none depending on $N$, on the data, or on the data-generating parameter, such that the following hold for every realisation of the data. The constants are defined explicitly in \eqref{eq:LambdaRecursion} in the proof.
\begin{itemize}
\item[(i)] For every $t \in \lfloor T \rfloor$ and every $\theta_{\lfloor T \rfloor} \in \Theta_T$, the vector $\blambda^N_{t}(\theta_{\lfloor t \rfloor}) \oslash N$ lies in $[0, \infty)^M$ and satisfies
\begin{equation}\label{eq:massBothBounds}
\bone_M^\top \big( \blambda^N_{t}(\theta_{\lfloor t \rfloor}) \oslash N \big) \;\leq\; 1 + t .
\end{equation}
\item[(ii)] For every $t \in \lceil T \rceil$ the four maps
\begin{equation}\label{eq:fourMaps}
\begin{split}
& \theta_{\lfloor t \rfloor} \mapsto \blambda^N_t\big(\theta_{\lfloor t \rfloor}\big) \oslash N,
\qquad
\theta_{\lfloor t \rfloor} \mapsto \blambda^\infty_t\big(\theta_{\lfloor t \rfloor}\big),\\
& \theta_{\lfloor t \rfloor} \mapsto \bmu^N_t\big(\theta_{\lfloor t \rfloor}\big) \oslash N,
\qquad
\theta_{\lfloor t \rfloor} \mapsto \bmu^\infty_t\big(\theta_{\lfloor t \rfloor}\big)
\end{split}
\end{equation}
are $L_t$-Lipschitz from $\big(\Theta_T, \operatorname{dist}_t\big)$ to $\big(\mathbb{R}^M, \norm{\cdot}_1\big)$.
\end{itemize}
\end{lemma}

\begin{lemma}[Pathwise error bounds]\label{lemma:pathwiseError}
Let Assumptions~\ref{ass:compact},~\ref{ass:continuity}, and~\ref{ass:support} hold, let $d_{\max}$ be as in Appendix~\ref{sec:L4bounds}, and define $a_0 \coloneqq 0$ and
\begin{equation}\label{eq:aAndB}
a_t \coloneqq 1 + M (3 + 2 d_{\max})\, a_{t-1} \;=\; \sum_{s = 0}^{t - 1} \big( M (3 + 2 d_{\max}) \big)^{s} \qquad \text{for } t \in \lceil T \rceil .
\end{equation}
Then $\mathbf{r}_0 \equiv \bzeros_M$ and, for every realisation of the data and every $t \in \lceil T \rceil$,
\begin{equation}\label{eq:pathwiseBounds}
\norm{\mathbf{r}_{t|t-1}}_{\sup} \;\leq\; a_t\, \varepsilon_{\mathrm{tot}},
\qquad
\norm{\mathbf{r}_t}_{\sup} \;\leq\; a_t\, \varepsilon_{\mathrm{tot}},
\qquad
\norm{\mathbf{r}^{\bmu}_t}_{\sup} \;\leq\; a_t\, \varepsilon_{\mathrm{tot}},
\end{equation}
where $\varepsilon_{\mathrm{tot}}$ is defined in \eqref{eq:localErrors}.
\end{lemma}

\begin{proof}[Proof of Lemma~\ref{lemma:massLipschitzFiniteN}]
\emph{Claim (i).} As recorded at the beginning of Appendix~\ref{sec:wellDefined}, every vector produced by the recursion of Section~\ref{sec:PAL} is non-negative, since $\bpi_0(\theta_0)$, $\by^N_t$, $\bq(\theta_t)$, $\bone_M - \bq(\theta_t)$, and $\mathbf{K}_{\bar{\bx}}(\theta_t)$ are. This argument uses no property of the data beyond $\by^N_t \in \mathbb{N}_0^M$, and hence the non-negativity holds for every realisation. For the mass bound, note first that the prediction step preserves the total mass, by Lemma~\ref{lemma:predictionLipschitz}. Suppressing the argument $\theta_{\lfloor t \rfloor}$, the update step of the recursion in Section~\ref{sec:PAL} reads $\blambda^N_t = \by^N_t + \blambda^N_{t \vert t-1} - \bmu^N_t$. Summing over the compartments and dividing by $N$ therefore gives
\begin{equation}
\bone_M^\top \big( \blambda^N_t(\theta_{\lfloor t \rfloor}) \oslash N \big) = \bone_M^\top \big( \blambda^N_{t-1}(\theta_{\lfloor t-1 \rfloor}) \oslash N \big) + \bone_M^\top \big( \by^N_t \oslash N \big) - \bone_M^\top \big( \bmu^N_t(\theta_{\lfloor t \rfloor}) \oslash N \big) .
\end{equation}
The last term is non-negative. Moreover, $\bone_M^\top \by^N_t \leq \bone_M^\top \bx_t = N$, since the reported counts in \eqref{eq:prevalence_emission} are bounded by the compartment counts. Hence the normalised mass grows by at most one in each step. Since it equals one at time zero, induction gives \eqref{eq:massBothBounds} for every realisation of the data.

\emph{The constants.} Let $L_{\bpi_0}$ be a Lipschitz constant of $\bpi_0$ from $\big(\Theta_{\mathrm{init}}, \norm{\cdot}_2\big)$ to $\big(\mathbb{R}^M, \norm{\cdot}_1\big)$, and let $L_{\bq}$ be a Lipschitz constant of $\bq$ from $\big(\Theta, \norm{\cdot}_2\big)$ to $\big(\mathbb{R}^M, \norm{\cdot}_\infty\big)$. Both are finite by Assumptions~\ref{ass:compact} and~\ref{ass:continuity}. With $d_{\max}$ as in Appendix~\ref{sec:L4bounds} and $L_{\mathbf{K}}$ as in Lemma~\ref{lemma:predictionLipschitz}, we set $L_0 \coloneqq L_{\bpi_0}$ and
\begin{equation}\label{eq:LambdaRecursion}
L_t \coloneqq (3 + 2 d_{\max})\, L_{t-1} + t \big( L_{\mathbf{K}} + L_{\bq} \big) \qquad \text{for } t \in \lceil T \rceil .
\end{equation}
These constants depend only on the model and on $t$. In particular, they depend neither on $N$, nor on the data, nor on the data-generating parameter.

\emph{Claim (ii).} We show by induction over $t \in \lfloor T \rfloor$ that the two filter maps in \eqref{eq:fourMaps} are $L_t$-Lipschitz from $\big(\Theta_T, \operatorname{dist}_t\big)$ to $\big(\mathbb{R}^M, \norm{\cdot}_1\big)$, and we obtain the same for the two emission maps along the way. At $t = 0$, both filter maps equal $\theta_0 \mapsto \bpi_0(\theta_0)$, which is $L_0$-Lipschitz, since $\operatorname{dist}_0\big(\theta_{\lfloor 0 \rfloor}, \theta'_{\lfloor 0 \rfloor}\big) = \norm{\theta_0 - \theta'_0}_2$. Now let $t \in \lceil T \rceil$, assume that the claim holds at $t - 1$, and let $\theta_{\lfloor T \rfloor}, \theta'_{\lfloor T \rfloor} \in \Theta_T$. We abbreviate $\varpi \coloneqq \operatorname{dist}_t\big(\theta_{\lfloor t \rfloor}, \theta'_{\lfloor t \rfloor}\big)$, and we let $\mathbf{h}_{t-1}\big(\theta_{\lfloor t-1 \rfloor}\big)$ stand for either $\blambda^N_{t-1}\big(\theta_{\lfloor t-1 \rfloor}\big) \oslash N$ or $\blambda^\infty_{t-1}\big(\theta_{\lfloor t-1 \rfloor}\big)$. Since $\operatorname{dist}_{t-1} \leq \operatorname{dist}_t$, the induction hypothesis gives $\norm{\mathbf{h}_{t-1}(\theta_{\lfloor t-1 \rfloor}) - \mathbf{h}_{t-1}(\theta'_{\lfloor t-1 \rfloor})}_1 \leq L_{t-1}\, \varpi$. Moreover, $\mathbf{h}_{t-1}$ is non-negative with total mass at most $t$, by Lemma~\ref{lemma:massBounds} and claim (i), and hence $\norm{\mathbf{h}_{t-1}(\theta_{\lfloor t-1 \rfloor})}_1 \leq t$. In both recursions, the predicted vector is $\mathbf{h}_{t|t-1}\big(\theta_{\lfloor t \rfloor}\big) \coloneqq \mathbf{m}\big(\mathbf{h}_{t-1}(\theta_{\lfloor t-1 \rfloor}), \theta_t\big)$, since dividing by $N$ does not change the normalised vector. It follows from \eqref{eq:predictionLipschitz} for the first inequality and from the two previous bounds and $\norm{\theta_t - \theta'_t}_2 \leq \varpi$ for the second inequality that
\begin{equation}\label{eq:predictedLipschitz}
\begin{split}
\norm{\mathbf{h}_{t|t-1}(\theta_{\lfloor t \rfloor}) - \mathbf{h}_{t|t-1}(\theta'_{\lfloor t \rfloor})}_1
& \;\leq\; (3 + 2 d_{\max})\, \norm{\mathbf{h}_{t-1}(\theta_{\lfloor t-1 \rfloor}) - \mathbf{h}_{t-1}(\theta'_{\lfloor t-1 \rfloor})}_1\\
& \qquad + L_{\mathbf{K}}\, \norm{\mathbf{h}_{t-1}(\theta_{\lfloor t-1 \rfloor})}_1 \norm{\theta_t - \theta'_t}_2\\
& \;\leq\; \big( (3 + 2 d_{\max})\, L_{t-1} + t L_{\mathbf{K}} \big)\, \varpi .
\end{split}
\end{equation}
Since $\mathbf{m}$ preserves the total mass, $\mathbf{h}_{t|t-1}$ is non-negative with $\norm{\mathbf{h}_{t|t-1}(\theta'_{\lfloor t \rfloor})}_1 \leq t$ as well. The emission map at time $t$ is $\theta_{\lfloor t \rfloor} \mapsto \bq(\theta_t) \odot \mathbf{h}_{t|t-1}(\theta_{\lfloor t \rfloor})$, and the filter map at time $t$ is $\theta_{\lfloor t \rfloor} \mapsto \mathbf{c} + \big(\bone_M - \bq(\theta_t)\big) \odot \mathbf{h}_{t|t-1}(\theta_{\lfloor t \rfloor})$, where $\mathbf{c}$ equals $\by^N_t \oslash N$ or $\bnu_t(\theta^\star_{\lfloor t \rfloor})$, respectively. The vector $\mathbf{c}$ does not depend on the candidate parameter and cancels in differences; this is once more the additive structure of \eqref{eq:additiveNoise}. Let $\mathbf{w}$ be either $\bq$ or $\bone_M - \bq$. The entries of $\mathbf{w}$ lie in $[0, 1]$, and $\norm{\mathbf{w}(\theta_t) - \mathbf{w}(\theta'_t)}_\infty = \norm{\bq(\theta_t) - \bq(\theta'_t)}_\infty \leq L_{\bq}\, \varpi$. Adding and subtracting $\mathbf{w}(\theta_t) \odot \mathbf{h}_{t|t-1}(\theta'_{\lfloor t \rfloor})$, it follows from these two facts and $\norm{\bv \odot \bv'}_1 \leq \norm{\bv}_\infty \norm{\bv'}_1$ for $\bv, \bv' \in \mathbb{R}^M$ for the first inequality and from \eqref{eq:predictedLipschitz} and $\norm{\mathbf{h}_{t|t-1}(\theta'_{\lfloor t \rfloor})}_1 \leq t$ for the second inequality that
\begin{equation}
\begin{split}
& \norm{\mathbf{w}(\theta_t) \odot \mathbf{h}_{t|t-1}(\theta_{\lfloor t \rfloor}) - \mathbf{w}(\theta'_t) \odot \mathbf{h}_{t|t-1}(\theta'_{\lfloor t \rfloor})}_1\\
& \quad \;\leq\; \norm{\mathbf{h}_{t|t-1}(\theta_{\lfloor t \rfloor}) - \mathbf{h}_{t|t-1}(\theta'_{\lfloor t \rfloor})}_1 + L_{\bq}\, \varpi\, \norm{\mathbf{h}_{t|t-1}(\theta'_{\lfloor t \rfloor})}_1\\
& \quad \;\leq\; \big( (3 + 2 d_{\max})\, L_{t-1} + t L_{\mathbf{K}} + t L_{\bq} \big)\, \varpi \;=\; L_t\, \varpi .
\end{split}
\end{equation}
With $\mathbf{w} = \bq$, this shows that the two emission maps at time $t$ are $L_t$-Lipschitz, and with $\mathbf{w} = \bone_M - \bq$ that the two filter maps at time $t$ are $L_t$-Lipschitz. This proves claim (ii) at time $t$.
\end{proof}
\begin{proof}[Proof of Lemma~\ref{lemma:pathwiseError}]
Both recursions start from the same point, namely $\blambda^N_0(\theta_{\lfloor 0 \rfloor}) \oslash N = \bpi_0(\theta_0) = \blambda^\infty_0(\theta_{\lfloor 0 \rfloor})$. Hence $\mathbf{r}_0 \equiv \bzeros_M$, and since $\mathbf{r}_0$ is the only error defined at time zero, \eqref{eq:pathwiseBounds} holds at $t = 0$ with $a_0 = 0$. Now let $t \in \lceil T \rceil$ and assume that $\norm{\mathbf{r}_{t-1}}_{\sup} \leq a_{t-1} \varepsilon_{\mathrm{tot}}$. The prediction steps of the two recursions apply $\mathbf{m}(\cdot, \theta_t)$ to $\blambda^N_{t-1}(\theta_{\lfloor t-1 \rfloor}) \oslash N$ and to $\blambda^\infty_{t-1}(\theta_{\lfloor t-1 \rfloor})$, respectively, which are non-negative by Lemma~\ref{lemma:massLipschitzFiniteN}(i) and Lemma~\ref{lemma:massBounds}; for the former, recall that dividing by $N$ does not change the normalised vector. Hence it follows from $\norm{\cdot}_\infty \leq \norm{\cdot}_1 \leq M \norm{\cdot}_\infty$ on $\mathbb{R}^M$ for the first and the last inequality and from \eqref{eq:predictionLipschitz} for the second inequality that
\begin{equation}
\begin{split}
\norm{ \mathbf{r}_{t|t-1}\big(\theta_{\lfloor t \rfloor}\big) }_\infty
& \;\leq\; \norm{ \mathbf{r}_{t|t-1}\big(\theta_{\lfloor t \rfloor}\big) }_1 \;\leq\; (3 + 2 d_{\max}) \norm{ \mathbf{r}_{t-1}\big(\theta_{\lfloor t-1 \rfloor}\big) }_1\\
& \;\leq\; M (3 + 2 d_{\max}) \norm{ \mathbf{r}_{t-1}\big(\theta_{\lfloor t-1 \rfloor}\big) }_\infty
\end{split}
\end{equation}
for every $\theta_{\lfloor T \rfloor} \in \Theta_T$. 
Taking suprema over $\Theta_T$ and applying the induction hypothesis yields 
$$
\norm{\mathbf{r}_{t|t-1}}_{\sup} \leq M (3 + 2 d_{\max}) a_{t-1} \varepsilon_{\mathrm{tot}} \leq a_{t} \varepsilon_{\mathrm{tot}},
$$
as $a_t = 1+M (3 + 2 d_{\max})a_{t-1}$. Moreover, $\bq(\theta_t) \in [0, 1]^M$ and $\norm{\boldsymbol{\varepsilon}_t}_\infty \leq \varepsilon_{\mathrm{tot}}$. Hence \eqref{eq:additiveNoise} gives 
$$
\norm{\mathbf{r}_t}_{\sup} \leq \norm{\boldsymbol{\varepsilon}_t}_\infty + \norm{\mathbf{r}_{t|t-1}}_{\sup} \leq (1+M (3 + 2 d_{\max}) a_{t-1}) \varepsilon_{\mathrm{tot}}=a_{t} \varepsilon_{\mathrm{tot}}.
$$
Finally, $\mathbf{r}^{\bmu}_t(\theta_{\lfloor t \rfloor}) = \bq(\theta_t) \odot \mathbf{r}_{t|t-1}(\theta_{\lfloor t \rfloor})$ by \eqref{eq:additiveNoise} and $\bq(\theta_t) \in [0, 1]^M$, so that $\norm{\mathbf{r}^{\bmu}_t}_{\sup} \leq \norm{\mathbf{r}_{t|t-1}}_{\sup} \leq a_t \varepsilon_{\mathrm{tot}}$. This is \eqref{eq:pathwiseBounds} at time $t$ and completes the induction. The only property of the data that we used is $\norm{\boldsymbol{\varepsilon}_t}_\infty \leq \varepsilon_{\mathrm{tot}}$, which holds by definition of $\varepsilon_{\mathrm{tot}}$, and hence the bounds hold for every realisation.
\end{proof}

The lemmas above share the work as follows. Lemma~\ref{lemma:predictionLipschitz} is the only place where we analyse the prediction step, and it is the reason why the whole argument is pathwise. Lemma~\ref{lemma:massBounds} bounds the mass of the limiting filter, and Lemma~\ref{lemma:massLipschitzFiniteN}(i) bounds that of the finite-$N$ filter. These upper bounds make the filters Lipschitz in the parameter, and thereby the suprema in \eqref{eq:pathwiseBounds} measurable. Lemma~\ref{lemma:pathwiseError} then unrolls the error recursion. All of these arguments are deterministic. This allows us to control the suprema over $\Theta_T$ in \eqref{eq:pathwiseBounds} by the single scalar $\varepsilon_{\mathrm{tot}}$, so that no chaining or entropy argument is needed anywhere in the proof of Theorem~\ref{theorem:main}. It remains to derive a rate for $\varepsilon_{\mathrm{tot}}$.

\begin{proposition}[Uniform $L^4$ bounds for the PAL output]\label{prop:L4_PAL_local}
Let Assumptions~\ref{ass:compact},~\ref{ass:continuity}, and~\ref{ass:support} hold. Then there is a $\tilde{\psi} < \infty$, not depending on $N$ or on the data-generating parameter, such that
\begin{equation}\label{eq:L4localLambda}
\begin{split}
& \normiii[\big]{ \varepsilon_{\mathrm{tot}} }_4 \;\leq\; \tilde{\psi}\, N^{-\frac{1}{2}},\\
& \normiii[\big]{ \norm{\mathbf{r}_t}_{\sup} }_4 \;\leq\; \tilde{\psi}\, N^{-\frac{1}{2}},\\
& \normiii[\big]{ \norm{\mathbf{r}^{\bmu}_t}_{\sup} }_4 \;\leq\; \tilde{\psi}\, N^{-\frac{1}{2}},\\
& \normiii[\big]{ r^{\bmu}_N }_4 \;\leq\; \tilde{\psi}\, N^{-\frac{1}{2}},
\end{split}
\end{equation}
for every $t \in \lceil T \rceil$, where $r^{\bmu}_N \coloneqq \max_{s \in \lceil T \rceil} \norm{\mathbf{r}^{\bmu}_s}_{\sup}$.
\end{proposition}

\begin{proof}
\emph{Step 1: the data term.} Apply \eqref{eq:L4boundYt} of Proposition~\ref{prop:L4_DGP} with $\bof = \be_i$, which satisfies $\norm{\bof}_\infty \leq 1$; this gives $\normiii{\boldsymbol{\varepsilon}^{(i)}_t}_4 \leq \sqrt[4]{6}\, N^{-1 \slash 2} (1 + \xi_t)$ for every $i$ and every $t$. Since $\norm{\boldsymbol{\varepsilon}_t}_\infty \leq \sum_{i = 1}^{M} \abs{\boldsymbol{\varepsilon}^{(i)}_t}$, the Minkowski inequality gives the first bound in \eqref{eq:L4localLambda} with $\tilde{\psi}_T \coloneqq M \sqrt[4]{6} \sum_{t = 1}^{T} (1 + \xi_t)$ in place of $\tilde{\psi}$. Two uniformity remarks are in order. First, $\varepsilon_{\mathrm{tot}}$ involves no candidate parameter, so no supremum over $\Theta_T$ has to be controlled here. Secondly, $\varepsilon_{\mathrm{tot}}$ does involve the data-generating parameter, through the law of the data and through the centring $\bnu_t(\theta^\star_{\lfloor t \rfloor})$, but the constants $\xi_t$ of Proposition~\ref{prop:L4_DGP} are built from $M$, $T$, and $d_{\max}$ alone, so $\tilde{\psi}_T$ is free of $\theta^\star_{\lfloor T \rfloor}$.

\emph{Step 2: the error terms.} By Lemma~\ref{lemma:pathwiseError}, $\norm{\mathbf{r}_t}_{\sup} \leq a_t \varepsilon_{\mathrm{tot}}$ and $\norm{\mathbf{r}^{\bmu}_t}_{\sup} \leq a_t \varepsilon_{\mathrm{tot}}$ for every realisation of the data and every $t \in \lceil T \rceil$, so there is no exceptional event to discard. Hence Step~1 gives $\normiii[\big]{ \norm{\mathbf{r}_t}_{\sup} }_4 \leq a_t\, \tilde{\psi}_T N^{-1 \slash 2}$ and $\normiii[\big]{ \norm{\mathbf{r}^{\bmu}_t}_{\sup} }_4 \leq a_t\, \tilde{\psi}_T N^{-1 \slash 2}$. The sequence $a_t$ in \eqref{eq:aAndB} is non-decreasing with $a_1 = 1$. Since $r^{\bmu}_N \leq a_T \varepsilon_{\mathrm{tot}}$ by Lemma~\ref{lemma:pathwiseError} and $a_t$ is non-decreasing, Step~1 also gives $\normiii[\big]{ r^{\bmu}_N }_4 \leq a_T\, \tilde{\psi}_T N^{-1 \slash 2}$. Therefore \eqref{eq:L4localLambda} holds with $\tilde{\psi} \coloneqq a_T\, \tilde{\psi}_T$, which depends neither on $N$ nor on $\theta^\star_{\lfloor T \rfloor}$, since neither $a_T$ nor $\tilde{\psi}_T$ does.
\end{proof}

The proof of Proposition~\ref{prop:selfBounding} below takes logarithms of the finite-$N$ reported rates, and therefore needs those rates to be bounded away from zero, simultaneously in the time point, the compartment, and the candidate parameter. Note that for a degenerate pair the finite-$N$ reported rate vanishes identically, by Lemma~\ref{lemma:degeneratePairs}, and the coordinate never enters a logarithm at all. On the active pairs, Lemma~\ref{lemma:uniformLowerBounds} provides such a bound for the limiting rates only, and no bound valid for every realisation of the data is possible, since a reported count may well be zero. What is available is a bound on an event of probability tending to one, because by Proposition~\ref{prop:L4_PAL_local} the finite-$N$ rates are uniformly within $\mathcal{O}^\star_{\mathbb{P}}\big(N^{-1 \slash 2}\big)$ of the limiting ones. Note that neither Lemma~\ref{lemma:pathwiseError} nor Proposition~\ref{prop:L4_PAL_local} relies on the positivity of the finite-$N$ \emph{reported} rates, which is established only in the next lemma. Hence the argument is not circular.

\begin{lemma}[Reported rates at finite $N$]\label{lemma:positiveRatesFiniteN}
Let Assumptions~\ref{ass:compact},~\ref{ass:continuity}, and~\ref{ass:support} hold, and let $\mathcal{E}_N$ be the event on which $\big( \bmu^N_t(\theta_{\lfloor t \rfloor}) \oslash N \big)^{(i)} \geq c_{\bmu} \slash 2$ for every $(t, i) \in \mathcal{I}$ and every $\theta_{\lfloor T \rfloor} \in \Theta_T$. Then $\mathbb{P}^{\theta^\star_{\lfloor T \rfloor}}\big(\mathcal{E}_N\big) \to 1$, uniformly over the data-generating parameter.
\end{lemma}

\begin{proof}
By \eqref{eq:localErrors} and Lemma~\ref{lemma:uniformLowerBounds}, $\big( \bmu^N_t(\theta_{\lfloor t \rfloor}) \oslash N \big)^{(i)} \geq \bmu^{\infty}_t\big(\theta_{\lfloor t \rfloor}\big)^{(i)} - \norm{\mathbf{r}^{\bmu}_t}_{\sup} \geq c_{\bmu} - r^{\bmu}_N$ simultaneously for all $\theta_{\lfloor T \rfloor}$ and all $(t, i) \in \mathcal{I}$. Hence the complement of $\mathcal{E}_N$ is contained in the event that $r^{\bmu}_N$ of Proposition~\ref{prop:L4_PAL_local} exceeds $c_{\bmu} \slash 2$. By Proposition~\ref{prop:L4_PAL_local}, $\normiii[\big]{ r^{\bmu}_N }_4 \leq \tilde{\psi} N^{-1 \slash 2}$, and Markov's inequality applied to $\big( r^{\bmu}_N \big)^4$ gives
\begin{equation}\label{eq:markovEN}
\mathbb{P}^{\theta^\star_{\lfloor T \rfloor}}\big(\mathcal{E}_N^{\mathrm{c}}\big) \leq \mathbb{P}^{\theta^\star_{\lfloor T \rfloor}}\Big( \big( r^{\bmu}_N \big)^4 \geq \big( c_{\bmu} \slash 2 \big)^4 \Big) \leq \frac{\normiii[\big]{ r^{\bmu}_N }_4^4}{\big( c_{\bmu} \slash 2 \big)^4} \leq \big( 2 \tilde{\psi} N^{-1 \slash 2} \big/ c_{\bmu} \big)^4 ,
\end{equation}
which tends to zero as $N\to \infty$ and does not depend on $\theta^\star_{\lfloor T \rfloor}$.
\end{proof}

We turn to the deterministic half of the argument and record the comparison between the Poisson Kullback--Leibler divergence and a squared distance, which is what allows $-\mathcal{C}_T$ to be used as a yardstick.

\begin{lemma}[The divergence controls the discrepancy of the emissions]\label{lemma:klQuadraticMain}
Let Assumptions~\ref{ass:compact}, \ref{ass:continuity}, and~\ref{ass:support} hold. Then 
$$\sup_{\theta_{\lfloor T \rfloor},\theta^\star_{\lfloor T \rfloor} \in \Theta_T} -\mathcal{C}_T\big(\theta_{\lfloor T \rfloor}, \theta^\star_{\lfloor T \rfloor}\big) \leq C_{\max} \coloneqq (1 + T)^3\, \abs{\mathcal{I}} \big/ \big( 2 c_{\bmu}^2 \big)$$
on $\Theta_T \times \Theta_T$ and, with $C_{\mathrm{KL}} \coloneqq 2 \sqrt{(1 + T)\, \abs{\mathcal{I}}}$, for every $\theta_{\lfloor T \rfloor} \in \Theta_T$ and every $\theta^\star_{\lfloor T \rfloor} \in \Theta_T$,
\begin{equation}\label{eq:l1vsCT}
\sum_{t = 1}^{T} \norm{ \bmu^\infty_t\big(\theta_{\lfloor t \rfloor}\big) - \bnu_t\big(\theta^\star_{\lfloor t \rfloor}\big) }_1 \;\leq\; C_{\mathrm{KL}} \sqrt{ -\mathcal{C}_T\big(\theta_{\lfloor T \rfloor}, \theta^\star_{\lfloor T \rfloor}\big) } .
\end{equation}
\end{lemma}
\begin{proof}
\emph{Step 1: a two-sided quadratic bound for the Poisson divergence.} Fix $\mu_{\max} > 0$ and $c \in (0, \mu_{\max}]$. We show that
\begin{equation}\label{eq:klQuadraticMain}
\mathbf{KL}\big(\Pois(x) \Vert \Pois(y)\big) \geq \frac{(y - x)^2}{4 \mu_{\max}} \qquad \text{for } x, y \in [0, \mu_{\max}] ,
\end{equation}
and that, if in addition $x, y \geq c > 0$, then
\begin{equation}\label{eq:klQuadraticUpperMain}
\mathbf{KL}\big(\Pois(x) \Vert \Pois(y)\big) \leq \frac{\mu_{\max}}{2 c^2} (y - x)^2 .
\end{equation}
For the lower bound, recall that $\mathbf{KL}\big(\Pois(x) \Vert \Pois(y)\big) = y - x + x \log(x \slash y)$ for $x, y > 0$. The concavity of the logarithm gives $\log s \leq s - 1$ for every $s > 0$, the right side being the tangent at $s = 1$. Applied at $s = \sqrt{y \slash x}$ and doubled, this reads $\log(y \slash x) = 2 \log \sqrt{y \slash x} \leq 2 \big( \sqrt{y \slash x} - 1 \big)$. Multiplying by $-x$ gives $x \log(x \slash y) \geq 2 x - 2 \sqrt{x y}$, so that $y - x + x \log(x \slash y) \geq y + x - 2 \sqrt{x y} = \big( \sqrt{y} - \sqrt{x} \big)^2$. The same inequality holds at the boundary, both sides being equal to $y$ when $x = 0$, and the left side being infinite when $x > 0 = y$. Since $x, y \leq \mu_{\max}$ implies $\big( \sqrt{y} + \sqrt{x} \big)^2 \leq 4 \mu_{\max}$, we conclude that $\big( \sqrt{y} - \sqrt{x} \big)^2 = (y - x)^2 \big/ \big( \sqrt{y} + \sqrt{x} \big)^2 \geq (y - x)^2 \slash (4 \mu_{\max})$ whenever $(x, y) \neq (0, 0)$, while at $(0, 0)$ both sides of \eqref{eq:klQuadraticMain} vanish.

For the upper bound, fix $x \in [c, \mu_{\max}]$ and let $g(y) \coloneqq y - x + x \log(x \slash y)$. Then, $g(x) = 0$, $g'(y) = 1 - x \slash y$ vanishes at $y = x$, and $g''(y) = x \slash y^2$. Taylor's theorem with Lagrange remainder about $y = x$ gives $g(y) = \tfrac{1}{2} g''(\zeta) (y - x)^2$ for some $\zeta$ between $x$ and $y$, and $\zeta \geq c$ together with $x \leq \mu_{\max}$ gives $g''(\zeta) = x \slash \zeta^2 \leq \mu_{\max} \slash c^2$, which is \eqref{eq:klQuadraticUpperMain}.

\emph{Step 2: admissibility of $\mu_{\max} = 1 + T$ and $c = c_{\bmu}$, and boundedness of $-\mathcal{C}_T$.} We apply the two bounds coordinatewise with $x = \bnu_t(\theta^\star_{\lfloor t \rfloor})^{(i)}$ and $y = \bmu^{\infty}_t(\theta_{\lfloor t \rfloor})^{(i)}$ for $(t, i) \in \mathcal{I}$. The remaining coordinates contribute nothing to $\mathcal{C}_T$ or to either side of \eqref{eq:l1vsCT}: both vectors vanish outside $\mathcal{S}$ by Assumption~\ref{ass:support}, and both vanish on the degenerate pairs by Lemma~\ref{lemma:degeneratePairs}. Both coordinates lie in $[c_{\bmu}, 1 + T]$: the lower bounds are the second half of \eqref{eq:uniformLowerBounds}; the upper bound for $x$ holds because $\bnu^{(i)}_t \leq \bone_M^\top \bnu_t = \bq(\theta^\star_t)^\top \balpha_t(\theta^\star_{\lfloor t \rfloor}) \leq 1$, and that for $y$ because $\bmu^\infty_t \leq \blambda^\infty_{t|t-1}$ coordinatewise while $\bone_M^\top \blambda^\infty_{t|t-1}(\theta_{\lfloor t \rfloor}) = \bone_M^\top \blambda^\infty_{t-1}(\theta_{\lfloor t-1 \rfloor}) \leq 1 + T$, where the last step follows from Lemma~\ref{lemma:massBounds}. Summing \eqref{eq:klQuadraticUpperMain} over $(t, i) \in \mathcal{I}$, using $\mu_{\max} = 1 + T$ and $c = c_{\bmu}$, and bounding $(y - x)^2$ by $(1 + T)^2$, gives $-\mathcal{C}_T\big(\theta_{\lfloor T \rfloor}, \theta^\star_{\lfloor T \rfloor}\big) \leq C_{\max}$ by \eqref{eq:C_T_def_sumKL} uniformly in both $\theta_{\lfloor T \rfloor}, \theta^\star_{\lfloor T \rfloor}$.

\emph{Step 3: from the divergence to the $\ell^1$ distance.} Summing \eqref{eq:klQuadraticMain} with $\mu_{\max} = 1 + T$ over $(t, i) \in \mathcal{I}$ and recalling \eqref{eq:C_T_def_sumKL},
\begin{equation}
-\mathcal{C}_T\big(\theta_{\lfloor T \rfloor}, \theta^\star_{\lfloor T \rfloor}\big) \;\geq\; \frac{1}{4 (1 + T)} \sum_{(t, i) \in \mathcal{I}} \Big( \bmu^{\infty}_t\big(\theta_{\lfloor t \rfloor}\big)^{(i)} - \bnu_t\big(\theta^\star_{\lfloor t \rfloor}\big)^{(i)} \Big)^2 .
\end{equation}
The left side of \eqref{eq:l1vsCT} is the sum of the $\abs{\mathcal{I}}$ absolute values of these differences, the terms with $(t, i) \notin \mathcal{I}$ vanishing by Lemma~\ref{lemma:degeneratePairs}, so the Cauchy--Schwarz inequality bounds it by $\sqrt{\abs{\mathcal{I}}}$ times the square root of the sum, and hence by $\sqrt{\abs{\mathcal{I}}}\, \sqrt{4 (1 + T)}\, \sqrt{-\mathcal{C}_T\big(\theta_{\lfloor T \rfloor}, \theta^\star_{\lfloor T \rfloor}\big)}$, which is \eqref{eq:l1vsCT} with the stated $C_{\mathrm{KL}}$.
\end{proof}

\begin{lemma}[Exact decomposition of the deviation]\label{lemma:twoTermsDecomposition}
Let Assumptions~\ref{ass:compact}, \ref{ass:continuity}, and~\ref{ass:support} hold. We write $\bnu_t \coloneqq \bnu_t(\theta^\star_{\lfloor t \rfloor})$, and for $(t, i) \in \mathcal{I}$ and $\theta_{\lfloor T \rfloor} \in \Theta_T$ let $\mathbf{r}^{\log}_t(\theta_{\lfloor t \rfloor})^{(i)} \coloneqq \log \big(\bmu^N_t(\theta_{\lfloor t \rfloor}) \oslash N\big)^{(i)} - \log \bmu^\infty_t(\theta_{\lfloor t \rfloor})^{(i)}$ be the error of the emission rates at time $t$ on the logarithmic scale. Then, $\mathbb{P}^{\theta^\star_{\lfloor T \rfloor}}$-almost surely on the event $\mathcal{E}_N$ of Lemma~\ref{lemma:positiveRatesFiniteN}, 
\begin{equation}
\mathcal{R}_N\big(\theta_{\lfloor T \rfloor}\big) = \sum_{(t, i) \in \mathcal{I}} \big[ \chi^{(i)}_t + \upsilon^{(i)}_t \big],
\end{equation}
for every $\theta_{\lfloor T \rfloor} \in \Theta_T$, with
\begin{equation}\label{eq:twoTerms}
\begin{split}
& \chi^{(i)}_t = \boldsymbol{\varepsilon}^{(i)}_t \log \frac{\big(\bmu^N_t(\theta_{\lfloor t \rfloor}) \oslash N\big)^{(i)}}{\big(\bmu^N_t(\theta^\star_{\lfloor t \rfloor}) \oslash N\big)^{(i)}},\\
& \upsilon^{(i)}_t = \bnu^{(i)}_t \big[ \mathbf{r}^{\log}_t(\theta_{\lfloor t \rfloor})^{(i)} - \mathbf{r}^{\log}_t(\theta^\star_{\lfloor t \rfloor})^{(i)} \big] - \big[ \mathbf{r}^{\bmu}_t(\theta_{\lfloor t \rfloor})^{(i)} - \mathbf{r}^{\bmu}_t(\theta^\star_{\lfloor t \rfloor})^{(i)} \big] .
\end{split}
\end{equation}
\end{lemma}
\begin{proof}
All statements hold $\mathbb{P}^{\theta^\star_{\lfloor T \rfloor}}$-almost surely on $\mathcal{E}_N$; we fix $t \in \lceil T \rceil$ and $\theta_{\lfloor T \rfloor} \in \Theta_T$.

\emph{Reduction to the active pairs.} By Lemma~\ref{lemma:degeneratePairs}, if $i \notin \mathcal{S}_t$, then $(\bmu^N_t)^{(i)} = (\bmu^\infty_t)^{(i)} = \bnu^{(i)}_t = 0$ at every parameter and $(\by^N_t)^{(i)} = 0$ almost surely. With the convention $0 \log 0 = 0$, these coordinates contribute nothing to $\ell^N_t$, to the divergence in \eqref{eq:C_T_def_sumKL}, or to any expression below, so every inner product below may be read as a sum over $i \in \mathcal{S}_t$.

\emph{The likelihood increment.} By the definition of $\ell^N_t$ in Section~\ref{sec:PAL}, and since a ratio of two rates is unchanged when both are divided by $N$,
\begin{equation}
\begin{split}
& N^{-1} \big[ \ell^N_t(\theta_{\lfloor t \rfloor}) - \ell^N_t(\theta^\star_{\lfloor t \rfloor}) \big]
= \big(\by^N_t \oslash N\big)^\top \log \Big( \big(\bmu^N_t(\theta_{\lfloor t \rfloor}) \oslash N\big) \oslash \big(\bmu^N_t(\theta^\star_{\lfloor t \rfloor}) \oslash N\big) \Big)\\
& \qquad\qquad - \bone_M^\top \big[ \big(\bmu^N_t(\theta_{\lfloor t \rfloor}) \oslash N\big) - \big(\bmu^N_t(\theta^\star_{\lfloor t \rfloor}) \oslash N\big) \big] .
\end{split}
\end{equation}

\emph{The divergence.} The divergence between products of Poisson distributions is the sum of the coordinatewise divergences $\mathbf{KL}\big(\Pois(x) \Vert \Pois(y)\big) = y - x + x \log(x \slash y)$, so, replacing $\bnu_t$ by $\bmu^\infty_t(\theta^\star_{\lfloor t \rfloor})$ by Lemma~\ref{lemma:identity_infinity_pal},
\begin{equation}
\begin{split}
& \mathbf{KL}\big( \Pois(\bnu_t) \Vert \Pois(\bmu^\infty_t(\theta_{\lfloor t \rfloor})) \big)\\
& \quad = \bone_M^\top \big[ \bmu^\infty_t(\theta_{\lfloor t \rfloor}) - \bmu^\infty_t(\theta^\star_{\lfloor t \rfloor}) \big] - \bnu_t^\top \log \Big( \bmu^\infty_t(\theta_{\lfloor t \rfloor}) \oslash \bmu^\infty_t(\theta^\star_{\lfloor t \rfloor}) \Big) .
\end{split}
\end{equation}

\emph{Adding and rearranging.} Adding the two displays, and adding and subtracting $\bnu_t^\top \log\big( (\bmu^N_t(\theta_{\lfloor t \rfloor}) \oslash N) \oslash (\bmu^N_t(\theta^\star_{\lfloor t \rfloor}) \oslash N) \big)$,
\begin{equation}
\begin{split}
& N^{-1} \big[ \ell^N_t(\theta_{\lfloor t \rfloor}) - \ell^N_t(\theta^\star_{\lfloor t \rfloor}) \big] + \mathbf{KL}\big( \Pois(\bnu_t) \Vert \Pois(\bmu^\infty_t(\theta_{\lfloor t \rfloor})) \big)\\
& \quad = \big( \by^N_t \oslash N - \bnu_t \big)^\top \log \Big( \big(\bmu^N_t(\theta_{\lfloor t \rfloor}) \oslash N\big) \oslash \big(\bmu^N_t(\theta^\star_{\lfloor t \rfloor}) \oslash N\big) \Big)\\
& \qquad + \bnu_t^\top \Big[ \log \Big( \big(\bmu^N_t(\theta_{\lfloor t \rfloor}) \oslash N\big) \oslash \big(\bmu^N_t(\theta^\star_{\lfloor t \rfloor}) \oslash N\big) \Big) - \log \Big( \bmu^\infty_t(\theta_{\lfloor t \rfloor}) \oslash \bmu^\infty_t(\theta^\star_{\lfloor t \rfloor}) \Big) \Big]\\
& \qquad - \bone_M^\top \mathbf{r}^{\bmu}_t(\theta_{\lfloor t \rfloor}) + \bone_M^\top \mathbf{r}^{\bmu}_t(\theta^\star_{\lfloor t \rfloor}) ,
\end{split}
\end{equation}
the four $\bone_M^\top$-terms having regrouped by parameter value into the last line by the definition \eqref{eq:localErrors} of $\mathbf{r}^{\bmu}_t$. The first term on the right is $\sum_{i \in \mathcal{S}_t} \chi^{(i)}_t$, again by \eqref{eq:localErrors}. In the second term, the $i$-th coordinate of the bracket regroups by parameter value into $\big[ \log \big(\bmu^N_t(\theta_{\lfloor t \rfloor}) \oslash N\big)^{(i)} - \log \bmu^\infty_t(\theta_{\lfloor t \rfloor})^{(i)} \big] - \big[ \log \big(\bmu^N_t(\theta^\star_{\lfloor t \rfloor}) \oslash N\big)^{(i)} - \log \bmu^\infty_t(\theta^\star_{\lfloor t \rfloor})^{(i)} \big] = \mathbf{r}^{\log}_t(\theta_{\lfloor t \rfloor})^{(i)} - \mathbf{r}^{\log}_t(\theta^\star_{\lfloor t \rfloor})^{(i)}$, so the second and third terms together are $\sum_{i \in \mathcal{S}_t} \upsilon^{(i)}_t$.

\emph{Summing over time.} Summing the resulting per-time-point identity over $t \in \lceil T \rceil$ and recalling \eqref{eq:RNdef} and \eqref{eq:C_T_def_sumKL} gives the claim.
\end{proof}

We can now state the main inequality of this subsection. It bounds the deviation $\mathcal{R}_N$ of \eqref{eq:RNdef} not by a constant but by the square root of $-\mathcal{C}_T$, the very quantity whose smallness is at issue at a maximiser over a class containing the truth, and it does so simultaneously over the whole parameter space.

\begin{proposition}[Self-bounding likelihood-ratio inequality]\label{prop:selfBounding}
Let Assumptions~\ref{ass:compact},~\ref{ass:continuity}, and~\ref{ass:support} hold. Then there is a random variable $\Xi_N$ such that $\Xi_N$ and the random variable $r^{\bmu}_N$ of Proposition~\ref{prop:L4_PAL_local} are both $\mathcal{O}^\star_{\mathbb{P}}\big(N^{-1 \slash 2}\big)$, neither depends on the candidate parameter, and on the event $\mathcal{E}_N$ of Lemma~\ref{lemma:positiveRatesFiniteN}
\begin{equation}\label{eq:selfBounding}
\abs{\mathcal{R}_N\big(\theta_{\lfloor T \rfloor}\big)} \;\leq\; \Xi_N \Big[ \sqrt{-\mathcal{C}_T\big(\theta_{\lfloor T \rfloor}, \theta^\star_{\lfloor T \rfloor}\big)} + r^{\bmu}_N \Big] ,
\end{equation}
simultaneously for all $\theta_{\lfloor T \rfloor} \in \Theta_T$.
\end{proposition}
\begin{proof}
Throughout, $\bnu_t = \bnu_t(\theta^\star_{\lfloor t \rfloor})$ as in Lemma~\ref{lemma:twoTermsDecomposition}, and we recall from Lemma~\ref{lemma:identity_infinity_pal} that $\bmu^\infty_t(\theta^\star_{\lfloor t \rfloor}) = \bnu_t$, so that $\mathcal{R}_N(\theta^\star_{\lfloor T \rfloor}) = 0$.

\emph{Step 1: an exact decomposition of $\mathcal{R}_N$.} 
Lemma~\ref{lemma:twoTermsDecomposition} gives us the following decomposition of $\mathcal{R}_N$
\begin{equation}
\mathcal{R}_N\big(\theta_{\lfloor T \rfloor}\big) = \sum_{(t, i) \in \mathcal{I}} \big[ \chi^{(i)}_t + \upsilon^{(i)}_t \big].
\end{equation}

\emph{Step 2: two yardsticks.} Two quantities recur below, $\Sigma$ and the random variable $r^{\bmu}_N$ of Proposition~\ref{prop:L4_PAL_local}:
\begin{equation}\label{eq:SigmaVarsigma}
\begin{split}
& \Sigma\big(\theta_{\lfloor T \rfloor}\big) \coloneqq \sum_{t = 1}^{T} \norm{ \bmu^\infty_t\big(\theta_{\lfloor t \rfloor}\big) - \bnu_t }_1 = \sum_{(t, i) \in \mathcal{I}} \abs{ \bmu^{\infty}_t\big(\theta_{\lfloor t \rfloor}\big)^{(i)} - \bnu^{(i)}_t } ,\\
& r^{\bmu}_N = \max_{t \in \lceil T \rceil} \norm{\mathbf{r}^{\bmu}_t}_{\sup} .
\end{split}
\end{equation}

The second expression for $\Sigma$ holds because the remaining coordinates vanish, by Lemma~\ref{lemma:degeneratePairs}. The first is deterministic given the candidate parameter and measures how well it reproduces the limiting observations. By \eqref{eq:l1vsCT}, it is at most $C_{\mathrm{KL}}$ times the square root of $-\mathcal{C}_T\big(\theta_{\lfloor T \rfloor}, \theta^\star_{\lfloor T \rfloor}\big)$. 
The second is random but free of the candidate parameter, and $\normiii{r^{\bmu}_N}_4 \leq  \tilde{\psi} N^{-1 \slash 2}$ by Proposition~\ref{prop:L4_PAL_local}, so that $r^{\bmu}_N = \mathcal{O}^\star_{\mathbb{P}}\big(N^{-1 \slash 2}\big)$.

\emph{Step 3: Bounding term $\chi$.} On $\mathcal{E}_N$ both arguments of the logarithm in $\chi^{(i)}_t$ are at least $c_{\bmu} \slash 2$, and $\abs{\log a - \log b} \leq \abs{a - b} \slash \min(a,b)$, so
\begin{equation}
\begin{split}
& \abs{ \log \big(\bmu^N_t(\theta_{\lfloor t \rfloor}) \oslash N\big)^{(i)} - \log \big(\bmu^N_t(\theta^\star_{\lfloor t \rfloor}) \oslash N\big)^{(i)} }\\
& \qquad \leq \frac{2}{c_{\bmu}} \abs{ \big(\bmu^N_t(\theta_{\lfloor t \rfloor}) \oslash N\big)^{(i)} - \big(\bmu^N_t(\theta^\star_{\lfloor t \rfloor}) \oslash N\big)^{(i)} } .
\end{split}
\end{equation}
Fix $t \in \lceil T \rceil$, inserting $\bmu^\infty_t(\theta_{\lfloor t \rfloor}),\bnu_t$ and the triangle inequality give
\begin{equation}
\begin{split}
& \norm{ \big(\bmu^N_t(\theta_{\lfloor t \rfloor}) \oslash N\big) - \big(\bmu^N_t(\theta^\star_{\lfloor t \rfloor}) \oslash N\big) }_1\\
& \quad \leq \norm{ \big(\bmu^N_t(\theta_{\lfloor t \rfloor}) \oslash N\big) - \bmu^\infty_t(\theta_{\lfloor t \rfloor}) }_1 + \norm{ \bmu^\infty_t(\theta_{\lfloor t \rfloor}) - \bnu_t }_1\\
& \qquad + \norm{ \bnu_t - \big(\bmu^N_t(\theta^\star_{\lfloor t \rfloor}) \oslash N\big) }_1\\
& \quad = \norm{ \mathbf{r}^{\bmu}_t(\theta_{\lfloor t \rfloor}) }_1 + \norm{ \bmu^\infty_t(\theta_{\lfloor t \rfloor}) - \bnu_t }_1 + \norm{ \mathbf{r}^{\bmu}_t(\theta^\star_{\lfloor t \rfloor}) }_1\\
& \quad \leq \norm{ \bmu^\infty_t(\theta_{\lfloor t \rfloor}) - \bnu_t }_1 + 2 M r^{\bmu}_N ,
\end{split}
\end{equation}
where the last step uses $\norm{\mathbf{r}^{\bmu}_t(\cdot)}_1 \leq M \norm{\mathbf{r}^{\bmu}_t(\cdot)}_\infty \leq M \norm{\mathbf{r}^{\bmu}_t}_{\sup} \leq M r^{\bmu}_N$. Summing over $t \in \lceil T \rceil$ and recalling the definition \eqref{eq:SigmaVarsigma} of $\Sigma$ gives
\begin{equation}\label{eq:MdiffBound}
\sum_{t = 1}^{T} \norm{ \big(\bmu^N_t(\theta_{\lfloor t \rfloor}) \oslash N\big) - \big(\bmu^N_t(\theta^\star_{\lfloor t \rfloor}) \oslash N\big) }_1 \;\leq\; \Sigma\big(\theta_{\lfloor T \rfloor}\big) + 2 T M r^{\bmu}_N .
\end{equation}
Since $\abs{\boldsymbol{\varepsilon}^{(i)}_t} \leq \norm{\boldsymbol{\varepsilon}_t}_\infty \leq \varepsilon_{\mathrm{tot}}$, combining the two displays and summing over $(t, i) \in \mathcal{I}$ gives
\begin{equation}\label{eq:termIbound}
\sum_{(t, i) \in \mathcal{I}} \abs{\chi^{(i)}_t} \;\leq\; \frac{2}{c_{\bmu}}\, \varepsilon_{\mathrm{tot}} \Big[ \Sigma\big(\theta_{\lfloor T \rfloor}\big) + 2 T M r^{\bmu}_N \Big] .
\end{equation}

\emph{Step 4: Term $\upsilon$ and the cancellation.} Since $\log a - \log b = (a - b) \int_0^1 \big[ (1 - s) b + s a \big]^{-1} \mathrm{d}s$, we may write $\mathbf{r}^{\log}_t(\theta_{\lfloor t \rfloor})^{(i)} = \Gamma^{(i)}_t(\theta_{\lfloor t \rfloor})\, \mathbf{r}^{\bmu}_t(\theta_{\lfloor t \rfloor})^{(i)}$ with
\begin{equation}
\Gamma^{(i)}_t\big(\theta_{\lfloor t \rfloor}\big) \coloneqq \int_0^1 \Big[ (1 - s)\, \bmu^\infty_t\big(\theta_{\lfloor t \rfloor}\big)^{(i)} + s\, \big(\bmu^N_t(\theta_{\lfloor t \rfloor}) \oslash N\big)^{(i)} \Big]^{-1} \mathrm{d}s.
\end{equation}
The identity applies because, on $\mathcal{E}_N$, both rates are positive: $\bmu^\infty_t(\theta_{\lfloor t \rfloor})^{(i)} \geq c_{\bmu}$ by Lemma~\ref{lemma:uniformLowerBounds} and $\big(\bmu^N_t(\theta_{\lfloor t \rfloor}) \oslash N\big)^{(i)} \geq c_{\bmu} \slash 2$ by the definition of $\mathcal{E}_N$, so the integrand lies in $(0, 2 \slash c_{\bmu}]$ and $\Gamma^{(i)}_t(\theta_{\lfloor t \rfloor})$ is well defined. The formula exhibits $\Gamma^{(i)}_t(\theta_{\lfloor t \rfloor})$ as the average of $z \mapsto z^{-1}$ along the segment from the limiting rate to the finite-$N$ rate. Substituting this into \eqref{eq:twoTerms} and collecting the two occurrences of $\mathbf{r}^{\bmu}_t$,
\begin{equation}\label{eq:termJsplit}
\upsilon^{(i)}_t = \mathbf{r}^{\bmu}_t\big(\theta_{\lfloor t \rfloor}\big)^{(i)} \Big[ \bnu^{(i)}_t\, \Gamma^{(i)}_t\big(\theta_{\lfloor t \rfloor}\big) - 1 \Big] - \mathbf{r}^{\bmu}_t\big(\theta^\star_{\lfloor t \rfloor}\big)^{(i)} \Big[ \bnu^{(i)}_t\, \Gamma^{(i)}_t\big(\theta^\star_{\lfloor t \rfloor}\big) - 1 \Big] .
\end{equation}
Write $z_s \coloneqq (1 - s)\, \bmu^\infty_t(\theta_{\lfloor t \rfloor})^{(i)} + s\, \big(\bmu^N_t(\theta_{\lfloor t \rfloor}) \oslash N\big)^{(i)}$ for the point of the segment at $s \in [0, 1]$, so that $\bnu^{(i)}_t\, \Gamma^{(i)}_t(\theta_{\lfloor t \rfloor}) - 1 = \bnu^{(i)}_t \int_0^1 \big( z_s^{-1} - (\bnu^{(i)}_t)^{-1} \big)\, \mathrm{d}s$. On $\mathcal{E}_N$ every point involved is at least $c_{\bmu} \slash 2$: the endpoints satisfy $z_0 = \bmu^\infty_t(\theta_{\lfloor t \rfloor})^{(i)} \geq c_{\bmu}$ by Lemma~\ref{lemma:uniformLowerBounds} and $z_1 = \big(\bmu^N_t(\theta_{\lfloor t \rfloor}) \oslash N\big)^{(i)} \geq c_{\bmu} \slash 2$ by the definition of $\mathcal{E}_N$, hence $z_s \geq c_{\bmu} \slash 2$ for every $s$ by convexity, and $c_{\bmu} \leq \bnu^{(i)}_t \leq 1$ by Lemma~\ref{lemma:uniformLowerBounds} and Step~2 of the proof of Lemma~\ref{lemma:klQuadraticMain}. Therefore
\begin{equation}
\begin{split}
\abs{ \bnu^{(i)}_t\, \Gamma^{(i)}_t\big(\theta_{\lfloor t \rfloor}\big) - 1 }
 \;\leq\; &\abs{ \Gamma^{(i)}_t\big(\theta_{\lfloor t \rfloor}\big) - 1 \slash \bnu^{(i)}_t }
 \;\leq\; \sup_{s \in [0, 1]} \abs{ z_s^{-1} - (\bnu^{(i)}_t)^{-1} }\\
= & \sup_{s \in [0, 1]} \frac{ \abs{ \bnu^{(i)}_t - z_s } }{ z_s\, \bnu^{(i)}_t } \;\leq\; \frac{2}{c_{\bmu}^2} \sup_{s \in [0, 1]} \abs{ z_s - \bnu^{(i)}_t } ,
\end{split}
\end{equation}
because of $\bnu^{(i)}_t \leq 1$, the average of a function is bounded by its supremum, and $z_s \geq c_{\bmu} \slash 2, \bnu^{(i)}_t \geq c_{\bmu}$. 

Consider now $\sup_{s \in [0, 1]} \abs{ z_s - \bnu^{(i)}_t }$ by the triangle inequality:
$$
\sup_{s \in [0, 1]} \abs{ z_s - \bnu^{(i)}_t }
\leq 
\sup_{s \in [0, 1]} \abs{ z_s - z_0} + \abs{z_0 - \bnu^{(i)}_t }
\leq
\abs{ z_1 - z_0} + \abs{z_0 - \bnu^{(i)}_t },
$$
as the maximum distance between $z_s, z_0$ is when $z_s$ is the other endpoint. As $\abs{z_0 - \bnu^{(i)}_t} = \abs{ \bmu^\infty_t(\theta_{\lfloor t \rfloor})^{(i)} - \bnu^{(i)}_t }$ and, since $z_1 - z_0 = \mathbf{r}^{\bmu}_t(\theta_{\lfloor t \rfloor})^{(i)}$ by \eqref{eq:localErrors}, we conclude
\begin{equation}\label{eq:GammaMinusOne}
\abs{ \bnu^{(i)}_t\, \Gamma^{(i)}_t\big(\theta_{\lfloor t \rfloor}\big) - 1 } \;\leq\; \frac{4}{c_{\bmu}^2} \Big[ \abs{ \bmu^\infty_t\big(\theta_{\lfloor t \rfloor}\big)^{(i)} - \bnu^{(i)}_t } + \abs{ \mathbf{r}^{\bmu}_t\big(\theta_{\lfloor t \rfloor}\big)^{(i)} } \Big] ,
\end{equation}
At $\theta_{\lfloor T \rfloor} = \theta^\star_{\lfloor T \rfloor}$ the first term vanishes by Lemma~\ref{lemma:identity_infinity_pal}, so \eqref{eq:GammaMinusOne} covers both brackets in \eqref{eq:termJsplit}. Bounding $\abs{(\mathbf{r}^{\bmu}_t)^{(i)}}$ by $r^{\bmu}_N$ and summing over $(t, i) \in \mathcal{I}$,
\begin{equation}\label{eq:termJbound}
\sum_{(t, i) \in \mathcal{I}} \abs{\upsilon^{(i)}_t} \;\leq\; \frac{4 r^{\bmu}_N}{c_{\bmu}^2} \Big[ \Sigma\big(\theta_{\lfloor T \rfloor}\big) + 2 T M r^{\bmu}_N \Big] .
\end{equation}

\emph{Step 5: conclusion.} Adding \eqref{eq:termIbound} and \eqref{eq:termJbound} and bounding $\Sigma$ by way of \eqref{eq:l1vsCT} gives \eqref{eq:selfBounding} with
\begin{equation}
\Xi_N \coloneqq \max\big\{ C_{\mathrm{KL}},\ 2 T M \big\} \Big[ \frac{2 \varepsilon_{\mathrm{tot}}}{c_{\bmu}} + \frac{4 r^{\bmu}_N}{c_{\bmu}^2} \Big] ,
\end{equation}
which is free of the candidate parameter and is $\mathcal{O}^\star_{\mathbb{P}}\big(N^{-1 \slash 2}\big)$ by Proposition~\ref{prop:L4_PAL_local}, Step~2, and the Minkowski inequality.
\end{proof}

Since $-\mathcal{C}_T \leq C_{\max}$ by Lemma~\ref{lemma:klQuadraticMain}, \eqref{eq:selfBounding} gives in particular
\begin{equation*}
\sup_{\theta_{\lfloor T \rfloor} \in \Theta_T} \abs{\mathcal{R}_N\big(\theta_{\lfloor T \rfloor}\big)} \leq \Xi_N \big[ \sqrt{C_{\max}} + r^{\bmu}_N \big] \quad \text{on } \mathcal{E}_N,
\end{equation*}
and the right-hand side is $\mathcal{O}^\star_{\mathbb{P}}\big(N^{-1 \slash 2}\big)$. As this bound is uniform in the parameter, it holds at every maximiser of $\mathcal{L}^N_T$ over a subset of $\Theta_T$, and since $\mathbb{P}^{\theta^\star_{\lfloor T \rfloor}}(\mathcal{E}_N) \to 1$ uniformly by Lemma~\ref{lemma:positiveRatesFiniteN}, this proves \eqref{eq:crudeLikelihoodRatio}. The following corollary improves the bound to order $N^{-1}$ at a maximiser over a class containing the truth.

\begin{corollary}[Excess and deviation at a maximiser]\label{cor:excessAtMaximiser}
Under the assumptions of Proposition~\ref{prop:selfBounding}, let $\Theta' \subseteq \Theta_T$ be compact with $\theta^\star_{\lfloor T \rfloor} \in \Theta'$, and let $\hat{\theta}'_{\lfloor T \rfloor}$ be a maximiser of $\mathcal{L}^N_T$ over $\Theta'$. Then
\begin{equation}\label{eq:excessAtMaximiserNull}
-\mathcal{C}_T\big(\hat{\theta}'_{\lfloor T \rfloor}, \theta^\star_{\lfloor T \rfloor}\big) = \mathcal{O}^\star_{\mathbb{P}}\big(N^{-1}\big)
\qquad \text{and} \qquad
\abs{ \mathcal{R}_N\big(\hat{\theta}'_{\lfloor T \rfloor}\big) } = \mathcal{O}^\star_{\mathbb{P}}\big(N^{-1}\big) .
\end{equation}
\end{corollary}
\begin{proof}
Throughout, we argue on the event $\mathcal{E}_N$. Since $\mathbb{P}^{\theta^\star_{\lfloor T \rfloor}}(\mathcal{E}_N) \to 1$ as $N \to \infty$ uniformly over the data-generating parameter by Lemma~\ref{lemma:positiveRatesFiniteN}, bounds established on $\mathcal{E}_N$ against quantities of order $\mathcal{O}^\star_{\mathbb{P}}(\cdot)$ yield the unconditional $\mathcal{O}^\star_{\mathbb{P}}(\cdot)$ statements claimed.

Since $\theta^\star_{\lfloor T \rfloor} \in \Theta'$, we have $\mathcal{L}^N_T(\hat{\theta}'_{\lfloor T \rfloor}) \geq \mathcal{L}^N_T(\theta^\star_{\lfloor T \rfloor})$, so the first bracket in \eqref{eq:RNdef} is non-negative at $\hat{\theta}'_{\lfloor T \rfloor}$ and therefore
\begin{equation}\label{eq:excessBelowR}
-\mathcal{C}_T\big(\hat{\theta}'_{\lfloor T \rfloor}, \theta^\star_{\lfloor T \rfloor}\big) \;\leq\; \mathcal{R}_N\big(\hat{\theta}'_{\lfloor T \rfloor}\big) .
\end{equation}
Write $x \coloneqq \sqrt{-\mathcal{C}_T\big(\hat{\theta}'_{\lfloor T \rfloor}, \theta^\star_{\lfloor T \rfloor}\big)} \geq 0$. Bounding the right side of \eqref{eq:excessBelowR} by \eqref{eq:selfBounding} turns it into the quadratic inequality
\begin{equation}\label{eq:selfBoundingQuadratic}
x^2 \;\leq\; \Xi_N \big[ x + r^{\bmu}_N \big] .
\end{equation}
This is the self-bounding step: the excess appears on both sides, on the left to the second power and on the right only to the first. Hence $x$ is at most the positive root ($x$ is also greater than the negative root) of the quadratic $x^2 - \Xi_N x - \Xi_N r^{\bmu}_N$, that is
\begin{equation}
x \;\leq\; \tfrac{1}{2} \Big( \Xi_N + \sqrt{\Xi_N^2 + 4 \Xi_N r^{\bmu}_N} \Big) \;\leq\; 2 \Xi_N + r^{\bmu}_N \;=\; \mathcal{O}^\star_{\mathbb{P}}\big(N^{-1 \slash 2}\big) ,
\end{equation}
using $\sqrt{a + b} \leq \sqrt{a} + \sqrt{b}$ and $\sqrt{\Xi_N r^{\bmu}_N} \leq \tfrac{1}{2} \big( \Xi_N + r^{\bmu}_N \big)$. Squaring gives the first half of \eqref{eq:excessAtMaximiserNull}. Substituting the bound on $x$ into \eqref{eq:selfBounding} once more gives $\abs{\mathcal{R}_N(\hat{\theta}'_{\lfloor T \rfloor})} \leq \Xi_N \big[ x + r^{\bmu}_N \big] = \mathcal{O}^\star_{\mathbb{P}}\big(N^{-1}\big)$, the second half.
\end{proof}

\subsubsection{Proof of Theorem~\ref{theorem:main}}\label{sec:proofMainProper}

\begin{proof}[Proof of Theorem~\ref{theorem:main}]
All statements below hold on the event $\mathcal{E}_N$ of Lemma~\ref{lemma:positiveRatesFiniteN}, whose probability tends to one as $N\to \infty$ uniformly over the data-generating parameter, so it suffices to prove them there; in the last step we make explicit how the complement of $\mathcal{E}_N$ is accounted for. Write
\begin{equation}
\kappa_N \coloneqq N \inf_{\theta^{\star, N}_{\lfloor T \rfloor} \in \Theta_{T,\tau}^{1,N}} \big[ -\mathcal{C}_T\big(\theta^{\star,0}_{\lfloor T \rfloor}, \theta^{\star, N}_{\lfloor T \rfloor}\big) \big] ,
\end{equation}
which tends to infinity by Assumption~\ref{ass:largeKLalternative}. Fix any sequence $c^N_T > 0$ with
\begin{equation}\label{eq:thresholdChoice}
c^N_T \to \infty
\qquad \text{and} \qquad
c^N_T \big/ \kappa_N \to 0 ,
\end{equation}
for instance $c^N_T \coloneqq \max\big\{ 1, \kappa_N^{1 \slash 2} \big\}$. Recall that $\hat{\theta}^{0}_{\lfloor T \rfloor}$ and $\hat{\theta}^{1,\tau}_{\lfloor T \rfloor}$ denote the maximisers of $\mathcal{L}^N_T$ over $\Theta^0_T$ and over $\Theta^{1}_{T,\tau}$ respectively, so that $\mathcal{T}_T(\tau) = \mathcal{L}^N_T(\hat{\theta}^{1,\tau}_{\lfloor T \rfloor}) - \mathcal{L}^N_T(\hat{\theta}^{0}_{\lfloor T \rfloor})$ by \eqref{eq:testStatisticSingleChange}. Both sets are compact, as images of $\Theta_{\mathrm{init}} \times \Theta$ and of $\Theta_{\mathrm{init}} \times \Theta \times \Theta$ under continuous maps, so Corollary~\ref{cor:excessAtMaximiser} may be applied to either of them.

\emph{Proof of \eqref{eq:statementNull}.} Let $\theta^{\star, N}_{\lfloor T \rfloor} \in \Theta^0_T$. Since $\theta^{\star, N}_{\lfloor T \rfloor} \in \Theta^0_T$ we have $\mathcal{L}^N_T(\hat{\theta}^{0}_{\lfloor T \rfloor}) \geq \mathcal{L}^N_T(\theta^{\star, N}_{\lfloor T \rfloor})$, and since $\Theta^0_T \subseteq \Theta^{1}_{T,\tau}$ we have $\mathcal{L}^N_T(\hat{\theta}^{1,\tau}_{\lfloor T \rfloor}) \geq \mathcal{L}^N_T(\hat{\theta}^{0}_{\lfloor T \rfloor})$. Hence, using that $\mathcal{C}_T$ is a non-positive function and \eqref{eq:RNdef}, we get
\begin{equation}
0 \leq N^{-1} \mathcal{T}_T(\tau)
\leq N^{-1}\Big[ \mathcal{L}^N_T\big(\hat{\theta}^{1,\tau}_{\lfloor T \rfloor}\big) - \mathcal{L}^N_T\big(\theta^{\star, N}_{\lfloor T \rfloor}\big) \Big]
= \mathcal{C}_T\big(\hat{\theta}^{1,\tau}_{\lfloor T \rfloor}, \theta^{\star, N}_{\lfloor T \rfloor}\big) + \mathcal{R}_N\big(\hat{\theta}^{1,\tau}_{\lfloor T \rfloor}\big)
\leq \mathcal{R}_N\big(\hat{\theta}^{1,\tau}_{\lfloor T \rfloor}\big) .
\end{equation}
As $\theta^{\star, N}_{\lfloor T \rfloor} \in \Theta^0_T \subseteq \Theta^{1}_{T,\tau}$, \eqref{eq:excessAtMaximiserNull} of Corollary~\ref{cor:excessAtMaximiser} applies with $\Theta' = \Theta^{1}_{T,\tau}$ and gives $\mathcal{R}_N(\hat{\theta}^{1,\tau}_{\lfloor T \rfloor}) = \mathcal{O}^\star_{\mathbb{P}}(N^{-1})$. Therefore $\mathcal{T}_T(\tau) = \mathcal{O}^\star_{\mathbb{P}}(1)$, uniformly over $\theta^{\star, N}_{\lfloor T \rfloor} \in \Theta^0_T$, and since $c^N_T \to \infty$ the probability of $\mathcal{T}_T(\tau) > c^N_T$ tends to zero uniformly, which is \eqref{eq:statementNull}.

\emph{Proof of \eqref{eq:statementAlternative}.} Let $\theta^{\star, N}_{\lfloor T \rfloor} \in \Theta_{T,\tau}^{1,N}$ and abbreviate $c_{\star,0} \coloneqq -\mathcal{C}_T\big(\theta^{\star,0}_{\lfloor T \rfloor}, \theta^{\star, N}_{\lfloor T \rfloor}\big)$, the quantity in Assumption~\ref{ass:largeKLalternative}, so that $N c_{\star,0} \geq \kappa_N$ by definition of $\kappa_N$. Write
\begin{equation}
x \coloneqq \Big[ -\mathcal{C}_T\big(\hat{\theta}^{0}_{\lfloor T \rfloor}, \theta^{\star, N}_{\lfloor T \rfloor}\big) \Big]^{1 \slash 2} \geq 0
\end{equation}
for the square root of the excess at the no-change maximiser. Since $\theta^{\star,0}_{\lfloor T \rfloor}$ maximises $\mathcal{C}_T\big(\cdot, \theta^{\star, N}_{\lfloor T \rfloor}\big)$ over $\Theta^0_T$ and $\hat{\theta}^{0}_{\lfloor T \rfloor} \in \Theta^0_T$, we have $x^2 \geq c_{\star,0}$. Moreover, $\theta^{\star, N}_{\lfloor T \rfloor} \in \Theta^{1}_{T,\tau}$ gives $\mathcal{L}^N_T(\hat{\theta}^{1,\tau}_{\lfloor T \rfloor}) \geq \mathcal{L}^N_T(\theta^{\star, N}_{\lfloor T \rfloor})$, so by \eqref{eq:RNdef}
\begin{equation}
N^{-1}\mathcal{T}_T(\tau)
\;\geq\; N^{-1}\Big[ \mathcal{L}^N_T\big(\theta^{\star, N}_{\lfloor T \rfloor}\big) - \mathcal{L}^N_T\big(\hat{\theta}^{0}_{\lfloor T \rfloor}\big) \Big]
= x^2 - \mathcal{R}_N\big(\hat{\theta}^{0}_{\lfloor T \rfloor}\big) \geq x^2 - \abs{\mathcal{R}_N\big(\hat{\theta}^{0}_{\lfloor T \rfloor}\big)} .
\end{equation}
We bound $\mathcal{R}_N(\hat{\theta}^{0}_{\lfloor T \rfloor})$ by applying Proposition~\ref{prop:selfBounding} directly at $\hat{\theta}^{0}_{\lfloor T \rfloor}$. This is admissible because \eqref{eq:selfBounding} holds on $\mathcal{E}_N$ simultaneously for all $\theta_{\lfloor T \rfloor} \in \Theta_T$, and hence also at the data-dependent maximiser, where the square root in \eqref{eq:selfBounding} is exactly $x$. It matters that $x$ is kept in the bound. Replacing $x^2$ first by an upper bound of the form $c_{\star,0} + \mathcal{O}^\star_{\mathbb{P}}(N^{-1 \slash 2})$, and only then inserting it into \eqref{eq:selfBounding}, would add a term of order $N^{-1 \slash 4}$ to the bracket, and after multiplication by $N$ an error of order $N^{1 \slash 4}$ would remain, which Assumption~\ref{ass:largeKLalternative} does not control. It follows from \eqref{eq:selfBounding} for the first inequality, from $\Xi_N x \leq \tfrac{1}{2} x^2 + \tfrac{1}{2} \Xi_N^2$, i.e.~$(x - \Xi_N)^2 \geq 0$, for the second inequality, and from $x^2 \geq c_{\star,0}$ for the third inequality that, on $\mathcal{E}_N$,
\begin{equation}
N^{-1}\mathcal{T}_T(\tau)
\;\geq\; x^2 - \Xi_N \big[ x + r^{\bmu}_N \big]
\;\geq\; \tfrac{1}{2} x^2 - \tfrac{1}{2} \Xi_N^2 - \Xi_N r^{\bmu}_N
\;\geq\; \tfrac{1}{2} c_{\star,0} - \tfrac{1}{2} \Xi_N^2 - \Xi_N r^{\bmu}_N .
\end{equation}
The second inequality is where the rate is saved. The error enters linearly in $x$ and the main term quadratically, so at most half of $x^2$ is lost, however large $x$ is, and what remains of the error no longer involves $x$. This is the same comparison of a quadratic with a linear term as in \eqref{eq:selfBoundingQuadratic}, now used for a lower bound. Multiplying by $N$ gives, on $\mathcal{E}_N$,
\begin{equation}\label{eq:alternativeLowerBound}
\mathcal{T}_T(\tau) \;\geq\; \tfrac{1}{2} N c_{\star,0} - \Pi_N ,
\qquad
\Pi_N \coloneqq \tfrac{1}{2} \big( \sqrt{N}\, \Xi_N \big)^2 + \big( \sqrt{N}\, \Xi_N \big) \big( \sqrt{N}\, r^{\bmu}_N \big) .
\end{equation}
By Proposition~\ref{prop:selfBounding}, $\sqrt{N}\, \Xi_N$ and $\sqrt{N}\, r^{\bmu}_N$ are $\mathcal{O}^\star_{\mathbb{P}}(1)$, and since sums and products of $\mathcal{O}^\star_{\mathbb{P}}(1)$ terms are again $\mathcal{O}^\star_{\mathbb{P}}(1)$, so is $\Pi_N$.

It remains to compare \eqref{eq:alternativeLowerBound} with the threshold. By the second part of \eqref{eq:thresholdChoice} there is $N_0 \in \mathbb{N}$ with $c^N_T \leq \tfrac{1}{4} \kappa_N$ for all $N \geq N_0$. As $\kappa_N \leq N c_{\star,0}$, this gives $c^N_T \leq \tfrac{1}{4} N c_{\star,0}$ for all $N \geq N_0$ and all $\theta^{\star, N}_{\lfloor T \rfloor} \in \Theta_{T,\tau}^{1,N}$ at once. For such $N$, on the event $\mathcal{E}_N \cap \{ \mathcal{T}_T(\tau) \leq c^N_T \}$, \eqref{eq:alternativeLowerBound} and the above give $\tfrac{1}{2} N c_{\star,0} - \Pi_N \leq \tfrac{1}{4} N c_{\star,0}$, that is $\Pi_N \geq \tfrac{1}{4} N c_{\star,0} \geq \tfrac{1}{4} \kappa_N$. Hence, for all $N \geq N_0$,
\begin{equation}
\begin{split}
    \mathbb{P}^{\theta^{\star, N}_{\lfloor T \rfloor}}\big( \mathcal{T}_T(\tau) \leq c^N_T \big)
    &=
    \mathbb{P}^{\theta^{\star, N}_{\lfloor T \rfloor}}\big( \{ \mathcal{T}_T(\tau) \leq c^N_T \} \cap \mathcal{E}_N^{\mathrm{c}} \big)+
    \mathbb{P}^{\theta^{\star, N}_{\lfloor T \rfloor}}\big( \{ \mathcal{T}_T(\tau) \leq c^N_T \} \cap \mathcal{E}_N\big)\\
    &\leq
    \mathbb{P}^{\theta^{\star, N}_{\lfloor T \rfloor}}\big( \mathcal{E}_N^{\mathrm{c}} \big)
    + \mathbb{P}^{\theta^{\star, N}_{\lfloor T \rfloor}}\big( \Pi_N \geq \tfrac{1}{4} \kappa_N \big).    
\end{split}
\end{equation}
The first term tends to zero uniformly over the data-generating parameter by Lemma~\ref{lemma:positiveRatesFiniteN}. Since $\Pi_N = \mathcal{O}^\star_{\mathbb{P}}(1)$, uniformly over $\theta^{\star, N}_{\lfloor T \rfloor} \in \Theta_{T,\tau}^{1,N}$, and $\kappa_N \to \infty$ the probability of $\Pi_N \geq \tfrac{1}{4} \kappa_N$ tends to zero uniformly, which is \eqref{eq:statementAlternative}.

\end{proof}

\subsection{Proof of Lemma~\ref{lemma:expansionMu}}\label{app:expansionMu}

The proof proceeds in three steps. Lemma~\ref{lemma:alphaExpansionGeneral} expands the data-generating trajectory around the baseline, Lemma~\ref{lemma:expansionGeneral} does the same for the asymptotic PAL filter run at a no-change vector and deduces \eqref{eq:KLquadratic}, and Proposition~\ref{prop:affineGeneral} collects the resulting recursions into the affine form \eqref{eq:affineMu}, with explicit expressions for $\mathbf{P}_t$ and $\mathbf{R}_t$. Together these three results prove Lemma~\ref{lemma:expansionMu}. They give the expansions for a fixed pre-change pair, a fixed direction $\Delta_{\theta}$, and a fixed $D$. The uniformity of both remainders is shown at the end of this subsection, in the proof of Lemma~\ref{lemma:expansionMu}.

\paragraph{Derivatives at the baseline.} For $v \in \mathbb{R}^{p}$ and $\bw \in \mathbb{R}^M$ with $\bone_M^\top \bw = 0$ we write
\begin{equation}\label{eq:KderivativeGeneral}
\mathbf{K}'_t[v, \bw] \coloneqq \frac{\mathrm{d}}{\mathrm{d}\epsilon}\bigg\vert_{\epsilon = 0} \mathbf{K}_{\balpha^{\circ}_t + \epsilon \bw}\big(\theta^{\star} + \epsilon v\big) \in \mathbb{R}^{M \times M}
\end{equation}
for the first-order response of the transition kernel at the baseline to a perturbation $v$ of the parameter and $\bw$ of the state, and we set $\dot{\bq} \coloneqq \partial_{\theta} \bq(\theta^{\star}) \in \mathbb{R}^{M \times p}$ and $\bPi \coloneqq \partial_{\theta_0} \bpi_0(\theta^{\star}_0) \in \mathbb{R}^{M \times p_0}$. By Assumption~\ref{ass:differentiable} together with Assumption~\ref{ass:continuity}(a), for $v_0 \in \mathbb{R}^{p_0}$, $v \in \mathbb{R}^{p}$ and $\bw$ as above,
\begin{equation}\label{eq:firstOrderModelGeneral}
\begin{split}
& \bpi_0\big(\theta^{\star}_0 + v_0 \Delta\big) = \balpha^{\circ}_0 + \bPi v_0 \Delta + o(\Delta),\\
& \bq\big(\theta^{\star} + v \Delta\big) = \bq^{\circ} + \dot{\bq} v \Delta + o(\Delta),\\
& \mathbf{K}_{\balpha^{\circ}_t + \bw \Delta}\big(\theta^{\star} + v \Delta\big) = \mathbf{K}^{\circ}_t + \mathbf{K}'_t[v, \bw] \Delta + o(\Delta).
\end{split}
\end{equation}
The map $(v, \bw) \mapsto \mathbf{K}'_t[v, \bw]$ is linear, and since $\mathbf{K}_{\bar{\bx}}(\theta) \bone_M = \bone_M$ for every argument we have $\mathbf{K}'_t[v, \bw] \bone_M = \bzeros_M$; likewise $\bone_M^\top \bPi = \bzeros_{p_0}^\top$, because $\bpi_0$ takes values in $\mathbb{S}^M$. Finally, Assumption~\ref{ass:support} forces $(\bq^{\circ})^{(i)} = 0$ and $(\dot{\bq} v)^{(i)} = 0$ for every $i \notin \mathcal{S}$ and every $v$, since then $\bq(\theta)^{(i)} = 0$ for all $\theta \in \Theta$.

The point $\balpha^{\circ}_t$ may lie on the boundary of $\mathbb{S}^M$, for instance when a compartment is still empty. Then $\balpha^{\circ}_t + \epsilon \bw$ may leave $\mathbb{S}^M$ for arbitrarily small $\epsilon$, so that \eqref{eq:KderivativeGeneral} evaluates $\mathbf{K}$ outside the domain of Assumption~\ref{ass:continuity}. We therefore read Assumption~\ref{ass:continuity}(a) as saying that $(\bar{\bx}, \theta) \mapsto \mathbf{K}_{\bar{\bx}}(\theta)$ is the restriction to $\mathbb{S}^M \times \Theta$ of a continuously differentiable map on an open neighbourhood of this set. The derivative of such an extension in a direction $\bw$ with $\bone_M^\top \bw = 0$ is the limit of its derivatives at points in the relative interior of $\mathbb{S}^M$, where it is determined by the values on $\mathbb{S}^M$, so that $\mathbf{K}'_t$ does not depend on the extension. All arguments at which $\mathbf{K}$ is evaluated below, in particular the normalised filter rates $\bar{\blambda}_t$, lie in $\mathbb{S}^M$. In the SIR model, \eqref{eq:K_SIR} defines such an extension, since the formula makes sense for every $\bar{\bx} \in \mathbb{R}^3$.

\begin{lemma}[Expansion of the true trajectory]\label{lemma:alphaExpansionGeneral}
Consider the setting of Section~\ref{sec:largeKLalternative} and suppose Assumption~\ref{ass:differentiable} holds, together with Assumption~\ref{ass:continuity}(a). Then, for any $t \in \lfloor T \rfloor$, $\balpha_t = \balpha^{\circ}_t + \big(\bDelta_{\balpha}\big)_t \Delta + o(\Delta)$, with $\big(\bDelta_{\balpha}\big)_0 = \bzeros_M$ and
\begin{equation}\label{eq:alphaRecursionGeneral}
\big(\bDelta_{\balpha}\big)_{t + 1} = \Big[ \big(\bDelta_{\balpha}\big)_t^\top \mathbf{K}^{\circ}_t + \big(\balpha^{\circ}_t\big)^\top \mathbf{K}'_t\big[ \ind\{t \geq \tau\} \Delta_{\theta},\, \big(\bDelta_{\balpha}\big)_t \big] \Big]^\top .
\end{equation}
Moreover $\bnu_t = \bnu^{\circ}_t + \big(\bDelta_{\bnu}\big)_t \Delta + o(\Delta)$ with
\begin{equation}\label{eq:deltaNuGeneral}
\big(\bDelta_{\bnu}\big)_t = \bq^{\circ} \odot \big(\bDelta_{\balpha}\big)_t + \big( \dot{\bq}\, \ind\{t > \tau\} \Delta_{\theta} \big) \odot \balpha^{\circ}_t ,
\end{equation}
and $\big(\bDelta_{\bnu}\big)_t^{(i)} = 0$ for every $i \notin \mathcal{S}$. Furthermore, $\bone_M^\top \big(\bDelta_{\balpha}\big)_t = 0$ for every $t \in \lfloor T \rfloor$. Finally, $\big(\bDelta_{\balpha}\big)_t = \bzeros_M$ and $\big(\bDelta_{\bnu}\big)_t = \bzeros_M$ for every $t \leq \tau$, and the change first enters the truth through
\begin{equation}\label{eq:alphaInjectionGeneral}
\big(\bDelta_{\balpha}\big)_{\tau + 1} = \Big[ \big(\balpha^{\circ}_{\tau}\big)^\top \mathbf{K}'_{\tau}\big[ \Delta_{\theta},\, \bzeros_M \big] \Big]^\top .
\end{equation}
\end{lemma}
\begin{proof}
The initial conditions agree, $\balpha_0 = \bpi_0(\theta^{\star}_0) = \balpha^{\circ}_0$, so $\big(\bDelta_{\balpha}\big)_0 = \bzeros_M$ and $\bone_M^\top \big(\bDelta_{\balpha}\big)_0 = 0$. Since $\bpi_0(\theta_0) \in \mathbb{S}^M$ and $\mathbf{K}$ is stochastic, $\bone_M^\top \balpha_t = \bone_M^\top \balpha^{\circ}_t = 1$ for every $t$, so that $\bar{\balpha}_t = \balpha_t$ and $\bar{\balpha}^{\circ}_t = \balpha^{\circ}_t$, and the two trajectories are generated by
\begin{align*}
\balpha_{t + 1} & = \big[ \balpha_t^\top \mathbf{K}_{\balpha_t}\big(\theta^{\star, N}_{t + 1}\big) \big]^\top, & \theta^{\star, N}_{t + 1} & = \theta^{\star} + \ind\{t \geq \tau\} \Delta_{\theta} \Delta,\\
\balpha^{\circ}_{t + 1} & = \big[ (\balpha^{\circ}_t)^\top \mathbf{K}^{\circ}_t \big]^\top, & \mathbf{K}^{\circ}_t & = \mathbf{K}_{\balpha^{\circ}_t}(\theta^{\star}).
\end{align*}
We proceed by induction. Assume $\balpha_t = \balpha^{\circ}_t + \big(\bDelta_{\balpha}\big)_t \Delta + o(\Delta)$ with $\bone_M^\top \big(\bDelta_{\balpha}\big)_t = 0$, so that $\big(\bDelta_{\balpha}\big)_t$ is an admissible direction in \eqref{eq:KderivativeGeneral}. By the third identity in \eqref{eq:firstOrderModelGeneral},
\begin{equation}
\mathbf{K}_{\balpha_t}\big(\theta^{\star, N}_{t + 1}\big) = \mathbf{K}^{\circ}_t + \mathbf{K}'_t\big[ \ind\{t \geq \tau\} \Delta_{\theta},\, \big(\bDelta_{\balpha}\big)_t \big] \Delta + o(\Delta),
\end{equation}
and multiplying out, the product of the two terms of order $\Delta$ being absorbed into the remainder,
\begin{align*}
\balpha_{t + 1} & = \Big[ \big( \balpha^{\circ}_t + \big(\bDelta_{\balpha}\big)_t \Delta \big)^\top \Big( \mathbf{K}^{\circ}_t + \mathbf{K}'_t\big[ \ind\{t \geq \tau\} \Delta_{\theta},\, \big(\bDelta_{\balpha}\big)_t \big] \Delta \Big) \Big]^\top + o(\Delta)\\
& = \balpha^{\circ}_{t + 1} + \big(\bDelta_{\balpha}\big)_{t + 1} \Delta + o(\Delta)
\end{align*}
with $\big(\bDelta_{\balpha}\big)_{t + 1}$ as in \eqref{eq:alphaRecursionGeneral}. Multiplying \eqref{eq:alphaRecursionGeneral} by $\bone_M$ and using $\mathbf{K}^{\circ}_t \bone_M = \bone_M$ and $\mathbf{K}'_t[v, \bw] \bone_M = \bzeros_M$ gives $\bone_M^\top \big(\bDelta_{\balpha}\big)_{t + 1} = \bone_M^\top \big(\bDelta_{\balpha}\big)_t = 0$, completing the induction.

For the emissions, $\bnu_t = \bq\big(\theta^{\star, N}_t\big) \odot \balpha_t$ with $\theta^{\star, N}_t = \theta^{\star} + \ind\{t > \tau\} \Delta_{\theta} \Delta$, so by the second identity in \eqref{eq:firstOrderModelGeneral},
\begin{align*}
\bnu_t & = \Big( \bq^{\circ} + \big( \dot{\bq}\, \ind\{t > \tau\} \Delta_{\theta} \big) \Delta \Big) \odot \Big( \balpha^{\circ}_t + \big(\bDelta_{\balpha}\big)_t \Delta \Big) + o(\Delta) \\
& = \bnu^{\circ}_t + \big(\bDelta_{\bnu}\big)_t \Delta + o(\Delta)
\end{align*}
with $\big(\bDelta_{\bnu}\big)_t$ as in \eqref{eq:deltaNuGeneral}; its $i$-th entry vanishes for $i \notin \mathcal{S}$ because both $(\bq^{\circ})^{(i)}$ and $(\dot{\bq} v)^{(i)}$ do.

Let now $t \leq \tau$. Then $\theta^{\star, N}_{s} = \theta^{\star}$ for every $s \leq t$, so $\balpha_{\lfloor t \rfloor}$ and $\balpha^{\circ}_{\lfloor t \rfloor}$ solve the same recursion from the same initial condition and are therefore identical, hence $\big(\bDelta_{\balpha}\big)_t = \bzeros_M$; the same argument applied to $\bq\big(\theta^{\star, N}_t\big) = \bq^{\circ}$ gives $\big(\bDelta_{\bnu}\big)_t = \bzeros_M$. Evaluating \eqref{eq:alphaRecursionGeneral} at $t = \tau$, where $\big(\bDelta_{\balpha}\big)_{\tau} = \bzeros_M$, yields \eqref{eq:alphaInjectionGeneral}.
\end{proof}

\begin{lemma}[Expansion of the asymptotic PAL filter]\label{lemma:expansionGeneral}
Consider the setting of Section~\ref{sec:largeKLalternative} under Assumptions~\ref{ass:continuity},~\ref{ass:support}, and~\ref{ass:differentiable}, and let $\big(\bDelta_{\balpha}\big)_t$ and $\big(\bDelta_{\bnu}\big)_t$ be as in Lemma~\ref{lemma:alphaExpansionGeneral}. For any $t$, $\blambda_t\big(\theta^0(D); \bnu\big) = \balpha^{\circ}_t + \big(\bDelta_{\blambda}\big)_t \Delta + o(\Delta)$ and
\begin{equation}
\blambda_{t + 1 \vert t}\big(\theta^0(D); \bnu\big) = \balpha^{\circ}_{t + 1} + \big(\bDelta_{\blambda}\big)_{t + 1 \vert t} \Delta + o(\Delta),
\end{equation}
with
\begin{align}
\big(\bDelta_{\blambda}\big)_0 & = \bPi \delta_0, \label{eq:lambdaInitGeneral}\\
\big(\bDelta_{\blambda}\big)_{t + 1 \vert t} & = \Big[ \big(\bDelta_{\blambda}\big)_t^\top \mathbf{K}^{\circ}_t + \big(\balpha^{\circ}_t\big)^\top \mathbf{K}'_t\big[ \delta,\, \big(\bar{\bDelta}_{\blambda}\big)_t \big] \Big]^\top,\label{eq:lambdaPredGeneral}\\
\big(\bDelta_{\blambda}\big)_{t + 1} & = \big(\bDelta_{\bnu}\big)_{t + 1} + \big( \bone_M - \bq^{\circ} \big) \odot \big(\bDelta_{\blambda}\big)_{t + 1 \vert t} - \big( \dot{\bq} \delta \big) \odot \balpha^{\circ}_{t + 1}, \label{eq:lambdaUpdateGeneral}
\end{align}
where
\begin{equation}\label{eq:barDeltaGeneral}
\big(\bar{\bDelta}_{\blambda}\big)_t = \big(\bDelta_{\blambda}\big)_t - \balpha^{\circ}_t\, \bone_M^\top \big(\bDelta_{\blambda}\big)_t,
\qquad \text{which satisfies } \bone_M^\top \big(\bar{\bDelta}_{\blambda}\big)_t = 0 .
\end{equation}
We also have $\bmu_t\big(\theta^0(D); \bnu\big) = \bnu_t + \big(\bDelta_{\bmu}\big)_t \Delta + o(\Delta)$ for $t \in \lceil T \rceil$, where
\begin{equation}\label{eq:muGeneral}
\big(\bDelta_{\bmu}\big)_t = \bq^{\circ} \odot \big(\bDelta_{\blambda}\big)_{t \vert t - 1} + \big( \dot{\bq} \delta \big) \odot \balpha^{\circ}_t - \big(\bDelta_{\bnu}\big)_t ,
\end{equation}
and $\big(\bDelta_{\bmu}\big)_t^{(i)} = 0$ for every $i \notin \mathcal{S}$. Finally,
\begin{equation}\label{eq:KLquadraticGeneral}
\begin{split}
& \sum_{t \in \lceil T \rceil} \mathbf{KL}\Big( \Pois\big(\bnu_t\big) \,\Big\Vert\, \Pois\big(\bmu_t\big(\theta^0(D); \bnu\big)\big) \Big)\\
& \quad = \frac{\Delta^2}{2} \sum_{t \in \lceil T \rceil} \sum_{i \in \mathcal{S}_t} \frac{\Big( \big(\bDelta_{\bmu}\big)_t^{(i)} \Big)^2}{(\bq^{\circ})^{(i)} \big(\balpha^{\circ}_t\big)^{(i)}} + o\big(\Delta^2\big).
\end{split}
\end{equation}
\end{lemma}

\begin{proof}
Written out, the recursion \eqref{rec:filter_asym} evaluated at $\theta^0(D)_{\lfloor T \rfloor}$ reads
\begin{equation}\label{eq:filterCoordinatesGeneral}
\begin{aligned}
\blambda_0 & = \bpi_0\big(\theta^{0}_0\big), & \bmu_{t + 1} & = \bq\big(\theta^{0}_{t + 1}\big) \odot \blambda_{t + 1 \vert t},\\
\blambda_{t + 1 \vert t} & = \big[ \blambda_t^\top \mathbf{K}_{\bar{\blambda}_t}\big(\theta^{0}_{t + 1}\big) \big]^\top, & \blambda_{t + 1} & = \bnu_{t + 1} + \big( \bone_M - \bq\big(\theta^{0}_{t + 1}\big) \big) \odot \blambda_{t + 1 \vert t},
\end{aligned}
\end{equation}
with $\bar{\blambda}_t = \blambda_t \oslash \big( \bone_M^\top \blambda_t \big)$ and, by \eqref{eq:deviationDefsGeneral}, $\theta^{0}_0 = \theta^{\star}_0 + \delta_0 \Delta$ and $\theta^{0}_{t + 1} = \theta^{\star} + \delta \Delta$ for every $t$.

The initial condition follows from the first identity in \eqref{eq:firstOrderModelGeneral}: $\blambda_0 = \bpi_0\big(\theta^{\star}_0 + \delta_0 \Delta\big) = \balpha^{\circ}_0 + \bPi \delta_0 \Delta + o(\Delta)$, which is \eqref{eq:lambdaInitGeneral}. We proceed by induction and assume $\blambda_t = \balpha^{\circ}_t + \big(\bDelta_{\blambda}\big)_t \Delta + o(\Delta)$. Two expansions are needed. First, $\bar{\blambda}_t$ is well defined by Corollary~\ref{corol:PAL_positivity}, and, using $\bone_M^\top \balpha^{\circ}_t = 1$ and hence $\bone_M^\top \blambda_t = 1 + \mathcal{O}(\Delta)$, its denominator is bounded away from zero for $\Delta$ small enough,
\begin{equation}
\bar{\blambda}_t
= \frac{\balpha^{\circ}_t + \big(\bDelta_{\blambda}\big)_t \Delta + o(\Delta)}{1 + \bone_M^\top \big(\bDelta_{\blambda}\big)_t \Delta + o(\Delta)}
= \balpha^{\circ}_t + \big(\bar{\bDelta}_{\blambda}\big)_t \Delta + o(\Delta)
\end{equation}
with $\big(\bar{\bDelta}_{\blambda}\big)_t$ as in \eqref{eq:barDeltaGeneral}; it satisfies $\bone_M^\top \big(\bar{\bDelta}_{\blambda}\big)_t = 0$, because $\bone_M^\top \balpha^{\circ}_t = 1$, and is therefore an admissible direction in \eqref{eq:KderivativeGeneral}. Secondly, for the kernel, by the third identity in \eqref{eq:firstOrderModelGeneral},
\begin{equation}
\mathbf{K}_{\bar{\blambda}_t}\big(\theta^{0}_{t + 1}\big) = \mathbf{K}^{\circ}_t + \mathbf{K}'_t\big[ \delta,\, \big(\bar{\bDelta}_{\blambda}\big)_t \big] \Delta + o(\Delta) .
\end{equation}
Multiplying out and using \eqref{eq:baselineTrajectoryGeneral} gives the prediction step,
\begin{align*}
\blambda_{t + 1 \vert t} & = \Big[ \big( \balpha^{\circ}_t + \big(\bDelta_{\blambda}\big)_t \Delta \big)^\top \Big( \mathbf{K}^{\circ}_t + \mathbf{K}'_t\big[ \delta,\, \big(\bar{\bDelta}_{\blambda}\big)_t \big] \Delta \Big) \Big]^\top + o(\Delta)\\
& = \balpha^{\circ}_{t + 1} + \big(\bDelta_{\blambda}\big)_{t + 1 \vert t} \Delta + o(\Delta)
\end{align*}
with $\big(\bDelta_{\blambda}\big)_{t + 1 \vert t}$ as in \eqref{eq:lambdaPredGeneral}. For the emission, by the second identity in \eqref{eq:firstOrderModelGeneral} and $\bnu^{\circ}_{t + 1} = \bq^{\circ} \odot \balpha^{\circ}_{t + 1}$,
\begin{align*}
\bmu_{t + 1} & = \big( \bq^{\circ} + \dot{\bq} \delta \Delta \big) \odot \Big( \balpha^{\circ}_{t + 1} + \big(\bDelta_{\blambda}\big)_{t + 1 \vert t} \Delta \Big) + o(\Delta)\\
& = \bnu^{\circ}_{t + 1} + \Big( \bq^{\circ} \odot \big(\bDelta_{\blambda}\big)_{t + 1 \vert t} + \big( \dot{\bq} \delta \big) \odot \balpha^{\circ}_{t + 1} \Big) \Delta + o(\Delta),
\end{align*}
and subtracting $\bnu_{t + 1} = \bnu^{\circ}_{t + 1} + \big(\bDelta_{\bnu}\big)_{t + 1} \Delta + o(\Delta)$ from Lemma~\ref{lemma:alphaExpansionGeneral} gives \eqref{eq:muGeneral}; its $i$-th entry vanishes for $i \notin \mathcal{S}$ because $(\bq^{\circ})^{(i)}$, $(\dot{\bq} \delta)^{(i)}$, and $\big(\bDelta_{\bnu}\big)_t^{(i)}$ all do. For the update, the same two expansions give
\begin{align*}
\blambda_{t + 1} & = \bnu^{\circ}_{t + 1} + \big( \bone_M - \bq^{\circ} \big) \odot \balpha^{\circ}_{t + 1}\\
& \quad + \Big( \big(\bDelta_{\bnu}\big)_{t + 1} + \big( \bone_M - \bq^{\circ} \big) \odot \big(\bDelta_{\blambda}\big)_{t + 1 \vert t} - \big( \dot{\bq} \delta \big) \odot \balpha^{\circ}_{t + 1} \Big) \Delta + o(\Delta),
\end{align*}
whose leading term equals $\bq^{\circ} \odot \balpha^{\circ}_{t + 1} + \big( \bone_M - \bq^{\circ} \big) \odot \balpha^{\circ}_{t + 1} = \balpha^{\circ}_{t + 1}$; this is \eqref{eq:lambdaUpdateGeneral} and completes the induction.

It remains to prove \eqref{eq:KLquadraticGeneral}. For $x, y > 0$ put $w \coloneqq (y - x) \slash x$, so that $w > -1$. Then $\mathbf{KL}\big(\Pois(x) \Vert \Pois(y)\big) = y - x + x \log(x \slash y) = x \big( w - \log(1 + w) \big)$, and a Taylor expansion yields $w - \log(1 + w) = w^2 \slash 2 + \mathcal{O}(w^3)$ as $w \to 0$. Fix $t \in \lceil T \rceil$. By the definition of the Kullback--Leibler divergence between Poisson distributions with multidimensional rates, the left-hand side of \eqref{eq:KLquadraticGeneral} is the sum over $i \in \lceil M \rceil$ of the corresponding one-dimensional divergences. For $i \notin \mathcal{S}_t$ we have $\bnu_t^{(i)} = \bmu_t^{(i)} = 0$ by Lemma~\ref{lemma:degeneratePairs}, applied with $\theta^{\star, N}_{\lfloor T \rfloor}$ in the role of the truth and $\theta^0(D)_{\lfloor T \rfloor}$ in that of the candidate, since $\bnu$ is the emission trajectory of $\theta^{\star, N}_{\lfloor T \rfloor}$ and hence $\bmu_t = \bmu^{\infty}_t\big(\theta^0(D)_{\lfloor t \rfloor}\big)$, and the $i$-th summand vanishes. Let therefore $i \in \mathcal{S}_t$. By Lemma~\ref{lemma:alphaExpansionGeneral} and \eqref{eq:muGeneral}, $\bnu^{(i)}_t = (\bq^{\circ})^{(i)} \big(\balpha^{\circ}_t\big)^{(i)} + \mathcal{O}(\Delta)$ and $\bmu^{(i)}_t - \bnu^{(i)}_t = \big(\bDelta_{\bmu}\big)_t^{(i)} \Delta + o(\Delta)$, and $(\bq^{\circ})^{(i)} \big(\balpha^{\circ}_t\big)^{(i)} = (\bnu^{\circ}_t)^{(i)} > 0$ by \eqref{eq:zeroPatternEmission} and $i \in \mathcal{S}_t$; in particular $\bnu^{(i)}_t$ and $\bmu^{(i)}_t$ are strictly positive for $\Delta$ small enough. Applying the above with $x = \bnu^{(i)}_t$ and $y = \bmu^{(i)}_t$ gives
\begin{equation}
w = \frac{\bmu^{(i)}_t - \bnu^{(i)}_t}{\bnu^{(i)}_t}
= \frac{\big(\bDelta_{\bmu}\big)_t^{(i)}}{(\bq^{\circ})^{(i)} \big(\balpha^{\circ}_t\big)^{(i)}} \Delta + o(\Delta) .
\end{equation}
Consequently, since $\bnu^{(i)}_t$ is bounded and $w = \mathcal{O}(\Delta)$, we have $\bnu^{(i)}_t \, \mathcal{O}(\abs{w}^3) = o\big(\Delta^2\big)$ and $\mathbf{KL}\Big(\Pois\big(\bnu^{(i)}_t\big) \Big\Vert \Pois\big(\bmu^{(i)}_t\big)\Big) = \frac{\big( \big(\bDelta_{\bmu}\big)_t^{(i)} \big)^2}{2\, (\bq^{\circ})^{(i)} \big(\balpha^{\circ}_t\big)^{(i)}} \Delta^2 + o\big(\Delta^2\big)$. Summing over $(t, i) \in \mathcal{I}$ gives \eqref{eq:KLquadraticGeneral}, since the number of summands is finite and independent of $\Delta$.
\end{proof}

\begin{proposition}[Affine structure]\label{prop:affineGeneral}
Consider the setting of Section~\ref{sec:largeKLalternative} under Assumption~\ref{ass:continuity}(a) and Assumption~\ref{ass:differentiable}. For $v \in \mathbb{R}^{p}$ and $\bw \in \mathbb{R}^M$ with $\bone_M^\top \bw = 0$ put
\begin{equation}\label{eq:oneStepOperatorsGeneral}
\mathbf{K}^{\partial\theta}_t v \coloneqq \big[ (\balpha^{\circ}_t)^\top \mathbf{K}'_t[v, \bzeros_M] \big]^\top,
\qquad
\mathbf{K}^{\partial\bx}_t \bw \coloneqq \big[ (\balpha^{\circ}_t)^\top \mathbf{K}'_t[\bzeros_p, \bw] \big]^\top,
\end{equation}
so that $\big[ (\balpha^{\circ}_t)^\top \mathbf{K}'_t[v, \bw] \big]^\top = \mathbf{K}^{\partial\theta}_t v + \mathbf{K}^{\partial\bx}_t \bw$ by linearity, and let $\mathbf{U}_t$ be the one-step operator
\begin{equation}\label{eq:UtGeneral}
\mathbf{U}_t \bx \coloneqq \big[ \bx^\top \mathbf{K}^{\circ}_t \big]^\top + \mathbf{K}^{\partial\bx}_t\big( \bx - \balpha^{\circ}_t\, \bone_M^\top \bx \big), \qquad \bx \in \mathbb{R}^M ,
\end{equation}
which is well defined because $\bone_M^\top \big( \bx - \balpha^{\circ}_t \bone_M^\top \bx \big) = 0$. Writing $\bx \odot \mathbf{C}$ for the matrix obtained by scaling the $i$-th row of a matrix $\mathbf{C}$ with $M$ rows by $\bx^{(i)}$, which extends $\odot$ from pairs of vectors to a vector and a matrix, define $\mathbf{F}_t, \mathbf{G}_t, \mathbf{W}_t \in \mathbb{R}^{M \times p}$ and $\mathbf{L}_t \in \mathbb{R}^{M \times (p_0 + p)}$ by $\mathbf{F}_0 = \mathbf{W}_0 = \bzeros_{M \times p}$, $\mathbf{L}_0 D = \bPi \delta_0$ and
\begin{align}
\mathbf{F}_{t + 1} & = \mathbf{U}_t \mathbf{F}_t + \ind\{t \geq \tau\}\, \mathbf{K}^{\partial\theta}_t, \qquad \mathbf{G}_t = \bq^{\circ} \odot \mathbf{F}_t + \ind\{t > \tau\}\, \balpha^{\circ}_t \odot \dot{\bq}, \label{eq:FGrecursionGeneral}\\
\mathbf{L}_{t + 1} D & = \big( \bone_M - \bq^{\circ} \big) \odot \big[ \mathbf{U}_t \mathbf{L}_t D + \mathbf{K}^{\partial\theta}_t \delta \big] - \balpha^{\circ}_{t + 1} \odot \dot{\bq} \delta, \label{eq:LrecursionGeneral}\\
\mathbf{W}_{t + 1} & = \big( \bone_M - \bq^{\circ} \big) \odot \mathbf{U}_t \mathbf{W}_t + \mathbf{G}_{t + 1} . \label{eq:WrecursionGeneral}
\end{align}
Then, for every $t$, every $D \in \mathbb{R}^{p_0 + p}$, and every $\Delta_{\theta} \in \mathbb{R}^{p}$,
\begin{equation}\label{eq:affineExpansionsGeneral}
\big(\bDelta_{\balpha}\big)_t = \mathbf{F}_t \Delta_{\theta},
\qquad
\big(\bDelta_{\bnu}\big)_t = \mathbf{G}_t \Delta_{\theta},
\qquad
\big(\bDelta_{\blambda}\big)_t = \mathbf{L}_t D + \mathbf{W}_t \Delta_{\theta},
\end{equation}
and
\begin{equation}\label{eq:affineMuGeneral}
\big(\bDelta_{\bmu}\big)_t = \mathbf{P}_t D - \mathbf{R}_t \Delta_{\theta},
\end{equation}
where
\begin{equation}\label{eq:constantsPtRt}
\begin{split}
& \mathbf{P}_t D = \bq^{\circ} \odot \big[ \mathbf{U}_{t - 1} \mathbf{L}_{t - 1} D + \mathbf{K}^{\partial\theta}_{t - 1} \delta \big] + \balpha^{\circ}_t \odot \dot{\bq} \delta,\\
& \mathbf{R}_t = \mathbf{G}_t - \bq^{\circ} \odot \mathbf{U}_{t - 1} \mathbf{W}_{t - 1} .
\end{split}
\end{equation}
Moreover $\mathbf{L}_t$ and $\mathbf{P}_t$ depend on neither $\tau$ nor $\Delta_{\theta}$, and $\mathbf{F}_t = \mathbf{G}_t = \mathbf{W}_t = \bzeros_{M \times p}$ and $\mathbf{R}_t = \bzeros_{M \times p}$ for every $t \leq \tau$.
\end{proposition}
\begin{proof}
The recursions of Lemma~\ref{lemma:alphaExpansionGeneral} and of Lemma~\ref{lemma:expansionGeneral} are all affine in the triple consisting of $\big(\bDelta_{\blambda}\big)_t$, $D$, and $\Delta_{\theta}$, so it is a matter of collecting terms.

For the truth, $\big(\bDelta_{\balpha}\big)_0 = \bzeros_M = \mathbf{F}_0 \Delta_{\theta}$, and by \eqref{eq:alphaRecursionGeneral} and the linearity of $\mathbf{K}'_t$,
\begin{equation}
\big(\bDelta_{\balpha}\big)_{t + 1} = \big[ \big(\bDelta_{\balpha}\big)_t^\top \mathbf{K}^{\circ}_t \big]^\top + \mathbf{K}^{\partial\bx}_t \big(\bDelta_{\balpha}\big)_t + \ind\{t \geq \tau\}\, \mathbf{K}^{\partial\theta}_t \Delta_{\theta} .
\end{equation}
Since $\bone_M^\top \big(\bDelta_{\balpha}\big)_t = 0$ by Lemma~\ref{lemma:alphaExpansionGeneral}, the first two terms are $\mathbf{U}_t \big(\bDelta_{\balpha}\big)_t$, so as $\big(\bDelta_{\balpha}\big)_t = \mathbf{F}_t \Delta_{\theta}$ by the induction hypothesis $\big(\bDelta_{\balpha}\big)_{t + 1} = \big( \mathbf{U}_t \mathbf{F}_t + \ind\{t \geq \tau\} \mathbf{K}^{\partial\theta}_t \big) \Delta_{\theta}$, which is the recursion for $\mathbf{F}_t$ in \eqref{eq:FGrecursionGeneral}. Looking at \eqref{eq:deltaNuGeneral} we can notice that:
$$
\big(\bDelta_{\bnu}\big)_t = \bq^{\circ} \odot \mathbf{F}_t \Delta_{\theta} + \big( \dot{\bq}\, \ind\{t > \tau\} \Delta_{\theta} \big) \odot \balpha^{\circ}_t,
$$
from which we can get the expression for $\mathbf{G}_t$.

For the filter, $\big(\bDelta_{\blambda}\big)_0 = \bPi \delta_0 = \mathbf{L}_0 D + \mathbf{W}_0 \Delta_{\theta}$. By \eqref{eq:barDeltaGeneral}, the state argument in \eqref{eq:lambdaPredGeneral} is $\big(\bDelta_{\blambda}\big)_t - \balpha^{\circ}_t \bone_M^\top \big(\bDelta_{\blambda}\big)_t$, so that $\big(\bDelta_{\blambda}\big)_{t + 1 \vert t} = \mathbf{U}_t \big(\bDelta_{\blambda}\big)_t + \mathbf{K}^{\partial\theta}_t \delta$, and substituting this into \eqref{eq:lambdaUpdateGeneral} gives
\begin{equation}
\big(\bDelta_{\blambda}\big)_{t + 1} = \big( \bone_M - \bq^{\circ} \big) \odot \big[ \mathbf{U}_t \big(\bDelta_{\blambda}\big)_t + \mathbf{K}^{\partial\theta}_t \delta \big] - \balpha^{\circ}_{t + 1} \odot \dot{\bq} \delta + \big(\bDelta_{\bnu}\big)_{t + 1} .
\end{equation}
Inserting $\big(\bDelta_{\blambda}\big)_t = \mathbf{L}_t D + \mathbf{W}_t \Delta_{\theta}$ and $\big(\bDelta_{\bnu}\big)_{t + 1} = \mathbf{G}_{t + 1} \Delta_{\theta}$ and separating the terms carrying $D$ from those carrying $\Delta_{\theta}$ yields \eqref{eq:LrecursionGeneral} and \eqref{eq:WrecursionGeneral}, completing the induction. Substituting the same expression for $\big(\bDelta_{\blambda}\big)_{t \vert t - 1}$ into \eqref{eq:muGeneral} and separating in the same way gives \eqref{eq:affineMuGeneral}.

The matrices $\mathbf{U}_t$, $\mathbf{K}^{\partial\theta}_t$, $\bq^{\circ}$, $\balpha^{\circ}_t$, $\dot{\bq}$, and $\bPi$ are built from the baseline alone, so $\mathbf{L}_t$, and hence $\mathbf{P}_t$, depend on neither $\tau$ nor $\Delta_{\theta}$. Finally, if $t + 1 \leq \tau$ then $\ind\{t \geq \tau\} = 0$, so $\mathbf{F}_{t + 1} = \mathbf{U}_t \mathbf{F}_t$; with $\mathbf{F}_0 = \bzeros_{M \times p}$, induction gives $\mathbf{F}_t = \bzeros_{M \times p}$ for $t \leq \tau$, then $\mathbf{G}_t = \bzeros_{M \times p}$ because $\ind\{t > \tau\} = 0$, then $\mathbf{W}_t = \bzeros_{M \times p}$ by the same induction on \eqref{eq:WrecursionGeneral}, and finally $\mathbf{R}_t = \mathbf{G}_t - \bq^{\circ} \odot \mathbf{U}_{t - 1} \mathbf{W}_{t - 1} = \bzeros_{M \times p}$.
\end{proof}

\begin{proof}[Proof of Lemma~\ref{lemma:expansionMu}]
Lemmas~\ref{lemma:alphaExpansionGeneral}~and~\ref{lemma:expansionGeneral} give the expansion $\bmu_t\big(\theta^0(D); \bnu\big) = \bnu_t + \big(\bDelta_{\bmu}\big)_t \Delta + o(\Delta)$; Proposition~\ref{prop:affineGeneral} gives the affine form \eqref{eq:affineMuGeneral}, establishing \eqref{eq:affineMu}, and \eqref{eq:KLquadratic} is \eqref{eq:KLquadraticGeneral}.

It remains to show that both remainders are uniform over $\Theta^{\mathrm{pre}}$, over $\norm{\Delta_\theta}_2 = 1$, and over $\norm{D}_2 \leq c_D$, for an arbitrary but fixed $c_D < \infty$. We first show that all parameters involved lie in a common compact subset of the interior of $\Theta_{\mathrm{init}} \times \Theta$. On this set the first derivatives are uniformly continuous, which gives the uniformity of the remainder of the expansion of $\bmu_t$, and from it we deduce the uniformity of the remainder in \eqref{eq:KLquadraticGeneral}.

\emph{A common compact set.} By Assumption~\ref{ass:differentiable}, $\Theta^{\mathrm{pre}}$ is a compact subset of the interior of $\Theta_{\mathrm{init}} \times \Theta$. Hence there is an $r_1 > 0$ such that the closed $r_1$-neighbourhood
\begin{equation*}
\mathcal{N}_{r_1} \coloneqq \Big\{ z_1 : \inf_{z_2 \in \Theta^{\mathrm{pre}}} \norm{z_1 - z_2}_2 \leq r_1 \Big\}
\end{equation*}
is compact and still contained in the interior of $\Theta_{\mathrm{init}} \times \Theta$. Let $z = (\theta_0^\star,\theta^\star) \in \Theta^{\mathrm{pre}}$ be a pre-change pair and let $\norm{D}_2 \leq c_D$. It follows from the triangle inequality for the first inequality and from $z \in \Theta^{\mathrm{pre}}$ for the second that the candidate pair $z + \Delta D$ satisfies
$$
\inf_{z_2 \in \Theta^{\mathrm{pre}}} \norm{z+\Delta D-z_2}_2
\leq \inf_{z_2 \in \Theta^{\mathrm{pre}}} \norm{z- z_2}_2 + \norm{\Delta D}_2
\leq \norm{\Delta D}_2 \le c_D \Delta.
$$
Likewise, the pair $z + \Delta (\bzeros_{p_0}^\top, \Delta_\theta^\top)^\top$, which carries the post-change evolution parameter, has distance at most $\Delta$ from $\Theta^{\mathrm{pre}}$, since $\norm{\Delta_\theta}_2 = 1$. Therefore, if
\begin{equation*}
0 < \Delta < \frac{r_1}{\max\{c_D, 1\}},
\end{equation*}
both pairs and the segments joining them to $z$ lie in $\mathcal{N}_{r_1}$, simultaneously for every pre-change pair, every $\norm{D}_2\leq c_D$, and every $\Delta_\theta$ with $\norm{\Delta_\theta}_2 = 1$.

\emph{Uniformity of the expansion of $\bmu_t$.} For a pre-change pair $z=(\theta_0^\star,\theta^\star)\in\Theta^{\mathrm{pre}}$ and perturbations $u=(u_0,u_1)$ and $v$, let $\theta_z^0(u)$ be the no-change vector with initial parameter $\theta_0^\star+u_0$ and evolution parameter $\theta^\star+u_1$, and let $\bnu(z,v)$ be the emission trajectory of the truth with pre-change pair $z$ and post-change evolution parameter $\theta^\star+v$. We define the residuals
\begin{equation*}
\mathbf{m}_t(z; u, v) \coloneqq \bmu_t\big(\theta_z^0(u); \bnu(z, v)\big) - \bnu_t(z, v).
\end{equation*}
At $(u, v) = (0, 0)$ the truth has no change and the candidate coincides with it, so $\mathbf{m}_t(z; 0, 0) = \bzeros_M$ by \eqref{eq:baselineFixedPoint}. The residual in the expansion of $\bmu_t$ is $\mathbf{m}_t(z; \Delta D, \Delta \Delta_\theta)$, since the truth changes at $\tau$ and the candidate is $\theta_z^0(\Delta D) = \theta^0(D)$. By the previous step, we may restrict $(z, u, v)$ to the compact set of triples with $z\in\Theta^{\mathrm{pre}}$, $\norm{u}_2 \leq r_1$, and $\norm{v}_2 \leq r_1$, on which all parameters lie in $\mathcal{N}_{r_1}$ and are hence admissible. By Assumption~\ref{ass:continuity}(a), and since the denominators of the normalisations are strictly positive by Corollary~\ref{corol:PAL_positivity}, $\mathbf{m}_t$ is a composition of continuously differentiable maps. Hence it is continuously differentiable in $(u, v)$, with a derivative $\partial_{(u,v)} \mathbf{m}_t$ that is jointly continuous in $(z, u, v)$, and $\partial_{(u,v)} \mathbf{m}_t$ is uniformly continuous on this compact set by the Heine--Cantor theorem.

By the chain rule, the derivative at $\Delta = 0$ of the map $\Delta \mapsto \mathbf{m}_t(z; \Delta D, \Delta \Delta_\theta)$ is $\partial_{(u,v)} \mathbf{m}_t(z; 0, 0)$ applied to $\big(D^\top, \Delta_\theta^\top\big)^\top$, while Lemmas~\ref{lemma:alphaExpansionGeneral} and~\ref{lemma:expansionGeneral} and Proposition~\ref{prop:affineGeneral} show that this map equals $(\mathbf{P}_t D - \mathbf{R}_t \Delta_\theta) \Delta + o(\Delta)$. Hence
\begin{equation*}
\partial_{(u,v)} \mathbf{m}_t(z; 0, 0) \begin{pmatrix} D\\ \Delta_\theta \end{pmatrix} = \mathbf{P}_t D - \mathbf{R}_t \Delta_\theta,
\end{equation*}
and, as $\mathbf{m}_t(z; 0, 0) = \bzeros_M$, the remainder of the expansion is
$$
\tilde{\mathbf{m}}_{t,\Delta}
\coloneqq
\mathbf{m}_t(z;\Delta D,\Delta\Delta_\theta)
-\Delta(\mathbf{P}_t D- \mathbf{R}_t\Delta_\theta).
$$
The fundamental theorem of calculus, applied to $s \mapsto \mathbf{m}_t(z; s \Delta D, s \Delta \Delta_\theta)$ on $[0, 1]$, gives
\begin{equation*}
\tilde{\mathbf{m}}_{t,\Delta} = \int_0^1 \Big[ \partial_{(u,v)} \mathbf{m}_t(z; s \Delta D, s \Delta \Delta_\theta) - \partial_{(u,v)} \mathbf{m}_t(z; 0, 0) \Big] \begin{pmatrix} D\\ \Delta_\theta \end{pmatrix} \Delta \, \mathrm{d}s.
\end{equation*}
Let $\epsilon>0$. By the uniform continuity of $\partial_{(u,v)} \mathbf{m}_t$, there is an $h_\epsilon > 0$, independent of $z$, $D$, and $\Delta_\theta$, such that the difference of derivatives in this integral has operator norm $\norm{\cdot}_{\mathrm{op}}$ at most $\epsilon$ whenever $\norm{\big(D^\top, \Delta_\theta^\top\big)^\top \Delta}_2 < h_\epsilon$. Since $\norm{D}_2 \leq c_D$ and $\norm{\Delta_\theta}_2 = 1$,
\begin{equation*}
\norm{\begin{pmatrix} D\\ \Delta_\theta \end{pmatrix} \Delta}_2 = \Delta \sqrt{\norm{D}_2^2 + \norm{\Delta_\theta}_2^2} \leq \Delta \sqrt{c_D^2 + 1},
\end{equation*}
so that this condition holds, for every $s \in [0, 1]$, as soon as $\Delta \sqrt{c_D^2 + 1} < h_\epsilon$. For all such $\Delta$ and every $t$, it follows that
$$
\sup_{
z \in \Theta^{\mathrm{pre}},\, \norm{D}_2\leq c_D,\, \norm{\Delta_\theta}_2=1} 
\frac{\norm{\tilde{\mathbf{m}}_{t,\Delta}}_2}{\Delta}
\leq \epsilon \sqrt{c_D^2 + 1}.
$$
As $\epsilon>0$ was arbitrary, the remainder of the expansion of $\bmu_t$ is $o(\Delta)$ uniformly over the stated sets. The same argument, with Lemma~\ref{lemma:alphaExpansionGeneral} and Proposition~\ref{prop:affineGeneral} identifying the derivative as $\mathbf{G}_t \Delta_\theta$, shows that the linear expansion of $\bnu_t$ holds uniformly as well.

\emph{Uniformity of the expansion of the divergences.} By Lemmas~\ref{lemma:zeroPattern} and~\ref{lemma:degeneratePairs}, the left-hand side of \eqref{eq:KLquadraticGeneral} is the sum of the one-dimensional divergences over $(t,i)\in\mathcal I$, and $\mathcal I$ does not depend on the parameters. Fix $(t,i)\in\mathcal I$ and write
$$
\nu\coloneqq\bnu_t(z,\Delta\Delta_\theta)^{(i)},
\qquad
\mu\coloneqq\bmu_t\bigl(\theta^0(D);\bnu\bigr)^{(i)},
$$
let $\mathrm{kl}(x, y)$ denote $\mathbf{KL}\big(\Pois(x) \Vert \Pois(y)\big)$ for $x, y \geq 0$, and let $\nu^{\circ} \coloneqq (\bnu^{\circ}_t)^{(i)} = (\bq^{\circ})^{(i)} (\balpha^{\circ}_t)^{(i)}$ be the denominator of the summand of $(t, i)$ in \eqref{eq:KLquadraticGeneral}. By the uniform expansions of $\bmu_t$ and $\bnu_t$,
$$
\mu-\nu=a\Delta+o(\Delta),
\qquad
\nu=\nu^\circ+\mathcal{O}(\Delta),
$$
uniformly over the stated sets, where $a \coloneqq \big(\bDelta_{\bmu}\big)_t^{(i)}$ is bounded uniformly over these sets, since it depends continuously on the pre-change pair, on $D$, and on $\Delta_\theta$, all of which range over compact sets. By Lemma~\ref{lemma:uniformLowerBounds}, $\nu \geq c_{\bmu}$ and $\nu^\circ \geq c_{\bmu}$ uniformly over the stated sets, so that
$$
w\coloneqq\frac{\mu-\nu}{\nu}=\mathcal{O}(\Delta)
$$
uniformly. Since $\mathrm{kl}(\nu,\mu) = \mu - \nu + \nu \log(\nu \slash \mu) = \nu\bigl(w-\log(1+w)\bigr)$, the expansion $\log(1+w)=w-w^2/2+o(w^2)$ gives
$$
\mathrm{kl}(\nu,\mu)
=\frac{\nu w^2}{2} + \nu\, o\big(w^2\big)
=\frac{(\mu-\nu)^2}{2\nu}+o(\Delta^2)
$$
uniformly, where the remainder is $o(\Delta^2)$ because $\nu w^2=(\mu-\nu)^2 \slash \nu=\mathcal{O}(\Delta^2)$ uniformly. Moreover, uniformly over the same sets,
$$
(\mu-\nu)^2=a^2\Delta^2+o(\Delta^2),
\qquad
\frac1\nu=\frac1{\nu^\circ}+\mathcal{O}(\Delta),
$$
the latter since $\nu, \nu^\circ \geq c_{\bmu}$. Hence
\begin{align*}
\mathrm{kl}(\nu,\mu)
&=
\frac12\bigl(a^2\Delta^2+o(\Delta^2)\bigr)
\left(\frac1{\nu^\circ}+\mathcal{O}(\Delta)\right)
+o(\Delta^2)\\
&=
\frac{a^2\Delta^2}{2\nu^\circ}+o(\Delta^2),
\end{align*}
uniformly over the stated sets. Summing over the finite index set $\mathcal I$ shows that the remainder in \eqref{eq:KLquadraticGeneral} is uniform, which completes the proof.
\end{proof}

\subsection{Proof of Theorem~\ref{theorem:largeKLGeneral}}\label{app:largeKLGeneral}

Lemma~\ref{lemma:interchange} isolates, in abstract form, the interchange of expansion and minimisation described in Section~\ref{sec:largeKLalternative}; Lemma~\ref{lemma:quadraticConstantGeneral} verifies its hypotheses for $-\mathcal{C}_T$ and establishes the expansion of $-\mathcal{C}_T$, uniformly over the truths in $\Theta_{T,\tau}^{1}\big(\Theta^{\mathrm{pre}}\big)$. Theorem~\ref{theorem:largeKLGeneral} is deduced from it at the end of this subsection.

By \eqref{eq:affineMu} we have, for every $(t, i) \in \mathcal{I}$, every $D \in \mathbb{R}^{p_0 + p}$ and every $\Delta_{\theta} \in \mathbb{R}^{p}$,
\begin{equation}\label{eq:residualIdentityGeneral}
\frac{\big(\bDelta_{\bmu}\big)_t^{(i)}}{\sqrt{(\bq^{\circ})^{(i)} \big(\balpha^{\circ}_t\big)^{(i)}}} = \big(\mathbf{A} D - \mathbf{B} \Delta_{\theta}\big)^{(t, i)}.
\end{equation}

\begin{lemma}[Interchanging an expansion with a minimisation]\label{lemma:interchange}
Let $(\mathcal{X}, \operatorname{dist})$ be a compact metric space. Let $x^{\circ} \in \mathcal{X}$ be such that, for some $\varrho_0 > 0$, the ball $\{x : \operatorname{dist}(x, x^{\circ}) < \varrho_0\}$ is identified with $\{u \in \mathbb{R}^k : \norm{u}_2 < \varrho_0\}$ by a map $u \mapsto x^{\circ} + u$ with $\operatorname{dist}(x^{\circ} + u, x^{\circ}) = \norm{u}_2$. For $\epsilon > 0$ let $f_{\epsilon} : \mathcal{X} \to [0, \infty]$ be such that $m_{\epsilon} \coloneqq \inf_{x \in \mathcal{X}} f_{\epsilon}(x)$ is attained. Suppose there are a continuous $\Psi : \mathbb{R}^k \to [0, \infty)$ and constants $a, \epsilon_1 > 0$ and $\varrho_1 \in (0, \varrho_0)$ with

\begin{align}
& \lim_{\epsilon \downarrow 0}\ \sup_{\norm{u}_2 \leq b}\ \Big\vert\, \epsilon^{-2} f_{\epsilon}\big(x^{\circ} + \epsilon u\big) - \Psi(u) \,\Big\vert = 0 \qquad \text{for every } b > 0, \label{eq:A1}\\
& \liminf_{\epsilon \downarrow 0}\ \inf_{x\, :\, \operatorname{dist}(x, x^{\circ}) \geq \varrho} f_{\epsilon}(x) > 0 \qquad \text{for every } \varrho > 0, \label{eq:A2}\\
& f_{\epsilon}\big(x^{\circ} + u\big) \geq a \norm{u}_2^2 - a^{-1} \epsilon^2 \qquad \text{for } \norm{u}_2 \leq \varrho_1 \text{ and } \epsilon \leq \epsilon_1 . \label{eq:A3}
\end{align}
Then
\begin{equation}\label{eq:interConclusion}
\lim_{\epsilon \downarrow 0} \epsilon^{-2} m_{\epsilon} = \inf_{u \in \mathbb{R}^k} \Psi(u),
\end{equation}
and there exist $b' < \infty$ and $\epsilon_5 > 0$ such that every $\hat{x}_{\epsilon} \in \mathcal{X}$ with $f_{\epsilon}\big(\hat{x}_{\epsilon}\big) = m_{\epsilon}$ satisfies $\operatorname{dist}\big(\hat{x}_{\epsilon}, x^{\circ}\big) \leq b' \epsilon$ for every $\epsilon \leq \epsilon_5$.
\end{lemma}
\begin{proof}
We bound $\epsilon^{-2} m_{\epsilon}$ from above and from below by $\inf_{u} \Psi(u)$, up to an error vanishing as $\epsilon \downarrow 0$.

\emph{Upper bound.} Let $\zeta > 0$ be arbitrary but fixed. Since $\Psi \geq 0$, the infimum $\inf_{u} \Psi(u)$ is finite, so by its definition there is a $u_{\zeta} \in \mathbb{R}^k$ with $\Psi(u_{\zeta}) \leq \inf_{u \in \mathbb{R}^k} \Psi(u) + \zeta$. For every $\epsilon$ small enough such that $\epsilon \norm{u_{\zeta}}_2 < \varrho_0$ it follows that $x^{\circ} + \epsilon u_{\zeta} \in \mathcal{X}$. It is therefore one of the competitors in the infimum defining $m_{\epsilon}$, so that $m_{\epsilon} \leq f_{\epsilon}\big(x^{\circ} + \epsilon u_{\zeta}\big)$. Dividing by $\epsilon^2$ and using \eqref{eq:A1} with $b = \norm{u_{\zeta}}_2$,

\begin{equation}
\limsup_{\epsilon \downarrow 0} \epsilon^{-2} m_{\epsilon} \leq \lim_{\epsilon \downarrow 0} \epsilon^{-2} f_{\epsilon}\big(x^{\circ} + \epsilon u_{\zeta}\big) = \Psi(u_{\zeta}) \leq \inf_{u \in \mathbb{R}^k} \Psi(u) + \zeta.
\end{equation}
As $\zeta$ was arbitrary,
\begin{equation}\label{eq:interUpper}
\limsup_{\epsilon \downarrow 0} \epsilon^{-2} m_{\epsilon} \leq \inf_{u \in \mathbb{R}^k} \Psi(u);
\end{equation}
in particular there are $C < \infty$ and $\epsilon_2 > 0$ such that $m_{\epsilon} \leq C \epsilon^2$ for every $\epsilon \leq \epsilon_2$.

The lower bound requires two intermediate steps: \emph{consistency} places $\hat{x}_{\epsilon}$ in a fixed small neighbourhood of $x^{\circ}$, and \emph{rate} shrinks that neighbourhood to radius proportional to $\epsilon$.

\emph{Consistency.} Fix $\varrho \in (0, \varrho_1]$, with $\varrho_1$ as in \eqref{eq:A3}. By \eqref{eq:A2} there are $\kappa > 0$ and $\epsilon_3 > 0$ such that $f_{\epsilon}(x) \geq \kappa$ whenever $\operatorname{dist}(x, x^{\circ}) \geq \varrho$ and $\epsilon \leq \epsilon_3$. Let $\epsilon_4 \leq \min\{\epsilon_2, \epsilon_3\}$ be small enough that $C \epsilon^2 < \kappa$ for $\epsilon \leq \epsilon_4$. Then, by the upper bound, $f_{\epsilon}\big(\hat{x}_{\epsilon}\big) = m_{\epsilon} \leq C \epsilon^2 < \kappa$, so $\hat{x}_{\epsilon}$ cannot lie in the region on which $f_{\epsilon}$ is at least $\kappa$; that is,
\begin{equation}
\operatorname{dist}\big(\hat{x}_{\epsilon}, x^{\circ}\big) < \varrho \leq \varrho_1 \qquad \text{for every } \epsilon \leq \epsilon_4 .
\end{equation}

\emph{Rate.} By the previous step, for $\epsilon \leq \epsilon_4$ the minimiser lies in the ball of radius $\varrho_1 < \varrho_0$ about $x^{\circ}$, so we may write $\hat{x}_{\epsilon} = x^{\circ} + \hat{u}_{\epsilon}$ with $\norm{\hat{u}_{\epsilon}}_2 < \varrho_1$. Applying \eqref{eq:A3} at $u = \hat{u}_{\epsilon}$, and again using $f_{\epsilon}(\hat{x}_{\epsilon}) = m_{\epsilon}$ together with the upper bound,
\begin{equation}
a \norm{\hat{u}_{\epsilon}}_2^2 - a^{-1} \epsilon^2 \leq f_{\epsilon}\big(\hat{x}_{\epsilon}\big) = m_{\epsilon} \leq C \epsilon^2
\qquad \text{for every } \epsilon \leq \epsilon_5 \coloneqq \min\{\epsilon_1, \epsilon_4\},
\end{equation}
and rearranging gives
\begin{equation}\label{eq:interRate}
\operatorname{dist}\big(\hat{x}_{\epsilon}, x^{\circ}\big) = \norm{\hat{u}_{\epsilon}}_2 \leq b' \epsilon,
\qquad
b' \coloneqq \big( (C + a^{-1}) \slash a \big)^{1 \slash 2},
\end{equation}
for every $\epsilon \leq \epsilon_5$. Since nothing in the argument used uniqueness, this holds for every minimiser, and it is the second claim of the lemma.

\emph{Lower bound.} By \eqref{eq:interRate} the point $u = \hat{u}_{\epsilon} \slash \epsilon$ satisfies $\norm{u}_2 \leq b'$, so \eqref{eq:A1} with $b = b'$ may be applied at it. As $x^{\circ} + \epsilon u = \hat{x}_{\epsilon}$ and $f_{\epsilon}(\hat{x}_{\epsilon}) = m_{\epsilon}$, this gives
\begin{equation}
\epsilon^{-2} m_{\epsilon} = \Psi\big(\hat{u}_{\epsilon} \slash \epsilon\big) + o(1) \geq \inf_{u \in \mathbb{R}^k} \Psi(u) + o(1),
\end{equation}
where the $o(1)$ is the supremum in \eqref{eq:A1} over $\norm{u}_2 \leq b'$ and therefore does not depend on $\hat{u}_{\epsilon}$. Hence $\liminf_{\epsilon \downarrow 0} \epsilon^{-2} m_{\epsilon} \geq \inf_{u} \Psi(u)$, which together with \eqref{eq:interUpper} proves \eqref{eq:interConclusion}.
\end{proof}

The three conditions live at different scales. Condition~\eqref{eq:A1} is a statement on a window of width $\epsilon$: it determines the answer but says nothing about competitors further away, since rescaling it back covers only $\norm{u}_2 \leq b \epsilon$. Condition~\eqref{eq:A2} is global and keeps the minimiser in a fixed neighbourhood of $x^{\circ}$; condition~\eqref{eq:A3} is local at a fixed scale and shrinks that neighbourhood to width $\epsilon$, which is where \eqref{eq:A1} may finally be used. Below, \eqref{eq:A1} is the expansion of the Kullback--Leibler divergence, \eqref{eq:A2} is identifiability at the baseline and \eqref{eq:A3} is the full rank of the design; this is what Assumptions~\ref{ass:identifiabilityBaseline}~and~\ref{ass:fullRank} are for.

\begin{lemma}[The leading constant]\label{lemma:quadraticConstantGeneral}
Consider the setting of Section~\ref{sec:largeKLalternative} and let $\mathbf{V}_{\tau}$ be as in \eqref{eq:VtauGeneral}. Suppose that Assumptions~\ref{ass:compact},~\ref{ass:continuity},~\ref{ass:support},~\ref{ass:differentiable},~\ref{ass:fullRank}, and~\ref{ass:identifiabilityBaseline} hold. Then
\begin{equation}\label{eq:CTconstantGeneral}
-\mathcal{C}_T\big(\theta^{\star,0}_{\lfloor T \rfloor}, \theta_{\lfloor T \rfloor}^{\star, N}\big) = \frac{1}{2} \big( \theta^{\star, N}_{\tau + 1} - \theta^{\star, N}_{1} \big)^\top \mathbf{V}_{\tau} \big( \theta^{\star, N}_{\tau + 1} - \theta^{\star, N}_{1} \big) + o\big(\Delta^2\big) ,
\end{equation}
with a remainder that is uniform over the truths in $\Theta_{T,\tau}^{1}\big(\Theta^{\mathrm{pre}}\big)$ of \eqref{eq:TclassGeneral}, in the sense that
\begin{equation}\label{eq:uniformExpansionClassGeneral}
\lim_{h \downarrow 0}\ \sup_{\substack{\theta^{\star, N}_{\lfloor T \rfloor} \in \Theta_{T,\tau}^{1}(\Theta^{\mathrm{pre}})\\ 0 < \Delta \leq h}}\ \frac{1}{\Delta^2} \left\vert -\mathcal{C}_T\big(\theta^{\star,0}_{\lfloor T \rfloor}, \theta^{\star, N}_{\lfloor T \rfloor}\big) - \frac{1}{2} \big( \theta^{\star, N}_{\tau + 1} - \theta^{\star, N}_1 \big)^\top \mathbf{V}_{\tau} \big( \theta^{\star, N}_{\tau + 1} - \theta^{\star, N}_1 \big) \right\vert = 0 .
\end{equation}
The leading term in \eqref{eq:CTconstantGeneral} is non-negative, and it is strictly positive if and only if $\mathbf{B} \Delta_{\theta}$ does not lie in the column space of $\mathbf{A}$, that is, if and only if the no-change model cannot imitate the change to first order.
\end{lemma}

\begin{proof}
By \eqref{eq:C_T_def_sumKL}, $-\mathcal{C}_T$ is a minimisation problem over all no-change vectors. Recall from Section~\ref{sec:largeKLalternative} that $\theta^0(D)$ is the no-change vector with initial parameter $\theta^{\star}_0 + \delta_0 \Delta$ and evolution parameter $\theta^{\star} + \delta \Delta$, so that by \eqref{eq:deviationDefsGeneral} the map $D \mapsto \theta^0(D)$ is a bijection onto the no-change vectors and, by \eqref{eq:C_T_def_sumKL} and the definition of $\theta^{\star,0}_{\lfloor T \rfloor}$ as the maximiser of $\mathcal{C}_T$ over the admissible no-change vectors,
\begin{equation}\label{eq:minOverDGeneral}
-\mathcal{C}_T\big(\theta^{\star,0}_{\lfloor T \rfloor}, \theta_{\lfloor T \rfloor}^{\star, N}\big) = \min_{D\, :\, \theta^0(D) \text{ admissible}} \sum_{t = 1}^{T} \mathbf{KL}\Big( \Pois\big(\bnu_t\big) \,\Big\Vert\, \Pois\big(\bmu_t(\theta^0(D); \bnu)\big) \Big) .
\end{equation}
The minimum is attained: the admissible set is compact by Assumption~\ref{ass:compact}, $\theta^0 \mapsto \bmu_t$ is continuous, and $\bmu \mapsto \mathbf{KL}\big(\Pois(\bnu_t) \Vert \Pois(\bmu)\big)$ is lower semicontinuous on $[0, \infty)^M$, while the objective is finite at the baseline no-change vector $\theta^{\circ}$. Moreover, the objective $\theta^0 \mapsto \sum_{t = 1}^{T} \mathbf{KL}\big(\Pois(\bnu_t) \Vert \Pois(\bmu_t(\theta^0; \bnu))\big)$ is continuous on $\Theta_T^{0}$, since the rates on $\mathcal{I}$ are bounded away from zero by Lemma~\ref{lemma:uniformLowerBounds}, and the pairs outside $\mathcal{I}$ contribute nothing by Lemma~\ref{lemma:degeneratePairs}.

We apply Lemma~\ref{lemma:interchange}. Writing
\begin{equation}\label{eq:unscaledDeviationGeneral}
v\big(\theta^0\big) \coloneqq \Big( \big(\theta^0_0 - \theta^{\star}_0\big)^\top, \big(\theta^0_1 - \theta^{\star}\big)^\top \Big)^\top \in \mathbb{R}^{p_0 + p}
\end{equation}
for the unscaled deviation of a no-change vector from the baseline, so that $v\big(\theta^0\big) = \bzeros_{p_0 + p}$ exactly when $\theta^0_{\lfloor T \rfloor} = \theta^{\circ}$ and $v\big(\theta^0(D)\big) = D \Delta$, we take
\begin{equation}\label{eq:dictionaryGeneral}
\begin{split}
& \mathcal{X} = \Theta_T^{0}, \qquad \operatorname{dist}\big(\theta^0, \tilde{\theta}^0\big) = \norm{v(\theta^0) - v(\tilde{\theta}^0)}_2,\\
& x^{\circ} = \theta^{\circ}, \qquad k = p_0 + p, \qquad \epsilon = \Delta,
\end{split}
\end{equation}
and
\begin{equation}\label{eq:dictionaryGeneralTwo}
\begin{split}
& f_{\Delta}\big(\theta^0\big) \coloneqq \sum_{t = 1}^{T} \mathbf{KL}\Big( \Pois\big(\bnu_t\big) \,\Big\Vert\, \Pois\big(\bmu_t(\theta^0; \bnu)\big) \Big) = -\mathcal{C}_T\big(\theta^0, \theta_{\lfloor T \rfloor}^{\star, N}\big),\\
& \Psi(D) \coloneqq \frac{1}{2} \norm{\mathbf{A} D - \mathbf{B} \Delta_{\theta}}_2^2 .
\end{split}
\end{equation}
The criterion $f_{\Delta}$ depends on $\Delta$ through the emission means $\bnu$ of the truth, which depend on the size of the change, cf.~Lemma~\ref{lemma:alphaExpansionGeneral}.

The space $\Theta_T^{0}$ is a copy of $\Theta_{\mathrm{init}} \times \Theta$ and hence compact by Assumption~\ref{ass:compact}, and $\theta^{\circ}$ is interior by Assumption~\ref{ass:differentiable}. Hence the map required by the lemma exists, and it is the inverse of $v$: for $u = \big(u_0^\top, u_1^\top\big)^\top \in \mathbb{R}^{p_0 + p}$ with $\norm{u}_2 < \varrho_0$, where $\varrho_0$ is the distance of $\Theta^{\mathrm{pre}}$ to the boundary of $\Theta_{\mathrm{init}} \times \Theta$, which is positive by the same assumption and does not depend on the pre-change pair, $\theta^{\circ} + u$ denotes the no-change vector with initial parameter $\theta^{\star}_0 + u_0$ and evolution parameter $\theta^{\star} + u_1$, which is the unique element of $\Theta_T^{0}$ with $v(\theta^0) = u$. The map $v$ is the unscaled counterpart of $D$: the two are related by $v\big(\theta^0(D)\big) = D \Delta$, so that $\theta^0(D) = \theta^{\circ} + \Delta D$ and $D$ plays the role of the rescaled variable $u \slash \epsilon$ of the lemma. Moreover $m_{\Delta} = -\mathcal{C}_T\big(\theta^{\star,0}_{\lfloor T \rfloor}, \theta_{\lfloor T \rfloor}^{\star, N}\big)$ by \eqref{eq:minOverDGeneral}, and $\inf_{u \in \mathbb{R}^k} \Psi = \tfrac{1}{2} \Delta_{\theta}^\top \mathbf{V}_{\tau} \Delta_{\theta}$ by \eqref{eq:VtauGeneral}. After substituting $\Delta_{\theta} \Delta = \theta^{\star, N}_{\tau + 1} - \theta^{\star, N}_{1}$, the conclusion of the lemma is therefore \eqref{eq:CTconstantGeneral}. Condition~\eqref{eq:A1} is the expansion \eqref{eq:KLquadratic} of Lemma~\ref{lemma:expansionMu}, written with \eqref{eq:residualIdentityGeneral}, whose remainder is uniform over bounded $D$ and over the truths. It remains to verify \eqref{eq:A2} and \eqref{eq:A3}.

\emph{Notation.} A truth in $\Theta_{T,\tau}^{1}\big(\Theta^{\mathrm{pre}}\big)$ is determined by its pre-change pair $(\theta^{\star}_0, \theta^{\star}) \in \Theta^{\mathrm{pre}}$, by the direction $\Delta_{\theta}$, and by the size $\Delta$ of its change, see \eqref{eq:changeSizeGeneral}. We write $\xi \coloneqq (\theta^{\star}_0, \theta^{\star}, \Delta_{\theta})$ and $\mathcal{U} \coloneqq \Theta^{\mathrm{pre}} \times \{\Delta_{\theta} \in \mathbb{R}^{p} : \norm{\Delta_{\theta}}_2 = 1\}$ for the set of all such triples, which is compact by Assumption~\ref{ass:differentiable}. Conversely, for every $\xi \in \mathcal{U}$ and every $0 < \Delta \leq \varrho_0 \slash 2$ the truth with parameters $(\xi, \Delta)$ lies in $\Theta_{T,\tau}^{1}\big(\Theta^{\mathrm{pre}}\big)$, since $\norm{\Delta_{\theta} \Delta}_2 < \varrho_0$, and at $\Delta = 0$ it is the baseline. We let $\bnu = \bnu(\xi, \Delta)$ be the emission means of this truth, so that $\bnu(\xi, 0) = \bnu^{\circ}$, and define the residual vector $\mathbf{s}\big(\theta^0; \xi, \Delta\big) \in \mathbb{R}^{\mathcal{I}}$ by
\begin{equation*}
\mathbf{s}\big(\theta^0; \xi, \Delta\big)^{(t, i)} \coloneqq \bmu_t\big(\theta^0; \bnu\big)^{(i)} - \bnu_t^{(i)}, \qquad (t, i) \in \mathcal{I}.
\end{equation*}
The pairs outside $\mathcal{I}$ contribute nothing to $f_{\Delta}$ by Lemma~\ref{lemma:degeneratePairs}, so that
\begin{equation}\label{eq:fAsKl}
f_{\Delta}\big(\theta^0\big) = \sum_{(t, i) \in \mathcal{I}} \mathrm{kl}\Big( \bnu_t^{(i)}, \bmu_t\big(\theta^0; \bnu\big)^{(i)} \Big),
\end{equation}
where $\mathrm{kl}$ is the one-dimensional divergence of the proof of Lemma~\ref{lemma:expansionMu} in Appendix~\ref{app:expansionMu}, $\mathrm{kl}(\nu, \mu) = \mathbf{KL}\big(\Pois(\nu) \Vert \Pois(\mu)\big)$, which equals $\mu - \nu + \nu \log(\nu \slash \mu)$ for $\nu, \mu > 0$. By Step~3 of the proof of Lemma~\ref{lemma:klQuadraticMain},
\begin{equation}\label{eq:kllowerbound}
    f_{\Delta}\big(\theta^0\big) \geq \frac{1}{4(1+T)} \norm{\mathbf{s}}_2^2.
\end{equation}
This holds for every $\theta^0_{\lfloor T \rfloor} \in \Theta_T^{0}$, $\xi \in \mathcal{U}$, and $\Delta \in [0, \varrho_0 \slash 2]$, with $\mathbf{s} = \mathbf{s}\big(\theta^0; \xi, \Delta\big)$, since both $\theta^0_{\lfloor T \rfloor}$ and the truth lie in $\Theta_T$. Moreover, the map $\big(\theta^0, \xi, \Delta\big) \mapsto \mathbf{s}\big(\theta^0; \xi, \Delta\big)$ is continuous on the compact set $\Theta_T^{0} \times \mathcal{U} \times [0, \varrho_0 \slash 2]$: it is a finite composition of $\bpi_0$, $\bq$, and $\mathbf{K}$, which are continuous by Assumption~\ref{ass:continuity}, of sums and products, and of divisions by the total masses $\bone_M^\top \blambda_t$, which are at least $c_{\blambda} > 0$ by Lemma~\ref{lemma:uniformLowerBounds}.

\emph{Proof of \eqref{eq:A2}.} Fix $\varrho > 0$ and let
$$
\mathcal{A}_{\varrho}
\coloneqq \left \{ \big(\theta^0_{\lfloor T \rfloor}, \xi\big) \in \Theta_T^{0} \times \mathcal{U} : \norm{v(\theta^0)}_2 \geq \varrho \right \},
$$
where $v$ of \eqref{eq:unscaledDeviationGeneral} depends on $\xi$ through the pre-change pair. It is closed in the compact set $\Theta_T^{0} \times \mathcal{U}$, since $v$ is continuous in $\big(\theta^0, \xi\big)$, and hence compact. The function $\big(\theta^0, \xi\big) \mapsto \norm{\mathbf{s}\big(\theta^0; \xi, 0\big)}_2$ is continuous on $\mathcal{A}_{\varrho}$. It is also strictly positive there. Indeed, if $\mathbf{s}\big(\theta^0; \xi, 0\big) = \bzeros_{\abs{\mathcal{I}}}$, then $\bmu_t\big(\theta^0; \bnu^{\circ}\big)^{(i)} = (\bnu^{\circ}_t)^{(i)}$ for $(t, i) \in \mathcal{I}$, and also for $(t, i) \notin \mathcal{I}$, where both sides vanish by Lemma~\ref{lemma:degeneratePairs}, so that Assumption~\ref{ass:identifiabilityBaseline} forces $\theta^0_{\lfloor T \rfloor} = \theta^{\circ}$, that is $v(\theta^0) = \bzeros_{p_0 + p}$, which contradicts $\big(\theta^0_{\lfloor T \rfloor}, \xi\big) \in \mathcal{A}_{\varrho}$. Hence its minimum $\underline{m}(\varrho)$ over $\mathcal{A}_{\varrho}$ is attained and positive. As $\mathbf{s}$ is continuous on the compact set $\Theta_T^{0} \times \mathcal{U} \times [0, \varrho_0 \slash 2]$, it is uniformly continuous there by the Heine--Cantor theorem. Hence there is an $h_{\varrho} > 0$ such that $\norm{\mathbf{s}\big(\theta^0; \xi, \Delta\big) - \mathbf{s}\big(\theta^0; \xi, 0\big)}_2 \leq \underline{m}(\varrho) \slash 2$ for all $\theta^0_{\lfloor T \rfloor}$, all $\xi$, and all $\Delta \leq h_{\varrho}$. By the reverse triangle inequality for the first inequality, and by the definition of $\underline{m}(\varrho)$ and the choice of $h_{\varrho}$ for the second, for $\big(\theta^0, \xi\big) \in \mathcal{A}_{\varrho}$ and $\Delta \leq h_{\varrho}$,
$$
\norm{\mathbf{s}\big(\theta^0; \xi, \Delta\big)}_2 \geq \norm{\mathbf{s}\big(\theta^0; \xi, 0\big)}_2 - \norm{\mathbf{s}\big(\theta^0; \xi, \Delta\big)-\mathbf{s}\big(\theta^0; \xi, 0\big)}_2 \geq \frac{\underline{m}(\varrho)}{2},
$$
Inserting this into \eqref{eq:kllowerbound} gives, for the same $\big(\theta^0, \xi\big)$ and $\Delta$,
\begin{equation*}
f_{\Delta}\big(\theta^0\big) \geq \frac{1}{4(1+T)}\, \norm{\mathbf{s}\big(\theta^0; \xi, \Delta\big)}_2^2 \geq \frac{\underline{m}(\varrho)^2}{16(1+T)} > 0,
\end{equation*}
which is \eqref{eq:A2}, with a lower bound that does not depend on $\xi$.

\emph{Proof of \eqref{eq:A3}.} For $\xi \in \mathcal{U}$ let
$$
\mathbf{s}_\xi(u,\Delta)
\coloneqq
\mathbf{s}(\theta^\circ+u;\xi,\Delta),
$$
so that $\mathbf{s}_\xi(0,0)=\bzeros_{\abs{\mathcal{I}}}$ by \eqref{eq:baselineFixedPoint}. Since $\bpi_0$, $\bq$, and $\mathbf{K}$ are continuously differentiable by Assumption~\ref{ass:continuity}(a), and the total masses $\bone_M^\top \blambda_t$ by which the filter divides are at least $c_{\blambda} > 0$ by Lemma~\ref{lemma:uniformLowerBounds}, the chain rule shows that $\mathbf{s}_\xi$ is continuously differentiable on $\{\norm{u}_2 \leq \varrho_0 \slash 2\} \times [0, \varrho_0 \slash 2]$, with derivatives jointly continuous in $(\xi,u,\Delta)$. By the Heine--Cantor theorem, these derivatives are uniformly continuous on the compact set $\mathcal{U} \times \{\norm{u}_2 \leq \varrho_0 \slash 2\} \times [0, \varrho_0 \slash 2]$.

We first bound $\mathbf{s}_\xi(u,0)$ from below. Let $\mathbf{J}(\xi)\coloneqq \partial_u \mathbf{s}_\xi(0,0)$. By Lemma~\ref{lemma:expansionMu} and \eqref{eq:residualIdentityGeneral}, its rows are
$$
\mathbf{J}(\xi)^{((t,i),\cdot)}
=
\sqrt{(\bnu_t^\circ)^{(i)}}\,\mathbf{A}^{((t,i),\cdot)},
\qquad (t, i) \in \mathcal{I}.
$$
Hence $\mathbf{J}(\xi)$ has full column rank, by Assumption~\ref{ass:fullRank} and since the active baseline rates are positive by Lemma~\ref{lemma:uniformLowerBounds}. As $\mathbf{J}$ is continuous in $\xi$ and $\mathcal{U}$ is compact, the smallest singular value $\sigma \coloneqq \min_{\xi\in\mathcal U}\sigma_{\min}(\mathbf{J}(\xi))$ is positive, where $\sigma_{\min}$ denotes the smallest singular value of a matrix. By the uniform continuity of $\partial_u \mathbf{s}_\xi$, there is a $\varrho_1\in(0,\varrho_0/2)$, independent of $\xi$, such that $\norm{\partial_u \mathbf{s}_\xi(u', 0) - \mathbf{J}(\xi)}_{\mathrm{op}} \leq \sigma \slash 2$ for all $\xi \in \mathcal{U}$ and all $\norm{u'}_2 \leq \varrho_1$. Since $\mathbf{s}_\xi(u,0) - \mathbf{J}(\xi) u = \int_0^1 \big[ \partial_u \mathbf{s}_\xi(w u, 0) - \partial_u \mathbf{s}_\xi(0, 0) \big] u \,\mathrm{d}w$ by the fundamental theorem of calculus, this gives
$$
\norm{\mathbf{s}_\xi(u,0)-\mathbf{J}(\xi)u}_2
\le\frac{\sigma}{2}\norm{u}_2
\qquad\text{for }\norm{u}_2\le \varrho_1.
$$
It follows from the reverse triangle inequality for the first inequality and from the definition of $\sigma$ for the second that
$$
\norm{\mathbf{s}_\xi(u,0)}_2
\geq \norm{\mathbf{J}(\xi)u}_2 - \frac{\sigma}{2}\norm{u}_2\ge\frac{\sigma}{2}\norm{u}_2
\qquad\text{for }\norm{u}_2\le \varrho_1.
$$

Next we bound the effect of the change. The derivative of $\mathbf{s}_\xi$ with respect to $\Delta$ is bounded on the compact set above, so the mean value theorem gives an $L<\infty$, independent of $\xi$, such that
$$
\norm{\mathbf{s}_\xi(u,\Delta)-\mathbf{s}_\xi(u,0)}_2
\le L\Delta
\qquad \text{for } \norm{u}_2\le \varrho_1 \text{ and } 0\le\Delta\le \varrho_1.
$$
Combining the two bounds with the triangle inequality gives
$$
\frac{\sigma}{2}\norm{u}_2 \le \norm{\mathbf{s}_\xi(u,0)}_2
\le \norm{\mathbf{s}_\xi(u,\Delta)}_2 + L\Delta.
$$
Both sides are non-negative, so squaring and using $(x+y)^2\le2x^2+2y^2$ gives
$$
\norm{\mathbf{s}_\xi(u,\Delta)}_2^2
\ge
\frac{\sigma^2}{8}\norm{u}_2^2-L^2\Delta^2.
$$
Inserting this into \eqref{eq:kllowerbound} gives
$$
f_\Delta(\theta^\circ+u) \geq \frac{1}{4(1+T)} \norm{\mathbf{s}_\xi(u,\Delta)}_2^2
\ge
\frac{\sigma^2}{32(1+T)}\norm{u}_2^2-\frac{L^2}{4(1+T)} \Delta^2.
$$
Hence \eqref{eq:A3} holds with $\epsilon_1 \coloneqq \varrho_1$ and any $a > 0$ such that $a \leq \sigma^2 \slash (32(1+T))$ and $a^{-1} \geq L^2 \slash (4(1+T))$. Neither $a$ nor $\epsilon_1$ depends on $\xi$.

Lemma~\ref{lemma:interchange} now yields \eqref{eq:CTconstantGeneral}. Moreover, by the continuity of $\mathbf{A}$ and $\mathbf{B}$, the compactness of $\mathcal U$, and Assumption~\ref{ass:fullRank}, the minimisers of $\Psi$ are uniformly bounded, and so are the minimal values $\tfrac{1}{2} \Delta_{\theta}^\top \mathbf{V}_{\tau} \Delta_{\theta} \leq \tfrac{1}{2} \norm{\mathbf{B} \Delta_{\theta}}_2^2$. Together with the uniform expansion \eqref{eq:A1} and the common constants in \eqref{eq:A2} and \eqref{eq:A3}, this makes the argument of Lemma~\ref{lemma:interchange} uniform in $\xi$, which proves \eqref{eq:uniformExpansionClassGeneral}. Finally, $\mathbf{I}_{\abs{\mathcal{I}}} - \mathbf{A} \big(\mathbf{A}^\top \mathbf{A}\big)^{-1} \mathbf{A}^\top$ in \eqref{eq:VtauGeneral} is the orthogonal projection onto the orthogonal complement of the column space of $\mathbf{A}$, so that $\Delta_{\theta}^\top \mathbf{V}_{\tau} \Delta_{\theta} = \norm{\big(\mathbf{I}_{\abs{\mathcal{I}}} - \mathbf{A} (\mathbf{A}^\top \mathbf{A})^{-1} \mathbf{A}^\top\big) \mathbf{B} \Delta_{\theta}}_2^2$. Hence the leading term in \eqref{eq:CTconstantGeneral} is non-negative, and it vanishes exactly when $\mathbf{B} \Delta_{\theta}$ lies in the column space of $\mathbf{A}$.
\end{proof}

\begin{proof}[Proof of Theorem~\ref{theorem:largeKLGeneral}]
We show that, for all $N$ large enough, $-\mathcal{C}_T\big(\theta^{\star,0}_{\lfloor T \rfloor}, \theta^{\star, N}_{\lfloor T \rfloor}\big)$ and the quadratic form in \eqref{eq:largeKLsufficientGeneral} are both bounded from above and from below by multiples of $\Delta^2$, with constants that do not depend on the truth. Recall that $\theta^{\star,0}_{\lfloor T \rfloor}$ maximises $\mathcal{C}_T\big(\cdot, \theta^{\star, N}_{\lfloor T \rfloor}\big)$ over $\Theta_T^0$, so that Assumption~\ref{ass:largeKLalternative} is equivalent to
\begin{equation*}
\lim_{N \to \infty}\ \inf_{\theta_{\lfloor T \rfloor}^{\star, N} \in \Theta_{T,\tau}^{1,N}} N\big[-\mathcal{C}_T\big(\theta^{\star,0}_{\lfloor T \rfloor}, \theta_{\lfloor T \rfloor}^{\star, N}\big)\big] = \infty .
\end{equation*}
By the first hypothesis in \eqref{eq:uniformHypothesesGeneral}, the change sizes of the truths in $\Theta_{T,\tau}^{1,N} \subseteq \Theta_{T,\tau}^{1}\big(\Theta^{\mathrm{pre}}\big)$ tend to zero uniformly. Hence \eqref{eq:uniformExpansionClassGeneral} of Lemma~\ref{lemma:quadraticConstantGeneral} applies along the sequence of classes, and the difference between $\Delta^{-2}\big[-\mathcal{C}_T\big(\theta^{\star,0}_{\lfloor T \rfloor}, \theta^{\star, N}_{\lfloor T \rfloor}\big)\big]$ and $\tfrac{1}{2}\Delta_{\theta}^\top \mathbf{V}_{\tau} \Delta_{\theta}$ tends to zero uniformly over $\Theta_{T,\tau}^{1,N}$. The latter is bounded from below by a positive constant by the second hypothesis in \eqref{eq:uniformHypothesesGeneral}, and from above since $\mathbf{V}_{\tau}$ is bounded on $\Theta^{\mathrm{pre}}$ and $\norm{\Delta_\theta}_2 = 1$. Moreover, the quadratic form in \eqref{eq:largeKLsufficientGeneral} equals $\Delta^2 \Delta_{\theta}^\top \mathbf{V}_{\tau} \Delta_{\theta}$, since $\theta^{\star, N}_{\tau + 1} - \theta^{\star, N}_{1} = \Delta_{\theta} \Delta$ by \eqref{eq:changeSizeGeneral}. Hence there are $0 < b_- \leq b_+ < \infty$ and $N_0 \in \mathbb{N}$ such that, for every $N \geq N_0$ and every $\theta^{\star, N}_{\lfloor T \rfloor} \in \Theta_{T,\tau}^{1,N}$,
$$
b_- \Delta^2 \leq -\mathcal{C}_T\big(\theta^{\star,0}_{\lfloor T \rfloor}, \theta^{\star, N}_{\lfloor T \rfloor}\big)
\leq b_+ \Delta^2
\text{ and }
b_- \Delta^2 \leq \tfrac{1}{2}\big(\theta^{\star, N}_{\tau + 1} - \theta^{\star, N}_1\big)^\top \mathbf{V}_{\tau} \big(\theta^{\star, N}_{\tau + 1} - \theta^{\star, N}_1\big)
\leq b_+ \Delta^2.
$$ 
Multiplying by $N$ and taking infima over $\Theta_{T,\tau}^{1,N}$ shows that the limit in Assumption~\ref{ass:largeKLalternative}, the limit in \eqref{eq:largeKLsufficientGeneral}, and the limit of $N \inf_{\Theta_{T,\tau}^{1,N}} \Delta^2$ are infinite together, which proves the theorem.
\end{proof}

\subsection{Proof of Theorem~\ref{theorem:lowerBound}}\label{app:lowerBound}

We require one technical lemma.

\begin{lemma}[Lipschitz square roots]\label{lemma:sqrtLipschitz}
Let Assumptions~\ref{ass:continuity}(a) and~\ref{ass:differentiable} hold, and let $\Theta^{\mathrm{pre}}_1 \coloneqq \{ \theta_1 : (\theta_0, \theta_1) \in \Theta^{\mathrm{pre}} \}$. Then there are $\varrho > 0$ and $L_{1 \slash 2} < \infty$ such that, for every $\theta \in \Theta^{\mathrm{pre}}_1$ and every $\theta' \in \mathbb{R}^p$ with $\norm{\theta' - \theta}_2 \leq \varrho$, the parameter $\theta'$ lies in $\Theta$, and each of the maps $f = \mathbf{K}_{\bar{\bx}}(\cdot)^{(i,j)}$, $f = \bq(\cdot)^{(i)}$, and $f = 1 - \bq(\cdot)^{(i)}$, with $\bar{\bx} \in \mathbb{S}^M$ and $i, j \in \lceil M \rceil$, satisfies
\begin{equation}\label{eq:sqrtLipschitz}
\abs{ \sqrt{f(\theta')} - \sqrt{f(\theta)} } \;\leq\; L_{1 \slash 2} \norm{\theta' - \theta}_2 .
\end{equation}
\end{lemma}
\begin{proof}
The set $\Theta^{\mathrm{pre}}_1$ is compact, as the image of the compact set $\Theta^{\mathrm{pre}}$ under a coordinate projection, and it is contained in the interior of $\Theta$ by Assumption~\ref{ass:differentiable}, since the interior of a product is the product of the interiors. Hence there is a $\varrho > 0$ such that the closed $2\varrho$-neighbourhood $U_{2\varrho}$ of $\Theta^{\mathrm{pre}}_1$ lies in the interior of $\Theta$; we write $U_\varrho \subseteq U_{2\varrho}$ for the closed $\varrho$-neighbourhood. Let $f$ be one of the maps in the statement. It is non-negative, being a probability, and by Assumption~\ref{ass:continuity}(a) its gradient is $L$-Lipschitz and, $\mathbb{S}^M \times U_{2\varrho}$ being compact, bounded by some $L_0 < \infty$ on $U_{2\varrho}$, where $L$ and $L_0$ may be chosen independently of $\bar{\bx}$, $i$, and $j$.

We first show that
\begin{equation}\label{eq:glaeser}
\norm{\nabla f(\theta'')}_2^2 \;\leq\; \kappa f(\theta''), \qquad \kappa \coloneqq \max\{ 2 L, 2 L_0 \slash \varrho \},
\end{equation}
for every $\theta'' \in U_\varrho$. Let $g \coloneqq \nabla f(\theta'') \neq \bzeros_p$, the case $g = \bzeros_p$ being trivial, and $w \coloneqq g \slash \norm{g}_2$. For $s \in [0, \varrho]$ the segment from $\theta''$ to $\theta'' - s w$ lies in $U_{2\varrho}$, since each of its points is within distance $s \leq \varrho$ of $\theta'' \in U_\varrho$, so that $f(\theta'' - s w) \geq 0$, and $f$ is continuously differentiable along it. By the fundamental theorem of calculus for the first equality, since $\nabla f(\theta'')^\top w = g^\top g \slash \norm{g}_2 = \norm{g}_2$ for the second, by the Cauchy--Schwarz inequality and $\norm{w}_2 = 1$ for the first inequality, and since $\nabla f$ is $L$-Lipschitz on $U_{2\varrho}$ for the second inequality,
\begin{align*}
f(\theta'' - s w) & = f(\theta'') - \int_0^s \nabla f(\theta'' - v w)^\top w \,\mathrm{d}v\\
& = f(\theta'') - s \norm{g}_2 - \int_0^s \big( \nabla f(\theta'' - v w) - \nabla f(\theta'') \big)^\top w \,\mathrm{d}v\\
& \leq f(\theta'') - s \norm{g}_2 + \int_0^s \norm{ \nabla f(\theta'' - v w) - \nabla f(\theta'')}_2 \,\mathrm{d}v\\
& \leq f(\theta'') - s \norm{g}_2 + \int_0^s L v \,\mathrm{d}v
\;=\; f(\theta'') - s \norm{g}_2 + \frac{L s^2}{2}.
\end{align*}
Hence, as $f(\theta'' - s w) \geq 0$, $f(\theta'') \geq s \norm{g}_2 - L s^2 \slash 2$ for every $s \in [0, \varrho]$. If $\norm{g}_2 \leq L \varrho$, the choice $s = \norm{g}_2 \slash L$ gives $f(\theta'') \geq \norm{g}_2^2 \slash (2 L)$. Otherwise $s = \varrho$ gives $f(\theta'') \geq \varrho \norm{g}_2 - L \varrho^2 \slash 2 \geq \varrho \norm{g}_2 \slash 2 \geq \varrho \norm{g}_2^2 \slash (2 L_0)$. In both cases \eqref{eq:glaeser} follows.

Now let $\theta$ and $\theta'$ be as in the statement. The segment between them lies in $U_\varrho$, and in particular $\theta' \in \Theta$. For $h > 0$ the map $\sqrt{f + h}$ is continuously differentiable on $U_\varrho$, with gradient $\nabla f \big/ \big( 2 \sqrt{f + h} \big)$ of norm at most $\sqrt{\kappa f} \big/ \big( 2 \sqrt{f + h} \big) \leq \sqrt{\kappa} \slash 2$ by \eqref{eq:glaeser}. The mean value theorem gives $\abs{ \sqrt{f(\theta') + h} - \sqrt{f(\theta) + h} } \leq \tfrac{1}{2} \sqrt{\kappa}\, \norm{\theta' - \theta}_2$, and letting $h \downarrow 0$ proves \eqref{eq:sqrtLipschitz} with $L_{1 \slash 2} \coloneqq \sqrt{\kappa} \slash 2$.
\end{proof}

\begin{proof}[Proof of Theorem~\ref{theorem:lowerBound}]
We first show that there are constants $C < \infty$ and $h_0 > 0$, depending only on the model, on $T$, and on $\Theta^{\mathrm{pre}}$, such that for every $N \in \mathbb{N}$, every $\theta^{\star, N}_{\lfloor T \rfloor} \in \Theta_{T,\tau}^{1}\big(\Theta^{\mathrm{pre}}\big)$ with $\Delta \leq h_0$, and every test $\phi_N$,
\begin{equation}\label{eq:lowerBound}
\mathbb{P}^{\theta^{\circ}}\big( \phi_N = 1 \big) + \mathbb{P}^{\theta^{\star, N}_{\lfloor T \rfloor}}\big( \phi_N = 0 \big) \;\geq\; \tfrac{1}{2} \exp\big( -C N \Delta^2 \big) ,
\end{equation}
where $\theta^{\circ} \in \Theta_T^0$ is the baseline no-change vector of $\theta^{\star, N}_{\lfloor T \rfloor}$. The left-hand side is the sum of the two error probabilities of $\phi_N$ when testing $\theta^{\circ}$ against $\theta^{\star, N}_{\lfloor T \rfloor}$.

Our proof strategy for \eqref{eq:lowerBound} is as follows. The sum of the two error probabilities of any test is bounded from below by the squared Hellinger affinity between the two laws of the observations, and this affinity can only decrease when the unobserved states and transitions are added to the data. The law of the complete data is a product of Multinomial and Binomial steps, and Lemma~\ref{lemma:sqrtLipschitz} bounds the squared Hellinger distance that the change introduces into each step by a multiple of $\Delta^2$ per individual.

We call $\omega \coloneqq \big( \bx_0, \bZ_1, \by^N_1, \ldots, \bZ_T, \by^N_T \big)$ the complete data and write $\mathbb{P} \coloneqq \mathbb{P}^{\theta^{\star, N}_{\lfloor T \rfloor}}$ and $\mathbb{Q} \coloneqq \mathbb{P}^{\theta^{\circ}}$ for its joint laws under $\theta^{\star, N}_{\lfloor T \rfloor}$ and under $\theta^{\circ}$, respectively, and $\mathbb{P}_{\by}$ and $\mathbb{Q}_{\by}$ for the corresponding marginal laws of $\by^N_{\lceil T \rceil}$. All of them are supported on finite sets, and for two probability mass functions $f_1$ and $f_2$ on a finite set we write $\operatorname{aff}(f_1, f_2) \coloneqq \sum_{\omega} \sqrt{f_1(\omega) f_2(\omega)} \in [0, 1]$ for their Hellinger affinity.

\emph{Step 1.} We first bound the affinity of the laws of the observations. Writing each product $\mathbb{P}_{\by}(\by) \mathbb{Q}_{\by}(\by)$ as the product of the minimum and the maximum of its two factors, it follows from the Cauchy--Schwarz inequality for the first inequality and from $\max\big\{ \mathbb{P}_{\by}(\by), \mathbb{Q}_{\by}(\by) \big\} \leq \mathbb{P}_{\by}(\by) + \mathbb{Q}_{\by}(\by)$, whose sum over $\by$ is two, for the second inequality that
\begin{equation}\label{eq:affinityMin}
\begin{split}
\operatorname{aff}\big( \mathbb{P}_{\by}, \mathbb{Q}_{\by} \big)^2
& = \left(\sum_{\by} \sqrt{\min\big\{ \mathbb{P}_{\by}(\by), \mathbb{Q}_{\by}(\by) \big\}}\sqrt{\max\big\{ \mathbb{P}_{\by}(\by), \mathbb{Q}_{\by}(\by) \big\}}\right)^2\\
& \leq \left(\sum_{\by} \min\big\{ \mathbb{P}_{\by}(\by), \mathbb{Q}_{\by}(\by) \big\}\right) \left(\sum_{\by} \max\big\{ \mathbb{P}_{\by}(\by), \mathbb{Q}_{\by}(\by) \big\} \right)\\
& \leq 2 \sum_{\by} \min\big\{ \mathbb{P}_{\by}(\by), \mathbb{Q}_{\by}(\by) \big\}.
\end{split}
\end{equation}
Now let $\phi_N$ be a test, and write $\phi_N(\by) \in \{0, 1\}$ for its decision at the observations $\by$. The equality below is the law of total probability. The first inequality holds since each summand is a convex combination of $\mathbb{P}_{\by}(\by)$ and $\mathbb{Q}_{\by}(\by)$, and hence at least their minimum. The second inequality is \eqref{eq:affinityMin}. The third follows from the Cauchy--Schwarz inequality as well, since $\mathbb{P}_{\by}(\by)$ and $\mathbb{Q}_{\by}(\by)$ are the sums of $\mathbb{P}(\omega)$ and of $\mathbb{Q}(\omega)$ over the $\omega$ with observations $\by$. Hence
\begin{equation}\label{eq:leCam}
\begin{split}
\mathbb{Q}_{\by}(\phi_N = 1) + \mathbb{P}_{\by}(\phi_N = 0) & 
=
\sum_{\by} \left [ \mathbb{Q}_{\by}(\by) \phi_N(\by) + \mathbb{P}_{\by}(\by) \big(1-\phi_N(\by)\big) \right ]\\
&\geq
\sum_{\by} \min\big\{ \mathbb{P}_{\by}(\by), \mathbb{Q}_{\by}(\by) \big\}\\
& \;\geq\; \tfrac{1}{2} \operatorname{aff}\big( \mathbb{P}_{\by}, \mathbb{Q}_{\by} \big)^2 \;\geq\; \tfrac{1}{2} \operatorname{aff}\big( \mathbb{P}, \mathbb{Q} \big)^2 .
\end{split}
\end{equation}

\emph{Step 2.} By \eqref{eq:prevalence_compartmental_model} and \eqref{eq:prevalence_emission},
\begin{equation}
\mathbb{P}(\omega) = \mathbb{P}(\bx_0) \prod_{t = 1}^{T} \mathbb{P}\big( \bZ_t \mid \bx_{t-1} \big)\, \mathbb{P}\big( \by^N_t \mid \bx_t \big),
\end{equation}
and likewise for $\mathbb{Q}$. The two laws of $\bx_0$ coincide, both vectors having the initial parameter $\theta^{\star}_0$, and so do the two conditional laws in every factor with $t \leq \tau$, where both evolution parameters equal $\theta^{\star}$. For $t \in \{\tau + 1, \ldots, T\}$ let $\underline{\operatorname{aff}}_t$ be the smallest affinity between the two conditional laws of $\bZ_t$ given $\bx_{t-1} = \bx$, or between the two conditional laws of $\by^N_t$ given $\bx_t = \bx$, over all $\bx \in \mathbb{N}_0^M$ with $\bone_M^\top \bx = N$, i.e.
\begin{equation}\label{eq:minAffinity}
\begin{split}
\underline{\operatorname{aff}}_t \coloneqq \min_{\substack{\bx \in \mathbb{N}_0^M\\ \bone_M^\top \bx = N}} \min\Big\{ & \operatorname{aff}\Big( \mathbb{P}\big( \bZ_t \in \cdot \mid \bx_{t-1} = \bx \big), \mathbb{Q}\big( \bZ_t \in \cdot \mid \bx_{t-1} = \bx \big) \Big),\\
& \operatorname{aff}\Big( \mathbb{P}\big( \by^N_t \in \cdot \mid \bx_t = \bx \big), \mathbb{Q}\big( \by^N_t \in \cdot \mid \bx_t = \bx \big) \Big) \Big\} ,
\end{split}
\end{equation}
a minimum over finitely many values. Summing over $\by^N_T$, then over $\bZ_T$, and so on backwards in time, every sum being over non-negative terms, gives
\begin{equation}\label{eq:affinityProduct}
\operatorname{aff}\big( \mathbb{P}, \mathbb{Q} \big) \;\geq\; \prod_{t = \tau + 1}^{T} \underline{\operatorname{aff}}_t^{\, 2} .
\end{equation}

\emph{Step 3.} We show that $\underline{\operatorname{aff}}_t \geq \big( 1 - C_H \Delta^2 \big)^N$ for every $t > \tau$, with $C_H \coloneqq M L_{1 \slash 2}^2$, a constant that depends neither on $N$ nor on the truth. Let $h_0 \coloneqq \min\big\{ \varrho, (2 C_H)^{-1 \slash 2} \big\}$, with $\varrho$ and $L_{1 \slash 2}$ as in Lemma~\ref{lemma:sqrtLipschitz}, and let $\Delta \leq h_0$ and $t > \tau$, so that the two evolution parameters are $\theta' \coloneqq \theta^{\star} + \Delta_{\theta} \Delta$ and $\theta^{\star}$, under $\mathbb{P}$ and under $\mathbb{Q}$, respectively. The first entry of the minimum defining $h_0$ makes Lemma~\ref{lemma:sqrtLipschitz} applicable: $\theta^{\star} \in \Theta^{\mathrm{pre}}_1$, since the pre-change pair $(\theta^{\star}_0, \theta^{\star})$ lies in $\Theta^{\mathrm{pre}}$, and $\norm{\theta' - \theta^{\star}}_2 = \Delta \leq \varrho$, since $\norm{\Delta_{\theta}}_2 = 1$ by \eqref{eq:changeSizeGeneral}. Hence \eqref{eq:sqrtLipschitz} with $\theta = \theta^{\star}$ gives, for all $\bar{\bx} \in \mathbb{S}^M$ and $i, j \in \lceil M \rceil$,
\begin{equation}\label{eq:sqrtDifferences}
\begin{split}
& \Big( \sqrt{\mathbf{K}_{\bar{\bx}}(\theta')^{(i,j)}} - \sqrt{\mathbf{K}_{\bar{\bx}}(\theta^{\star})^{(i,j)}} \Big)^2 \;\leq\; L_{1 \slash 2}^2 \Delta^2 ,\\
& \Big( \sqrt{\bq(\theta')^{(i)}} - \sqrt{\bq(\theta^{\star})^{(i)}} \Big)^2 + \Big( \sqrt{1 - \bq(\theta')^{(i)}} - \sqrt{1 - \bq(\theta^{\star})^{(i)}} \Big)^2 \;\leq\; 2 L_{1 \slash 2}^2 \Delta^2 .
\end{split}
\end{equation}
The second entry gives $C_H \Delta^2 \leq 1 \slash 2$, which is used below and in Step~4.

We next compute the affinity between two Multinomial distributions. Let $n \in \mathbb{N}_0$ and $\bv, \bw \in \mathbb{S}^M$. The probability mass function of $\Multi(n, \bv^\top)$ at $\bz \in \mathbb{N}_0^M$ with $\bone_M^\top \bz = n$ is $n! \prod_{j =1}^M (\bv^{(j)})^{\bz^{(j)}} \big/ \bz^{(j)}!$, and likewise for $\bw$. Hence, by the multinomial theorem for the second equality, and by expanding the squares and using $\sum_{j} \bv^{(j)} = \sum_{j} \bw^{(j)} = 1$ for the third, the affinity between two Multinomial distributions with size $n$ and probability vectors $\bv, \bw \in \mathbb{S}^M$ is
\begin{equation}\label{eq:multinomialAffinity}
\begin{split}
& \operatorname{aff}\big( \Multi(n, \bv^\top), \Multi(n, \bw^\top) \big)\\
& \quad = \sum_{\substack{\bz \in \mathbb{N}_0^M\\ \bone_M^\top \bz = n}} \frac{n!}{\prod_{j =1}^M \bz^{(j)}!} \prod_{j =1}^M \Big( \sqrt{\bv^{(j)} \bw^{(j)}} \Big)^{\bz^{(j)}}\\
& \quad = \Big( \sum_{j =1}^M \sqrt{\bv^{(j)} \bw^{(j)}} \Big)^n = \Big( 1 - \tfrac{1}{2} \sum_{j =1}^M \big( \sqrt{\bv^{(j)}} - \sqrt{\bw^{(j)}} \big)^2 \Big)^n ,
\end{split}
\end{equation}

We now bound the affinities in \eqref{eq:minAffinity}, first for the transitions. Given $\bx_{t-1} = \bx$, the rows of $\bZ_t$ are independent, the $i$-th of them Multinomial with size $\bx^{(i)}$ and probability vector the $i$-th row of $\mathbf{K}_{\bar{\bx}}(\theta')$ and of $\mathbf{K}_{\bar{\bx}}(\theta^{\star})$, respectively, where $\bar{\bx} = \bx \oslash N$, by \eqref{eq:prevalence_compartmental_model}. The affinity between two laws of independent components is the product of the affinities between the components, since the square root of a product is the product of the square roots and the sum over a product set factorises. We apply \eqref{eq:multinomialAffinity} with $n = \bx^{(i)}$. The first inequality below holds since each of the $M$ summands is at most $L_{1 \slash 2}^2 \Delta^2$ by the first line of \eqref{eq:sqrtDifferences}. The second holds since $\tfrac{1}{2} M L_{1 \slash 2}^2 \leq C_H$, since $1 - C_H \Delta^2 \geq 1 \slash 2 > 0$, so that raising to non-negative powers preserves the inequality, and since $\sum_{i} \bx^{(i)} = \bone_M^\top \bx = N$. Hence
\begin{align*}
& \operatorname{aff}\Big( \mathbb{P}\big( \bZ_t \in \cdot \mid \bx_{t-1} = \bx \big), \mathbb{Q}\big( \bZ_t \in \cdot \mid \bx_{t-1} = \bx \big) \Big)\\
& \quad = \prod_{i =1}^M \Big( 1 - \tfrac{1}{2} \sum_{j =1}^M \Big( \sqrt{\mathbf{K}_{\bar{\bx}}(\theta')^{(i,j)}} - \sqrt{\mathbf{K}_{\bar{\bx}}(\theta^{\star})^{(i,j)}} \Big)^2 \Big)^{\bx^{(i)}}\\
& \quad \geq \prod_{i =1}^M \big( 1 - \tfrac{1}{2} M L_{1 \slash 2}^2 \Delta^2 \big)^{\bx^{(i)}} \;\geq\; \big( 1 - C_H \Delta^2 \big)^N .
\end{align*}

For the observations, given $\bx_t = \bx$ the coordinates of $\by^N_t$ are independent by \eqref{eq:prevalence_emission}, the $i$-th of them Binomial with size $\bx^{(i)}$ and probability $\bq(\theta')^{(i)}$ under $\mathbb{P}$ and $\bq(\theta^{\star})^{(i)}$ under $\mathbb{Q}$. The Binomial distributions in \eqref{eq:prevalence_emission} are Multinomial distributions with the two categories reported and not reported, whose probabilities $\bq^{(i)}$ and $1 - \bq^{(i)}$ are covered by Lemma~\ref{lemma:sqrtLipschitz} as well; more precisely, a count $y$ of size $n$ corresponds one-to-one to the pair $(y, n - y)$, and this relabelling does not change the affinity. Hence \eqref{eq:multinomialAffinity} with two categories gives the equality below, the second line of \eqref{eq:sqrtDifferences} gives the first inequality, and the second inequality holds for the same reasons as before, now with $L_{1 \slash 2}^2 \leq M L_{1 \slash 2}^2 = C_H$:
\begin{align*}
& \operatorname{aff}\Big( \mathbb{P}\big( \by^N_t \in \cdot \mid \bx_t = \bx \big), \mathbb{Q}\big( \by^N_t \in \cdot \mid \bx_t = \bx \big) \Big)\\
& \quad = \prod_{i =1}^M \Big( 1 - \tfrac{1}{2} \Big[ \Big( \sqrt{\bq(\theta')^{(i)}} - \sqrt{\bq(\theta^{\star})^{(i)}} \Big)^2\\
& \hphantom{\quad = \prod_{i =1}^M \Big( 1 - \tfrac{1}{2} \Big[} + \Big( \sqrt{1 - \bq(\theta')^{(i)}} - \sqrt{1 - \bq(\theta^{\star})^{(i)}} \Big)^2 \Big] \Big)^{\bx^{(i)}}\\
& \quad \geq \prod_{i =1}^M \big( 1 - L_{1 \slash 2}^2 \Delta^2 \big)^{\bx^{(i)}} \;\geq\; \big( 1 - C_H \Delta^2 \big)^N .
\end{align*}
Taking the minimum over $\bx$ in \eqref{eq:minAffinity}, $\underline{\operatorname{aff}}_t \geq \big( 1 - C_H \Delta^2 \big)^N$.

\emph{Step 4.} The function $u \mapsto \log(1 - u) + 2 u$ is concave, vanishes at $u = 0$, and is positive at $u = 1 \slash 2$, so that $\log(1 - u) \geq -2 u$ for $u \in [0, 1 \slash 2]$. As $C_H \Delta^2 \leq 1 \slash 2$, Step~3 therefore gives $\underline{\operatorname{aff}}_t \geq \exp\big( -2 C_H N \Delta^2 \big)$ for every $t > \tau$. Inserting this into \eqref{eq:affinityProduct}, which has $T - \tau \leq T$ factors, gives
\begin{equation*}
\operatorname{aff}\big( \mathbb{P}, \mathbb{Q} \big) \;\geq\; \prod_{t = \tau + 1}^{T} \underline{\operatorname{aff}}_t^{\, 2}
\;\geq\; \exp\big( -4 C_H (T - \tau) N \Delta^2 \big)
\;\geq\; \exp\big( -4 C_H T N \Delta^2 \big).
\end{equation*}
Together with \eqref{eq:leCam}, this proves \eqref{eq:lowerBound} with $C \coloneqq 8 C_H T$, which depends only on $M$, $T$, and the constants of Lemma~\ref{lemma:sqrtLipschitz}.

It remains to deduce the theorem from \eqref{eq:lowerBound}. As the limit inferior in its statement is finite, there are $B < \infty$, indices $N_1 < N_2 < \cdots$, and truths $\theta^{\star,N_k}_{\lfloor T \rfloor} \in \Theta_{T,\tau}^{1,N_k}$ whose change sizes $\Delta_{N_k}$ satisfy $N_k \Delta_{N_k}^2 \leq B$. Then $\Delta_{N_k} \leq (B \slash N_k)^{1 \slash 2} \leq h_0$ for all $k$ large enough, and the baseline no-change vector of $\theta^{\star,N_k}_{\lfloor T \rfloor}$ lies in $\Theta_T^0$. By \eqref{eq:lowerBound}, the sum of the supremum in \eqref{eq:statementNull} and of the supremum in \eqref{eq:statementAlternative}, both with the events replaced as in the statement, is at least $\tfrac{1}{2} e^{-C B}$ for all such $k$, so the two limits cannot both vanish.
\end{proof}

\subsection{Proofs in Section~\ref{sec:SIRmodel}}\label{sec:proofSIR}

To keep the displays readable, we drop the parentheses around the index of an entry in this subsection, e.g.~we write $\bx^S$ for $\bx^{(S)}$ and $\balpha^{\circ, I}_t$ for $\big(\balpha^{\circ}_t\big)^{(I)}$; only the proof of Lemma~\ref{lemma:oneDimRank} and Lemma~\ref{lemma:VtauLower}, which concern the general setting of Section~\ref{sec:largeKLalternative}, keeps them. Since $\mathcal{S} = \{I\}$, we moreover index the rows of the design by $t$ alone, e.g.~$\mathbf{A}^{t, \cdot}$ stands for $\mathbf{A}^{((t, I), \cdot)}$. For a matrix $\mathbf{Z}$ and $k \in \mathbb{N}$ we write $\mathbf{Z}_{\lceil k \rceil}$ for the block of its first $k$ rows and first $k$ columns, whereas $\mathbf{A}_k$ denotes, as in Section~\ref{sec:SIRmodel}, the first $k$ columns of $\mathbf{A}$.

In the setting of Section~\ref{sec:SIRmodel}, the SIR model satisfies every condition of Assumption~\ref{ass:support} except the one on the support of $\mathbf{K}$, since the entry $1 - e^{-\beta(\theta) \bar{\bx}^{I}}$ of \eqref{eq:K_SIR} vanishes at states without infectious individuals, and only there. This condition enters the proofs only in Appendix~\ref{sec:wellDefined}, and the next lemma shows that the conclusions of that appendix hold for the SIR model nevertheless, since the three recursions \eqref{rec:DGP_asym}, \eqref{rec:filter_asym}, and that of Section~\ref{sec:PAL} never reach such a state.

\begin{lemma}[Well-definedness for the SIR model]\label{lemma:wellDefinedSIR}
In the setting of Section~\ref{sec:SIRmodel}, the conclusions of Lemmas~\ref{lemma:PAL_well_defLambdatbartm1Tox}, \ref{lemma:PAL_well_defLambdaTox}, \ref{lemma:zeroPattern}, \ref{lemma:degeneratePairs}, and~\ref{lemma:uniformLowerBounds}, of Propositions~\ref{prop:PAL_well_def} and~\ref{prop:infPAL_well_def}, and of Corollary~\ref{corol:PAL_positivity} hold, with $\mathcal{M}_0 = \{S, I\}$ and $\mathcal{M}_t = \{S, I, R\}$ for $t \in \lceil T \rceil$.
\end{lemma}

\begin{proof}
We compute the vanishing coordinates of every vector involved directly, and then verify the conclusions one by one. Throughout, $\theta_{\lfloor T \rfloor}, \theta^\star_{\lfloor T \rfloor} \in \Theta_T$ are arbitrary. In Steps~1 and~2 the recursion of Section~\ref{sec:PAL} is run on an arbitrary sequence $\by^N_1, \ldots, \by^N_T \in \mathbb{N}_0^3$, so that the bounds obtained there hold for every realisation of the data.

\emph{Step 1: the infectious compartment never empties.} We show by induction over $t \in \lfloor T \rfloor$ that the $S$- and $I$-coordinates of $\balpha_t(\theta^\star_{\lfloor t \rfloor})$, $\blambda^\infty_t(\theta_{\lfloor t \rfloor})$, and $\blambda^N_t(\theta_{\lfloor t \rfloor})$ are positive, with
\begin{equation}\label{eq:infectiousLowerSIR}
\begin{split}
\balpha^{I}_t\big(\theta^\star_{\lfloor t \rfloor}\big) & \geq \pi_- e^{-\gamma_+ t},\\
\blambda^{\infty, I}_t\big(\theta_{\lfloor t \rfloor}\big) & \geq \pi_- \big( (1 - q_+) e^{-\gamma_+} \big)^t,\\
\blambda^{N, I}_t\big(\theta_{\lfloor t \rfloor}\big) & \geq N \pi_- \big( (1 - q_+) e^{-\gamma_+} \big)^t,
\end{split}
\end{equation}
and that the $S$- and $I$-coordinates of $\blambda^\infty_{t \vert t-1}(\theta_{\lfloor t \rfloor})$ and $\blambda^N_{t \vert t-1}(\theta_{\lfloor t \rfloor})$ are positive for $t \in \lceil T \rceil$. At $t = 0$ the three vectors are $\bpi_0(\theta^\star_0)$, $\bpi_0(\theta_0)$, and $N \bpi_0(\theta_0)$. By \eqref{eq:SIRrestrictions} and \eqref{eq:SIRThetaPre}, $\bpi_0 = \big(1 - \pi_{0, I},\ \pi_{0, I},\ 0\big)^\top$ with $\pi_{0, I} \in [\pi_-, \pi_+] \subset (0, 1)$, which gives the claim at $t = 0$. Now let $t \in \lceil T \rceil$ and assume the claim at $t - 1$. Then the three vectors at time $t - 1$ have positive total mass, so that the normalisations in \eqref{rec:filter_asym} and in Section~\ref{sec:PAL} are well defined at time $t$. All entries of \eqref{eq:K_SIR} and of the vectors it is applied to are non-negative, and its first two diagonal entries satisfy $e^{-\beta(\theta) \bar{\bx}^{I}} \geq e^{-\beta_+}$ and $e^{-\gamma(\theta)} \geq e^{-\gamma_+}$ at every state $\bar{\bx} \in \mathbb{S}^3$ and every $\theta \in \Theta$. Hence each prediction step keeps at least the fraction $e^{-\beta_+}$ of the $S$-coordinate and the fraction $e^{-\gamma_+}$ of the $I$-coordinate, which proves the claim for $\balpha_t$, $\blambda^\infty_{t \vert t-1}$, and $\blambda^N_{t \vert t-1}$. The update steps add the non-negative vectors $\bnu_t(\theta^\star_{\lfloor t \rfloor})$ and $\by^N_t$, respectively, to the predicted vector multiplied coordinatewise by $\bone_3 - \bq(\theta_t) = \big(1,\ 1 - q_I(\theta_t),\ 1\big)^\top$, whose entries are all at least $1 - q_+ > 0$. Hence, coordinatewise,
\begin{equation}\label{eq:updateLowerSIR}
\blambda^\infty_t\big(\theta_{\lfloor t \rfloor}\big) \geq (1 - q_+)\, \blambda^\infty_{t \vert t-1}\big(\theta_{\lfloor t \rfloor}\big),
\qquad
\blambda^N_t\big(\theta_{\lfloor t \rfloor}\big) \geq (1 - q_+)\, \blambda^N_{t \vert t-1}\big(\theta_{\lfloor t \rfloor}\big),
\end{equation}
which proves the claim for the two filters and completes the induction. In particular, none of the three recursions evaluates \eqref{eq:K_SIR} at a state with $\bar{\bx}^{I} = 0$.

\emph{Step 2: the supports.} At $t = 0$ the vectors $\balpha_0(\theta^\star_{\lfloor 0 \rfloor})$, $\blambda^\infty_0(\theta_{\lfloor 0 \rfloor})$, and $\blambda^N_0(\theta_{\lfloor 0 \rfloor})$ have support $\{S, I\} = \mathcal{M}_0$, by Step~1 and $\pi_{0, R} = 0$. Now let $t \in \lceil T \rceil$. The $I \to R$ entry of \eqref{eq:K_SIR} is $1 - e^{-\gamma(\theta)} \geq 1 - e^{-\gamma_-} > 0$ at every state and every $\theta \in \Theta$, so each prediction step moves a positive fraction of the $I$-coordinate at time $t - 1$, which is positive by Step~1, to the $R$-coordinate. Together with Step~1 and \eqref{eq:updateLowerSIR}, it follows that $\balpha_t(\theta^\star_{\lfloor t \rfloor})$, $\blambda^\infty_{t \vert t-1}(\theta_{\lfloor t \rfloor})$, $\blambda^\infty_t(\theta_{\lfloor t \rfloor})$, $\blambda^N_{t \vert t-1}(\theta_{\lfloor t \rfloor})$, and $\blambda^N_t(\theta_{\lfloor t \rfloor})$ have support $\{S, I, R\} = \mathcal{M}_t$. Moreover, $\bq(\theta) = \big(0,\ q_I(\theta),\ 0\big)^\top$ with $q_I(\theta) \geq q_- > 0$ for every $\theta \in \Theta$, so that $\mathcal{S} = \{I\}$ and the emission means $\bnu_t(\theta^\star_{\lfloor t \rfloor})$, $\bmu^\infty_t(\theta_{\lfloor t \rfloor})$, and $\bmu^N_t(\theta_{\lfloor t \rfloor})$ have support $\{I\} = \mathcal{S} \cap \mathcal{M}_t$. In particular, $\mathcal{S}_t = \{I\}$.

\emph{Step 3: the well-definedness results.} We first record two facts about the data. The initial state $\bx_0$ is Multinomial with probability parameter $\bpi_0(\theta^\star_0)$, whose $R$-coordinate vanishes, and by \eqref{eq:prevalence_emission} the reported counts $(\by^N_t)^{S}$ and $(\by^N_t)^{R}$ are Binomial with probability parameters $q_S(\theta^\star_t) = q_R(\theta^\star_t) = 0$. Hence, almost surely in $\mathbb{P}$,
\begin{equation}\label{eq:dataZerosSIR}
(\bx_0)^{R} = 0
\qquad \text{and} \qquad
(\by^N_t)^{S} = (\by^N_t)^{R} = 0 \quad \text{for every } t \in \lceil T \rceil ,
\end{equation}
and this null event does not depend on $\theta_{\lfloor T \rfloor}$. Lemmas~\ref{lemma:PAL_well_defLambdatbartm1Tox} and~\ref{lemma:PAL_well_defLambdaTox}, and the second statements of Propositions~\ref{prop:PAL_well_def} and~\ref{prop:infPAL_well_def}, assert that $\bx_t$ vanishes, almost surely under the respective measure, at every coordinate at which $\blambda^N_{t \vert t-1}(\theta_{\lfloor t \rfloor})$, $\blambda^N_t(\theta_{\lfloor t \rfloor})$, or $\blambda^\infty_t(\theta_{\lfloor t \rfloor})$ vanishes. For $t \in \lceil T \rceil$ these vectors have no vanishing coordinate, by Step~2, so these conclusions hold vacuously. At $t = 0$, which only Lemma~\ref{lemma:PAL_well_defLambdaTox} concerns, the only vanishing coordinate of $\blambda^N_0(\theta_{\lfloor 0 \rfloor})$ is $R$, where $\bx_0$ vanishes almost surely by \eqref{eq:dataZerosSIR}. Note that it plays no role that the hidden process itself may lose all its infectious individuals with positive probability, as these conclusions constrain $\bx_t$ at $t = 0$ only. The first statements of the two propositions assert that $\by^N_t$ vanishes almost surely at every coordinate at which $\bmu^N_t(\theta_{\lfloor t \rfloor})$ or $\bmu^\infty_t(\theta_{\lfloor t \rfloor})$ vanishes. By Step~2 these coordinates are $S$ and $R$, at every parameter, so that \eqref{eq:dataZerosSIR} gives both statements, simultaneously for every $\theta_{\lfloor T \rfloor} \in \Theta_T$. Finally, Corollary~\ref{corol:PAL_positivity} follows from \eqref{eq:infectiousLowerSIR}, which even holds for every realisation of the data.

\emph{Step 4: the zero pattern and the lower bounds.} The identities \eqref{eq:zeroPattern} and \eqref{eq:zeroPatternEmission} of Lemma~\ref{lemma:zeroPattern} are the supports computed in Step~2. Of its finite-population inclusions, those for $\bx_t$ and $\blambda^N_t(\theta_{\lfloor t \rfloor})$ are immediate for $t \in \lceil T \rceil$, as $\mathcal{M}_t$ then contains all three compartments, and follow at $t = 0$ from \eqref{eq:dataZerosSIR} and Step~2. Those for $\by^N_t$ and $\bmu^N_t(\theta_{\lfloor t \rfloor})$ follow from \eqref{eq:dataZerosSIR} and Step~2 as well. In Lemma~\ref{lemma:degeneratePairs}, $\mathcal{S}_t = \{I\}$, so that only $i \in \{S, R\}$ has to be considered. There, all four quantities in that lemma vanish, by Step~2 and \eqref{eq:dataZerosSIR}, and the consequence follows as in its proof. It follows from $\bone_3^\top \blambda^\infty_t(\theta_{\lfloor t \rfloor}) \geq \blambda^{\infty, I}_t(\theta_{\lfloor t \rfloor})$ and \eqref{eq:infectiousLowerSIR} that the first half of \eqref{eq:uniformLowerBounds} holds with $c_{\blambda} = \pi_- \big( (1 - q_+) e^{-\gamma_+} \big)^T \in (0, 1]$. The second half, with $c_{\bmu} = q_-^2 \pi_- e^{-\gamma_+ T}$, is Lemma~\ref{lemma:positiveRatesSIR} below, whose proof is a direct computation that uses neither Assumption~\ref{ass:support} nor Lemma~\ref{lemma:uniformLowerBounds}.
\end{proof}

We first record that the four cases of Section~\ref{sec:SIRmodel} are nested, in the sense that everything the analysis requires is inherited by the cases with fewer unknown parameters, and that the leading constant can only decrease as further parameters are left unknown.

\begin{lemma}[Nesting of the cases]\label{lemma:nestedCases}
Let $1 \leq j \leq k \leq 4$. Then,
\begin{enumerate}
\item[(i)] if $\mathbf{A}_k$ has full column rank, so does $\mathbf{A}_j$,
\item[(ii)] if Assumption~\ref{ass:identifiabilityBaseline} holds in case $k$, then it holds in case $j$,
\item[(iii)] $C_j \geq C_k \geq 0$.
\end{enumerate}
\end{lemma}

\begin{proof}[Proof of Lemma~\ref{lemma:nestedCases}]
(i) By definition, the columns of $\mathbf{A}_j$ are a subset of those of $\mathbf{A}_k$, and a subset of a linearly independent set is linearly independent.

(ii) Write $\Theta_T^{0}[k]$ for the set $\Theta_T^{0}$ of case $k$. By definition, $\Theta_T^{0}[j] \subseteq \Theta_T^{0}[k]$. In case $j$, Assumption~\ref{ass:identifiabilityBaseline} asserts two things: that $\theta^{\circ}$ belongs to $\Theta_T^{0}[j]$ and reproduces the baseline emissions, and that no other element of $\Theta_T^{0}[j]$ reproduces them. The first holds in every case and needs no hypothesis, since $\theta^{\circ}$ is the no-change vector carrying the true pre-change value in all four entries, hence in particular in those that case $j$ holds fixed, and since it reproduces the baseline emissions by \eqref{eq:baselineFixedPoint}. For the second, let $\theta^0_{\lfloor T \rfloor} \in \Theta_T^{0}[j]$ satisfy $\bmu_t\big(\theta^0; \bnu^{\circ}\big) = \bnu^{\circ}_t$ for every $t \in \lceil T \rceil$. By the inclusion it lies in $\Theta_T^{0}[k]$ as well, where it satisfies the same identity, so the assumption in case $k$ forces $\theta^0_{\lfloor T \rfloor} = \theta^{\circ}$.

(iii) Since $\mathbf{A}_j D = \mathbf{A}_k \big(D^\top, \bzeros_{k - j}^\top\big)^\top$ for every $D \in \mathbb{R}^{j}$, the minimum defining $C_j$ is taken over a subset of the set over which the one defining $C_k$ is taken, and both are halves of squared norms.
\end{proof}

The positivity of the reported rates is not an assumption but a consequence of Assumptions~\ref{ass:compact}, \ref{ass:continuity}, and~\ref{ass:support}, by Lemma~\ref{lemma:uniformLowerBounds}. The constant $c_{\bmu}$ it supplies is, however, not explicit. In the model of Section~\ref{sec:SIRmodel} it can be computed explicitly, and every pair is active, thanks to the lower bounds $\pi_-$ and $q_-$.
\begin{lemma}[Explicit lower bound for the SIR model]\label{lemma:positiveRatesSIR}
In the setting of Section~\ref{sec:SIRmodel}, $\mathcal{S}_t = \{I\}$ for every $t \in \lceil T \rceil$, so that $\mathcal{I} = \lceil T \rceil \times \{I\}$, and the second half of \eqref{eq:uniformLowerBounds} holds with the explicit constant
\begin{equation}\label{eq:cmuSIR}
c_{\bmu} = q_-^2\, \pi_-\, e^{-\gamma_+ T} > 0 .
\end{equation}
\end{lemma}

\begin{proof}
Only the coordinate $i = I$ has to be considered, since $\mathcal{S} = \{I\}$ by \eqref{eq:SIRrestrictions}. The bound \eqref{eq:nuLowerSIR} below is strictly positive at every $t \in \lceil T \rceil$, so $\mathcal{S}_t = \{I\}$ for every $t$ and $\mathcal{I} = \lceil T \rceil \times \{I\}$, as claimed. All entries of \eqref{eq:K_SIR} and of the vectors it is applied to are non-negative, and the $I \to I$ entry is $e^{-\gamma(\theta_t)} \geq e^{-\gamma_+}$ on $\Theta$, so on the $I$-coordinate one step of \eqref{rec:DGP_asym}, and likewise the prediction step of \eqref{rec:filter_asym}, loses at most the factor $e^{-\gamma_+}$, that is $\balpha^I_t \geq \balpha^I_{t - 1} e^{-\gamma_+}$ and $\blambda^{\infty, I}_{t \vert t - 1} \geq \blambda^{\infty, I}_{t - 1} e^{-\gamma_+}$. For the truth, $\balpha^I_0 = \pi_{0, I}(\theta^{\star}_0) \geq \pi_-$ by \eqref{eq:SIRThetaPre}, whence $\balpha^I_t \geq \pi_- e^{-\gamma_+ t}$ and, for every $\theta^{\star}_{\lfloor T \rfloor} \in \Theta_T$,
\begin{equation}\label{eq:nuLowerSIR}
\bnu^I_t\big(\theta^{\star}_{\lfloor t \rfloor}\big) = q_I(\theta^{\star}_t)\, \balpha^I_t \geq q_-\, \pi_-\, e^{-\gamma_+ t} \qquad \text{for every } t \in \lceil T \rceil .
\end{equation}
For an arbitrary candidate $\theta_{\lfloor T \rfloor} \in \Theta_T$, the update step of \eqref{rec:filter_asym} gives $\blambda^{\infty, I}_t \geq \bnu^I_t\big(\theta^{\star}_{\lfloor t \rfloor}\big)$, its second summand being non-negative, and $\blambda^{\infty, I}_0 = \pi_{0, I}(\theta_0) \geq \pi_-$. Hence $\blambda^{\infty, I}_{1 \vert 0} \geq \pi_- e^{-\gamma_+}$, and $\blambda^{\infty, I}_{t \vert t - 1} \geq q_- \pi_- e^{-\gamma_+ t}$ for $2 \leq t \leq T$ by \eqref{eq:nuLowerSIR}. Multiplying by $q_I(\theta_t) \geq q_-$ and using $q_- \leq 1$ and $t \leq T$ gives $\big(\bmu^{\infty}_t(\theta_{\lfloor t \rfloor})\big)^{I} \geq q_-^2\, \pi_-\, e^{-\gamma_+ T}$ in both cases, for every $t \in \lceil T \rceil$ and all $\theta_{\lfloor T \rfloor}, \theta^{\star}_{\lfloor T \rfloor} \in \Theta_T$.
\end{proof}

\begin{proof}[Proof of Lemma~\ref{lemma:oneDimRank}]
The assumption $\ba^{(t, i)} \neq 0$ for some $(t, i) \in \mathcal{I}$ with $t \leq \tau$ gives $\ba \neq \bzeros_{\abs{\mathcal{I}}}$, which is Assumption~\ref{ass:fullRank}. Suppose $\mathbf{V}_{\tau} = 0$. By \eqref{eq:VtauOneDim} and the equality case in the Cauchy--Schwarz inequality, $\bb = c\, \ba$ for some $c \in \mathbb{R}$. By Proposition~\ref{prop:affineGeneral}, $\bb^{(t, i)} = 0$ for every $t \leq \tau$, so $c\, \ba^{(t, i)} = 0$ for those rows, and $\ba^{(t, i)} \neq 0$ for some $(t, i) \in \mathcal{I}$ with $t \leq \tau$ forces $c = 0$ and hence $\bb = \bzeros_{\abs{\mathcal{I}}}$, which is a contradiction to the assumptions.
\end{proof}

\paragraph{Asymptotic expansion for SIR model}

We will specify the terms in Proposition~\ref{prop:affineGeneral} for the given model. We write $\balpha^{\circ, S}_t$, $\balpha^{\circ, I}_t$, and $\balpha^{\circ, R}_t$ for the three coordinates of the baseline trajectory, as we do for $\bnu^{\circ, I}_t$, and abbreviating the two exponentials that \eqref{eq:K_SIR} is built from by
\begin{equation}\label{eq:EGNotationBaseline}
\zeta^{\circ}_t \coloneqq e^{-\beta \balpha^{\circ, I}_t},
\qquad
\chi \coloneqq e^{-\gamma}.
\end{equation}
The baseline kernel of \eqref{eq:baselineTrajectoryGeneral} is
\begin{equation}\label{eq:KcircSIR}
\mathbf{K}^{\circ}_t = \mathbf{K}_{\balpha^{\circ}_t}\big(\theta^{\star}\big) =
\begin{pmatrix}
\zeta^{\circ}_t & 1 - \zeta^{\circ}_t & 0\\[2pt]
0 & \chi & 1 - \chi\\[2pt]
0 & 0 & 1
\end{pmatrix},
\end{equation}
and the recursion $\balpha^{\circ}_{t + 1} = \big[ (\balpha^{\circ}_t)^\top \mathbf{K}^{\circ}_t \big]^\top$ reads
\begin{equation}\label{eq:baselineRecursionSIR}
\begin{split}
\balpha^{\circ, S}_{t + 1} & = \balpha^{\circ, S}_t \zeta^{\circ}_t,\\
\balpha^{\circ, I}_{t + 1} & = \balpha^{\circ, S}_t \big(1 - \zeta^{\circ}_t\big) + \balpha^{\circ, I}_t \chi,\\
\balpha^{\circ, R}_{t + 1} & = \balpha^{\circ, R}_t + \balpha^{\circ, I}_t \big(1 - \chi\big),
\end{split}
\end{equation}
started at $\balpha^{\circ, S}_0 = 1 - \pi_{0, I}$, $\balpha^{\circ, I}_0 = \pi_{0, I}$, and $\balpha^{\circ, R}_0 = 0$ by \eqref{eq:SIRrestrictions}. Since $\zeta^{\circ}_t$ and $\chi$ are strictly positive and $0 < \pi_- \leq \pi_{0, I} \leq \pi_+ < 1$ by \eqref{eq:SIRThetaPre}, we have $\balpha^{\circ, S}_t, \balpha^{\circ, I}_t > 0$ for every $t \in \lfloor T \rfloor$.

We turn to the derivatives. A perturbation of the evolution parameter $\theta = (\beta, \gamma, q_I)$ is a vector $v = (v_{\beta}, v_{\gamma}, v_{q, I})^\top$, and a perturbation of the state is a vector $\bz \in \mathbb{R}^3$ with $\bone_3^\top \bz = 0$. We obtain,
\begin{equation}\label{eq:SIRexponentialDerivatives}
\begin{split}
& \frac{\mathrm{d}}{\mathrm{d}\epsilon}\bigg\vert_{\epsilon = 0} e^{-(\beta + \epsilon v_{\beta})\left(\balpha^{\circ, I}_t + \epsilon \bz^I\right)}  = -\zeta^{\circ}_t \big( \balpha^{\circ, I}_t v_{\beta} + \beta \bz^I \big),\\
& \frac{\mathrm{d}}{\mathrm{d}\epsilon}\bigg\vert_{\epsilon = 0} e^{-(\gamma + \epsilon v_{\gamma})}  = -\chi v_{\gamma},
\end{split}
\end{equation}
so that the derivative of the kernel at the baseline is
\begin{equation}\label{eq:KprimeSIR}
\mathbf{K}'_t[v, \bz] =
\begin{pmatrix}
-\zeta^{\circ}_t \big( \balpha^{\circ, I}_t v_{\beta} + \beta \bz^I \big) & \zeta^{\circ}_t \big( \balpha^{\circ, I}_t v_{\beta} + \beta \bz^I \big) & 0\\[2pt]
0 & -\chi v_{\gamma} & \chi v_{\gamma}\\[2pt]
0 & 0 & 0
\end{pmatrix}.
\end{equation}
Multiplying \eqref{eq:KprimeSIR} from the left by $(\balpha^{\circ}_t)^\top = \big( \balpha^{\circ, S}_t,\ \balpha^{\circ, I}_t,\ \balpha^{\circ, R}_t \big)$ and using $\balpha^{\circ, S}_t \zeta^{\circ}_t = \balpha^{\circ, S}_{t + 1}$ from \eqref{eq:baselineRecursionSIR}, \eqref{eq:oneStepOperatorsGeneral} reads as
\begin{equation}\label{eq:SIRderivatives}
\mathbf{K}^{\partial\theta}_t v = \begin{pmatrix} -\balpha^{\circ, S}_{t + 1} \balpha^{\circ, I}_t v_{\beta}\\ \balpha^{\circ, S}_{t + 1} \balpha^{\circ, I}_t v_{\beta} - \balpha^{\circ, I}_t \chi v_{\gamma}\\ \balpha^{\circ, I}_t \chi v_{\gamma} \end{pmatrix},
\qquad\qquad
\mathbf{K}^{\partial\bx}_t \bz = \beta\, \balpha^{\circ, S}_{t + 1} \bz^I \begin{pmatrix} -1\\ 1\\ 0 \end{pmatrix}.
\end{equation}
By \eqref{eq:SIRrestrictions} the initial distribution is $\bpi_0(\theta_0) = \big( 1 - \pi_{0, I},\ \pi_{0, I},\ 0 \big)^\top$ and the reporting vector is $\bq(\theta_t) = (0, q_I, 0)^\top$, so
\begin{equation}\label{eq:SIRPiQ}
\bPi = \begin{pmatrix} -1\\ 1\\ 0 \end{pmatrix},
\qquad\qquad
\dot{\bq} v = \begin{pmatrix} 0\\ v_{q, I}\\ 0 \end{pmatrix} .
\end{equation}

It remains to substitute this into the one-step operator \eqref{eq:UtGeneral}. We obtain
\begin{equation}\label{eq:SIRUt}
\mathbf{U}_t \bx = \begin{pmatrix} \zeta^{\circ}_t \bx^S - \balpha^{\circ, S}_{t + 1} \mathcal{H}_t(\bx)\\ \big(1 - \zeta^{\circ}_t\big) \bx^S + \chi \bx^I + \balpha^{\circ, S}_{t + 1} \mathcal{H}_t(\bx)\\ \big(1 - \chi\big) \bx^I + \bx^R \end{pmatrix},
\end{equation}
where
\begin{equation}\label{eq:hbarSIR}
\mathcal{H}_t(\bx) \coloneqq \beta\big( \bx^I - \balpha^{\circ, I}_t\, \bone_3^\top \bx \big).
\end{equation}
The three recursions of Proposition~\ref{prop:affineGeneral} follow by substitution. Of the matrices $\mathbf{F}_t$, $\mathbf{G}_t$, and $\mathbf{W}_t$ only the $\beta$-column is needed, since the direction of the change is $\Delta_{\theta} = \pm \be_{\beta}$. We write
\begin{equation*}
\bof_t \coloneqq \mathbf{F}_t \be_{\beta},
\qquad\qquad
\bw_t \coloneqq \mathbf{W}_t \be_{\beta},
\qquad\qquad
\bell_t \coloneqq \mathbf{L}_t D.
\end{equation*}

From \eqref{eq:FGrecursionGeneral} at $\be_{\beta}$ we have that $\bof_{t + 1} = \mathbf{U}_t \bof_t + \ind\{t \geq \tau\}\, \mathbf{K}^{\partial\theta}_t \be_{\beta}$ and $\bof_0 = \bzeros_3$. It follows from \eqref{eq:SIRUt} at $\bx = \bof_t$ and \eqref{eq:SIRderivatives} at $v = \be_{\beta}$, the latter being $\mathbf{K}^{\partial\theta}_t \be_{\beta} = \balpha^{\circ, S}_{t + 1} \balpha^{\circ, I}_t (-1, 1, 0)^\top$, that
\begin{align*}\label{eq:fSIR}
\bof_{t + 1} & =
\begin{pmatrix}
\zeta^{\circ}_t \bof^S_t - \balpha^{\circ, S}_{t + 1} \mathcal{H}_t\big(\bof_t\big)\\
\big(1 - \zeta^{\circ}_t\big) \bof^S_t + \chi \bof^I_t + \balpha^{\circ, S}_{t + 1} \mathcal{H}_t\big(\bof_t\big)\\
\bof^R_t + \big(1 - \chi\big) \bof^I_t
\end{pmatrix}
+ \ind\{t \geq \tau\}\, \balpha^{\circ, S}_{t + 1} \balpha^{\circ, I}_t
\begin{pmatrix} -1\\ 1\\ 0 \end{pmatrix}\\
& = \begin{pmatrix}
\zeta^{\circ}_t \bof^S_t - \balpha^{\circ, S}_{t + 1} \varpi_t\\
\big(1 - \zeta^{\circ}_t\big) \bof^S_t + \chi \bof^I_t + \balpha^{\circ, S}_{t + 1} \varpi_t\\
\bof^R_t + \big(1 - \chi\big) \bof^I_t
\end{pmatrix},
\end{align*}
with $\varpi_t \coloneqq \mathcal{H}_t\big(\bof_t\big) + \ind\{t \geq \tau\}\, \balpha^{\circ, I}_t$.

Next, we obtain $\bell_t$. It starts at $\bell_0 = \bPi \delta_0 = \delta_{\pi, I} (-1, 1, 0)^\top$ by \eqref{eq:SIRPiQ}. Besides \eqref{eq:SIRUt} at $\bx = \bell_t$ it needs the update vector $\bone_3 - \bq^{\circ} = (1, 1 - q_I, 1)^\top$, the perturbation $\dot{\bq} \delta = (0, \delta_{q, I}, 0)^\top$, and \eqref{eq:SIRderivatives} at $v = \delta$, the evolution part $\big(\delta_{\beta}, \delta_{\gamma}, \delta_{q, I}\big)^\top$:
\begin{equation}\label{eq:KthetaDeltaSIR}
\mathbf{K}^{\partial\theta}_t \delta = \big( -\balpha^{\circ, S}_{t + 1} \balpha^{\circ, I}_t \delta_{\beta},\ \ \balpha^{\circ, S}_{t + 1} \balpha^{\circ, I}_t \delta_{\beta} - \balpha^{\circ, I}_t \chi \delta_{\gamma},\ \ \balpha^{\circ, I}_t \chi \delta_{\gamma} \big)^\top .
\end{equation}
With
\begin{equation}\label{eq:hSIR}
h_t \coloneqq \mathcal{H}_t\big(\bell_t\big) + \delta_{\beta}\, \balpha^{\circ, I}_t ,
\end{equation}
the bracket of \eqref{eq:LrecursionGeneral} reads
\begin{equation*}
\mathbf{U}_t \bell_t + \mathbf{K}^{\partial\theta}_t \delta =
\begin{pmatrix}
\zeta^{\circ}_t \bell^S_t - \balpha^{\circ, S}_{t + 1} h_t\\
\big(1 - \zeta^{\circ}_t\big) \bell^S_t + \chi \bell^I_t + \balpha^{\circ, S}_{t + 1} h_t - \balpha^{\circ, I}_t \chi \delta_{\gamma}\\
\bell^R_t + \big(1 - \chi\big) \bell^I_t + \balpha^{\circ, I}_t \chi \delta_{\gamma}
\end{pmatrix} .
\end{equation*}
Multiplying it by $\bone_3 - \bq^{\circ}$ and subtracting $\balpha^{\circ}_{t + 1} \odot \dot{\bq} \delta = \big(0,\ \balpha^{\circ, I}_{t + 1} \delta_{q, I},\ 0\big)^\top$, both of which act on the $I$-coordinate alone, we obtain
\begin{equation}\label{eq:lSIR}
\bell_{t + 1} = \begin{pmatrix}
\zeta^{\circ}_t \bell^S_t - \balpha^{\circ, S}_{t + 1} h_t\\
\big(1 - q_I\big) \Omega_t D - \balpha^{\circ, I}_{t + 1} \delta_{q, I}\\
\bell^R_t + \big(1 - \chi\big) \bell^I_t + \balpha^{\circ, I}_t \chi \delta_{\gamma}
\end{pmatrix},
\end{equation}
where $\Omega_t D$ abbreviates the $I$-coordinate of the bracket, defined in \eqref{eq:OmegaSIR} below.

For $\bw_t$ we have the start $\bw_0 = \bzeros_3$. Its inhomogeneity is
\begin{equation}\label{eq:GeSIR}
\mathbf{G}_{t + 1} \be_{\beta} = \bq^{\circ} \odot \bof_{t + 1} + \ind\{t + 1 > \tau\}\, \balpha^{\circ}_{t + 1} \odot \dot{\bq} \be_{\beta} = \big( 0,\ q_I \bof^I_{t + 1},\ 0 \big)^\top ,
\end{equation}
the second term of $\mathbf{G}_t$ in \eqref{eq:FGrecursionGeneral} vanishing because $\dot{\bq} \be_{\beta} = \bzeros_3$. Damping $\mathbf{U}_t \bw_t$ by $\bone_3 - \bq^{\circ}$ and adding the inhomogeneity gives us
\begin{equation}\label{eq:wSIR}
\bw_{t + 1} = \begin{pmatrix}
\zeta^{\circ}_t \bw^S_t - \balpha^{\circ, S}_{t + 1} \mathcal{H}_t\big(\bw_t\big)\\
\big(1 - q_I\big) \omega_t + q_I \bof^I_{t + 1}\\
\bw^R_t + \big(1 - \chi\big) \bw^I_t
\end{pmatrix},
\end{equation}
where the two $I$-coordinates before the update step are
\begin{equation}\label{eq:OmegaSIR}
\begin{split}
\Omega_t D & \coloneqq \big(1 - \zeta^{\circ}_t\big) \bell^S_t + \chi \bell^I_t + \balpha^{\circ, S}_{t + 1} h_t - \balpha^{\circ, I}_t \chi \delta_{\gamma},\\
\omega_t & \coloneqq \big(1 - \zeta^{\circ}_t\big) \bw^S_t + \chi \bw^I_t + \balpha^{\circ, S}_{t + 1} \mathcal{H}_t\big(\bw_t\big) .
\end{split}
\end{equation}
This allows us to calculate the design for the SIR model.

\begin{proposition}[The design of the SIR model]\label{prop:designSIR}
Consider the setting of Section~\ref{sec:SIRmodel}. The design of Definition~\ref{def:designMatrixGeneral} is a matrix $\mathbf{A} \in \mathbb{R}^{T \times 4}$ and only the $\beta$-column $\bb \in \mathbb{R}^{T}$ of $\mathbf{B}$, see \eqref{eq:nestedDesigns}, is used. For $t = 0, \ldots, T - 1$,
\begin{equation}\label{eq:designMatrixBaseline}
\mathbf{A}^{t + 1, \cdot} = \frac{q_I \Omega_t + \balpha^{\circ, I}_{t + 1}\, \be_{q_I}^\top}{\sqrt{q_I\, \balpha^{\circ, I}_{t + 1}}},
\qquad\qquad
\bb^{t + 1} = - \frac{q_I \big( \omega_t - \bof^I_{t + 1} \big)}{\sqrt{q_I\, \balpha^{\circ, I}_{t + 1}}}.
\end{equation}
Here $\be_{q_I} \coloneqq \be_3$ is the $q_I$-direction of $D$ in \eqref{eq:deviationDefs}, so that $\be_{q_I}^\top D = \delta_{q, I}$. Every entry of $\mathbf{A}$ is a function of $\balpha^{\circ}_{\lfloor T \rfloor}$, $\beta$, $\gamma$, and $q_I$ alone. Finally, $\bb^t = 0$ for every $t \leq \tau$.
\end{proposition}
\begin{proof}
Lemma~\ref{lemma:positiveRatesSIR} has shown that $\mathcal{S} = \{I\}$ and $\mathcal{I} = \lceil T \rceil \times \{I\}$, which concludes the dimension of the design.

We have to calculate the terms in \eqref{eq:designMatrixGeneral}. We begin with $\mathbf{P}_{t + 1}$. Its bracket in \eqref{eq:constantsPtRt} is $\mathbf{U}_t \bell_t + \mathbf{K}^{\partial\theta}_t \delta$, the same combination whose $I$-coordinate produced the $I$-line of \eqref{eq:lSIR} before the update step, hence equal to $\Omega_t D$ by \eqref{eq:OmegaSIR}. Multiplying it by $(\bq^{\circ})^{I} = q_I$ and adding the term $\big(\balpha^{\circ}_{t + 1} \odot \dot{\bq} \delta\big)^{I} = \balpha^{\circ, I}_{t + 1} \delta_{q, I} = \balpha^{\circ, I}_{t + 1} \be_{q_I}^\top D$, we obtain
\begin{equation*}
\big(\mathbf{P}_{t + 1} D\big)^{I} = q_I \Omega_t D + \balpha^{\circ, I}_{t + 1}\, \be_{q_I}^\top D.
\end{equation*}
The normalisation of \eqref{eq:designMatrixGeneral} is $\big((\bq^{\circ})^{I} (\balpha^{\circ}_{t + 1})^{I}\big)^{1 \slash 2} = \sqrt{q_I \balpha^{\circ, I}_{t + 1}}$, which is strictly positive by Lemma~\ref{lemma:positiveRatesSIR}, and dividing by it gives the first half of \eqref{eq:designMatrixBaseline}.

For $\mathbf{R}_{t + 1}$, the two terms of \eqref{eq:constantsPtRt} are $\mathbf{G}_{t + 1} \be_{\beta} = \big(0, q_I \bof^I_{t + 1}, 0\big)^\top$ by \eqref{eq:GeSIR} and $\big(\bq^{\circ} \odot \mathbf{U}_t \mathbf{W}_t \be_{\beta}\big)^{I} = q_I \omega_t$, the $I$-coordinate of $\mathbf{U}_t \bw_t$ being $\omega_t$ by the calculations leading to \eqref{eq:wSIR} and \eqref{eq:OmegaSIR}. Hence $\big(\mathbf{R}_{t + 1} \be_{\beta}\big)^{I} = q_I \big( \bof^I_{t + 1} - \omega_t \big)$, and dividing by the same normalisation gives the second half of \eqref{eq:designMatrixBaseline}.

The final statements are those of Proposition~\ref{prop:affineGeneral}. The matrices $\mathbf{U}_t$, $\mathbf{K}^{\partial\theta}_t$, $\bq^{\circ}$, $\balpha^{\circ}_t$, $\dot{\bq}$, and $\bPi$ are built from the baseline alone, so neither $\bell_t$ nor $\Omega_t$ involves $\tau$ or $\Delta_{\theta}$, and row $t + 1$ of $\mathbf{A}$ is a function of $\balpha^{\circ}_{\lfloor t + 1 \rfloor}$, $\beta$, $\gamma$, and $q_I$ only. Finally $\mathbf{R}_t$ vanishes for every $t \leq \tau$, so $\bb^t = 0$ there. In the recursions this is visible as $\varpi_t = \mathcal{H}_t(\bof_t)$ for every $t < \tau$, which with $\bof_0 = \bzeros_3$ forces $\bof_t = \bzeros_3$, and then $\bw_t = \bzeros_3$ and $\omega_t = 0$, for every $t \leq \tau$.
\end{proof}

Two later important entries of the design can be read off directly. The first is the entry of $\bb$ at the first post-change time. By Proposition~\ref{prop:designSIR}, $\bof_{\tau} = \bw_{\tau} = \bzeros_3$, so $\omega_{\tau} = 0$ by \eqref{eq:OmegaSIR}. Hence,
\begin{equation*}
\varpi_{\tau} = \mathcal{H}_{\tau}\big(\bof_{\tau}\big) + \balpha^{\circ, I}_{\tau} = \balpha^{\circ, I}_{\tau},
\end{equation*}
and
\begin{equation*}
\bof^I_{\tau + 1} = \big(1 - \zeta^{\circ}_{\tau}\big) \bof^S_{\tau} + \chi \bof^I_{\tau} + \balpha^{\circ, S}_{\tau + 1} \varpi_{\tau} = \balpha^{\circ, S}_{\tau + 1} \balpha^{\circ, I}_{\tau}.
\end{equation*}
Substituting this into \eqref{eq:designMatrixBaseline} gives
\begin{equation}\label{eq:bFirstEntryBaseline}
\bb^{\tau + 1} = - \frac{q_I \big( \omega_{\tau} - \bof^I_{\tau + 1} \big)}{\sqrt{q_I\, \balpha^{\circ, I}_{\tau + 1}}} = \frac{q_I\, \balpha^{\circ, S}_{\tau + 1}\, \balpha^{\circ, I}_{\tau}}{\sqrt{q_I\, \balpha^{\circ, I}_{\tau + 1}}} = \sqrt{q_I}\; \frac{\balpha^{\circ, S}_{\tau + 1}\, \balpha^{\circ, I}_{\tau}}{\sqrt{\balpha^{\circ, I}_{\tau + 1}}} > 0.
\end{equation}
It is strictly positive because $q_I \geq q_- > 0$ and because the two baseline coordinates entering it are positive, as noted after \eqref{eq:baselineRecursionSIR}.

The second is the top left entry of $\mathbf{A}$. At $D = \be_1$ we have $\delta_{\beta} = 1$ and $\delta_{\gamma} = \delta_{q, I} = \delta_{\pi, I} = 0$. Hence, $\bell_0 = \bzeros_3$, \eqref{eq:hSIR}, and \eqref{eq:OmegaSIR} give
\begin{equation*}
h_0 = \mathcal{H}_0\big(\bell_0\big) + \balpha^{\circ, I}_0 = \balpha^{\circ, I}_0,
\text{ and }
\Omega_0 \be_1 = \balpha^{\circ, S}_1 h_0 = \balpha^{\circ, S}_1 \balpha^{\circ, I}_0.
\end{equation*}
The three terms of $\Omega_0$ that do not carry $h_0$ vanish and $\be_{q_I}^\top \be_1 = 0$ removes the second summand of \eqref{eq:designMatrixBaseline} as well, so
\begin{equation}\label{eq:AFirstEntryBaseline}
\mathbf{A}^{1, 1} = \frac{q_I \Omega_0 \be_1 + \balpha^{\circ, I}_1\, \be_{q_I}^\top \be_1}{\sqrt{q_I\, \balpha^{\circ, I}_1}} = \frac{q_I\, \balpha^{\circ, S}_1\, \balpha^{\circ, I}_0}{\sqrt{q_I\, \balpha^{\circ, I}_1}} = \sqrt{q_I}\; \frac{\balpha^{\circ, S}_1\, \balpha^{\circ, I}_0}{\sqrt{\balpha^{\circ, I}_1}} > 0.
\end{equation}
This is again strictly positive, and a pre-change row whenever $\tau \geq 1$.

For the rank computations it is convenient to clear the denominators: we write $\tilde{\mathbf{A}}$ for the matrix with rows $\tilde{\mathbf{A}}^{t, \cdot} \coloneqq \sqrt{q_I \balpha^{\circ, I}_t}\, \mathbf{A}^{t, \cdot} = q_I \Omega_{t - 1} + \balpha^{\circ, I}_t\, \be_{q_I}^\top$. The rescaling changes neither ranks nor the solvability of the least-squares equations, and it removes every square root. Its leading block $\tilde{\mathbf{A}}_{\lceil k \rceil}$ consists of the first $k$ rows of the first $k$ columns.

\begin{corollary}[The leading constant for the SIR model]\label{cor:CTSIR}
Consider case $k$ of Section~\ref{sec:SIRmodel} and suppose that Assumptions~\ref{ass:fullRank}~and~\ref{ass:identifiabilityBaseline} hold for it. Then
\begin{equation}\label{eq:CTconstantBaseline}
-\mathcal{C}_T\big(\theta^{\star,0}_{\lfloor T \rfloor}, \theta_{\lfloor T \rfloor}^{\star, N}\big)
= C_k\, \Delta_{\beta}^2 + o\big(\Delta_{\beta}^2\big),
\text{ with}
\quad
C_k = \frac{1}{2} \min_{D \in \mathbb{R}^{k}} \norm{\mathbf{A}_k D - \bb}_2^2 ,
\end{equation}
and a remainder uniform over $\Theta_{T,\tau}^{1}(\Theta^{\mathrm{pre}})$. The minimum is attained at $D_{\mathrm{LS}} = \big(\mathbf{A}_k^\top \mathbf{A}_k\big)^{-1} \mathbf{A}_k^\top \bb$, and $C_k \geq 0$ with $C_k > 0$ if and only if $\bb$ does not lie in the column space of $\mathbf{A}_k$. If moreover $\Theta_{T,\tau}^{1,N} \subseteq \Theta_{T,\tau}^{1}\big(\Theta^{\mathrm{pre}}\big)$ with $C_k$ bounded away from zero along these sets and $\sup \abs{\Delta_{\beta}} \to 0$, then Assumption~\ref{ass:largeKLalternative} holds if and only if $N \inf \Delta_{\beta}^2 \to \infty$, that is, if and only if $\abs{\Delta_{\beta}} \gg N^{-1 \slash 2}$ uniformly over the class.
\end{corollary}
\begin{proof}
By \eqref{eq:VtauGeneral} and Proposition~\ref{prop:designSIR}, $\be_{\beta}^\top \mathbf{V}_{\tau} \be_{\beta} = \min_{D} \norm{\mathbf{A}_k D - \bb}_2^2 = 2 C_k$, so the leading term in \eqref{eq:CTconstantGeneral} is $\tfrac{1}{2} \Delta_{\beta}^2\, \be_{\beta}^\top \mathbf{V}_{\tau} \be_{\beta} = C_k \Delta_{\beta}^2$, and the remainder is the one of \eqref{eq:CTconstantGeneral}, since $\Delta = \abs{\Delta_{\beta}}$ here. The characterisation of $C_k > 0$ is the least-squares fact recorded after Theorem~\ref{theorem:largeKLGeneral}, and the final claim is Theorem~\ref{theorem:largeKLGeneral}, whose second hypothesis in \eqref{eq:uniformHypothesesGeneral} reads $\inf 2 C_k > 0$ here.
\end{proof}

\paragraph{Quantitative lower bound.} The next lemma holds in the generality of Section~\ref{sec:largeKLalternative} and organises everything that follows: it turns invertibility of a pre-change block into an explicit positive lower bound. The heuristic behind it is the one announced after Theorem~\ref{theorem:largeKLGeneral}: the pre-change observations constrain the no-change parameter without carrying any information about the change, so the no-change model cannot use them freely to absorb it.

\begin{lemma}[A quantitative lower bound]\label{lemma:VtauLower}
Consider the setting of Section~\ref{sec:largeKLalternative}, and suppose that a matrix $\mathbf{M}$ formed from some of the rows of $\mathbf{A}$ with $t \leq \tau$ has full column rank $p_0 + p$. Then, for every row index $(t_0, i_0)$ with $t_0 > \tau$, writing $\mathbf{c}_0$ for the corresponding row of $\mathbf{A}$ as a column vector and $b_0 \coloneqq \big(\mathbf{B} \Delta_{\theta}\big)^{(t_0, i_0)}$,
\begin{equation}\label{eq:rowBound}
\Delta_{\theta}^\top \mathbf{V}_{\tau} \Delta_{\theta} \geq \frac{b_0^2}{1 + \mathbf{c}_0^\top \big(\mathbf{M}^\top \mathbf{M}\big)^{-1} \mathbf{c}_0} > 0 \qquad \text{whenever } b_0 \neq 0 .
\end{equation}
\end{lemma}
\begin{proof}
Since $\mathbf{B}$ vanishes on the rows with $t \leq \tau$, dropping all rows other than those of $\mathbf{M}$ and the row $(t_0, i_0)$ can only decrease the least-squares value 
\begin{equation}
\Delta_{\theta}^\top \mathbf{V}_{\tau} \Delta_{\theta} = \min_{D} \norm{\mathbf{A} D - \mathbf{B} \Delta_{\theta}}_2^2 \geq \min_{D} \big[ \norm{\mathbf{M} D}_2^2 + \big(\mathbf{c}_0^\top D - b_0\big)^2 \big] \eqqcolon m.
\end{equation}
The function minimised is a positive-definite quadratic, $\mathbf{M}^\top \mathbf{M}$ being invertible, with normal equations $\big(\mathbf{M}^\top \mathbf{M} + \mathbf{c}_0 \mathbf{c}_0^\top\big) D = \mathbf{c}_0 b_0$, so the minimiser is $D_{\mathrm{LS}} = \big(\mathbf{M}^\top \mathbf{M} + \mathbf{c}_0 \mathbf{c}_0^\top\big)^{-1} \mathbf{c}_0 b_0$. Substituting it back,
\begin{equation*}
\begin{split}
m & = \norm{\mathbf{M} D_{\mathrm{LS}}}_2^2 + \big(\mathbf{c}_0^\top D_{\mathrm{LS}} - b_0\big)^2
= D_{\mathrm{LS}}^\top \big(\mathbf{M}^\top \mathbf{M} + \mathbf{c}_0 \mathbf{c}_0^\top\big) D_{\mathrm{LS}} - 2 b_0\, \mathbf{c}_0^\top D_{\mathrm{LS}} + b_0^2\\
& = b_0\, \mathbf{c}_0^\top D_{\mathrm{LS}} - 2 b_0\, \mathbf{c}_0^\top D_{\mathrm{LS}} + b_0^2
= b_0^2 \Big( 1 - \mathbf{c}_0^\top \big(\mathbf{M}^\top \mathbf{M} + \mathbf{c}_0 \mathbf{c}_0^\top\big)^{-1} \mathbf{c}_0 \Big) ,
\end{split}
\end{equation*}
where the third equality uses the normal equations and the last the definition of $D_{\mathrm{LS}}$. By the Sherman--Morrison formula, $\big(\mathbf{M}^\top \mathbf{M} + \mathbf{c}_0 \mathbf{c}_0^\top\big)^{-1} \mathbf{c}_0 = \big(\mathbf{M}^\top \mathbf{M}\big)^{-1} \mathbf{c}_0 \slash (1 + \kappa)$ with $\kappa \coloneqq \mathbf{c}_0^\top \big(\mathbf{M}^\top \mathbf{M}\big)^{-1} \mathbf{c}_0 \geq 0$, so $\mathbf{c}_0^\top \big(\mathbf{M}^\top \mathbf{M} + \mathbf{c}_0 \mathbf{c}_0^\top\big)^{-1} \mathbf{c}_0 = \kappa \slash (1 + \kappa)$ and $m = b_0^2 \slash (1 + \kappa)$.
\end{proof}

In the considered SIR cases $\abs{\mathcal{S}} = 1$. If $k \leq \tau \leq T - 1$ and $\det \tilde{\mathbf{A}}_{\lceil k \rceil} \neq 0$, then applying Lemma~\ref{lemma:VtauLower} with $\mathbf{M} = (\mathbf{A}_k)_{\lceil k \rceil}$, the block of the first $k$ rows of $\mathbf{A}_k$, and $t_0 = \tau + 1$ gives
\begin{equation}\label{eq:CTlowerSIR}
C_k \geq \frac{1}{2}\, \frac{\big(\bb^{\tau + 1}\big)^2}{1 + \mathbf{c}_{\tau + 1}^\top \big( ((\mathbf{A}_k)_{\lceil k \rceil})^\top (\mathbf{A}_k)_{\lceil k \rceil} \big)^{-1} \mathbf{c}_{\tau + 1}} > 0,
\end{equation}
where $\mathbf{c}_{\tau + 1}^\top$ is row $\tau + 1$ of $\mathbf{A}_k$ and $\bb^{\tau + 1} > 0$ was defined in \eqref{eq:bFirstEntryBaseline}. The condition $\tau \geq k$ makes the first $k$ rows pre-change rows. And $\det \tilde{\mathbf{A}}_{\lceil k \rceil} \neq 0$ ensures invertibility of $(\mathbf{A}_k)_{\lceil k \rceil}$. Everything therefore reduces to the leading minor $\det \tilde{\mathbf{A}}_{\lceil k \rceil}$, which we now control for $k \in \{1, 2, 3, 4\}$.

\paragraph{One unknown parameter.} 
With $\gamma$, $q_I$, and $\pi_{0, I}$ known, both substantive assumptions hold unconditionally. This is the situation $p = 1$, $p_0 = 0$ of Lemma~\ref{lemma:oneDimRank}, which settles the rank condition in the generality of Section~\ref{sec:largeKLalternative}; we record here what it gives for the SIR model, together with the explicit lower bound that the general lemma does not provide.

\begin{proposition}[The one-parameter case]\label{prop:oneDimBaseline}
Let $k = 1$, with unknown parameter $\beta$, and write $\ba \coloneqq \mathbf{A}_1 \in \mathbb{R}^{T}$ for the single column of the design. Then:
\begin{itemize}
\item[(i)] $\mathbf{A}_1$ has full column rank and Assumption~\ref{ass:fullRank} holds, for every $\tau$ and every $T \geq 1$.
\item[(ii)] Assumption~\ref{ass:identifiabilityBaseline} holds for every $T \geq 1$.
\item[(iii)] $C_1 > 0$ if $1 \leq \tau \leq T - 1$, in which case
\begin{equation}\label{eq:oneDimLowerBound}
C_1 \;\geq\; \frac{1}{2}\, \frac{\big(\bb^{\tau + 1}\big)^2 \big(\ba^{1}\big)^2}{\big(\ba^{1}\big)^2 + \big(\ba^{\tau + 1}\big)^2} .
\end{equation}
\end{itemize}
\end{proposition}
\begin{proof}
(i) The single column satisfies $\ba^{1} = \mathbf{A}^{1, 1} > 0$ by \eqref{eq:AFirstEntryBaseline}, so $\ba \neq \bzeros_T$.

(ii) With the baseline emissions as input, the first predicted mean $\bmu^I_1\big(\beta^0; \bnu^{\circ}\big) = q_I \big( \balpha^{\circ, S}_0 \big( 1 - e^{-\beta^0 \balpha^{\circ, I}_0} \big) + \balpha^{\circ, I}_0 \chi \big)$ is strictly increasing in $\beta^0$, since $\balpha^{\circ, S}_0 \balpha^{\circ, I}_0 > 0$, so $\bmu^I_1\big(\beta^0; \bnu^{\circ}\big) = q_I \balpha^{\circ, I}_1$ forces $\beta^0 = \beta$.

(iii) Let $1 \leq \tau \leq T - 1$, so that at least one observation falls on either side of the change. We check the hypotheses of Lemma~\ref{lemma:oneDimRank}. Case $k = 1$ has $p = 1$ and $p_0 = 0$ by \eqref{eq:SIRdictionary}. The entry $\ba^{1} = \mathbf{A}^{1, 1} > 0$ of \eqref{eq:AFirstEntryBaseline} sits in the row $t = 1 \leq \tau$ and in the only reported compartment $i = I$. And $\bb \neq \bzeros_T$, since $\tau + 1 \leq T$ makes $\bb^{\tau + 1} > 0$ of \eqref{eq:bFirstEntryBaseline} an entry of $\bb$. Hence $\mathbf{V}_{\tau} > 0$, and $C_1 = \tfrac{1}{2} \mathbf{V}_{\tau} > 0$ by \eqref{eq:VtauOneDim}.

For the bound, $k = 1 \leq \tau$, so \eqref{eq:CTlowerSIR} applies with $\mathbf{M} = \ba^{1} \neq 0$. Here $\mathbf{M}$ and $a_{\tau + 1} = \ba^{\tau + 1}$ are scalars, so $a_{\tau + 1}^\top \big(\mathbf{M}^\top \mathbf{M}\big)^{-1} a_{\tau + 1} = \big(\ba^{\tau + 1}\big)^2 \big/ \big(\ba^{1}\big)^2$, and the result follows.
\end{proof}

\paragraph{Two unknown parameters.} With $q_I$ and $\pi_{0, I}$ known and $(\beta, \gamma)$ unknown, both substantive assumptions still hold unconditionally.

\begin{proposition}[The two-parameter case]\label{prop:twoDimBaseline}
Let $k = 2$, with unknown parameters $(\beta, \gamma)$. Then:
\begin{itemize}
\item[(i)] The leading $2 \times 2$ minor factors in closed form,
\begin{equation}\label{eq:det2SIR}
\det \tilde{\mathbf{A}}_{\lceil 2 \rceil} = -\, q_I^2\, \balpha^{\circ, I}_0\, \chi\, \balpha^{\circ, S}_1 \big(1 - \zeta^{\circ}_1\big) \big(\balpha^{\circ, I}_0 + \balpha^{\circ, I}_1\big) < 0 ,
\end{equation}
so $\mathbf{A}_2$ has full column rank and Assumption~\ref{ass:fullRank} holds, for every $\tau$ and every $T \geq 2$, with no further condition.
\item[(ii)] Assumption~\ref{ass:identifiabilityBaseline} holds for every $T \geq 2$, with no further condition.
\item[(iii)] $C_2 > 0$ for every $2 \leq \tau \leq T - 1$, with the bound \eqref{eq:CTlowerSIR}.
\end{itemize}
\end{proposition}
\begin{proof}
(i) We calculate $\Omega_0 D$ and $\Omega_1 D$, with $D = (\delta_{\beta}, \delta_{\gamma})^\top$ as this allows us to obtain $\tilde{\mathbf{A}}^{t, j} = q_I \Omega_{t - 1} \be_j$ for $j \leq 2$, by \eqref{eq:designMatrixBaseline}, and to compute $\det \tilde{\mathbf{A}}_{\lceil 2 \rceil}$. As $q_I$ and $\pi_{0, I}$ are known, we have that $\delta_{q, I} = \delta_{\pi, I} = 0$. So, only the first two columns of the design enter, and the initial condition of \eqref{eq:lSIR} is $\bell_0 = \bzeros_3$. We use the abbreviation
\begin{equation*}
X \coloneqq \big( \balpha^{\circ, S}_1,\ -\chi \big), \qquad \text{so that} \qquad X D = \balpha^{\circ, S}_1 \delta_{\beta} - \chi \delta_{\gamma}.
\end{equation*}
Since $\bell_0 = \bzeros_3$ we have $\mathcal{H}_0(\bell_0) = 0$ and $h_0 = \delta_{\beta}\, \balpha^{\circ, I}_0$ by \eqref{eq:hSIR}. So \eqref{eq:OmegaSIR} gives us $\Omega_0 D = \balpha^{\circ, S}_1 h_0 - \balpha^{\circ, I}_0 \chi \delta_{\gamma} = \balpha^{\circ, I}_0 X D$. The third column does not enter, so
\begin{equation*}
\tilde{\mathbf{A}}^{1, \cdot} = q_I \Omega_0 = q_I\, \balpha^{\circ, I}_0 \big( \balpha^{\circ, S}_1,\ -\chi \big) .
\end{equation*}

For the second row we need $\bell_1$. The three lines of \eqref{eq:lSIR} at $t = 0$ give
\begin{equation*}
\bell_1 = \big( -\balpha^{\circ, S}_1 \balpha^{\circ, I}_0 \delta_{\beta},\ \ (1 - q_I) \balpha^{\circ, I}_0 X D,\ \ \balpha^{\circ, I}_0 \chi \delta_{\gamma} \big)^\top.
\end{equation*}
Consequently, $\bone_3^\top \bell_1 = -q_I \balpha^{\circ, I}_0 X D$, which is $-q_I \Omega_0 D$. Hence $\mathcal{H}_1(\bell_1) = \beta \big( \bell^I_1 - \balpha^{\circ, I}_1 \bone_3^\top \bell_1 \big) = \beta c\, \balpha^{\circ, I}_0 X D$ with $c \coloneqq 1 - q_I + q_I \balpha^{\circ, I}_1 > 0$. Hence, $h_1 = \beta c\, \balpha^{\circ, I}_0 X D + \delta_{\beta}\, \balpha^{\circ, I}_1$ by \eqref{eq:hSIR}. Finally, $\tilde{\mathbf{A}}^{2, \cdot} = q_I \Omega_1$, where by \eqref{eq:OmegaSIR} we obtain
\begin{equation*}
\begin{split}
\Omega_1 D = & -\big(1 - \zeta^{\circ}_1\big) \balpha^{\circ, S}_1 \balpha^{\circ, I}_0 \delta_{\beta} + \chi (1 - q_I) \balpha^{\circ, I}_0 X D\\
& + \balpha^{\circ, S}_2 \big[ \beta c\, \balpha^{\circ, I}_0 X D + \delta_{\beta}\, \balpha^{\circ, I}_1 \big] - \balpha^{\circ, I}_1 \chi \delta_{\gamma} .
\end{split}
\end{equation*}

We can now evaluate $\det \tilde{\mathbf{A}}_{\lceil 2 \rceil} = q_I^2 \big[ (\Omega_0 \be_1) (\Omega_1 \be_2) - (\Omega_0 \be_2) (\Omega_1 \be_1) \big]$. Every term of $\Omega_1 D$ that is a multiple of $X D$ drops out, because $\Omega_0 D$ is itself the multiple $\balpha^{\circ, I}_0 X D$, so such a term contributes a multiple of $(X \be_1) (X \be_2) - (X \be_2) (X \be_1) = 0$. This leaves
\begin{equation*}
\det \tilde{\mathbf{A}}_{\lceil 2 \rceil} = q_I^2\, \balpha^{\circ, I}_0\, \chi \big[ \balpha^{\circ, I}_1 \big( \balpha^{\circ, S}_2 - \balpha^{\circ, S}_1 \big) - \balpha^{\circ, S}_1 \balpha^{\circ, I}_0 \big(1 - \zeta^{\circ}_1\big) \big] .
\end{equation*}
Since $\balpha^{\circ, S}_2 - \balpha^{\circ, S}_1 = -\balpha^{\circ, S}_1 \big(1 - \zeta^{\circ}_1\big)$ by \eqref{eq:baselineRecursionSIR}, the bracket is $-\balpha^{\circ, S}_1 \big(1 - \zeta^{\circ}_1\big) \big(\balpha^{\circ, I}_0 + \balpha^{\circ, I}_1\big)$, which is \eqref{eq:det2SIR}. It is strictly negative because $\balpha^{\circ, S}_1, \balpha^{\circ, I}_0, \balpha^{\circ, I}_1, \chi > 0$ and $\zeta^{\circ}_1 < 1$. The first two rows of $\mathbf{A}_2$ are therefore linearly independent, rescaling by the positive factors of \eqref{eq:designMatrixBaseline} changing no rank, and appending the rows $t \geq 3$ cannot decrease the rank, so $\mathbf{A}_2$ has full column rank for every $T \geq 2$.

(ii) Let $\theta^0_{\lfloor T \rfloor}$ have parameters $\big(\beta^0, \gamma^0\big)$ and satisfy $\bmu^I_t\big(\theta^0; \bnu^{\circ}\big) = \bnu^{\circ, I}_t$ for every $t \in \lceil T \rceil$, and write $\chi^0 \coloneqq e^{-\gamma^0}$. Since $q_I$ and $\bpi_0$ are known, $\blambda_0\big(\theta^0; \bnu^{\circ}\big) = \balpha^{\circ}_0$, and the match at $t = 1$ reads $\balpha^{\circ, S}_0 \big(1 - e^{-\beta^0 \balpha^{\circ, I}_0}\big) + \balpha^{\circ, I}_0 \chi^0 = \balpha^{\circ, I}_1$. Substituting it into the update step gives $\blambda_1\big(\theta^0; \bnu^{\circ}\big) = \big( \balpha^{\circ, S}_0 e^{-\beta^0 \balpha^{\circ, I}_0},\ \balpha^{\circ, I}_1,\ \balpha^{\circ, I}_0 (1 - \chi^0) \big)^\top$, whose total mass is $\balpha^{\circ, S}_0 + \balpha^{\circ, I}_0 = 1$, so the state entering the next prediction is already normalised, and the match at $t = 2$ reads $\balpha^{\circ, S}_0 e^{-\beta^0 \balpha^{\circ, I}_0} \big(1 - e^{-\beta^0 \balpha^{\circ, I}_1}\big) + \balpha^{\circ, I}_1 \chi^0 = \balpha^{\circ, I}_2$. Solving the first equation for $\chi^0$ and substituting into the second turns the pair into the single equation $\Psi\big(\beta^0\big) = \balpha^{\circ, I}_2$ with
\begin{equation}\label{eq:identTwoDim}
\begin{split}
& \Psi(s) \coloneqq \balpha^{\circ, S}_0 e^{-s \balpha^{\circ, I}_0} \big(1 - e^{-s \balpha^{\circ, I}_1}\big) + \frac{\balpha^{\circ, I}_1}{\balpha^{\circ, I}_0} \Big( \balpha^{\circ, I}_1 - \balpha^{\circ, S}_0 \big(1 - e^{-s \balpha^{\circ, I}_0}\big) \Big),\\
& \Psi'(s) = -\, \balpha^{\circ, S}_0 e^{-s \balpha^{\circ, I}_0} \big(\balpha^{\circ, I}_0 + \balpha^{\circ, I}_1\big) \big(1 - e^{-s \balpha^{\circ, I}_1}\big),
\end{split}
\end{equation}
which is strictly negative for every $s > 0$, so $\Psi$ is strictly decreasing and $\beta^0 = \beta$ is the only solution. The equation at $t = 1$ then gives $\chi^0 = \chi$, hence $\gamma^0 = \gamma$, and hence $\theta^0_{\lfloor T \rfloor} = \theta^{\circ}$.

(iii) By (i), $\tilde{\mathbf{A}}_{\lceil 2 \rceil}$ is invertible, so \eqref{eq:CTlowerSIR} applies for $2 \leq \tau \leq T - 1$.
\end{proof}

\paragraph{Three and four unknown parameters.}
We show in Proposition~\ref{prop:fourDimBaseline} below that both substantive assumptions hold for $T \geq 4$ when all four parameters are unknown, and hence, by Lemma~\ref{lemma:nestedCases}, in every case of Section~\ref{sec:SIRmodel}. Our proof strategy is as follows. We first reduce both assumptions to properties of the noise-free prevalence curve $t \mapsto q_I \balpha^{\circ, I}_t$, regarded as a function of the four parameters. Lemma~\ref{lemma:designJacobianSIR} shows that the design is a triangular transformation of the Jacobian of this curve, so that $\mathbf{A}_4$ has full column rank if and only if this Jacobian has. Lemma~\ref{lemma:noiseFreePrevalenceSIR} shows that a no-change vector reproduces the baseline emissions if and only if it reproduces the prevalence curve, so that Assumption~\ref{ass:identifiabilityBaseline} holds if and only if no other no-change vector generates the same curve. We then reduce the number of parameters from four to three. By Lemma~\ref{lemma:observedScaleSIR}, the prevalence curve follows an SIR recursion on the observed scale, which is started at the first prevalence and driven by three parameters only. By Lemma~\ref{lemma:reparametrisationSIR}, these three parameters and the first prevalence determine the four parameters of the model, and the change of parameters has a positive Jacobian determinant. It therefore suffices to show that, at a fixed first prevalence, the map from the three parameters of the recursion to the prevalences at times $2$, $3$, and $4$ is injective and has a non-vanishing Jacobian determinant. In the proof of Proposition~\ref{prop:fourDimBaseline}, both properties follow from the sign of a single $3 \times 3$ determinant. This is because the growth factors of the recursion, i.e.~the ratios of consecutive prevalences, are affine in two of its three parameters. We obtain the sign of this determinant in Lemma~\ref{lemma:WsignSIR}, from the representation of the growth factors as averages of an exponential function over consecutive intervals and from the fact that, for fixed $x > 0$, no non-trivial linear combination of the functions $1$, $e^{-xz}$, and $z e^{-xz}$ of $z$ has more than two zeros.

To make this precise, we regard the baseline trajectory $\balpha^{\circ}_{\lfloor T \rfloor}$ as a function of the four parameters $(\beta, \gamma, q_I, \pi_{0, I})$ of the pre-change pair, and we write $\balpha_t(\theta^0)$ for the trajectory \eqref{rec:DGP_asym} generated by a no-change vector $\theta^0_{\lfloor T \rfloor} \in \Theta_T^{0}$.

\begin{lemma}\label{lemma:designJacobianSIR}
Consider the setting of Section~\ref{sec:SIRmodel}, and let $\mathbf{J} \in \mathbb{R}^{T \times 4}$ be the Jacobian of the prevalence curve, that is, $\mathbf{J}^{t, \cdot}$ is the gradient of $q_I \balpha^{\circ, I}_t$ with respect to $(\beta, \gamma, q_I, \pi_{0, I})$, for $t \in \lceil T \rceil$. Then $\det \mathbf{J}_{\lceil k \rceil} = \det \tilde{\mathbf{A}}_{\lceil k \rceil}$ for every $k \leq \min\{4, T\}$, and $\mathbf{A}_k$ has full column rank if and only if the first $k$ columns of $\mathbf{J}$ are linearly independent.
\end{lemma}
\begin{proof}
We first show that there is a strictly lower triangular matrix $\mathbf{H} \in \mathbb{R}^{T \times T}$, depending only on the pre-change pair, with $\mathbf{J} = (\mathbf{I}_T + \mathbf{H}) \tilde{\mathbf{A}}$, and then deduce both claims from this factorisation. Fix $D \in \mathbb{R}^4$, with $\delta_0 = \delta_{\pi, I}$ and $\delta = \big(\delta_{\beta}, \delta_{\gamma}, \delta_{q, I}\big)^\top$ as in Section~\ref{sec:SIRmodel}, and let $\bsigma_t \in \mathbb{R}^3$ be the derivative of $\balpha^{\circ}_t$ in the direction $D$. Then $\bsigma_0 = \bPi \delta_0 = \bell_0$, and $\bone_3^\top \bsigma_t = 0$, as $\balpha^{\circ}_t \in \mathbb{S}^3$ at every parameter. Differentiating \eqref{eq:baselineTrajectoryGeneral} with the chain rule, and using \eqref{eq:KderivativeGeneral}, \eqref{eq:oneStepOperatorsGeneral}, and \eqref{eq:UtGeneral}, gives a recursion for $\bsigma_t$. In detail, for $\epsilon \in \mathbb{R}$ small enough, let $\balpha^{\circ}_t(\epsilon)$ be the baseline trajectory \eqref{eq:baselineTrajectoryGeneral} at the parameters $(\beta, \gamma, q_I, \pi_{0, I})^\top + \epsilon D$, so that $\balpha^{\circ}_t(0) = \balpha^{\circ}_t$ and $\balpha^{\circ}_t(\epsilon) = \balpha^{\circ}_t + \epsilon \bsigma_t + o(\epsilon)$. By \eqref{eq:baselineTrajectoryGeneral}, $\balpha^{\circ}_{t + 1}(\epsilon)$ is the row vector $\balpha^{\circ}_t(\epsilon)^\top$ multiplied by the kernel $\mathbf{K}_{\balpha^{\circ}_t(\epsilon)}\big(\theta^{\star} + \epsilon \delta\big)$, and both factors depend on $\epsilon$. The product rule therefore gives
\begin{equation*}
\begin{split}
\bsigma_{t + 1} & = \frac{\mathrm{d}}{\mathrm{d}\epsilon}\bigg\vert_{\epsilon = 0} \Big[ \balpha^{\circ}_t(\epsilon)^\top \mathbf{K}_{\balpha^{\circ}_t(\epsilon)}\big(\theta^{\star} + \epsilon \delta\big) \Big]^\top \\
& = \big[ \bsigma_t^\top \mathbf{K}^{\circ}_t \big]^\top + \bigg[ (\balpha^{\circ}_t)^\top \frac{\mathrm{d}}{\mathrm{d}\epsilon}\bigg\vert_{\epsilon = 0} \mathbf{K}_{\balpha^{\circ}_t(\epsilon)}\big(\theta^{\star} + \epsilon \delta\big) \bigg]^\top .
\end{split}
\end{equation*}
$(\bar{\bx}, \theta) \mapsto \mathbf{K}_{\bar{\bx}}(\theta)$ is continuously differentiable by Assumption~\ref{ass:continuity}(a) and the derivative is $\mathbf{K}'_t[\delta, \bsigma_t]$, see \eqref{eq:KderivativeGeneral}, which is defined because $\bone_3^\top \bsigma_t = 0$. By \eqref{eq:oneStepOperatorsGeneral}, $\big[ (\balpha^{\circ}_t)^\top \mathbf{K}'_t[\delta, \bsigma_t] \big]^\top = \mathbf{K}^{\partial\theta}_t \delta + \mathbf{K}^{\partial\bx}_t \bsigma_t$, which gives the first equality below. The second equality is \eqref{eq:UtGeneral} at $\bx = \bsigma_t$, since $\bsigma_t - \balpha^{\circ}_t\, \bone_3^\top \bsigma_t = \bsigma_t$. Altogether,
\begin{equation*}
\bsigma_{t + 1} = \big[ \bsigma_t^\top \mathbf{K}^{\circ}_t \big]^\top + \mathbf{K}^{\partial\theta}_t \delta + \mathbf{K}^{\partial\bx}_t \bsigma_t = \mathbf{U}_t \bsigma_t + \mathbf{K}^{\partial\theta}_t \delta ,
\end{equation*}
and hence $\mathbf{J}^{t + 1, \cdot} D = q_I \bsigma^I_{t + 1} + \balpha^{\circ, I}_{t + 1} \delta_{q, I} = q_I \be_I^\top \big( \mathbf{U}_t \bsigma_t + \mathbf{K}^{\partial\theta}_t \delta \big) + \balpha^{\circ, I}_{t + 1} \delta_{q, I}$. The perturbation $\bell_t$ of the filter follows the same recursion, except that the update step removes the design row from the $I$-coordinate. Indeed, the $I$-coordinate of $\mathbf{U}_t \bell_t + \mathbf{K}^{\partial\theta}_t \delta$ is $\Omega_t D$ as shown in the display before \eqref{eq:lSIR}. Its $S$- and $R$-coordinates coincide with those of $\bell_{t + 1}$ in \eqref{eq:lSIR}, since in these coordinates the update vector $\bone_3 - \bq^{\circ}$ equals one and $\dot{\bq} \delta$ vanishes. Its $I$-coordinate is $\Omega_t D$, whereas the $I$-coordinate of $\bell_{t + 1}$ is $(1 - q_I) \Omega_t D - \balpha^{\circ, I}_{t + 1} \delta_{q, I}$, which differs from $\Omega_t D$ by $q_I \Omega_t D + \balpha^{\circ, I}_{t + 1} \delta_{q, I}$. Hence
\begin{equation*}
\bell_{t + 1} = \begin{pmatrix}
\zeta^{\circ}_t \bell^S_t - \balpha^{\circ, S}_{t + 1} h_t\\
\Omega_t D - \big( q_I \Omega_t D + \balpha^{\circ, I}_{t + 1} \delta_{q, I} \big)\\
\bell^R_t + \big(1 - \chi\big) \bell^I_t + \balpha^{\circ, I}_t \chi \delta_{\gamma}
\end{pmatrix}
= \mathbf{U}_t \bell_t + \mathbf{K}^{\partial\theta}_t \delta - \big( q_I \Omega_t D + \balpha^{\circ, I}_{t + 1} \delta_{q, I} \big) \be_I .
\end{equation*}
By \eqref{eq:designMatrixBaseline} and the definition of $\tilde{\mathbf{A}}$ before Corollary~\ref{cor:CTSIR}, $\tilde{\mathbf{A}}^{t + 1, \cdot} = q_I \Omega_t + \balpha^{\circ, I}_{t + 1} \be_{q_I}^\top$, and $\be_{q_I}^\top D = \delta_{q, I}$. So the bracket in the last display is $\tilde{\mathbf{A}}^{t + 1, \cdot} D$, and since $\Omega_t D = \be_I^\top \big( \mathbf{U}_t \bell_t + \mathbf{K}^{\partial\theta}_t \delta \big)$, we obtain
\begin{equation*}
\bell_{t + 1} = \mathbf{U}_t \bell_t + \mathbf{K}^{\partial\theta}_t \delta - \big( \tilde{\mathbf{A}}^{t + 1, \cdot} D \big) \be_I , \qquad \tilde{\mathbf{A}}^{t + 1, \cdot} D = q_I \be_I^\top \big( \mathbf{U}_t \bell_t + \mathbf{K}^{\partial\theta}_t \delta \big) + \balpha^{\circ, I}_{t + 1} \delta_{q, I} .
\end{equation*}
Consequently, $\boldsymbol{\varsigma}_t \coloneqq \bsigma_t - \bell_t$ satisfies $\boldsymbol{\varsigma}_0 = \bzeros_3$ and $\boldsymbol{\varsigma}_{t + 1} = \mathbf{U}_t \boldsymbol{\varsigma}_t + \big( \tilde{\mathbf{A}}^{t + 1, \cdot} D \big) \be_I$, and $\mathbf{J}^{t + 1, \cdot} D = \tilde{\mathbf{A}}^{t + 1, \cdot} D + q_I \be_I^\top \mathbf{U}_t \boldsymbol{\varsigma}_t$. Unrolling the recursion for $\boldsymbol{\varsigma}_t$ yields, for $t = 0, \ldots, T - 1$,
\begin{equation*}
\mathbf{J}^{t + 1, \cdot} = \tilde{\mathbf{A}}^{t + 1, \cdot} + \sum_{s = 1}^{t} q_I\, \be_I^\top \mathbf{U}_t \mathbf{U}_{t - 1} \cdots \mathbf{U}_s \be_I\, \tilde{\mathbf{A}}^{s, \cdot} ,
\end{equation*}
which is $\mathbf{J} = (\mathbf{I}_T + \mathbf{H}) \tilde{\mathbf{A}}$ with $\mathbf{H}^{t + 1, s} \coloneqq q_I \be_I^\top \mathbf{U}_t \cdots \mathbf{U}_s \be_I$ for $s \leq t$ and $\mathbf{H}^{t + 1, s} \coloneqq 0$ for $s > t$. It depends only on the pre-change pair, as the matrices $\mathbf{U}_t$ are built from the baseline alone. Restricting to the first $k$ rows and columns gives $\mathbf{J}_{\lceil k \rceil} = (\mathbf{I}_k + \mathbf{H}_{\lceil k \rceil}) \tilde{\mathbf{A}}_{\lceil k \rceil}$, where $\mathbf{H}_{\lceil k \rceil}$, the block of the first $k$ rows and columns of $\mathbf{H}$, is strictly lower triangular, and hence $\det \mathbf{J}_{\lceil k \rceil} = \det \tilde{\mathbf{A}}_{\lceil k \rceil}$. Finally, $\mathbf{I}_T + \mathbf{H}$ is invertible, since it is lower triangular with all diagonal entries equal to one and hence has determinant one, and the rows of $\tilde{\mathbf{A}}$ are those of $\mathbf{A}$ multiplied by the positive factors $\big( q_I \balpha^{\circ, I}_t \big)^{1 \slash 2}$, so the first $k$ columns of $\mathbf{J}$, of $\tilde{\mathbf{A}}$, and of $\mathbf{A}$ have the same rank.
\end{proof}

\begin{lemma}\label{lemma:noiseFreePrevalenceSIR}
Consider the setting of Section~\ref{sec:SIRmodel}, and let $\theta^0_{\lfloor T \rfloor} \in \Theta_T^{0}$. Then $\bmu_t\big(\theta^0; \bnu^{\circ}\big) = \bnu^{\circ}_t$ for every $t \in \lceil T \rceil$ if and only if $q^0_I\, \balpha^I_t\big(\theta^0\big) = q_I \balpha^{\circ, I}_t$ for every $t \in \lceil T \rceil$.
\end{lemma}
\begin{proof}
Write $\bnu_t(\theta^0) \coloneqq \bq\big(\theta^0_t\big) \odot \balpha_t(\theta^0)$ for the noise-free emissions of $\theta^0_{\lfloor T \rfloor}$. We prove both implications of the lemma at once: we assume that one of the two identities holds, it does not matter which, and deduce that both hold. To this end, note that the second identity at time $t$ is equivalent to $\bnu_t(\theta^0) = \bnu^{\circ}_t$. The $S$- and $R$-coordinates of both vectors vanish by \eqref{eq:SIRrestrictions}, and their $I$-coordinates are $q_I\big(\theta^0_t\big)\, \balpha^I_t\big(\theta^0\big)$ and $q_I \balpha^{\circ, I}_t$, where $q_I\big(\theta^0_t\big) = q^0_I$ as $\theta^0_{\lfloor T \rfloor}$ is a no-change vector.

We now show by induction over $t$ that $\blambda_t\big(\theta^0; \bnu^{\circ}\big) = \balpha_t(\theta^0)$ for every $t \in \lfloor T \rfloor$ and $\bmu_t\big(\theta^0; \bnu^{\circ}\big) = \bnu_t(\theta^0) = \bnu^{\circ}_t$ for every $t \in \lceil T \rceil$. At $t = 0$ both trajectories start at $\bpi_0\big(\theta^0_0\big)$, by \eqref{rec:DGP_asym} and \eqref{rec:filter_asym}. Now let $t \in \lceil T \rceil$ and assume that $\blambda_{t - 1}\big(\theta^0; \bnu^{\circ}\big) = \balpha_{t - 1}(\theta^0)$. As this vector has total mass $1$, the normalisation in \eqref{rec:filter_asym} has no effect, so the prediction step of \eqref{rec:filter_asym} coincides with the step of \eqref{rec:DGP_asym}, and $\blambda_{t \vert t - 1}\big(\theta^0; \bnu^{\circ}\big) = \balpha_t(\theta^0)$. Hence $\bmu_t\big(\theta^0; \bnu^{\circ}\big) = \bq\big(\theta^0_t\big) \odot \balpha_t(\theta^0) = \bnu_t(\theta^0)$. Here the assumed identity enters. Under the first identity, $\bmu_t\big(\theta^0; \bnu^{\circ}\big) = \bnu^{\circ}_t$, so that $\bnu_t(\theta^0) = \bnu^{\circ}_t$, and under the second identity, $\bnu_t(\theta^0) = \bnu^{\circ}_t$ by the equivalence shown above. In both cases the data $\bnu^{\circ}_t$ that the update step adds coincide with the emissions $\bnu_t(\theta^0)$ predicted by the filter. The update step of \eqref{rec:filter_asym} therefore gives
\begin{equation*}
\begin{split}
\blambda_t\big(\theta^0; \bnu^{\circ}\big) & = \bnu^{\circ}_t + \big( \bone_3 - \bq\big(\theta^0_t\big) \big) \odot \balpha_t(\theta^0) \\
& = \bq\big(\theta^0_t\big) \odot \balpha_t(\theta^0) + \big( \bone_3 - \bq\big(\theta^0_t\big) \big) \odot \balpha_t(\theta^0) = \balpha_t(\theta^0) ,
\end{split}
\end{equation*}
which completes the induction.
\end{proof}

By Lemmas~\ref{lemma:designJacobianSIR} and~\ref{lemma:noiseFreePrevalenceSIR}, both substantive assumptions only concern the prevalence curve. On the observed scale, this curve follows an SIR recursion with three parameters, and these three parameters, together with the first prevalence, determine the four parameters of the model.

For the rest of this paragraph we put $\varkappa \coloneqq \beta (1 - \pi_{0, I})\, e^{-\beta \pi_{0, I}}$. Since $\balpha^{\circ, S}_1 = (1 - \pi_{0, I})\, e^{-\beta \pi_{0, I}}$ by \eqref{eq:baselineRecursionSIR}, $\varkappa = \beta \balpha^{\circ, S}_1$. We moreover write $\nu^{\circ}_t \coloneqq \bnu^{\circ, I}_t = q_I \balpha^{\circ, I}_t$ for the prevalence curve on the observed scale and $\Upsilon_t \coloneqq \nu^{\circ}_1 + \cdots + \nu^{\circ}_t$ for its cumulative sums, with $\Upsilon_0 \coloneqq 0$, and we put
\begin{equation*}
\psi_t(x) \coloneqq \frac{1}{\nu^{\circ}_t} \int_{\Upsilon_{t - 1}}^{\Upsilon_t} e^{-x z}\, \mathrm{d}z = \frac{e^{-x \Upsilon_{t - 1}} \big( 1 - e^{-x \nu^{\circ}_t} \big)}{x\, \nu^{\circ}_t}, \quad x > 0 ,
\end{equation*}
which is the average of $e^{-xz}$ over the interval $[\Upsilon_{t - 1}, \Upsilon_t]$.

\begin{lemma}\label{lemma:observedScaleSIR}
Consider the setting of Section~\ref{sec:SIRmodel}. Then $\nu^{\circ}_{t + 1} = \nu^{\circ}_t \big( \chi + \varkappa\, \psi_t(\beta \slash q_I) \big)$ for every $t \in \lceil T - 1 \rceil$. The same holds for every no-change vector $\theta^0_{\lfloor T \rfloor} \in \Theta_T^{0}$, with its parameters in place of $(\beta, \gamma, q_I, \pi_{0, I})$ and its prevalence curve $q^0_I \balpha^I_t\big(\theta^0\big)$ in place of $\nu^{\circ}_t$.
\end{lemma}
\begin{proof}
We write $x \coloneqq \beta \slash q_I$, so that $\beta \balpha^{\circ, I}_t = x \nu^{\circ}_t$. By \eqref{eq:baselineRecursionSIR}, $\balpha^{\circ, S}_t = \balpha^{\circ, S}_1 e^{-x \Upsilon_{t - 1}}$. Hence, since $e^{-x \Upsilon_{t - 1}} \big(1 - e^{-x \nu^{\circ}_t}\big) = x \nu^{\circ}_t\, \psi_t(x)$, we obtain
\begin{equation*}
\balpha^{\circ, I}_{t + 1} = \balpha^{\circ, S}_t \big( 1 - e^{-x \nu^{\circ}_t} \big) + \chi \balpha^{\circ, I}_t = \beta \balpha^{\circ, S}_1\, \balpha^{\circ, I}_t\, \psi_t(x) + \chi \balpha^{\circ, I}_t = \balpha^{\circ, I}_t \big( \chi + \varkappa\, \psi_t(x) \big) .
\end{equation*}
Multiplying by $q_I$ gives the claim. The computation only uses \eqref{eq:baselineRecursionSIR}, which holds for the trajectory generated by every no-change vector.
\end{proof}

\begin{lemma}\label{lemma:reparametrisationSIR}
Consider the setting of Section~\ref{sec:SIRmodel}. The map $\mathcal{R} \colon (\beta, \gamma, q_I, \pi_{0, I}) \mapsto (\nu^{\circ}_1, \chi, \varkappa, \beta \slash q_I)$, with $\nu^{\circ}_1 = q_I \big( (1 - \pi_{0, I}) (1 - e^{-\beta \pi_{0, I}}) + \pi_{0, I} \chi \big)$ by \eqref{eq:baselineRecursionSIR}, is injective on $(0, \infty)^3 \times (0, 1)$, and its Jacobian determinant is $\chi \beta e^{-\beta \pi_{0, I}} \big( \chi + \beta (1 - \pi_{0, I}) \big) \slash q_I > 0$.
\end{lemma}
\begin{proof}
Let $(\nu^{\circ}_1, \chi, \varkappa, x) = \mathcal{R}(\beta, \gamma, q_I, \pi_{0, I})$, and let $\xi_I \coloneqq q_I \pi_{0, I}$ and $\xi_S \coloneqq q_I (1 - \pi_{0, I})$ be the initial prevalence and the initial susceptible fraction on the observed scale. Then $\beta \pi_{0, I} = x \xi_I$ and $\varkappa = x \xi_S e^{-x \xi_I}$, so that
\begin{equation*}
\nu^{\circ}_1 = \xi_S \big( 1 - e^{-x \xi_I} \big) + \xi_I \chi = \frac{\varkappa}{x} \big( e^{x \xi_I} - 1 \big) + \xi_I \chi .
\end{equation*}
We show that the four parameters can be recovered from the value $(\nu^{\circ}_1, \chi, \varkappa, x)$ of $\mathcal{R}$, which proves injectivity. To this end, let $f(v) \coloneqq \varkappa \big( e^{x v} - 1 \big) \slash x + v \chi$ for $v \geq 0$, so that the display says $f(\xi_I) = \nu^{\circ}_1$. As $f'(v) = \varkappa e^{x v} + \chi > 0$, the function $f$ is strictly increasing, and the equation $f(v) = \nu^{\circ}_1$ has at most one solution $v \geq 0$. Since $f$ is built from the value of $\mathcal{R}$ only, every parameter vector with the value $(\nu^{\circ}_1, \chi, \varkappa, x)$ has the same $\xi_I$, namely this solution. Solving $\varkappa = x \xi_S e^{-x \xi_I}$ for $\xi_S$ then gives $\xi_S = \varkappa e^{x \xi_I} \slash x$, so $\xi_S$ is determined by the value of $\mathcal{R}$ as well. Finally, the four parameters are functions of $(\xi_I, \xi_S, \chi, x)$: $q_I = \xi_I + \xi_S$, $\pi_{0, I} = \xi_I \slash q_I$, $\beta = x q_I$, and $\gamma = -\log \chi$. Hence two parameter vectors with the same value of $\mathcal{R}$ coincide, and $\mathcal{R}$ is injective.

For the Jacobian determinant we expand along the row of $\chi$, whose only non-zero entry is $\partial \chi \slash \partial \gamma = -\chi$. The remaining $3 \times 3$ matrix, with rows $\nu^{\circ}_1$, $\varkappa$, and $x$ and columns $\beta$, $q_I$, and $\pi_{0, I}$, is
\begin{equation*}
\begin{pmatrix}
q_I \pi_{0, I} \balpha^{\circ, S}_1 & \balpha^{\circ, I}_1 & q_I \big( \chi - 1 + e^{-\beta \pi_{0, I}} + \beta \balpha^{\circ, S}_1 \big) \\
\balpha^{\circ, S}_1 (1 - \beta \pi_{0, I}) & 0 & -\beta e^{-\beta \pi_{0, I}} \big( 1 + \beta (1 - \pi_{0, I}) \big) \\
1 \slash q_I & -\beta \slash q_I^2 & 0
\end{pmatrix},
\end{equation*}
and a direct computation shows that its determinant is $-q_I^{-1} \beta e^{-\beta \pi_{0, I}} \big( \chi + \beta (1 - \pi_{0, I}) \big)$. Indeed, adding $\beta \slash q_I$ times the first column to the second column does not change the determinant, and it turns the last row into $(1 \slash q_I, 0, 0)$ and the first two entries of the second column into $\balpha^{\circ, I}_1 + \beta \pi_{0, I} \balpha^{\circ, S}_1$ and $\beta q_I^{-1} \balpha^{\circ, S}_1 (1 - \beta \pi_{0, I})$. Expanding along the last row, the determinant equals
\begin{equation*}
\begin{split}
& \frac{1}{q_I} \det \begin{pmatrix}
\balpha^{\circ, I}_1 + \beta \pi_{0, I} \balpha^{\circ, S}_1 & q_I \big( \chi - 1 + e^{-\beta \pi_{0, I}} + \beta \balpha^{\circ, S}_1 \big) \\
\beta q_I^{-1} \balpha^{\circ, S}_1 (1 - \beta \pi_{0, I}) & -\beta e^{-\beta \pi_{0, I}} \big( 1 + \beta (1 - \pi_{0, I}) \big)
\end{pmatrix} \\
& \qquad = -\frac{\beta}{q_I} \Big[ \big( \balpha^{\circ, I}_1 + \beta \pi_{0, I} \balpha^{\circ, S}_1 \big)\, e^{-\beta \pi_{0, I}} \big( 1 + \beta (1 - \pi_{0, I}) \big) \\
& \qquad \qquad + \balpha^{\circ, S}_1 (1 - \beta \pi_{0, I}) \big( \chi - 1 + e^{-\beta \pi_{0, I}} + \beta \balpha^{\circ, S}_1 \big) \Big] .
\end{split}
\end{equation*}
We insert $\balpha^{\circ, S}_1 = (1 - \pi_{0, I}) e^{-\beta \pi_{0, I}}$ and $\balpha^{\circ, I}_1 = (1 - \pi_{0, I}) \big( 1 - e^{-\beta \pi_{0, I}} \big) + \pi_{0, I} \chi$, both by \eqref{eq:baselineRecursionSIR}. The square bracket then becomes $e^{-\beta \pi_{0, I}}$ times
\begin{equation*}
\begin{split}
& \big( 1 + \beta (1 - \pi_{0, I}) \big) \big[ (1 - \pi_{0, I}) \big( 1 - e^{-\beta \pi_{0, I}} \big) + \pi_{0, I} \chi + \pi_{0, I}\, \beta (1 - \pi_{0, I}) e^{-\beta \pi_{0, I}} \big] \\
& \qquad + (1 - \pi_{0, I}) (1 - \beta \pi_{0, I}) \big[ \chi - \big( 1 - e^{-\beta \pi_{0, I}} \big) + \beta (1 - \pi_{0, I}) e^{-\beta \pi_{0, I}} \big] .
\end{split}
\end{equation*}
We collect the terms containing $\chi$, those containing $\beta (1 - \pi_{0, I}) e^{-\beta \pi_{0, I}}$, and those containing $(1 - \pi_{0, I}) \big( 1 - e^{-\beta \pi_{0, I}} \big)$. The first two groups have the same coefficient $\pi_{0, I} \big( 1 + \beta (1 - \pi_{0, I}) \big) + (1 - \pi_{0, I}) (1 - \beta \pi_{0, I}) = 1$. The third group has the coefficient $\big( 1 + \beta (1 - \pi_{0, I}) \big) - (1 - \beta \pi_{0, I}) = \beta$. The display therefore equals
\begin{equation*}
\chi + \beta (1 - \pi_{0, I}) e^{-\beta \pi_{0, I}} + \beta (1 - \pi_{0, I}) \big( 1 - e^{-\beta \pi_{0, I}} \big) = \chi + \beta (1 - \pi_{0, I}) ,
\end{equation*}
which proves the value of the determinant. Multiplying it by $-\chi$ gives the claim.
\end{proof}

\begin{lemma}\label{lemma:WsignSIR}
Consider the setting of Section~\ref{sec:SIRmodel}, and let $T \geq 3$. For $x > 0$ we put
\begin{equation}\label{eq:W4SIR}
\mathcal{W}(x) \coloneqq \det \begin{pmatrix} 1 & \psi_1(x) & \psi_1'(x) \\ 1 & \psi_2(x) & \psi_2'(x) \\ 1 & \psi_3(x) & \psi_3'(x) \end{pmatrix} .
\end{equation}
Then $\mathcal{W}(x) < 0$ for every $x > 0$.
\end{lemma}
\begin{proof}
We first write $\mathcal{W}(x)$ as an integral of a simpler determinant. Row $t$ of the matrix in \eqref{eq:W4SIR} is the average of $v_x(z) \coloneqq \big(1, e^{-xz}, -z e^{-xz}\big)$ over $z \in [\Upsilon_{t - 1}, \Upsilon_t]$, i.e.~it equals $\big(\nu^{\circ}_t\big)^{-1} \int_{\Upsilon_{t - 1}}^{\Upsilon_t} v_x(z)\, \mathrm{d}z$. For the first entry this holds since the interval has length $\nu^{\circ}_t$, for the second entry it is the definition of $\psi_t$, and for the third entry it follows by differentiating the definition of $\psi_t$ under the integral sign, which is allowed as the integrand is smooth and the interval is compact. As the determinant is multilinear in its rows, it is a linear function of each row when the other two rows are held fixed, and a linear function may be taken inside an integral. Applied to the first row, this gives $\mathcal{W}(x) = \big(\nu^{\circ}_1\big)^{-1} \int_{\Upsilon_0}^{\Upsilon_1} \det \mathbf{X}(z_1)\, \mathrm{d}z_1$, where $\mathbf{X}(z_1)$ is the matrix in \eqref{eq:W4SIR} with its first row replaced by $v_x(z_1)$. Applying it once more, inside this integral, to the second row, and then to the third row, gives
\begin{equation*}
\mathcal{W}(x) = \frac{1}{\nu^{\circ}_1 \nu^{\circ}_2 \nu^{\circ}_3} \int_{\Upsilon_0}^{\Upsilon_1} \int_{\Upsilon_1}^{\Upsilon_2} \int_{\Upsilon_2}^{\Upsilon_3} \mathcal{V}_x(z_1, z_2, z_3)\, \mathrm{d}z_3\, \mathrm{d}z_2\, \mathrm{d}z_1 ,
\end{equation*}
where $\mathcal{V}_x(z_1, z_2, z_3)$ denotes the determinant of the $3 \times 3$ matrix whose row $s$ is $v_x(z_s) = \big(1, e^{-x z_s}, -z_s e^{-x z_s}\big)$, for $s \in \{1, 2, 3\}$. Since $z_1 < z_2 < z_3$ in the interior of the domain of integration, and the boundary has measure zero, it suffices to show that $\mathcal{V}_x(z_1, z_2, z_3) < 0$ for $x > 0$ and $z_1 < z_2 < z_3$.

We next show that $\mathcal{V}_x(z_1, z_2, z_3)$ does not vanish. Suppose that $\mathcal{V}_x(z_1, z_2, z_3) = 0$ for some $x > 0$ and $z_1 < z_2 < z_3$. Then the three columns of the matrix are linearly dependent, so there is $(a_0, a_1, a_2) \neq (0, 0, 0)$ with $a_0 + a_1 e^{-x z_s} - a_2 z_s e^{-x z_s} = 0$ for $s \in \{1, 2, 3\}$. In other words, the non-trivial combination $a_0 + a_1 e^{-xz} - a_2 z e^{-xz}$ vanishes at $z_1$, $z_2$, and $z_3$. Multiplying it by $e^{xz} > 0$ does not change its zeros, so $\mathcal{P}(z) \coloneqq a_0 e^{xz} + a_1 - a_2 z$ vanishes at $z_1$, $z_2$, and $z_3$ as well. This is impossible if $a_0 \neq 0$. Indeed, $\mathcal{P}'$ would then have a zero in $(z_1, z_2)$ and one in $(z_2, z_3)$ by Rolle's theorem, and applying Rolle's theorem to $\mathcal{P}'$ between these two zeros, $\mathcal{P}''$ would have a zero. However, $\mathcal{P}''(z) = a_0 x^2 e^{xz} \neq 0$ for every $z$. If $a_0 = 0$, then $\mathcal{P}(z) = a_1 - a_2 z$ is affine, and it is not identically zero, as $(a_1, a_2) \neq (0, 0)$. Such a function has at most one zero, namely $a_1 \slash a_2$ if $a_2 \neq 0$ and none if $a_2 = 0$, so it cannot vanish at three distinct points either. Hence $\mathcal{V}_x(z_1, z_2, z_3) \neq 0$ whenever $x > 0$ and $z_1 < z_2 < z_3$.

It remains to determine the sign. The set of all $(x, z_1, z_2, z_3)$ with $x > 0$ and $z_1 < z_2 < z_3$ is an intersection of open half-spaces, hence convex and in particular connected, and $\mathcal{V}_x(z_1, z_2, z_3)$ is continuous in $(x, z_1, z_2, z_3)$. As it does not vanish on this set, it has a constant sign there by the intermediate value theorem, and it suffices to find one point at which it is negative. To this end, we fix $z_1 < z_2 < z_3$ and let $x \downarrow 0$. Subtracting the first column from the second, and then $x^{-1}$ times the new second column from the third, does not change the determinant and gives the matrix with rows $\big(1, e^{-x z_s} - 1, -z_s e^{-x z_s} - x^{-1} \big( e^{-x z_s} - 1 \big) \big)$. A Taylor expansion of the exponential function shows that its second entry is $-x z_s + \mathcal{O}\big(x^2\big)$ and its third entry is $x z_s^2 \slash 2 + \mathcal{O}\big(x^2\big)$. Taking the factor $-x$ out of the second column and $x \slash 2$ out of the third leaves, up to $\mathcal{O}(x)$, the Vandermonde matrix with rows $\big(1, z_s, z_s^2\big)$, whose determinant is $\prod_{1 \leq s < t \leq 3} (z_t - z_s)$. Hence
\begin{equation*}
\mathcal{V}_x(z_1, z_2, z_3) = -\frac{x^2}{2} \prod_{1 \leq s < t \leq 3} (z_t - z_s) + \mathcal{O}\big(x^3\big) \qquad \text{as } x \downarrow 0 ,
\end{equation*}
which is negative for small $x$, as $z_1 < z_2 < z_3$. Hence $\mathcal{V}_x < 0$ on the whole set, and $\mathcal{W}(x) < 0$ for every $x > 0$.
\end{proof}

\begin{proposition}[The four-parameter case]\label{prop:fourDimBaseline}
Let $k = 4$ and $T \geq 4$. Then:
\begin{itemize}
\item[(i)] $\det \tilde{\mathbf{A}}_{\lceil 4 \rceil} < 0$ at every pre-change pair, so $\mathbf{A}_4$ has full column rank and Assumption~\ref{ass:fullRank} holds, for every $\tau$.
\item[(ii)] Assumption~\ref{ass:identifiabilityBaseline} holds.
\item[(iii)] $C_4 > 0$ for every $4 \leq \tau \leq T - 1$, with the bound \eqref{eq:CTlowerSIR}.
\end{itemize}
\end{proposition}
\begin{proof}
(i) We show that
\begin{equation}\label{eq:det4SIR}
\det \tilde{\mathbf{A}}_{\lceil 4 \rceil} = \det \mathbf{J}_{\lceil 4 \rceil} = \nu^{\circ}_1 \nu^{\circ}_2 \nu^{\circ}_3\, \varkappa\, \mathcal{W}(\beta \slash q_I)\, \frac{\chi \beta e^{-\beta \pi_{0, I}} \big( \chi + \beta (1 - \pi_{0, I}) \big)}{q_I} < 0 .
\end{equation}
This proves (i), since the first four rows of $\mathbf{A}_4$ are then linearly independent, and $\mathbf{A}_4$ has full column rank for every $T \geq 4$. The first equality in \eqref{eq:det4SIR} is Lemma~\ref{lemma:designJacobianSIR} with $k = 4$, and the inequality follows from Lemma~\ref{lemma:WsignSIR}, as all other factors are positive. For the second equality, we factorise $\mathbf{J}_{\lceil 4 \rceil}$ by the chain rule and compute the determinants of both factors.

\emph{Factorisation.} By the chain rule, $\mathbf{J}_{\lceil 4 \rceil}$ is the product of two Jacobians, that of $(\nu^{\circ}_1, \ldots, \nu^{\circ}_4)$ with respect to $(\nu^{\circ}_1, \chi, \varkappa, \beta \slash q_I)$ and that of $\mathcal{R}$. This factorisation holds because, by Lemma~\ref{lemma:observedScaleSIR}, the prevalences $\nu^{\circ}_2$, $\nu^{\circ}_3$, and $\nu^{\circ}_4$ are obtained from $\nu^{\circ}_1$ by three steps of a recursion with parameters $(\chi, \varkappa, \beta \slash q_I)$, so that $(\nu^{\circ}_1, \ldots, \nu^{\circ}_4)$ depends on $(\beta, \gamma, q_I, \pi_{0, I})$ only through $\mathcal{R}$. By Lemma~\ref{lemma:reparametrisationSIR}, the determinant of the second factor is $\chi \beta e^{-\beta \pi_{0, I}} \big( \chi + \beta (1 - \pi_{0, I}) \big) \slash q_I$. It remains to show that the determinant of the first factor is $\nu^{\circ}_1 \nu^{\circ}_2 \nu^{\circ}_3\, \varkappa\, \mathcal{W}(\beta \slash q_I)$.

\emph{Reduction to three prevalences.} The first prevalence $\nu^{\circ}_1$ is at the same time the first entry of $(\nu^{\circ}_1, \ldots, \nu^{\circ}_4)$ and the first entry of $\mathcal{R}$, so its gradient with respect to $(\nu^{\circ}_1, \chi, \varkappa, \beta \slash q_I)$ is $(1, 0, 0, 0)$. The first factor hence has the row $(1, 0, 0, 0)$ for $t = 1$, and expanding its determinant along this row shows that it equals the determinant of the Jacobian of $(\nu^{\circ}_2, \nu^{\circ}_3, \nu^{\circ}_4)$ with respect to $(\chi, \varkappa, \beta \slash q_I)$ at fixed $\nu^{\circ}_1$.

\emph{The remaining $3 \times 3$ determinant.} By Lemma~\ref{lemma:observedScaleSIR}, in which $\psi_t$ depends on $\nu^{\circ}_1, \ldots, \nu^{\circ}_t$ only, the differential of $\nu^{\circ}_{t + 1}$ is $\nu^{\circ}_t \big( \mathrm{d}\chi + \psi_t\, \mathrm{d}\varkappa + \varkappa\, \psi_t'\, \mathrm{d}(\beta \slash q_I) \big)$, with $\psi_t$ and $\psi_t'$ evaluated at $\beta \slash q_I$, plus a linear combination of $\mathrm{d}\nu^{\circ}_2, \ldots, \mathrm{d}\nu^{\circ}_t$; no multiple of $\mathrm{d}\nu^{\circ}_1$ appears, as $\nu^{\circ}_1$ is held fixed. Hence the row of this Jacobian for $\nu^{\circ}_{t + 1}$ is $\nu^{\circ}_t \big( 1, \psi_t, \varkappa\, \psi_t' \big)$ plus a linear combination of its rows for $\nu^{\circ}_2, \ldots, \nu^{\circ}_t$. Subtracting these combinations, starting with the last row, does not change the determinant and leaves the matrix with rows $\nu^{\circ}_t \big( 1, \psi_t, \varkappa\, \psi_t' \big)$, $t \in \{1, 2, 3\}$. Taking $\nu^{\circ}_t$ out of each row and $\varkappa$ out of the last column, its determinant is $\nu^{\circ}_1 \nu^{\circ}_2 \nu^{\circ}_3\, \varkappa\, \mathcal{W}(\beta \slash q_I)$ by \eqref{eq:W4SIR}, which proves \eqref{eq:det4SIR}.

(ii) Let $\theta^0_{\lfloor T \rfloor} \in \Theta_T^{0}$ be a no-change vector of case $k = 4$ with parameters $\big(\beta^0, \gamma^0, q^0_I, \pi^0_{0, I}\big)$ and $\bmu_t\big(\theta^0; \bnu^{\circ}\big) = \bnu^{\circ}_t$ for every $t \in \lceil T \rceil$, and write $\chi^0 \coloneqq e^{-\gamma^0}$ and $\varkappa^0 \coloneqq \beta^0 (1 - \pi^0_{0, I}) e^{-\beta^0 \pi^0_{0, I}}$. By Lemma~\ref{lemma:noiseFreePrevalenceSIR}, its prevalence curve coincides with $(\nu^{\circ}_t)_{t \in \lceil T \rceil}$. The functions $\psi_t$ are built from this common curve, and Lemma~\ref{lemma:observedScaleSIR}, applied to $\theta^{\circ}$ and to $\theta^0_{\lfloor T \rfloor}$, gives, for $t \in \{1, 2, 3\}$,
\begin{equation*}
\frac{\nu^{\circ}_{t + 1}}{\nu^{\circ}_t} = \chi + \varkappa\, \psi_t(\beta \slash q_I) = \chi^0 + \varkappa^0\, \psi_t\big(\beta^0 \slash q^0_I\big) .
\end{equation*}
Since $e^{-xz}$ is strictly decreasing in $z$ and the intervals $[\Upsilon_{t - 1}, \Upsilon_t]$ are consecutive, $\psi_1(x) > \psi_2(x) > \psi_3(x)$ for $x > 0$. Subtracting the equation for $t = 1$ from the other two therefore gives $\varkappa \big( \psi_t - \psi_1 \big)(\beta \slash q_I) = \varkappa^0 \big( \psi_t - \psi_1 \big)\big(\beta^0 \slash q^0_I\big) \neq 0$ for $t \in \{2, 3\}$, and dividing yields $\mathcal{Q}(\beta \slash q_I) = \mathcal{Q}\big(\beta^0 \slash q^0_I\big)$, where $\mathcal{Q}(x) \coloneqq \big( \psi_3(x) - \psi_1(x) \big) \slash \big( \psi_2(x) - \psi_1(x) \big)$. The function $\mathcal{Q}$ is differentiable on $(0, \infty)$, since every $\psi_t$ is and its denominator does not vanish, and the quotient rule gives
\begin{equation*}
\mathcal{Q}'(x) = \frac{\big( \psi_2(x) - \psi_1(x) \big) \big( \psi_3'(x) - \psi_1'(x) \big) - \big( \psi_2'(x) - \psi_1'(x) \big) \big( \psi_3(x) - \psi_1(x) \big)}{\big( \psi_2(x) - \psi_1(x) \big)^2} .
\end{equation*}
Subtracting the first row of the matrix in \eqref{eq:W4SIR} from the other two does not change its determinant and gives the matrix with rows $\big( 1, \psi_1, \psi_1' \big)$, $\big( 0, \psi_2 - \psi_1, \psi_2' - \psi_1' \big)$, and $\big( 0, \psi_3 - \psi_1, \psi_3' - \psi_1' \big)$, all evaluated at $x$. Hence $\mathcal{Q}'(x) = \mathcal{W}(x) \slash \big( \psi_2(x) - \psi_1(x) \big)^2$, which is negative for every $x > 0$ by Lemma~\ref{lemma:WsignSIR}. As $(0, \infty)$ is an interval, the mean value theorem shows that $\mathcal{Q}$ is strictly decreasing on it. A strictly decreasing function is injective, so $\beta^0 \slash q^0_I = \beta \slash q_I$. Now, the difference of the equations for $t = 2$ and $t = 1$ above reads $\varkappa \big( \psi_2 - \psi_1 \big)(x) = \varkappa^0 \big( \psi_2 - \psi_1 \big)(x)$, and as $\psi_2(x) - \psi_1(x) \neq 0$, this gives $\varkappa^0 = \varkappa$. Inserting this into the equation for $t = 1$, both sides contain the same term $\varkappa\, \psi_1(x)$, so that $\chi^0 = \chi$. As the first prevalences coincide as well, Lemma~\ref{lemma:reparametrisationSIR} gives $\big(\beta^0, \gamma^0, q^0_I, \pi^0_{0, I}\big) = (\beta, \gamma, q_I, \pi_{0, I})$, that is, $\theta^0_{\lfloor T \rfloor} = \theta^{\circ}$.

(iii) By (i), $\tilde{\mathbf{A}}_{\lceil 4 \rceil}$ is invertible, so \eqref{eq:CTlowerSIR} applies for $4 \leq \tau \leq T - 1$.
\end{proof}

By Lemma~\ref{lemma:nestedCases}, Proposition~\ref{prop:fourDimBaseline} carries over to every case $k \leq 4$. If $T \geq 4$, then $\mathbf{A}_k$ has full column rank and Assumption~\ref{ass:identifiabilityBaseline} holds, and $C_k \geq C_4 > 0$ for $4 \leq \tau \leq T - 1$, in all four cases and without any restriction of the parameter box. Identifiability can nevertheless be weak. Numerically, we found parameter vectors far apart that produce almost the same prevalence curve, and at the parameters of Section~\ref{sec:simulations} the constant $C_4$ can be more than ten times smaller than $C_1$. This is in line with the outliers observed with three and four unknown parameters in Section~\ref{sec:sim_null}.

\subsection{Proof of Proposition~\ref{prop:largeChangeOneDim}}\label{sec:proofLargeChanges}

Lemma~\ref{lemma:CTcomparableD} bounds $-\mathcal{C}_T$ from below by the squared distance between the observation path of the truth and the paths the no-change model can produce. For a truth $\theta^{\star, N}_{\lfloor T \rfloor} \in \Theta_T$ with emission means $\bnu_t \coloneqq \bnu_t\big(\theta^{\star, N}_{\lfloor t \rfloor}\big)$, that distance is
\begin{equation}\label{eq:pathDistance}
\mathcal{D}_T\big(\theta^{\star, N}_{\lfloor T \rfloor}\big) \coloneqq \inf_{\theta^0_{\lfloor T \rfloor} \in \Theta_T^{0}} \bigg( \sum_{t = 1}^{T} \sum_{i \in \mathcal{S}} \Big( \bmu_t\big(\theta^0; \bnu\big)^{(i)} - \bnu_t^{(i)} \Big)^2 \bigg)^{1 \slash 2} ,
\end{equation}
with $\bmu_t\big(\theta^0; \bnu\big)$ the emission means \eqref{rec:filter_asym} produced by the no-change vector $\theta^0_{\lfloor T \rfloor}$, in the notation of Section~\ref{sec:largeKLalternative}.

\begin{lemma}\label{lemma:CTcomparableD}
Suppose Assumptions~\ref{ass:compact},~\ref{ass:continuity}, and~\ref{ass:support} hold. For any $\theta^{\star, N}_{\lfloor T \rfloor} \in \Theta_{T,\tau}^{1}$,
\begin{equation}\label{eq:CTlowerD}
-\mathcal{C}_T\big(\theta^{\star,0}_{\lfloor T \rfloor}, \theta^{\star, N}_{\lfloor T \rfloor}\big)
\;\geq\; \frac{1}{4 (1 + T)}\; \mathcal{D}_T\big(\theta^{\star, N}_{\lfloor T \rfloor}\big)^2 .
\end{equation}
\end{lemma}
\begin{proof}
Fix a no-change vector $\theta^0_{\lfloor T \rfloor} \in \Theta_T^{0}$. As $\bnu$ is the emission trajectory of the truth, $\bmu_t\big(\theta^0; \bnu\big) = \bmu^{\infty}_t\big(\theta^0_{\lfloor t \rfloor}\big)$ for every $t \in \lceil T \rceil$, and the summands of \eqref{eq:pathDistance} with $i \notin \mathcal{S}_t$ vanish, both means being zero on the degenerate pairs by Lemma~\ref{lemma:degeneratePairs}, so that the inner sum may equivalently be read over the active pairs $\mathcal{I}$ of \eqref{eq:activePairs}. Step~3 of the proof of Lemma~\ref{lemma:klQuadraticMain}, applied with $\theta^0_{\lfloor T \rfloor}$ in the role of the candidate and $\theta^{\star, N}_{\lfloor T \rfloor}$ in that of the truth, therefore gives
\begin{equation}
-\mathcal{C}_T\big(\theta^0_{\lfloor T \rfloor}, \theta^{\star, N}_{\lfloor T \rfloor}\big) \;\geq\; \frac{1}{4(1+T)} \sum_{t = 1}^{T} \sum_{i \in \mathcal{S}} \Big( \bmu_t\big(\theta^0; \bnu\big)^{(i)} - \bnu_t^{(i)} \Big)^2 .
\end{equation}
The left side is smallest at $\theta^{\star,0}_{\lfloor T \rfloor}$, which maximises $\mathcal{C}_T\big(\cdot, \theta^{\star, N}_{\lfloor T \rfloor}\big)$ over $\Theta_T^{0}$, so taking the infimum over $\theta^0_{\lfloor T \rfloor} \in \Theta_T^{0}$ on both sides gives \eqref{eq:CTlowerD}.
\end{proof}

\begin{proof}[Proof of Proposition~\ref{prop:largeChangeOneDim}]
By Lemma~\ref{lemma:CTcomparableD}, it suffices to bound $\mathcal{D}_T$ from below by a multiple of $\abs{\Delta_{\beta}}$. Since $\mathcal{S} = \{I\}$ and each summand is non-negative, it is enough to consider $(t, i) = (1, I)$ and $(t, i) = (\tau + 1, I)$. Step~1 fixes the notation and the bounds on the trajectory that both estimates use, Step~2 derives the estimate at the first observation, Step~3 the one at the first observation after the change, and Step~4 balances the two against each other.

\emph{Step 1: lower bounds for $\balpha$.} A no-change vector has a single free parameter $\beta^0 \in [\beta_-, \beta_+]$, and we write $\beta$ and $\beta + \Delta_{\beta}$ for the pre- and post-change values of the truth, with $\Delta_{\beta}$ as in Section~\ref{sec:SIRmodel}. Throughout, $v \coloneqq \abs{\beta^0 - \beta}$ measures how far a candidate lies from the pre-change value. Let $\balpha_t \coloneqq \balpha_t\big(\theta^{\star, N}_{\lfloor t \rfloor}\big)$ and let $\blambda_t\big(\beta^0\big) \coloneqq \blambda_t\big(\theta^0; \bnu\big)$ be the recursion run at $\beta^0$ with the emission means of the truth as input. Since $\balpha_{t + 1}^{(I)} \geq \balpha_t^{(I)} e^{-\gamma}$ and $\balpha_{t + 1}^{(S)} \geq \balpha_t^{(S)} e^{-\beta_+}$, for any $t \in \lfloor T \rfloor$,
\begin{equation}\label{eq:trajBounds}
\balpha_t^{(I)} \geq \pi_{0, I}\, e^{-\gamma T} \eqqcolon \underline{\alpha}_I > 0,
\qquad
\balpha_t^{(S)} \geq \big(1 - \pi_{0, I}\big) e^{-\beta_+ T} \eqqcolon \underline{\alpha}_S > 0.
\end{equation}
Similarly, we also have that $\blambda_t\big(\beta^0\big)^{(S)} \geq \underline{\alpha}_S$: we have that $\blambda_0\big(\beta^0\big)^{(S)} = \pi_{0, S} = 1 - \pi_{0, I}$ by \eqref{eq:SIRrestrictions}. The prediction step of \eqref{rec:filter_asym} multiplies the $S$-coordinate by $e^{-\beta^0 \bar{\blambda}_{t - 1}(\beta^0)^{(I)}} \geq e^{-\beta_+}$. The update step leaves that coordinate unchanged as $q_S = 0$. Iterating over the at most $T$ steps gives $\blambda_t\big(\beta^0\big)^{(S)} \geq \big(1 - \pi_{0, I}\big) e^{-\beta_+ t} \geq \underline{\alpha}_S$. Combined with the upper bound of Lemma~\ref{lemma:massBounds}, it confines the total mass to the corridor $\bone_3^\top \blambda_t\big(\beta^0\big) \in [\underline{\alpha}_S, 1 + T]$, on which the two Lipschitz constants of Step~3 are taken.
Next we show that
\begin{equation}\label{eq:fixedPointAtTruth}
\blambda_\tau\big(\beta\big) = \balpha_\tau .
\end{equation}
By Lemma~\ref{lemma:identity_infinity_pal}, running \eqref{rec:filter_asym} at $\theta^{\star, N}_{\lfloor T \rfloor}$ with input $\bnu$ returns $\balpha_t$ at every $t$. Now $\blambda_\tau$ depends on $\theta_0, \ldots, \theta_\tau$ only, and there $\theta^{\star, N}$ carries $\beta$, so the two recursions are identical up to time $\tau$, which gives \eqref{eq:fixedPointAtTruth}.

\emph{Step 2: the first observation.} We show that
\begin{equation}\label{eq:c1c2OneDim}
\big\vert \bmu_1\big(\beta^0\big)^{(I)} - \bnu_1^{(I)} \big\vert \geq c_1 v,
\qquad \text{ with }
c_1 \coloneqq q_I \big(1 - \pi_{0, I}\big) \pi_{0, I}\, e^{-\beta_+}.
\end{equation}
Let $g(b) \coloneqq q_I \big[ \pi_{0, S} \big(1 - e^{-b \pi_{0, I}}\big) + \pi_{0, I} e^{-\gamma} \big]$, then $\bmu_1\big(\beta^0\big)^{(I)} = g\big(\beta^0\big)$ and, since $\tau \geq 1$, $\bnu_1^{(I)} = g\big(\beta\big)$. As $g'(b) = q_I \pi_{0, S} \pi_{0, I} e^{-b \pi_{0, I}} \geq c_1$ for $b \in [\beta_-, \beta_+]$, because $\pi_{0, S} = 1 - \pi_{0, I}$ by \eqref{eq:SIRrestrictions} and $b \pi_{0, I} \leq \beta_+$ there, the mean value theorem gives \eqref{eq:c1c2OneDim}.

\emph{Step 3: the first observation after the change.} That observation is made at time $\tau + 1$, which is an observation time because $\tau \leq T - 1$. We show that
\begin{equation}\label{eq:postChangeOneDim}
\big\vert \bmu_{\tau + 1}\big(\beta^0\big)^{(I)} - \bnu_{\tau + 1}^{(I)} \big\vert \geq c_2 \abs{\Delta_{\beta}} - \big( c_2 + L_{\blambda} L_{\Phi} \big) v,
\qquad \text{ with }
c_2 \coloneqq q_I\, \underline{\alpha}_S\, \underline{\alpha}_I\, e^{-\beta_+},
\end{equation}
and $L_{\blambda}$ and $L_{\Phi}$ are the Lipschitz constants of \eqref{eq:L1L2OneDim} below. Let $\Phi(b, \bx) \coloneqq q_I \big[ \bx^{(S)} \big(1 - e^{-b \bar{\bx}^{(I)}}\big) + \bx^{(I)} e^{-\gamma} \big]$, such that $\bmu_{\tau + 1}\big(\beta^0\big)^{(I)} = \Phi\big(\beta^0, \blambda_\tau(\beta^0)\big)$ and $\bnu_{\tau + 1}^{(I)} = \Phi\big(\beta + \Delta_{\beta}, \balpha_\tau\big)$. Let
\begin{equation}\label{eq:L1L2OneDim}
L_{\blambda} \coloneqq \max_{s \in \lceil T - 1 \rceil}\ \sup_{\theta^{\star, N}_{\lfloor T \rfloor} \in \Theta_{T,s}^{1}}\ \sup_{b \neq b'} \frac{\norm{\blambda_s(b) - \blambda_s(b')}_1}{\abs{b - b'}},
\quad \text{and} \quad
L_{\Phi} \coloneqq \sup_{b \in [\beta_-, \beta_+]} \operatorname{Lip}\big( \Phi(b, \cdot) \big),
\end{equation}
where $\operatorname{Lip}(f)$ denotes the smallest Lipschitz constant of a map $f$, here taken with respect to $\norm{\cdot}_1$ in the vector argument, on the region singled out by \eqref{eq:trajBounds} and the mass bounds of Step~1. Both are finite by Assumption~\ref{ass:continuity}: on that region each $\blambda_s(b)$ is a composition of continuously differentiable maps whose normalisation has a denominator bounded below by $\underline{\alpha}_S$, so both maps are Lipschitz on the compact sets involved, with constants depending only on the quantities listed in the statement. Taking the maximum over $s$ makes $L_{\blambda}$ free of $\tau$. Moreover $\partial_{b} \Phi\big(b, \balpha_\tau\big) = q_I\, \balpha_\tau^{(S)}\, \balpha_\tau^{(I)}\, e^{-b \balpha_\tau^{(I)}} \geq c_2$ for $b \in [\beta_-, \beta_+]$ by \eqref{eq:trajBounds}, since $\bar{\balpha}_\tau = \balpha_\tau$. Hence, applying the triangle inequality, the Lipschitz property of $\Phi\big(\beta^0, \cdot\big)$, the identity \eqref{eq:fixedPointAtTruth}, the definition of $L_{\blambda}$, the mean value theorem, and $\abs{\beta^0 - \beta - \Delta_{\beta}} \geq \abs{\Delta_{\beta}} - v$, gives
\begin{equation}
\begin{split}
\big\vert \bmu_{\tau + 1}\big(\beta^0\big)^{(I)} - \bnu_{\tau + 1}^{(I)} \big\vert
& = \big\vert \Phi\big(\beta^0, \blambda_\tau(\beta^0)\big) - \Phi\big(\beta + \Delta_{\beta}, \balpha_\tau\big) \big\vert\\
& \geq \big\vert \Phi\big(\beta^0, \balpha_\tau\big) - \Phi\big(\beta + \Delta_{\beta}, \balpha_\tau\big) \big\vert\\
& \qquad - \big\vert \Phi\big(\beta^0, \blambda_\tau(\beta^0)\big) - \Phi\big(\beta^0, \balpha_\tau\big) \big\vert\\
& \geq \big\vert \Phi\big(\beta^0, \balpha_\tau\big) - \Phi\big(\beta + \Delta_{\beta}, \balpha_\tau\big) \big\vert - L_{\Phi} \norm{\blambda_\tau\big(\beta^0\big) - \balpha_\tau}_1\\
& = \big\vert \Phi\big(\beta^0, \balpha_\tau\big) - \Phi\big(\beta + \Delta_{\beta}, \balpha_\tau\big) \big\vert - L_{\Phi} \norm{\blambda_\tau\big(\beta^0\big) - \blambda_\tau\big(\beta\big)}_1\\
& \geq c_2 \abs{\beta^0 - \beta - \Delta_{\beta}} - L_{\blambda} L_{\Phi}\, \abs{\beta^0 - \beta}\\
& \geq c_2 \big( \abs{\Delta_{\beta}} - v \big) - L_{\blambda} L_{\Phi}\, v
= c_2 \abs{\Delta_{\beta}} - \big( c_2 + L_{\blambda} L_{\Phi} \big) v .
\end{split}
\end{equation}

\emph{Step 4: combining the two terms.} For every $\beta^0$ the sum in \eqref{eq:pathDistance} is at least the larger of the squares of \eqref{eq:c1c2OneDim} and \eqref{eq:postChangeOneDim}, so
\begin{equation}\label{eq:tradeOffOneDim}
\mathcal{D}_T \;\geq\; \inf_{v \geq 0}\ \max\Big\{ c_1 v,\ c_2 \abs{\Delta_{\beta}} - (c_2 + L_{\blambda} L_{\Phi})\, v \Big\}
\;=\; \frac{c_1 c_2}{c_1 + c_2 + L_{\blambda} L_{\Phi}}\, \abs{\Delta_{\beta}}.
\end{equation}
The equality follows from the facts that the first term is increasing in $v$ from $0$ and the second is decreasing from $c_2 \abs{\Delta_{\beta}}$, so the infimum is attained where they cross, at $v_0 = c_2 \abs{\Delta_{\beta}} \slash (c_1 + c_2 + L_{\blambda} L_{\Phi})$, with value $c_1 v_0$. All four constants are strictly positive and depend only on $T$, $\beta_-$, $\beta_+$, $\gamma$, $q_I$, and $\pi_{0, I}$, so \eqref{eq:CTlowerD} gives \eqref{eq:largeChangeOneDim} with
\begin{equation}\label{eq:cOneDim}
c \coloneqq \frac{1}{4 (1 + T)} \left( \frac{c_1 c_2}{c_1 + c_2 + L_{\blambda} L_{\Phi}} \right)^{2}.
\end{equation}
Since \eqref{eq:largeChangeOneDim} holds at every truth in $\Theta_{T,\tau}^{1,N}$ with a constant free of it, $N \inf \Delta_{\beta}^2 \to \infty$ implies Assumption~\ref{ass:largeKLalternative}.
\end{proof}

\newpage
\bibliography{references}
\end{document}